\documentclass[12pt]{article}
\usepackage[letterpaper,margin=1in]{geometry}
\usepackage{setspace}
\usepackage{placeins}
\usepackage{amsmath,amssymb,amsthm}
\usepackage{booktabs}
\usepackage{tabularx}
\usepackage{array}
\usepackage{enumitem}
\usepackage{xcolor}
\usepackage{graphicx}
\usepackage[round]{natbib}
\usepackage{xurl}
\usepackage{pdfpages}
\usepackage[colorlinks=true,linkcolor=blue!60!black,citecolor=blue!60!black,urlcolor=blue!60!black]{hyperref}

\newcommand{\osfmain}{\href{https://osf.io/r5hbw}{osf.io/r5hbw}}
\newcommand{\osfcsl}{\href{https://osf.io/xd3gf}{osf.io/xd3gf}}%
\newcommand{\Var}{\operatorname{Var}}
\newcommand{\Cov}{\operatorname{Cov}}
\newcommand{\SE}{\mathit{SE}}
\newcommand{\Tfull}{T2_{\text{full}}}
\newcommand{\Thalf}{T2_{\text{half}}}

\theoremstyle{plain}
\newtheorem{proposition}{Proposition}
\newtheorem{lemma}{Lemma}
\newtheorem{corollary}{Corollary}

\theoremstyle{definition}
\newtheorem{definition}{Definition}
\theoremstyle{remark}

\setlist[itemize]{leftmargin=1.5em, itemsep=2pt}
\newcommand{\spacingset}{\doublespacing}%

\title{Model-estimation error and the reliability of model-derived player metrics: evidence from soccer and basketball}
\author{ Tianyu Guan\thanks{Corresponding author. Email: \texttt{tguan@yorku.ca}.}\\
Department of Mathematics and Statistics, York University,\\
Toronto, Canada, and TY Sports Analytics Inc., Canada\\[1ex]
Yang Zhou\\
TY Sports Analytics Inc., Canada\\[1ex]
and Haixu Wang\\
Department of Mathematics and Statistics, University of Calgary,\\
Calgary, Canada}
\date{}

\begin{document}
\maketitle
\spacingset

\begin{abstract}
When a player metric is evaluated on the same games used to fit its model, holding the model fixed can distort estimates of both reliability and uncertainty. In a Gaussian random-effects model, when a player's fitted parameter enters the metric positively, as in value metrics with player parameters, fitting once overstates reliability and fixed-model intervals are too narrow; when it enters negatively, as in above-expected metrics with player offsets, reliability is understated, possibly sign-reversed. In general pipelines the direction also depends on a covariance condition and how fitting changes the metric's spread across players. In pre-registered analyses, fitting once gives a basketball possession-value metric reliability 0.70 where refitting gives 0.49, and shots above expectation with shooter offsets 0.12 where refitting gives 0.28; in a pre-registered replication it reports $-0.75$ for passes completed above expectation where refitting gives 0.69. In exploratory analyses, placebo players without true differences get 0.44 from fitting once and 0.02 from refitting (possession value), and fitting once favors published style features in an action-value model (0.34 to 0.59) that refitting does not support (0.33 to 0.20). Half-season pipeline reliability should be estimated by refitting in each half, and standard errors checked on refitted, never fit-once, metrics.
\end{abstract}

{\raggedright\noindent\textit{Keywords:} split-half reliability; empirical Bayes; bootstrap intervals; cross-fitting; pre-registration\par}

\section{Introduction}
\label{sec:intro}

Player metrics used to scout, sign and select players are increasingly functions of fitted models. A possession-value metric credits a basketball player with the change in the expected value of a possession that a fitted model attributes to the player's actions \citep{Cervone2016}; action-value metrics in soccer do the same with fitted classifiers \citep{Decroos2019}; and metrics ``above expectation'' subtract what a fitted model would have expected. The model is fitted to the same data on which the players are evaluated. The reliability of such metrics is commonly checked with a split-half correlation \citep[Sec.~5.5]{Davis2024ml}, and their precision with a bootstrap over games \citep{Franks2016}; when the model is fitted on the same season and held fixed, both treat the fitted model as known. How often published metrics are evaluated in this way we cannot say; we show what happens when they are.

\begin{figure}[htbp]
  \centering
  \includegraphics[width=0.78\linewidth]{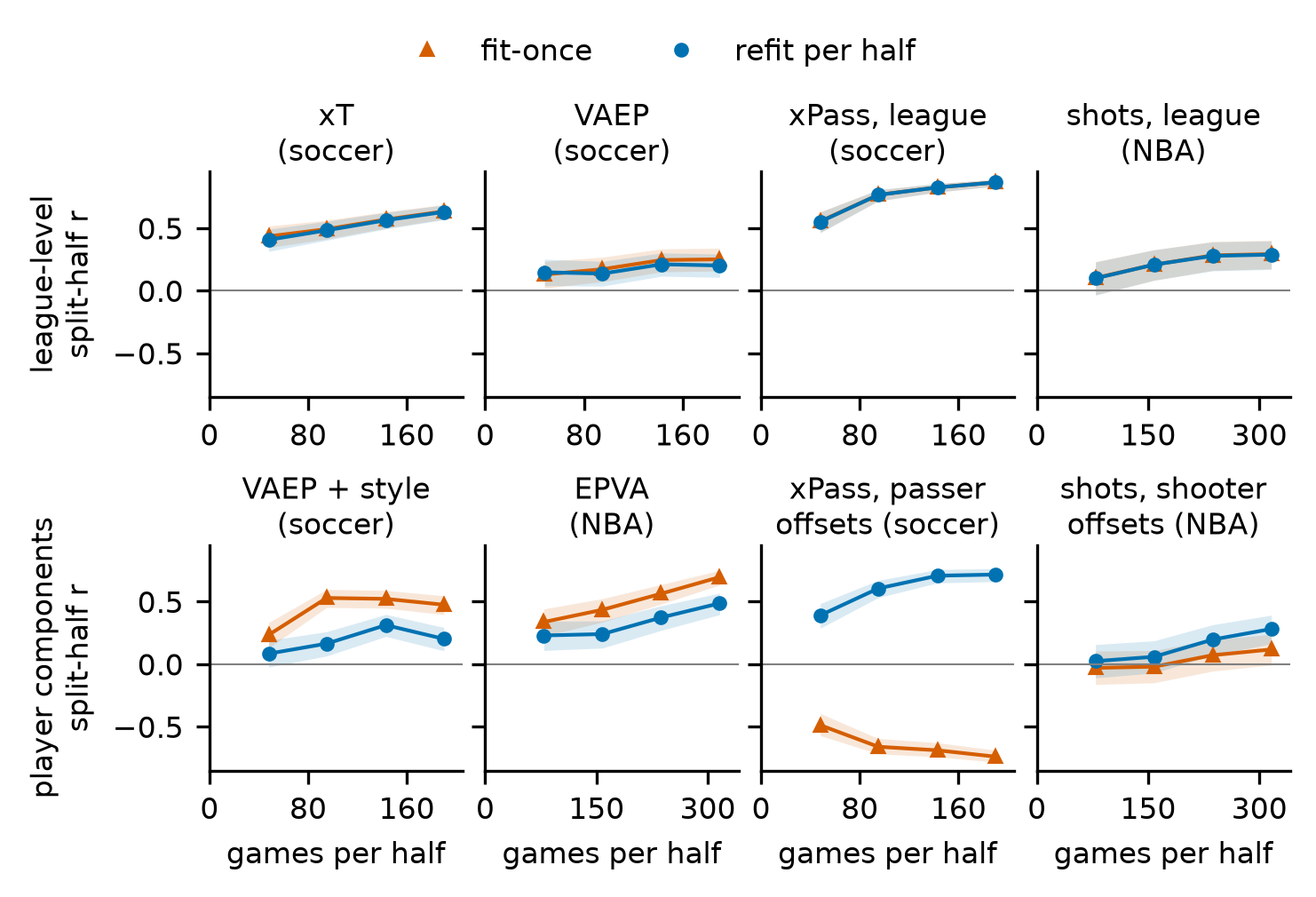}
  \caption{Split-half reliability against the number of games per half for eight model-derived player metrics, under fit-once (triangles) and refit per half (circles), with 95\% Fisher $z$ bands. Top row: models with league-level parameters only (xT, VAEP and passes above expectation, xPass, in soccer, EPL 2015/16; shots above expectation with a league model in basketball, NBA 2015--16). Bottom row: models with player components, value-type (VAEP with player-style features; EPVA) and above-expected with player offsets (xPass with passer offsets; shots with shooter offsets). The 100\% points of xT, the two shot metrics and EPVA are the registered analyses of Section~\ref{sec:cases}, and those of the two VAEP panels the corrective rerun with corrected features (Section~\ref{sec:cases-design}; Table~\ref{tab:splithalf}); the xPass metrics and all subsets are exploratory (Supplement~S3.5): nested random subsets of each half's games, thresholds scaled, both estimators on the same players. The curves coincide or nearly coincide in the top row (VAEP: within $0.05$) and separate in the bottom row. Public data only; the replication is in Figure~\ref{fig:csl-splithalf}.}
  \label{fig:curves}
\end{figure}

We show that ignoring the model's estimation error misstates both. In a Gaussian random-effects model the direction of the error is set by how the player's own fitted effect enters the metric, the \emph{sign of leakage}, which can usually be read from the metric's construction; in more general pipelines it also depends on how the player's observations move the fitted model and on how fitting changes the spread of the metric across players (Section~\ref{sec:theory}). Figure~\ref{fig:curves} shows the consequence. For metrics from models with only league-level parameters of fixed dimension, the split-half reliability is approximately the same whether the model is fitted once on the season or refitted in each half. For metrics with a player component the two separate, in opposite directions: in these cases fit-once gives value-type metrics a higher reliability and metrics above an expectation that contains the player's own offset a lower one.

The negative case has a simple explanation. Suppose the expectation contains a player offset estimated on the whole season that absorbs the player's mean outcome, so that it is approximately the average of the two halves. The metric of half A is then approximately $\bar y_A - (\bar y_A + \bar y_B)/2 = (\bar y_A - \bar y_B)/2$ and that of half B its negative, and their correlation across players is $-1$, whatever the players' true differences. Real data come close: in the replication of Section~\ref{sec:csl}, passes completed above expectation with passer offsets have a fit-once split-half of $-0.753$, while refitting the model in each half gives $0.689$. In the positive case both halves share the estimation error of the player's own full-season estimate, and the correlation counts it as signal. The same sign governs intervals: a bootstrap that holds the model fixed gives intervals that are too narrow under positive leakage and too wide under negative leakage, where refitting absorbs part of the player's own luck.

That reusing data to estimate individual parameters biases second moments is known (Section~\ref{sec:related}). To our knowledge, what has not been given is a sign criterion for model-derived performance metrics, together with its consequences for intervals, quantified across sports and tested in pre-registered analyses. Our contributions are three:
\begin{enumerate}[label=(\arabic*), leftmargin=2em]
  \item \emph{one pipeline, errors in opposite directions}: a sign criterion, exact in a Gaussian random-effects model and at first order under stated conditions in general pipelines, under which fitting once overstates the reliability of metrics whose player component enters positively and understates, possibly reversing, that of metrics above an expectation containing the player's own offset (Sections~\ref{sec:setup}--\ref{sec:simulations});
  \item \emph{one source for reliability and interval errors, and a self-check that hides both}: for each player the variance that a fixed-model bootstrap misses has the sign of the leakage, and the half-versus-half check of standard errors, on fit-once metrics with fixed-model standard errors, passes whatever the leakage in the Gaussian random-effects model, because the two errors cancel (Proposition~\ref{prop:ztest}), and in the case studies looks well calibrated for a metric whose reliability is overstated by $0.21$; resampling with refitting has failure modes of its own (Supplement Proposition~S4);
  \item \emph{evidence and limits of use}: pre-registered analyses in soccer and basketball, a pre-registered replication on independent tracking data, placebo players with no true differences, and the choice among candidate metrics that an analyst would make with and without refitting (Sections~\ref{sec:cases}, \ref{sec:csl}).
\end{enumerate}
What we identify are risk conditions: a fitted component that can identify the player enters the metric, and reliability is assessed on the data used to fit it. Such components arise when an expectation is adjusted for the player or a flexible model uses features that identify players (Section~\ref{sec:related}). The cases with the largest effects (VAEP with player style, passes above expectation with passer offsets, a reconstructed possession-value metric) demonstrate the mechanism, and the replication uses player features published on its data; whether a published metric meets these conditions has to be checked metric by metric.
Proofs, designs and further results are in the Supplementary Material (S1--S5).

\section{Related work}
\label{sec:related}

\paragraph{Leakage, circular analysis and quadratic forms.} \citet{Katahira2024} show for computational models of behavior that a hierarchical model fitted jointly to two sessions raises the test--retest correlation of the point estimates, and that the model-derived correlation can be underestimated, for reasons left open; the mechanism there is a shared prior, not the sign with which a player's own parameter enters a metric. Using the same data to select and to estimate is the circular analysis, or ``double dipping'', of \citet{Kriegeskorte2009}; in statistics the same problem is met by selective inference and by data splitting or fission \citep{Gao2024clust,Leiner2025}. A split-half covariance of fitted metrics is a quadratic form in estimated parameters, whose plug-in bias, $\operatorname{tr}(A\Var[\hat\beta])$ for $\hat\beta^\top A\hat\beta$, can be of either sign because $A$ need not be positive semi-definite \citep{Kline2020}; shared estimation error making a plug-in correlation negative is the limited-mobility bias of \citet{Andrews2008} \citep[see also][]{Bonhomme2023}, and an error that enters two quantities with opposite signs produces the spurious negative correlation known as division bias \citep{Borjas1980}. Our sign criterion is a special case of this algebra (Supplement Corollary~S1); it adds a reading of the sign from the construction of a metric and the consequences for reliability ratios and intervals.

\paragraph{Sports metrics.} \citet{Franks2016} introduced meta-metrics for sports statistics; they resample each team's games and recompute end-of-season metrics, and applied to a model-derived metric with the fitted model held fixed, this is our fixed-model baseline. Split-half and season-to-season correlations are common checks of a sports indicator's reliability \citep[Sec.~5.5]{Davis2024ml}, without attention to whether the model is refitted. \citet{Baron2024} report split-half correlations of goals above expectation close to zero with a data provider's expected-goals model, without an expectation that absorbs the player's own offset. \citet{VanRoy2020} report split-half correlations for xT and VAEP with models fitted on another season, the reliability of a fixed instrument rather than of the pipeline. The mechanism closest to negative leakage in sports is described by \citet{Davis2024xg}: an expected-goals model trained on elite finishers' shots absorbs part of their finishing ability, a statement about the level of the metric rather than its reliability. Metrics in which the player's own estimate enters positively are common, from regularized adjusted plus-minus \citep{Sill2010} to player effects estimated on the data for which they are reported in baseball, American football, soccer and ice hockey \citep{Deshpande2017,Yurko2019,Kharrat2020,Gramacy2013}. The opposite construction is less common, but a player-adjusted expected-goals model absorbs part of a shooter's finishing ability \citep{Scholtes2024}, so that a goals-above-expectation metric built on it would load negatively on the player's own estimate. To our knowledge, negative leakage has not been treated as a problem of reliability, and the observation that fixed-model intervals of such metrics are too wide has not been made.

\section{Setup}
\label{sec:setup}

\subsection{Data and the paired half-season design}
\label{sec:setup-data}

Consider one season with $P$ players of interest. The games are split into two halves, $k \in \{1, 2\}$, by the parity of their position in date order (or of the round), and every observation belongs to its game's half. A \emph{model-derived metric} for player $i$ in half $k$ is obtained by fitting a model with parameter $\theta$ on a set of games $S$ and computing a per-player summary of the half's data under the fitted model,
\begin{equation}
  M_{ik} = g_i\!\left(\hat\theta(D_S),\, D_k\right),
  \label{eq:metric}
\end{equation}
as for action values summed over a player's actions (xT, VAEP), expected-possession-value added (EPVA) or a player's outcomes above a fitted expectation. The \emph{split-half reliability} is the Pearson correlation of $M_{i1}$ and $M_{i2}$ across players, all estimators of one metric being compared on the same players; the player is the unit of analysis and the game the unit of resampling.

\subsection{What is estimated}
\label{sec:setup-targets}

Three reliabilities can be meant. \emph{Instrument reliability} (T1) is that of a model fitted elsewhere, on another season say, and used as a fixed measuring tool; scoring both halves with that model estimates it. \emph{Pipeline reliability} (T2), our target, is the correlation of the metric between two independent halves with the whole pipeline, model fitting included, rerun on each ($\Thalf$); it is what matters to an analyst who fits the model on the season's own data, and refit per half estimates it. \emph{Skill reliability} (T3) is that of the players' true skill under an ideal model and can be computed only in simulation. The fit-once split-half estimates none of the three (Supplement~S1.1). The full-season pipeline reliability $\Tfull$ that a user of a season-long metric would want cannot be observed from one season, and with shrinkage Spearman--Brown extrapolation from $\Thalf$ need not recover it; it is not estimated here. A high pipeline reliability does not mean that the metric keeps useful differences in ability: an above-expected metric whose values are nearly zero can still be highly reliable (Supplement~S3.9).

\subsection{Three ways to fit the model}
\label{sec:setup-estimators}

\begin{itemize}
  \item \emph{Fit-once.} One model is fitted on both halves, $\hat\theta(D_1 \cup D_2)$, and both halves are scored with it: the metric is computed from the season's model and the season is then split to assess it.
  \item \emph{Refit per half.} A separate model is fitted on each half, $M_{ik} = g_i(\hat\theta(D_k), D_k)$. This is the primary estimator.
  \item \emph{Cross-fit.} Each half is scored with the whole model, player-specific components included, fitted on the other half, $M_{i1} = g_i(\hat\theta(D_2), D_1)$ and conversely.
\end{itemize}
Each fit re-estimates every estimated component, style features included, from only the games the scheme specifies; structural choices and prespecified pseudo-counts are held fixed, and data-estimated hyperparameters are re-estimated whenever the pipeline is refitted. The refit bootstrap repeats the fit in each draw; the fixed-model bootstrap keeps the original fit and resamples games only for scoring. Refit per half yields independent estimation errors in the two halves if games are independent given the players' states, those states are stable over the season, and no data-driven component is shared between the halves; in the registered analyses every data-driven choice, early stopping included, is made within each half.

\subsection{The sign of leakage}
\label{sec:setup-types}

\begin{table}[htbp]
  \centering
  \small
  \caption{Three types of model-derived metric by the sign with which the player's own fitted parameter enters the metric, and the typical direction of the two errors studied: exact in the Gaussian random-effects model, and at first order in general pipelines conditional on the covariance condition of Proposition~\ref{prop:dominance}, $A_i \gtrless -\tfrac12 H_i$, which a positive entry does not guarantee there; across players the scale term of Corollary~\ref{cor:corr} also matters. ``Too narrow'' and ``too wide'' are in the sense of the half-versus-half diagnostic of Section~\ref{sec:setup-intervals}.}
  \label{tab:types}
  \begin{tabularx}{\linewidth}{@{}X l X X X@{}}
    \toprule
    Construction & Sign & Fit-once reliability & Fixed-model intervals & Examples \\
    \midrule
    Value-type metric with player-specific parameters, or a model whose features identify the player & positive & overstated & too narrow & EPVA; VAEP with player style \\
    \addlinespace
    Above-expected metric whose expectation contains the player's own offset, or uses features that identify the player & negative & understated, possibly with reversed sign, if the player's own data dominate & too wide, if the player's own data dominate & pass completion and shots above expectation with player offsets \\
    \addlinespace
    League-level model that cannot identify players & $\approx 0$, $O(1/P)$ & approximately unaffected & depends on the model & xT, VAEP, league-level pass and shot models \\
    \bottomrule
  \end{tabularx}
\end{table}

In the Gaussian random-effects model of Section~\ref{sec:theory} a half-season metric is
\begin{equation}
  M_{ik} = \beta\,\hat\theta_i + \gamma\,\bar y_{ik} + w_{ik},
  \label{eq:linear-metric}
\end{equation}
with $\hat\theta_i$ a player-specific fitted parameter, $\bar y_{ik}$ the player's raw outcome mean in half $k$ and $w_{ik}$ idiosyncratic noise. \emph{Plug-in (value-type)} metrics have $\beta = 1$, $\gamma = 0$: the fitted model is evaluated on the half's situations, as in EPVA, or in xT and VAEP, whose parameters are league-level. \emph{Above-expected} metrics have $\beta = -B \le 0$, $\gamma = 1$: the player's outcome minus a fitted expectation, with $B > 0$ when the expectation contains a player component, an explicit offset or features that identify the player. \emph{$\alpha$-type} metrics ($\beta = \alpha$, $\gamma = 1 - \alpha$) are used only to illustrate the dose--response.

What matters for the errors studied here is the sign with which the player's own fitted parameter enters the metric, the \emph{sign of leakage}\footnote{Leakage here is the dependence between the two halves that a shared fit creates, not data leakage in machine learning, where target information enters training or evaluation \citep{Kapoor2023}; deviation~8 (Supplement~S4) is an instance of the latter.} (Table~\ref{tab:types}). In the Gaussian random-effects model the directions in the table follow exactly. In general pipelines, Proposition~\ref{prop:dominance} gives a first-order sign condition for the change in a player's between-half covariance and the variance omitted by a fixed-model bootstrap; for the correlation across players, the change in the spread of expected scores also matters (Corollary~\ref{cor:corr}).

\subsection{Intervals and the half-versus-half \texorpdfstring{$z$}{z} test}
\label{sec:setup-intervals}

Per-player uncertainty is assessed by resampling games: the \emph{fixed-model bootstrap}, the game bootstrap of \citet{Franks2016} applied with the model held fixed, keeps the model fitted on the original games; the \emph{refit bootstrap} refits it on each resample; \emph{half-sampling} draws half of the games without replacement and rescales the variance, which avoids duplicated games. The target of an interval is the pipeline expectation $E[M_{ik} \mid \theta]$, what the metric would be without sampling and estimation error; it can be a shrunken quantity and is not the player's true ability (Supplement Proposition~S2). Standard errors are checked with the \emph{half-versus-half $z$ diagnostic},
\begin{equation}
  z_i = \frac{M_{i1} - M_{i2}}{\sqrt{\SE_{i1}^2 + \SE_{i2}^2}},
  \label{eq:ztest}
\end{equation}
on refit-per-half metrics. If the standard errors are correct, skill is stable between halves and the errors are independent across players, $\Var(z) \approx 1$ across players; $\Var(z) > 1$ then indicates standard errors that are small, and $\Var(z) < 1$ standard errors that are large, relative to the variation of the half-season difference. The statistic diagnoses the consistency of the standard errors of half-season differences; it is not a check of coverage. Because it is a variance across players within one split, it cannot reliably detect a model error $U$ common to all players: centering removes it completely when the standard errors are equal and leaves only $U(d_i^{-1} - \overline{d^{-1}})$ otherwise, $d_i$ being the denominator of $z_i$; differences in exposure or shrinkage between halves can shift it. We therefore also estimated the common component directly; it is $0.2$ to $1.7\%$ of the per-player resampling variance in our data (Supplement~S3). Split-half correlations carry Fisher $z$ intervals and $\Var(z)$ $\chi^2$ intervals, with players treated as independent; a team-cluster sensitivity analysis is reported in Section~\ref{sec:cases}.

\subsection{The leakage weight and a sensitivity diagnostic}
\label{sec:setup-lambda}

The \emph{leakage weight} $\lambda$ is the share of one half's metric that is determined by the other half's data through the fitted model: $0$ for refit per half, $\alpha/2$ for an $\alpha$-type metric without shrinkage and $1/2$ for a plug-in metric under fit-once in the linear model. The registered case studies also use a resampling statistic $\hat\lambda$, registered as an estimate of $\lambda$; we call it the \emph{cross-half sensitivity diagnostic}, because it measures how much the other half's data move a half's metric, not the amount of leakage (Supplement~S1).

\subsection{Registered and exploratory analyses}
\label{sec:setup-registered}

The case studies were pre-registered (\osfmain, 1 October 2026) before any split-half correlation, bootstrap interval, $\hat\lambda$ or $z$ statistic had been computed on real data, and an independent dataset was analyzed under an addendum registration (\osfcsl, 11 October 2026). Registered hypotheses are decided on point estimates by the registered rules, which are not by themselves statistical tests; every other result is labeled \emph{exploratory} and does not support or overturn a registered hypothesis.

\section{Theory}
\label{sec:theory}

This section works out what ignoring model-estimation error does to a split-half correlation, to a bootstrap interval and to the half-versus-half $z$ diagnostic. Its organizing result is a sign criterion at two levels: exact in a Gaussian random-effects model with a metric linear in the fitted parameter (Sections~\ref{sec:theory-leakage}--\ref{sec:theory-crossfit}), and at first order, under conditions, for general pipelines (Section~\ref{sec:theory-general}). Proofs, the remaining propositions and the assumptions are in Supplement~S1.

\subsection{A Gaussian random-effects model, the leakage weight and the split-half correlation}
\label{sec:theory-leakage}

Players $i = 1, \dots, P$ have true skills $\theta_i \sim N(\mu, \tau^2)$, the normal random-effects model of parametric empirical Bayes \citep{Morris1983}, so that $\tau^2$ is the between-player variance. In half $k \in \{1, 2\}$ the player's outcome mean is $\bar y_{ik} = \theta_i + e_{ik}$ with $e_{ik} \sim N(0, v)$, where $v = \sigma^2/m$ is the sampling variance of a half-season mean of $m$ observations; the idiosyncratic noise is $w_{ik} \sim N(0, \omega^2)$. The three sources are independent of each other and across players. The metric is \eqref{eq:linear-metric}, $M_{ik} = \beta\hat\theta_i + \gamma\bar y_{ik} + w_{ik}$, where the fitted player parameter is the empirical-Bayes posterior mean
\begin{equation}
  \text{fit-once: } \hat\theta_i = \mu + B_f\Big(\tfrac{\bar y_{i1} + \bar y_{i2}}{2} - \mu\Big), \qquad
  \text{refit per half: } \hat\theta_{ik} = \mu + B_h\,(\bar y_{ik} - \mu),
  \label{eq:fits}
\end{equation}
with shrinkage factors $B_f = \tau^2/(\tau^2 + v/2)$ and $B_h = \tau^2/(\tau^2 + v)$ ($B_f = B_h = 1$ without shrinkage). The hyperparameters $\mu$ and $\tau^2$ are treated as known; the effect of estimating them is taken up in Section~\ref{sec:theory-crossfit}. We drop the index $i$ and set $\mu = 0$ where no confusion arises.

\begin{lemma}[unified representation]
\label{lem:unified}
Under either fitting scheme the two half metrics can be written as
\begin{equation}
  M_1 = a\theta + p\,e_1 + q\,e_2 + w_1, \qquad M_2 = a\theta + q\,e_1 + p\,e_2 + w_2, \qquad a = p + q,
  \label{eq:unified}
\end{equation}
with $p = \beta B_f/2 + \gamma$ and $q = \beta B_f/2$ for fit-once, and $p = \beta B_h + \gamma$, $q = 0$ for refit per half.
\end{lemma}

\begin{definition}[leakage weight]
\label{def:lambda}
$\lambda = q/a$, defined for $a \ne 0$, is the share of a half's metric that comes from the other half's data. Refit per half has $\lambda = 0$; under fit-once an $\alpha$-type metric has $\lambda = \alpha/2$ (without shrinkage) and a plug-in metric $\lambda = 1/2$. For $\beta \ge 0$ and $\gamma \ge 0$, $\lambda \in [0, 1/2]$; an above-expected metric with $\beta < 0 < \gamma$ and $a > 0$ has $\lambda < 0$ (Section~\ref{sec:theory-crossfit}).
\end{definition}

\begin{proposition}[split-half correlation]
\label{prop:splithalf}
With $\kappa = 2\lambda(1 - \lambda)$, for $a \ne 0$ and a metric whose variance across players is non-zero,
\begin{equation}
  r = \frac{a^2\tau^2 + 2pq\,v}{a^2\tau^2 + (p^2 + q^2)\,v + \omega^2}
    = \frac{\tau^2 + \kappa\,v}{\tau^2 + (1 - \kappa)\,v + \omega^2/a^2}.
  \label{eq:prop1}
\end{equation}
\end{proposition}

The design enters only through $\lambda$ and the scale $a$: shrinkage, the mixing of raw and fitted components and the fitting scheme act on the leakage through $\lambda$, and on the correlation otherwise only through the idiosyncratic term $\omega^2/a^2$. Four consequences follow directly.

\begin{corollary}
\label{cor:splithalf}
\begin{enumerate}[label=(\roman*), leftmargin=2.2em]
  \item \emph{Refit per half recovers the target.} With $\lambda = 0$, the population split-half correlation is $r_{\text{refit}} = \tau^2/(\tau^2 + v + \omega^2/a^2)$, the true half-season reliability of the metric (true-score variance over total variance), that is, $\Thalf$; the sample Pearson correlation estimates it consistently, though not exactly without bias in finite samples.
  \item \emph{Fit-once overstates under positive leakage.} In this model, whenever $\beta > 0$, $\gamma \ge 0$ (so that $0 < \lambda \le 1/2$), $v > 0$ and $B_f \ge B_h$, as under empirical-Bayes shrinkage, and $B_f > 0$ (a player component shrunk away entirely makes fit-once and refit per half coincide), $r_{\text{once}} > r_{\text{refit}}$, and for fixed $a$ the overstatement increases with $\lambda$; more generally, for fixed $a$ the sign of $r_{\text{once}} - r_{\text{refit}}$ is that of $\kappa$, positive if and only if $0 < \lambda < 1$. When $\lambda < 0$ the direction is reversed (Section~\ref{sec:theory-crossfit}).
  \item \emph{Reliability without skill.} If $\tau^2 = 0$ and the shrinkage factors are held at $B_f = B_h = 1$ (no shrinkage), $r_{\text{once}} = \kappa\,v / \big((1 - \kappa)\,v + \omega^2/a^2\big)$: with $\omega^2 = 0$, an $\alpha$-type metric with $\alpha = 0.5$ has split-half $0.6$, and with $\alpha = 1$ it has $1$, although the metric contains no player signal at all; a metric equal to the fitted parameter itself ($M_{ik} = \hat\theta_i$) has $r_{\text{once}} = 1$ in every realization in which the fitted parameters vary across players, with or without shrinkage.
  \item \emph{Plug-in metrics.} $r_{\text{once}} = (\tau^2 + v/2)/(\tau^2 + v/2 + \omega^2/B_f^2)$, which is $(\tau^2 + v/2)/(\tau^2 + v/2 + \omega^2)$ without shrinkage: fit-once treats only the idiosyncratic noise as noise and counts the estimation noise $v/2$ as signal. The overstatement is largest when idiosyncratic noise is small relative to estimation noise (Supplement Figure~S2, left).
\end{enumerate}
\end{corollary}

With $\omega^2 = 0$ the fit-once correlation rises from the true reliability at $\lambda = 0$ to $1$ at $\lambda = 1/2$, whatever the signal (Supplement Figure~S1).

\subsection{Intervals and the half-versus-half \texorpdfstring{$z$}{z} test}
\label{sec:theory-intervals}

A fixed-model bootstrap holds $\hat\theta$ fixed, as two-step estimation with generated regressors does when it ignores the first step (Supplement~S1.11); the omitted contribution includes a covariance term and can therefore have either sign, depending on how model estimation error enters the metric; in the linear model it misses $(a_f^2 - \gamma^2)\,v/2$ of the full-season variance ($(a_h^2 - \gamma^2)\,v$ for a half-season metric), and its coverage is given in closed form in Supplement~S1.

Whether a set of standard errors is consistent with the variation of the half-season difference can be checked without knowing the truth, by comparing the two halves of a season (Section~\ref{sec:setup-intervals}): $z_i = (M_{i1} - M_{i2})/\sqrt{\SE_{i1}^2 + \SE_{i2}^2}$ should then have variance about $1$ across players. Even $\Var(z) \approx 1$ does not guarantee that each player's standard error, or the coverage of the intervals, is correct. The check also has a trap.

\begin{proposition}[the half-versus-half $z$ diagnostic]
\label{prop:ztest}
Let the two half metrics be obtained as in the following table, and let each standard error in the denominator of $z$ equal the sampling standard deviation that its bootstrap estimates, strictly positive in each row (for the first row $a_h^2 v + \omega^2 > 0$, for the second and third $\gamma^2 v + \omega^2 > 0$). Then, across players,
\begin{center}
\begin{tabular}{llc}
\toprule
Half metrics & Standard errors & $\Var(z)$ \\
\midrule
refit per half & refit bootstrap & $1$ \\
refit per half & fixed-model bootstrap & $(a_h^2 v + \omega^2)/(\gamma^2 v + \omega^2)$ \\
fit-once & fixed-model bootstrap & $1$ \\
\bottomrule
\end{tabular}
\end{center}
\end{proposition}

The second line exceeds 1 when $a_h^2 > \gamma^2$, that is, when $\beta B_h(\beta B_h + 2\gamma) > 0$, as for plug-in and $\alpha$-type metrics; for an above-expected metric with a player component ($\beta < 0 < \gamma$, $|\beta| B_h < 2\gamma$) it is below 1, and the fixed-model intervals are too wide. The third line is the trap. Under fit-once the two halves share $\hat\theta$, so the difference $M_1 - M_2 = (p - q)(e_1 - e_2) + (w_1 - w_2)$ contains no estimation noise at all ($p - q = \gamma$), and a fixed-model standard error misses exactly the same noise: the two errors cancel and $\Var(z) = 1$. The diagnostic passes under either sign of leakage, with overstated reliability and narrow intervals or understated reliability and wide ones. At first order the trap extends to general pipelines whose two halves have the same gradients and curvatures, and the cancellation is partial otherwise (Supplement~S1.10). Standard errors estimated from the data add noise of their own: for a mean of $m$ Gaussian observations per half with a common variance, $\Var(z) = m/(m-2)$ for $m > 2$ in the limit of infinitely many bootstrap draws (Supplement~S1.11); the cancellation in the third line is unaffected. The $z$ test is informative only on refit-per-half metrics, and that is how it is run in Section~\ref{sec:cases}.

\subsection{League-level parameters, cross-fitting and negative leakage}
\label{sec:theory-crossfit}

\paragraph{League-level parameters.} If league-level hyperparameters are estimated from all $P$ players, a player's own data enter them with weight $O(1/P)$, and so does the leakage. A flexible league model, such as a gradient-boosted classifier, has no explicit player parameter but can identify players through their features, and its leakage then need not be $O(1/P)$.

\paragraph{Negative leakage.} An above-expected metric $M_{ik} = \bar y_{ik} - \hat p_{ik}$ subtracts a fitted expectation. If the expectation contains a player component $B\hat\theta_i$ with $0 < B < 1$, whether through an explicit player offset or through features that let a league-level model identify the player (Section~\ref{sec:sim-l2}), then in \eqref{eq:linear-metric} $\beta = -B$ and $\gamma = 1$, and under fit-once (without shrinkage) Lemma~\ref{lem:unified} gives $p = 1 - B/2$, $q = -B/2$, $a = 1 - B$ and
\begin{equation}
  \lambda = \frac{q}{a} = -\frac{B}{2(1 - B)} < 0, \qquad \kappa = 2\lambda(1 - \lambda) < 0,
\end{equation}
so that $r_{\text{once}} < r_{\text{refit}}$ by Proposition~\ref{prop:splithalf}: the reliability is \emph{understated}. In the limit where the expectation absorbs the player's whole mean and shrinkage vanishes, that is, where the effective weight $B B_f$ tends to 1 ($B = 1$ and, under shrinkage, $\tau^2/v \to \infty$ with $\omega^2/v$ fixed), $p \to 1/2$ and $q \to -1/2$, and the $(p, q)$ form of Proposition~\ref{prop:splithalf} gives
\begin{equation}
  r_{\text{once}} \to -\frac{v}{v + 2\omega^2},
  \label{eq:neg-limit}
\end{equation}
whatever $\tau^2$ (the $\lambda$ form is undefined when $a = 0$). Without idiosyncratic noise the fit-once split-half tends to $-1$, while the refit-per-half correlation is unaffected as long as $B < 1$ (without shrinkage; $B B_h < 1$ with it), so that the refitted metric still varies across players (otherwise it is identically zero and its correlation undefined); real data stop short of $-1$ (Supplement~S3.5). With shrinkage $B$ becomes $B B_f$ or $B B_h$, and the direction is unchanged because $0 < a_f \le a_h$ makes the idiosyncratic term no smaller under fit-once.

\paragraph{When cross-fitting is enough.} Cross-fitting scores half 1 with the model fitted on half 2, $M_1 = \beta\hat\theta^{(2)} + \gamma\bar y_1 + w_1$ with $\hat\theta^{(2)} = B_h\bar y_2$, so that the player part of each half's metric comes from the other half: $p = \gamma$, $q = \beta B_h$, $a = a_h$, and
\begin{equation}
  \lambda_{\text{cross}} = \frac{\beta B_h}{\beta B_h + \gamma}.
\end{equation}

\begin{proposition}[cross-fitting]
\label{prop:crossfit}
For $a_h \ne 0$ the cross-fit split-half correlation is given by \eqref{eq:prop1} with $\kappa = 2\lambda_{\text{cross}}(1 - \lambda_{\text{cross}})$. With $B_h > 0$ and $v > 0$, it equals the true reliability $r_{\text{refit}}$ if and only if $\lambda_{\text{cross}} \in \{0, 1\}$, that is, if the model has no player component ($\beta = 0$) or the metric is of plug-in type ($\gamma = 0$); with $B_h = 0$ it equals $r_{\text{refit}}$ for every $\beta$ and $\gamma$. When $\beta$ and $\gamma$ have the same sign ($\alpha$-type metrics), cross-fitting overstates the reliability; when $\beta < 0 < \gamma$ (above-expected metrics with a player component), it understates it, and the cross-fit correlation can be negative (Supplement~S1.11).
\end{proposition}

In general pipelines, at first order and with symmetric halves, cross-fitting gives the refit-per-half correlation if and only if a centred covariance $\bar A_c$ between the players' gradients and their own data vanishes, provided the two estimators have the same conditional means; this holds for a league-level model of fixed dimension ($\bar A_c = O(1/P)$) and can fail when players are identified (Supplement~S1.10). Refit per half is the default estimator; cross-fitting is reported as a comparison.

\subsection{First-order theory for general pipelines}
\label{sec:theory-general}

Let $\hat\theta(D_S)$ be the estimator on game set $S$, of any dimension (a gradient-boosted classifier, a grid model, a Markov chain), and suppose that it is asymptotically linear with the same first-order terms in the half-season and full-season fits, $\hat\theta(D_k) - \theta^* \approx \phi_k$ and $\hat\theta(D_1 \cup D_2) - \theta^* \approx \tfrac12(\phi_1 + \phi_2)$, with $\phi_k$ a mean-zero sum of influence functions of half $k$ with variance $V_k$; and that the metric is differentiable, $M_{ik} = m_{ik} + G_{ik}^\top\phi + R_{ik}$ with $\phi$ the first-order term of the fit used, where $m_{ik}$ is the metric scored with the true model, $G_{ik}$ the deterministic limit of its expected gradient, and the total remainder, which collects the estimator's remainder in the direction of the gradient, the randomness of the gradient and the curvature, satisfies $\sup_i E[R_{ik}^2] = o(1/n)$, on the scale of the player's own data when each player has a parameter (Supplement Assumptions~S1 and~S2). The results below then hold at first order (for adaptive trees and early stopping, asymptotic linearity is an assumption); shrinkage whose strength depends on the sample size adds a scale term to moments taken across players (Corollary~\ref{cor:corr}).

\begin{proposition}[leakage covariance]
\label{prop:leakcov}
For each player, and given the players' parameters, fit-once adds to the covariance of the two half metrics, relative to refit per half,
\begin{equation}
  c_i = \tfrac12\, G_{i2}^\top \Cov(\phi_1, m_{i1}) + \tfrac12\, G_{i1}^\top \Cov(\phi_2, m_{i2}) + \tfrac14\, G_{i1}^\top (V_1 + V_2)\, G_{i2},
  \label{eq:prop6}
\end{equation}
and subtracts from the variance of each half metric $d_{ik} = \tfrac34 G_{ik}^\top V_k G_{ik} + G_{ik}^\top\Cov(\phi_k, m_{ik}) - \tfrac14 G_{ik}^\top V_{k'} G_{ik}$, $k' \ne k$. When the halves are symmetric ($V_1 = V_2 = V$, $G_{i1} = G_{i2} = G_i$, $\Cov(\phi_k, m_{ik})$ the same in both halves), $d_{ik} = c_i = G_i^\top \Cov(\phi, m_i) + \tfrac12 G_i^\top V G_i$. Across players both moments also contain a scale term, and $d \ne c$ in general (Corollary~\ref{cor:corr}; Supplement~S2.6).
\end{proposition}

\paragraph{The sign criterion.} The first two terms of \eqref{eq:prop6} carry the player's own data into the other half's metric; under refit per half all terms vanish. Centering across players removes model error common to all players from the split-half correlation, though not from the players' intervals. Leakage is of the order of the sampling noise when the gradient falls on parameters estimated mainly from the player's own data, and of order $1/P$ for a league-level model of fixed dimension, under non-degeneracy and concentration conditions (Supplement Proposition~S3); these are orders of magnitude, since a gradient can vanish or terms cancel. For a value-type metric, or a model whose features identify the player, good outcomes typically raise the fitted parameter and the parameter raises the metric, so the leakage is typically positive. For an above-expected metric the player component enters with the opposite sign, and the leakage is negative only if, in addition, the player's own data dominate the estimation error of that component, because shared estimation noise adds a non-negative term (Proposition~\ref{prop:dominance}). The algebra is that of plug-in quadratic-form biases, which can have either sign \citep{Andrews2008,Kline2020} (Supplement Corollary~S1).

\begin{proposition}[the variance a fixed-model bootstrap misses]
\label{prop:missing}
Holding $\hat\theta$ fixed and resampling the observations of half $k$ gives a bootstrap variance of approximately $\Var(m_{ik})$. The variance of the refit-per-half metric is
\begin{equation}
  \Var(M^{\text{refit}}_{ik}) \approx \Var(m_{ik}) + G_{ik}^\top V_k G_{ik} + 2\,G_{ik}^\top \Cov(\phi_k, m_{ik}),
\end{equation}
so that the fixed-model bootstrap misses $\delta_{ik} = G_{ik}^\top V_k G_{ik} + 2\,G_{ik}^\top\Cov(\phi_k, m_{ik})$, which is \emph{not} centered over players and includes model error common to all of them. In the half-versus-half $z$ diagnostic, $\Var(z) \approx 1 + (\delta_{i1} + \delta_{i2})/(\Var(m_{i1}) + \Var(m_{i2}))$, averaged over players, if players are independent and the component common to all players is negligible (Section~\ref{sec:setup-intervals}).
\end{proposition}

\begin{proposition}[covariance dominance, given the players' parameters]
\label{prop:dominance}
With symmetric halves, and given the players' parameters, write $A_i = G_i^\top\Cov(\phi_k, m_{ik})$, the covariance through which the player's own data return to the player's metric, and $H_i = G_i^\top V G_i \ge 0$, the whole estimation variance in the direction of the metric. Then, by a covariance decomposition, $c_i = A_i + \tfrac12 H_i$ and $\delta_{ik} = 2A_i + H_i = 2c_i$. Hence fit-once raises the covariance of the two halves and fixed-model intervals are too narrow if $A_i > -\tfrac12 H_i$, and fit-once lowers it and fixed-model intervals are too wide if $A_i < -\tfrac12 H_i$: for each player, one condition governs both the conditional leakage and the missing variance. In the Gaussian random-effects model, where the player component is estimated from the player's own data only, an above-expected metric has, at first order, $A \approx -BB_hv$, $H \approx B^2B_h^2v$ and $c \approx -BB_hv(1 - BB_h/2) < 0$; in finite samples $\delta = 2c$ holds exactly only when $B_f = B_h$ (Supplement~S1.10).
\end{proposition}

\begin{corollary}[direction of the split-half correlation]
\label{cor:corr}
With symmetric halves, let $C$ and $V$ be the expected within-sample covariance and variance across players (each half's metrics centered at their mean over players in every realization, divisor $P$), given the players' parameters. The fit-once and refit-per-half values differ by $\Delta C = \bar c + s$ and $\Delta V = V_{\text{refit}} - V_{\text{once}} = \bar d - s$, where $\bar c$ and $\bar d$ are the player averages of the conditional covariance increment and variance decrease of the centered metrics (given at first order by Proposition~\ref{prop:leakcov} with centered gradients), and $s = \Var_i(\mu_i^{\text{full}}) - \Var_i(\mu_i^{\text{half}})$ is the change, from a half-season to a full-season fit, in the spread of the players' expected metric values. Hence, with $r = C_{\text{refit}}/V_{\text{refit}}$ a ratio of expected moments (not the expected sample correlation),
\[
  \frac{C_{\text{once}}}{V_{\text{once}}} - r = \frac{\bar c + r\,\bar d + (1 - r)\,s}{V_{\text{once}}}.
\]
The numerator equals $(1 - r)\Delta C + r(\bar c + \bar d)$. In the Gaussian random-effects model, with a common shrinkage factor, $\bar d = \bar c - (a_f^2 - a_h^2)v$ and $s = (a_f^2 - a_h^2)\tau^2$ (up to $1 - 1/P$), so $\bar c + \bar d$ is the missing variance $\bar\delta$ of Proposition~\ref{prop:missing}, and for the metric types of Table~\ref{tab:types} both terms, and the direction, have the sign of the leakage. Having both terms share the sign of the leakage is sufficient but not necessary; otherwise the direction is set by their weighted sum; with heterogeneous exposure or shrinkage, early stopping or adaptive trees, $s$ has no general sign and has to be checked.
\end{corollary}

A positive $A_i$ is sufficient for positive conditional leakage and a negative $A_i$ necessary for negative leakage; the sign with which the parameter enters is neither (Supplement~S1.10 gives counterexamples in both directions).

\section{Simulations}
\label{sec:simulations}

Three generators of increasing realism test the theory (Supplement~S2 gives designs, seeds and full results). In each, the truth is the pipeline reliability $\Thalf$: the correlation between two independent reruns of the whole pipeline on fresh data for the same players.

\emph{Layer 1} is the Gaussian random-effects model of Section~\ref{sec:theory} with heterogeneous exposure and data-estimated empirical-Bayes shrinkage (eight designs, 100 replications): refit per half is within $0.011$ of $\Thalf$ in every design and fit-once is inflated as Proposition~\ref{prop:splithalf} predicts (for example from $0.310$ to $0.563$ for an $\alpha$-type metric).

\emph{Layer 2} replaces the model by a league-level gradient-boosting classifier fitted on context features, optionally with a player \emph{signature}: three fixed player-specific features that carry no information about outcomes but let the model identify the player (300 players, about 150 binary outcomes per player and half, 30 replications).
\label{sec:sim-l2}
Supplement Figure~S4 shows the sign criterion at work without any player parameter. With context features only, fit-once, refit per half and cross-fit agree with each other and with the truth. With the signature, the value-type metric is inflated from $0.501$ to $0.826$ (to $0.232$ when there is no skill at all), while the above-expected metric is deflated from $0.531$ to $0.210$, because the model absorbs part of the player's skill into the expectation; refit per half gives $0.540$.

\emph{Layer 3}, a mini possession-value model with fixed pseudo-counts (five designs, 60 replications), gives fit-once values of $0.998$ to $1.000$ in every design, including one whose true reliability is $0.002$, while refit per half and cross-fit are within $0.010$ of the truth; the plug-in formula of Corollary~\ref{cor:splithalf}(iv) predicts the fit-once value to within $0.001$.

\emph{Intervals under tuning.} In an exploratory simulation with early-stopped boosting (Supplement~S2.7), fixed-model intervals fail in both directions (coverage $0.75$ to $0.86$ for a value-type and $0.99$ to $1.00$ for an above-expected metric), and a validation set with copies of training rows makes value-type intervals too wide, as in our initial VAEP runs. Wherever $\Var(z)$ departs from 1 by more than its Monte Carlo error, coverage departs from $0.95$ in the matching direction.

\section{Recommended practice}
\label{sec:practice}

Table~\ref{tab:practice} summarizes what the theory, the simulations and the case studies imply; Supplement~S3 gives the detailed discussion.

\begin{table}[!b]
  \centering
  \footnotesize
  \caption{Recommended practice. Leakage diagnostics: Supplement~S3.8; full-season reliability is not estimated here.}
  \label{tab:practice}
  \begin{tabularx}{\linewidth}{@{}p{0.17\linewidth} X X@{}}
    \toprule
    Task & Recommendation & Basis \\
    \midrule
    Reliability & Refit the model in each half (two fits). Report fit-once beside it as a discrepancy, not as the size of the leakage; placebo players can reveal leakage, but a null placebo does not rule it out. & Recovers $\Thalf$ if errors are independent across halves (Proposition~\ref{prop:splithalf}); fit-once is typically biased in the direction of the leakage (Table~\ref{tab:types}; Corollary~\ref{cor:corr}). \\
        \addlinespace
    Cross-fitting & Equivalent to refit at first order if, after centering and averaging across players, the evaluation half's own data are orthogonal to that half's estimation error ($\bar A_c = 0$) and the conditional means agree to first order; approximately so for a league-level model of fixed dimension ($\bar A_c = O(1/P)$). & Proposition~\ref{prop:crossfit} and Section~\ref{sec:theory-crossfit}; player identification can break it (Layer~2 above-expected metric; replication M5; VAEP + style) but need not (Layer~2 value-type metric). \\
    \addlinespace
    Intervals & Refit resampling, with data-dependent tuning implemented correctly in each resample and stated as re-selected or held fixed (holding it fixed is an option, not a validated conditional interval), checked metric by metric with the $z$ test on refit-per-half metrics for consistency with the half-season variation, which does not by itself establish coverage. & The fixed-model bootstrap omits model variance (Proposition~\ref{prop:missing}); both the bootstrap and half-sampling can fail under shrinkage (Supplement Propositions~S4 and~S5). \\
    \addlinespace
    $z$ diagnostic of standard errors & Never on fit-once metrics with fixed-model standard errors. & In the linear model the two errors cancel exactly in the variance the standard errors estimate (Proposition~\ref{prop:ztest}), and often approximately on real data. \\
    \bottomrule
  \end{tabularx}
\end{table}

\section{Case studies}
\label{sec:cases}

\subsection{Data, metrics and registered design}
\label{sec:cases-design}

\paragraph{Soccer.} StatsBomb Open Data for the Premier League 2015/16, 380 matches converted to SPADL actions and split by the parity of their position in date order (190 per half). Three metrics are sums of action values per 90 minutes: \emph{xT}, from a $16 \times 12$ expected-threat grid fitted at league level; \emph{VAEP} \citep{Decroos2019}, from two gradient-boosted classifiers for scoring and conceding within the next 10 actions, with early stopping on a seeded validation fraction; and \emph{VAEP + player style}, the same with a player-identifying signature added to the features (the player's shares of action types and mean start location on the fitting games). The 408 players with at least 100 actions in each half are included; matches are bootstrapped ($B = 500$ for xT, 200 for the VAEP variants).

\paragraph{Basketball.} Public SportVU tracking data for the 2015--16 NBA season, 631 games to 23 January 2016 (316 and 315 per half), half-court possessions. \emph{Shots above expectation} use an L2-regularized logistic shot-make model with shot zone, distance, angle, defender distances, dribbles and catch-and-shoot, either league-level or with empirical-Bayes shooter-by-zone offsets (250 shooters with at least 50 attempts per half). \emph{EPVA} \citep{Cervone2016}, per 100 touches, is computed from a Markov chain with handler-specific hazards, make offsets and free-throw rates shrunk by empirical Bayes, against a replacement chain with league-average rows (305 players). Every estimated component is refitted in every estimator and every refit draw. Basketball uses half-sampling (200 draws per half), because the shrinkage changes when games are duplicated. Supplement~S3 gives the full specification and the fixed components.

\paragraph{Plan, initial execution and corrected analysis.} The registration fixed, for each metric and on point estimates, the direction of the gap fit-once $-$ refit per half (H1a: positive for VAEP + style and EPVA; H1b: negative for the shooter offsets; no direction for the league-level metrics), a positive rank correlation of the gap with $\hat\lambda$ over five metrics (H2), $\Var(z) > 1.25$ with fixed-model and $0.8 \le \Var(z) \le 1.25$ with refit standard errors (H3), and a threshold of 0.3 for reporting player-level EPVA (H4).

The initial execution had two implementation errors in the VAEP pipeline: away-team states were mirrored twice (deviation 7), and in the refit bootstrap copies of a repeated game entered both the training rows and the early-stopping validation set (deviation 8). Its results, the initial (registered) run, are kept as the audit record, on which H2 and H3 are decided; redeciding them on a run chosen after seeing results would itself depart from the registration. The VAEP results used below come from a corrected rerun with the same draws: corrected features and a \emph{frequency-weighted bootstrap}, which fits a game drawn $k$ times once, with weight $k$; it equals the original pipeline when no game repeats, but is not the same fit as duplicating games. Supplement~S4 documents both errors, the minor deviations and two registered analyses that were not done.

\subsection{Split-half reliability and leakage}
\label{sec:cases-leakage}

\begin{table}[htbp]
  \centering
  \footnotesize
  \setlength{\tabcolsep}{2.6pt}
  \caption{Split-half correlations (Pearson) under the three estimators, the gap fit-once $-$ refit per half, and $\Var(z)$ of the half-versus-half $z$ diagnostic with fixed-model and refit standard errors, both on refit-per-half metrics (unlike the fit-once values of Section~\ref{sec:cases-robust}). Team 95\%: interval of the gap over 2,000 resamples of teams, given the registered split and the fitted models; random splits: range of the gap over ten random balanced splits of the season (both exploratory; Supplement Table~S31). $^\dagger$Corrected run; the initial-run values, on which H2 and H3 are decided, Fisher and $\chi^2$ intervals and $\hat\lambda$ are in Supplement Tables~S12 and~S14.}
  \label{tab:splithalf}
  \begin{tabular}{@{}lr rrr r l l rr@{}}
    \toprule
    & & \multicolumn{3}{c}{split-half} & & & & \multicolumn{2}{c}{$\Var(z)$} \\
    \cmidrule(lr){3-5}\cmidrule(lr){9-10}
    Metric & $n$ & fit-once & refit & cross-fit & gap & team 95\% & random splits & fixed & refit \\
    \midrule
    \multicolumn{10}{@{}l}{\emph{Soccer, Premier League 2015/16}} \\
    xT & 408 & 0.634 & 0.630 & 0.631 & $+0.004$ & [$-0.006$, $0.015$] & [$-0.002$, $0.007$] & 1.60 & 1.19 \\
    VAEP$^\dagger$ & 408 & 0.251 & 0.201 & 0.239 & $+0.049$ & [$0.015$, $0.080$] & [$-0.021$, $0.047$] & 1.38 & 0.98 \\
    VAEP + style$^\dagger$ & 408 & 0.475 & 0.202 & 0.319 & $+0.273$ & [$0.193$, $0.341$] & [$0.141$, $0.292$] & 3.35 & 0.86 \\
    \addlinespace
    \multicolumn{10}{@{}l}{\emph{Basketball, NBA 2015--16}} \\
    shots, league model & 250 & 0.293 & 0.288 & 0.294 & $+0.005$ & [$-0.002$, $0.012$] & [$-0.005$, $0.004$] & 0.91 & 0.91 \\
    shots, shooter offsets & 250 & 0.117 & 0.281 & 0.133 & $-0.164$ & [$-0.185$, $-0.142$] & [$-0.173$, $-0.154$] & 0.77 & 0.83 \\
    EPVA & 305 & 0.696 & 0.486 & 0.482 & $+0.209$ & [$0.151$, $0.274$] & [$0.160$, $0.267$] & 1.67 & 1.29 \\
    \bottomrule
  \end{tabular}
\end{table}

\paragraph{Leakage (H1a, H1b).} H1a holds under both runs: fit-once exceeds refit per half by $0.273$ for VAEP + style ($0.475$ against $0.202$; initial run $0.175$) and by $0.209$ for EPVA ($0.696$ against $0.486$). H1b holds: with shooter offsets fit-once gives $0.117$ against $0.281$, a gap of $-0.164$, negative leakage on real data. These gaps are discrepancies between two pipelines; Section~\ref{sec:cases-robust} separates shared fitting from the difference in training size. The placebo analysis shows that fit-once can produce reliability where none exists (exploratory; Supplement~S3.6): for pseudo-players whose true split-half correlation is 0 by construction, fit-once gives $0.435$ for EPVA and $0.348$ for VAEP + style, against $0.024$ and $0.005$ under refit per half ($0.496$ against $0.013$ for the replication's M6b, Section~\ref{sec:csl}). The league-level gaps are small; that of the corrected VAEP, $+0.049$, cannot be distinguished from 0 across random splits of the season (Section~\ref{sec:cases-robust}). Cross-fitting closely matches refit per half for the plug-in EPVA ($0.482$ against $0.486$), as Proposition~\ref{prop:crossfit} predicts, but not for the two metrics whose models identify the player (Supplement~S3.3). The reporting threshold of H4 is met ($0.486 \ge 0.3$). H2 holds by its rule (Spearman correlation $+0.5$ over five metrics) but carries little information: five points, three gaps within noise of zero, and a diagnostic of cross-half sensitivity rather than of leakage (Supplement~S3.3).

\subsection{Choosing among candidate metrics}
\label{sec:cases-choice}

A common use of split-half reliability is to decide whether a metric, or which of several candidates, is stable enough to use. Table~\ref{tab:choice} shows four such decisions, with the retention of the top 20 players between halves as a direct measure of what an analyst sees. With fit-once, an analyst would add the published style features to VAEP in the replication, which raise its reliability from $0.337$ to $0.589$; trust a top-20 list by EPVA, 13 of whose players stay in the other half's top 20; discard the passer-offset metric, none of whose top 20 is retained; and prefer the league shot model to the shooter offsets. With refitting, the style features lower the reliability of VAEP, from $0.333$ to $0.199$, so the choice reverses. Over the ten random balanced splits (exploratory) the features raise the fit-once correlation by $0.21$ to $0.30$ in every split, while the refit change ranges from $-0.155$ to $+0.027$ (mean $-0.051$); the registered split shows a larger drop than most. The Premier League style signature behaves alike (gain $+0.22$ under fit-once, $+0.001$ under refitting, on average) and adds no predictive accuracy (scoring AUC $0.801$ against $0.803$; Supplement Table~S35): predictive validation cannot detect the shared estimation error that fit-once reliability counts as signal. Only 5 of the EPVA top 20 are retained, against 1.3 expected by chance. The passer-offset metric keeps 11 of its top 20, but its between-player spread is about a quarter of the league version's and it ranks players almost as that version does (Spearman correlation $0.97$ and $0.98$ in the two halves; $0.89$ and $0.90$ in the Premier League; exploratory, Supplement~S3.15): refitted, it is close to a rescaled league metric. The two shot metrics are about equally reliable and rank players almost identically ($0.99$). Reliability is necessary for a useful metric, not sufficient: whether a refitted metric measures ability is a question of validity that this paper does not address.

\begin{table}[htbp]
  \centering
  \footnotesize
  \setlength{\tabcolsep}{2pt}
  \caption{Choosing among candidate metrics. Split-half correlation and the number of the top 20 players of one half who are in the top 20 of the other (chance in parentheses), under fit-once and refit per half. SD: between-player standard deviation of the refitted metric in the two halves, in the metric's units (points per 100 touches; completions per 100 passes and crosses; made shots per 100 attempts, above expectation; not computed for M6a and M6b). Action-value and pass metrics: the replication's M6a, M6b, M1 and M2 (Section~\ref{sec:csl}). Top-20 retention and SD are exploratory.}
  \label{tab:choice}
  \begin{tabular}{@{}l rr cc l l l@{}}
    \toprule
    & \multicolumn{2}{c}{split-half} & \multicolumn{2}{c}{top 20 kept} & & \multicolumn{2}{c}{suggested decision} \\
    \cmidrule(lr){2-3}\cmidrule(lr){4-5}\cmidrule(lr){7-8}
    Candidate & fit-once & refit & fit-once & refit & SD (refit) & fit-once & refit \\
    \midrule
    \multicolumn{8}{@{}l}{\emph{Action value, replication}} \\
    VAEP (M6a) & 0.337 & 0.333 & 6 & 7 & --- & & \\
    VAEP + style (M6b) & 0.589 & 0.199 & 10 & 5 (1.2) & --- & add style & keep VAEP \\
    \multicolumn{8}{@{}l}{\emph{Possession value, NBA}} \\
    EPVA & 0.696 & 0.486 & 13 & 5 (1.3) & 2.48, 2.39 & top 20 looks stable & top 20 partly kept \\
    \multicolumn{8}{@{}l}{\emph{Pass completion, replication}} \\
    league model & 0.744 & 0.745 & 10 & 10 & 4.94, 4.60 & & \\
    passer offsets & $-0.753$ & 0.689 & 0 & 11 (1.5) & 1.14, 1.18 & discard offsets & small spread \\
    \multicolumn{8}{@{}l}{\emph{Shot making, NBA}} \\
    league model & 0.293 & 0.288 & 4 & 4 & 5.52, 5.50 & & \\
    shooter offsets & 0.117 & 0.281 & 1 & 3 (1.6) & 4.98, 5.15 & prefer league & about equal \\
    \bottomrule
  \end{tabular}
\end{table}

\subsection{The half-versus-half \texorpdfstring{$z$}{z} diagnostic}
\label{sec:cases-intervals}

The fixed-model standard errors are small relative to the variation of the half-season difference for the metrics with positive leakage (fixed-model $\Var(z)$ of $3.35$ for VAEP + style and $1.67$ for EPVA) and, if anything, large for the shooter offsets ($0.77$), where refitting a shooter's offset absorbs part of the shooter's own luck (Proposition~\ref{prop:missing}). H3 predicted values above 1.25 for every metric, without regard to the sign of leakage, so its failure for the two shot metrics is in the direction the theory gives; the record of H3, decided on the initial run, is in Supplement Table~S14. Refit standard errors give values between $0.83$ and $1.29$, except in the initial VAEP runs ($0.64$, $0.66$), whose refit bootstrap had the second implementation error ($0.98$ and $0.86$ under the frequency-weighted bootstrap). Two features of the data move $\Var(z)$ away from 1 even when the standard errors target the right variance: estimated standard errors add noise of their own (Proposition~\ref{prop:ztest}), and errors positively correlated across the halves lower it, to $1 - \rho$ when the two halves' standard errors are equal and correct; the parity split places adjacent games, and so short-term form, in different halves. Splitting the season in time leaves $\Var(z)$ nearly unchanged for xT and the two shot metrics but raises it for the passer offsets (bootstrap, 100 draws per half: $0.59$ under the parity split, $0.87$ under a time split and $0.82$ with two rounds on each side of the boundary left out; exploratory, Supplement~S3.15), consistent with such a correlation but not proof of it, since a time split also lets changes in form enter the difference. Team-cluster intervals and tail measures leave these directions unchanged except for xT, whose excess over 1 comes from heavy tails among low-exposure players (Supplement Table~S15).

\subsection{Robustness and consequences}
\label{sec:cases-robust}

The following checks were added after the registered analyses, without predictions (Supplement~S3). Resampling players by team, given the fitted results, makes the split-half intervals $0.84$ to $1.46$ times as wide as under independence in the Premier League and the NBA ($1.66$ with the replication). Every gap larger than $0.05$ in absolute value keeps its sign in all team-cluster draws and all ten random balanced splits; the corrected VAEP gap, $+0.049$ on the registered split, has a mean of $+0.014$ over the random splits (range $-0.021$ to $+0.047$) and cannot be distinguished from 0, a variation of the size that the randomness of the fitting algorithm alone produces (up to $0.04$; Supplement~S5). The counter-example of Proposition~\ref{prop:ztest} listed in the registration appears on real data: fit-once metrics with fixed-model standard errors give $\Var(z) = 0.98$ for EPVA, although its reliability is overstated by $0.21$, and $0.91$ for the shooter offsets, but $1.49$ for the corrected VAEP + style: the two errors cancel exactly in the Gaussian random-effects model and in real pipelines only in part (Supplement~S3.6). The diagnostic checks consistency with the half-season differences, not coverage, which rests on the simulations.

\paragraph{Shared fitting or training size?} The gap fit-once $-$ refit per half also contains the effect of fitting on twice as many games (the scale term of Corollary~\ref{cor:corr}). To isolate shared fitting, each season was split at random into four groups of games A--D, and the split-half correlation between A and B computed with one model fitted on A+B and with models fitted on A+C and on B+D: every model uses half a season and the scored quarter makes up half of its data, so the two differ only in whether the scored quarters share a fit (ten splits, five for EPVA; exploratory, Supplement~S3.15). Sharing the fit moves the correlation in the direction of the leakage in every split for the four metrics with a player component, and leaves VAEP and the league-level models unchanged (Table~\ref{tab:shared}). These are quarter-season correlations, whose sizes do not carry over to Table~\ref{tab:splithalf}.

\begin{table}[htbp]
  \centering
  \footnotesize
  \setlength{\tabcolsep}{3pt}
  \caption{Shared against independent fitting at equal training size (exploratory): mean split-half correlation between quarter seasons A and B over ten random splits (five for EPVA), with the range of shared $-$ independent and the number of splits with its sign. Shared: one model on A+B; independent: models on A+C and B+D; quarter: models on A and on B, which differ from independent fitting in both training size and the share of the scored data (for orientation only). Full table: Supplement Table~S33.}
  \label{tab:shared}
  \begin{tabular}{@{}l rrr l r@{}}
    \toprule
    Metric & shared & independent & quarter & shared $-$ independent & same sign \\
    \midrule
    passer offsets (EPL) & $-0.725$ & $0.093$ & $0.629$ & $-0.817$ [$-0.933$, $-0.709$] & 10/10 \\
    shooter offsets (NBA) & $0.064$ & $0.146$ & $0.160$ & $-0.081$ [$-0.108$, $-0.065$] & 10/10 \\
    VAEP + style (EPL) & $0.372$ & $0.152$ & $0.103$ & $+0.220$ [$+0.168$, $+0.274$] & 10/10 \\
    EPVA (NBA) & $0.478$ & $0.334$ & $0.309$ & $+0.144$ [$+0.114$, $+0.171$] & 5/5 \\
    VAEP; league pass and shot models & & & & mean within $\pm 0.01$ & \\
    \bottomrule
  \end{tabular}
\end{table} With the early-stopping validation set of VAEP drawn by game rather than by action (a single run; exploratory), the classifiers' accuracy is unchanged and the VAEP + style gap falls from $+0.273$ to $+0.176$, below its team-cluster interval, mainly because refit per half rises ($0.274$ against $0.202$): the sign holds, the size depends on this choice.

Applied unchanged to La Liga, Serie A and Ligue 1 (2015/16; exploratory, predictions written in advance), the soccer pipelines reproduce the pattern: VAEP + style is inflated and the passer-offset metric reverses sign in every league, while the league-level gaps lie between $-0.010$ and $+0.025$ (Supplement~S3.7).

\section{A pre-registered replication on independent event and tracking data}
\label{sec:csl}

The registered soccer metric with a player component, VAEP with player style, was constructed by us, and the sign reversal for passer offsets was found after the first registration. To test these findings as predictions, we registered an addendum (\osfcsl, 11 October 2026) for a different league, data provider and season, before computing any reliability quantity on those data. The sign reversal was also observed in this pre-registered replication; the other conclusions do not rest on it, because the data cannot be made public.

\subsection{Data and design}
\label{sec:csl-design}

The data are the 2019 Chinese Super League, provided by Stats Perform: 10\,Hz optical tracking and event data for 237 matches, split by the parity of the round (118 and 119 matches). The data are not publicly available; we report aggregate results only, without player names or rankings. They have been used before to study playing styles \citep{Guan2024}, acceleration and age \citep{GuanSwartz2024}, defensive team shape \citep{GuanCaoSwartz2023} and defensive anticipation \citep{Wu2023}. Eleven metrics (Supplement Table~S36) include pass completion above expectation with a league model or passer offsets, from event or tracking features (M1--M4); a pass model (M5) and VAEP (M6b) with the 30 style features that \citet{Guan2024} published on these data, and VAEP without them (M6a); xT fitted here (M7a) and a published grid \citep{Shaw2020} (M7b); the defensive-anticipation metric of \citet{Wu2023} (M8); and a flexible pass model on all players' positions, without identity (M9). Predictions C1--C10 are decided on point estimates, with ``about 0'' meaning within $\pm 0.05$; intervals are checked under half-sampling. Several predictions cover more than one metric (C2 five metrics, C4 six checks), and a prediction holds in full when every part holds.

\subsection{Results}
\label{sec:csl-results}

\begin{figure}[htbp]
  \centering
  \includegraphics[width=0.72\linewidth]{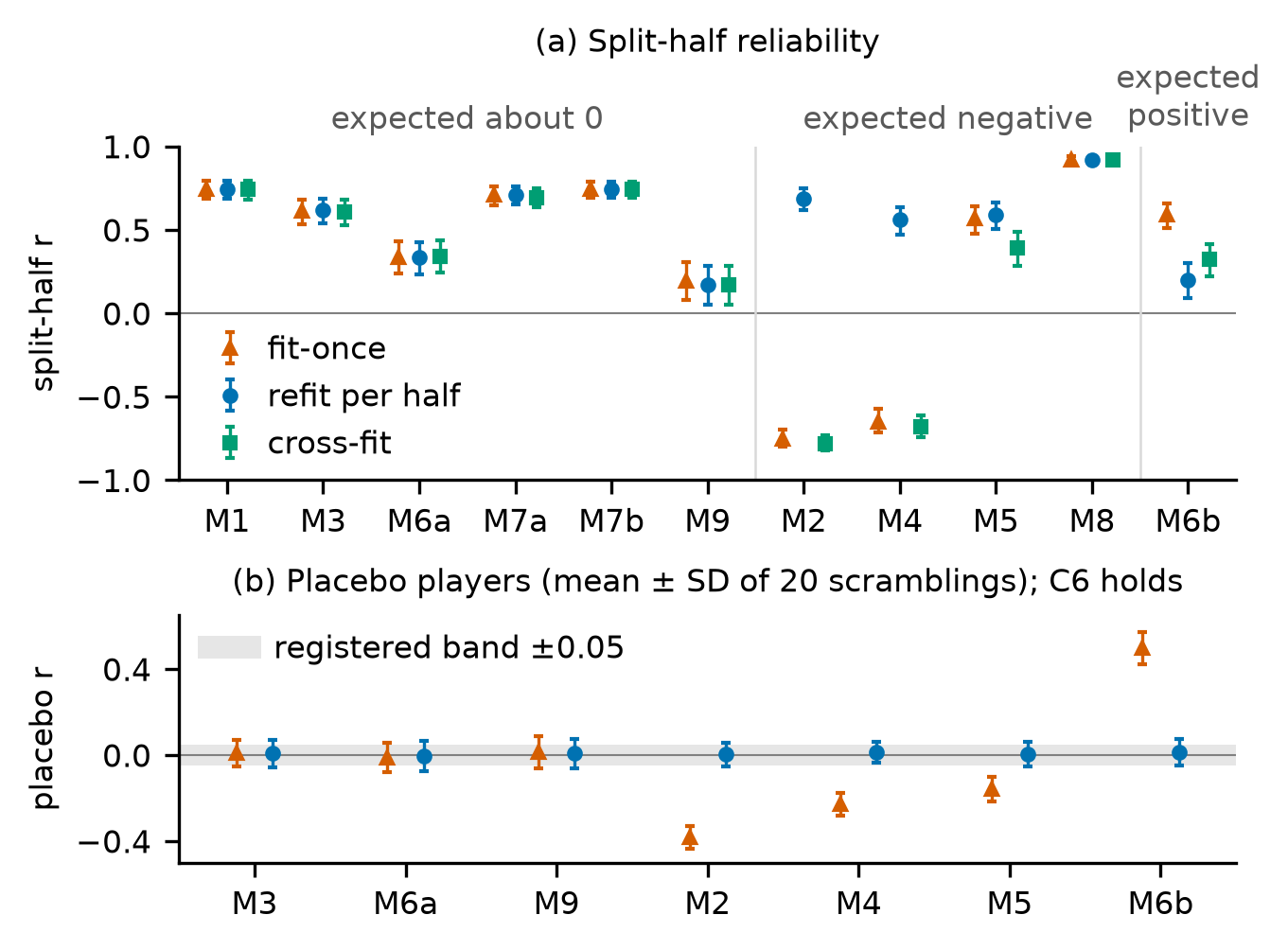}
  \caption{Replication (registered). (a) Split-half correlations of the eleven metrics (M1--M9, Supplement Table~S36) by estimator, grouped by the registered expectation; bars: approximate Fisher $z$ 95\% intervals assuming independent players. Fit-once $-$ refit and decision: M1 $-0.001$, M3 $-0.003$, M6a $+0.004$, M7a $-0.002$, M7b $0.000$ (C2 holds); M9 $+0.027$ (C8 holds); M2 $-1.442$ (C1 holds); M4 $-1.210$ (C7 fails); M5 $-0.026$ (C3 holds); M8 $+0.001$ (C10 fails); M6b $+0.390$ (C3 holds); C4 fails for M6a. (b) Placebo players: mean $\pm$ SD over 20 scramblings; shaded band: the registered $\pm 0.05$. 268 players for the pass metrics, 321 for VAEP and xT, 152 for M8; aggregates only.}
  \label{fig:csl-splithalf}
\end{figure}

Of the ten predictions, seven hold in full, one holds in part (C4, except for M6a) and two do not hold (C7, C10); Supplement Table~S37 gives the record, and Figure~\ref{fig:csl-splithalf} the split-half results. C8, no visible leakage for the flexible model M9, holds on the registered split (gap $+0.027$), but the gap is negative in all ten random balanced splits (mean $-0.038$; exploratory; Supplement~S5).

\paragraph{Negative leakage (C1).} As predicted by C1, fit-once gave a lower correlation than refitting for passer offsets, and the difference was large enough to reproduce the sign reversal observed in the Premier League: $-0.753$ against $0.689$, almost the Premier League values ($-0.740$ and $0.716$); the tracking-based version also reverses ($-0.650$ against $0.560$); for the league-level controls fit-once and refit per half agree to within $0.004$ (C2). Ranking players by completions above the passer-adjusted expectation per 100 passes (exploratory), the two halves shared none of their top 20 under fit-once and 11 under refit per half (Supplement Table~S43). Its refitted spread is small, as in the Premier League (Table~\ref{tab:choice}).

\paragraph{Leakage through published player features (C3, C6, C9).} Fit-once raises the reliability of VAEP with the published style vector (M6b) from $0.199$ under refit per half to $0.589$, a gap of $+0.390$; on placebo players fit-once gives $0.496$ against $0.013$; its fixed-model standard errors are far too small ($\Var(z) = 3.79$); and the fit-once split-half at half the season, extrapolated by Spearman--Brown, gives $0.638$ against $0.205$ observed under refit per half. The style features were published before this study \citep{Guan2024}; the VAEP + style metric and its evaluation are constructed here. For the pass model with the same features (M5) the direction agrees, but the gap, $-0.026$, is within the noise (team-cluster interval $[-0.067, 0.015]$; exploratory).

\paragraph{Standard errors (C4, C5).} As predicted, the fixed-model standard errors are large relative to the variation of the half-season difference for the offset metrics and M5 (M5 only under half-sampling) and small for M6b, and the bootstrap inflates the moment-estimated prior variance of the offsets by $0.82$ to $1.06$ times $\overline{1/I}$ (C5). The refit standard errors of the league-level VAEP are large ($\Var(z) = 0.720$ with the frequency-weighted bootstrap, against $0.980$ in the Premier League); the cause has not been established; errors correlated across the interleaved halves are one candidate, not tested for M6a (Section~\ref{sec:cases-intervals}).

\paragraph{Two predictions that failed.} C7 expected the tracking features to bring the fit-once bias of the offsets closer to its limit; both comparisons go the other way. C10 expected negative leakage for the published defensive metric (M8), whose covariates include the player's own movement 0.5\,s earlier; all three estimators give about $0.92$, either because the noise is too small for leakage to show or because the features identify the player only in part, neither of which is tested.

\section{Discussion}
\label{sec:discussion}

\paragraph{The sign of leakage.} Whether ignoring model-estimation error overstates or understates a metric's reliability, and whether fixed-model intervals are too narrow or too wide, is set in a Gaussian random-effects model by the sign with which the player's own fitted effect enters the metric; in general pipelines it also depends on the covariance condition of Proposition~\ref{prop:dominance} and, across players, on how fitting changes the spread of the metric (Corollary~\ref{cor:corr}), so the type of metric is a guide, not a guarantee. The same evaluation can thus err in either direction, change which metric an analyst adopts, and pass the usual check of its standard errors. The evidence is strongest where the gaps are large, where placebo players and fits of equal size isolate shared fitting, and where the registered replication reproduced them; two of its predictions failed and H2 has weak support.

\paragraph{What to do.} Same-season pipeline reliability should be estimated by refitting the model in each half, with fit-once reported beside it as a discrepancy; intervals should come from refit resampling with tuning implemented correctly in each resample, checked metric by metric with the half-versus-half test on refit-per-half metrics only (Table~\ref{tab:practice}).

\paragraph{Limitations.} The interval problem is not solved: there is no general correction, and the half-versus-half diagnostic checks standard errors, not coverage, assuming independent players and halves. The reliability studied is the half-season pipeline reliability; the full-season reliability of a published metric is not estimated. Further limitations are in Supplement~S3.

\section{Reproducibility}
\label{sec:repro}

The case studies were registered at \osfmain{} (1 October 2026) and the replication at \osfcsl{} (11 October 2026); every deviation is listed in Supplement~S4. The code, configurations and aggregate results behind every table and figure are provided as supplementary material (\texttt{reproducibility\_materials.zip}). It includes the code frozen at the two registrations (commits \texttt{ecd3adc} and \texttt{883cefe}; \texttt{registration\_\allowbreak snapshots/}), with only comments and docstrings edited (syntax trees identical), also tags \texttt{registration-1}, \texttt{-2} of \href{https://github.com/yangzhou-tysportsanalytics/EPV2}{\nolinkurl{github.com/yangzhou-tysportsanalytics/EPV2}}. The StatsBomb open data are not redistributed. The public 2015--16 NBA SportVU data are processed with a data package and a shot-quality model included at the pinned commits{} (\texttt{nbacore} \texttt{data-v1.6}, commit \texttt{bfe7662}; \texttt{ghost-defense} \texttt{xfg-v1.0}, commit \texttt{15ded21}; repositories \href{https://github.com/yangzhou-tysportsanalytics/nbacore}{\texttt{nbacore}} and \href{https://github.com/yangzhou-tysportsanalytics/ghosting_defence}{\texttt{ghosting\_defence}} of the same account); the full rebuild of the NBA data layer additionally uses the data package's repository, and only derived data are released. Tables and figures regenerate byte-identically from the committed results, and a re-estimation reproduced all 60 split-half checks. The Chinese Super League data were provided by Stats Perform and are neither public nor redistributed; we provide the replication's full code and aggregate results.

\paragraph{Disclosure statement.} The authors report there are no competing interests to declare. \textbf{Funding.} No funding was received for this work.

\FloatBarrier
\bibliographystyle{apalike}
\bibliography{refs}

\begin{thebibliography}{}

\bibitem[Andrews et~al., 2008]{Andrews2008}
Andrews, M.~J., Gill, L., Schank, T., and Upward, R. (2008).
\newblock High wage workers and low wage firms: Negative assortative matching
  or limited mobility bias?
\newblock {\em Journal of the Royal Statistical Society Series A: Statistics in
  Society}, 171(3):673--697.

\bibitem[Baron et~al., 2024]{Baron2024}
Baron, E., Sandholtz, N., Pleuler, D., and Chan, T. C.~Y. (2024).
\newblock Miss it like {Messi}: Extracting value from off-target shots in
  soccer.
\newblock {\em Journal of Quantitative Analysis in Sports}, 20(1):37--50.

\bibitem[Bonhomme et~al., 2023]{Bonhomme2023}
Bonhomme, S., Holzheu, K., Lamadon, T., Manresa, E., Mogstad, M., and Setzler,
  B. (2023).
\newblock How much should we trust estimates of firm effects and worker
  sorting?
\newblock {\em Journal of Labor Economics}, 41(2):291--322.

\bibitem[Borjas, 1980]{Borjas1980}
Borjas, G.~J. (1980).
\newblock The relationship between wages and weekly hours of work: The role of
  division bias.
\newblock {\em Journal of Human Resources}, 15(3):409--423.

\bibitem[Cervone et~al., 2016]{Cervone2016}
Cervone, D., D'Amour, A., Bornn, L., and Goldsberry, K. (2016).
\newblock A multiresolution stochastic process model for predicting basketball
  possession outcomes.
\newblock {\em Journal of the American Statistical Association},
  111(514):585--599.

\bibitem[Davis et~al., 2024]{Davis2024ml}
Davis, J., Bransen, L., Devos, L., Jaspers, A., Meert, W., Robberechts, P.,
  Van~Haaren, J., and Van~Roy, M. (2024).
\newblock Methodology and evaluation in sports analytics: Challenges,
  approaches, and lessons learned.
\newblock {\em Machine Learning}, 113(9):6977--7010.

\bibitem[Davis and Robberechts, 2024]{Davis2024xg}
Davis, J. and Robberechts, P. (2024).
\newblock Biases in expected goals models confound finishing ability.
\newblock arXiv:2401.09940v2, 28 Aug 2026.

\bibitem[Decroos et~al., 2019]{Decroos2019}
Decroos, T., Bransen, L., Van~Haaren, J., and Davis, J. (2019).
\newblock Actions speak louder than goals: valuing player actions in soccer.
\newblock In {\em Proceedings of the 25th ACM SIGKDD International Conference
  on Knowledge Discovery \& Data Mining (KDD)}.

\bibitem[Deshpande and Wyner, 2017]{Deshpande2017}
Deshpande, S.~K. and Wyner, A. (2017).
\newblock A hierarchical {B}ayesian model of pitch framing.
\newblock {\em Journal of Quantitative Analysis in Sports}, 13(3):95--112.

\bibitem[Franks et~al., 2016]{Franks2016}
Franks, A.~M., D'Amour, A., Cervone, D., and Bornn, L. (2016).
\newblock Meta-analytics: tools for understanding the statistical properties of
  sports metrics.
\newblock {\em Journal of Quantitative Analysis in Sports}, 12(4).
\newblock arXiv:1609.09830.

\bibitem[Gao et~al., 2024]{Gao2024clust}
Gao, L.~L., Bien, J., and Witten, D. (2024).
\newblock Selective inference for hierarchical clustering.
\newblock {\em Journal of the American Statistical Association},
  119(545):332--342.

\bibitem[Gramacy et~al., 2013]{Gramacy2013}
Gramacy, R.~B., Jensen, S.~T., and Taddy, M. (2013).
\newblock Estimating player contribution in hockey with regularized logistic
  regression.
\newblock {\em Journal of Quantitative Analysis in Sports}, 9(1):97--111.

\bibitem[Guan et~al., 2023]{GuanCaoSwartz2023}
Guan, T., Cao, J., and Swartz, T.~B. (2023).
\newblock Parking the bus.
\newblock {\em Journal of Quantitative Analysis in Sports}, 19(4):263--272.

\bibitem[Guan et~al., 2024]{Guan2024}
Guan, T., Sarkar, S., and Swartz, T.~B. (2024).
\newblock Comparison of individual playing styles in football.
\newblock {\em Journal of Quantitative Analysis in Sports}, 20(4):351--364.

\bibitem[Guan and Swartz, 2024]{GuanSwartz2024}
Guan, T. and Swartz, T.~B. (2024).
\newblock Acceleration and age in soccer.
\newblock {\em International Journal of Sports Science \& Coaching},
  19(3):1035--1041.

\bibitem[Kapoor and Narayanan, 2023]{Kapoor2023}
Kapoor, S. and Narayanan, A. (2023).
\newblock Leakage and the reproducibility crisis in machine-learning-based
  science.
\newblock {\em Patterns}, 4(9):100804.

\bibitem[Katahira et~al., 2024]{Katahira2024}
Katahira, K., Oba, T., and Toyama, A. (2024).
\newblock Does the reliability of computational models truly improve with
  hierarchical modeling? {Some} recommendations and considerations for the
  assessment of model parameter reliability.
\newblock {\em Psychonomic Bulletin \& Review}, 31(6):2465--2486.

\bibitem[Kharrat et~al., 2020]{Kharrat2020}
Kharrat, T., McHale, I.~G., and L{\'o}pez~Pe{\~n}a, J. (2020).
\newblock Plus--minus player ratings for soccer.
\newblock {\em European Journal of Operational Research}, 283(2):726--736.

\bibitem[Kline et~al., 2020]{Kline2020}
Kline, P., Saggio, R., and S{\o}lvsten, M. (2020).
\newblock Leave-out estimation of variance components.
\newblock {\em Econometrica}, 88(5):1859--1898.

\bibitem[Kriegeskorte et~al., 2009]{Kriegeskorte2009}
Kriegeskorte, N., Simmons, W.~K., Bellgowan, P. S.~F., and Baker, C.~I. (2009).
\newblock Circular analysis in systems neuroscience: the dangers of double
  dipping.
\newblock {\em Nature Neuroscience}, 12(5):535--540.

\bibitem[Leiner et~al., 2025]{Leiner2025}
Leiner, J., Duan, B., Wasserman, L., and Ramdas, A. (2025).
\newblock Data fission: Splitting a single data point.
\newblock {\em Journal of the American Statistical Association},
  120(549):135--146.

\bibitem[Morris, 1983]{Morris1983}
Morris, C.~N. (1983).
\newblock Parametric empirical {B}ayes inference: Theory and applications.
\newblock {\em Journal of the American Statistical Association},
  78(381):47--55.

\bibitem[Scholtes and Karaku{\c{s}}, 2024]{Scholtes2024}
Scholtes, A. and Karaku{\c{s}}, O. (2024).
\newblock {Bayes-xG}: player and position correction on expected goals ({xG})
  using {B}ayesian hierarchical approach.
\newblock {\em Frontiers in Sports and Active Living}, 6:1348983.

\bibitem[Shaw, 2020]{Shaw2020}
Shaw, L. (2020).
\newblock {LaurieOnTracking}: code for working with {Metrica} tracking and
  event data.
\newblock GitHub repository, Friends-of-Tracking-Data-FoTD.
\newblock Includes the expected possession value grid \texttt{EPV\_grid.csv}
  (added June 2020).

\bibitem[Sill, 2010]{Sill2010}
Sill, J. (2010).
\newblock Improved {NBA} adjusted +/- using regularization and out-of-sample
  testing.
\newblock In {\em MIT Sloan Sports Analytics Conference}.

\bibitem[Van~Roy et~al., 2020]{VanRoy2020}
Van~Roy, M., Robberechts, P., Decroos, T., and Davis, J. (2020).
\newblock Valuing on-the-ball actions in soccer: a critical comparison of {xT}
  and {VAEP}.
\newblock In {\em Proceedings of the AAAI-20 Workshop on Artificial
  Intelligence in Team Sports}.
\newblock \url{https://tomdecroos.github.io/reports/xt_vs_vaep.pdf}.

\bibitem[Wu and Swartz, 2023]{Wu2023}
Wu, L. and Swartz, T. (2023).
\newblock Evaluation of off-the-ball actions in soccer.
\newblock {\em Statistica Applicata -- Italian Journal of Applied Statistics},
  35(2).

\bibitem[Yurko et~al., 2019]{Yurko2019}
Yurko, R., Ventura, S., and Horowitz, M. (2019).
\newblock {nflWAR}: a reproducible method for offensive player evaluation in
  football.
\newblock {\em Journal of Quantitative Analysis in Sports}, 15(3):163--183.

\end{thebibliography}

\clearpage


\section*{Supplementary material}

# Supplementary Material for “Model-estimation error and the reliability of model-derived player metrics: evidence from soccer and basketball”


Tianyu Guan[*]
Department of Mathematics and Statistics, York University,
Toronto, Canada, and TY Sports Analytics Inc., Canada

Yang Zhou
TY Sports Analytics Inc., Canada

and Haixu Wang
Department of Mathematics and Statistics, University of Calgary,
Calgary, Canada


Numbers with the prefix S (sections, equations, results, figures, tables) refer to this Supplement; numbers without it refer to the main text.

## S1 Further theory and proofs

### S1.1 Three reliability estimands

“Reliability” of a model-derived metric can mean three different things, and the estimator that is correct for one is not correct for the others (Table S1).

The fit-once split-half corresponds to none of the three. It differs from T2 in the direction of the leakage, above it when estimation error shared by the two halves is counted as signal and below it under negative leakage, and it is not T1 because the model was fitted on the evaluation data. Under T1 the two halves still share one set of fitted parameters; the


[*]Corresponding author. Email: tguan@yorku.ca.

Table S1: Three reliability estimands for a model-derived metric.

| | Estimand | Question | Correct estimation |
|---|---|---|---|
| T1 | Instrument reliability | The model is fitted outside the evaluation data (another season, say) and treated as a fixed measurement tool. How consistent is the tool across two halves? | Score both halves with the fixed model; there is no within-sample leakage ($\lambda = 0$). |
| T2 | Pipeline reliability (primary) | The model is fitted on the season's own data and the metric computed from it, as a practitioner does. How much of the players' ordering would repeat if the whole pipeline were rerun on an independent season? | Refit per half (or cross-fit, under the condition of Section 4.3) for the half-season version; the model-based rerun estimator (Section S1.6) for the full-season version. |
| T3 | Skill reliability | Reliability of true skill under an ideal model without estimation error. | Computable only in a generative model (simulation); real data give bounds. |

consequences of that sharing are a matter of validity (a systematically wrong instrument), not of reliability, and should be reported as such.

Two versions of T2 are distinguished by sample size. The *half-season* pipeline reliability, $T2_{\text{half}}$, is the correlation of the metric between two independent half-seasons; it is what a split-half correlation of refit-per-half metrics estimates. The *full-season* pipeline reliability, $T2_{\text{full}}$, is the correlation between two independent full seasons with the whole pipeline rerun on each; it is the quantity a user of the published metric cares about, and it cannot be observed from one season. Section S1.4 shows when the Spearman–Brown formula extrapolates correctly from $T2_{\text{half}}$ to $T2_{\text{full}}$, and Section S1.6 gives an estimator that does not rely on that extrapolation.

## S1.2 Estimators of the leakage weight

The quantity that organizes the theory is the *leakage weight* $\lambda$: the share of one half's metric that is determined by the other half's data through the fitted model. In the Gaussian

random-effects model it has a closed form (Section 4.1): $\lambda = 0$ for refit per half, $\lambda = \alpha/2$ for an $\alpha$-type metric under fit-once without shrinkage, and $\lambda = 1/2$ for a plug-in metric under fit-once. For an arbitrary pipeline it is estimated in one of three ways.

- The *perturbation estimate* adds a small perturbation to a player's half-2 outcomes, refits the fit-once model and records the change in the player's half-1 metric, and conversely, so that it needs two fits for every perturbed player; it recovers $\lambda$ exactly only in the linear model with the hyperparameters and shrinkage weights held fixed (Supplement S2.8); our implementation re-estimates them, so it measures the full-pipeline sensitivity, and we use it only in the simulations.

- The *resampling estimate* $\hat{\lambda}$, the registered estimator of the case studies, which we call the *cross-half sensitivity diagnostic*, resamples only the games of half 2, refits the fit-once model, and records the variance across draws of each player's half-1 metric, $V_i^{\text{other}}$; it then resamples only the games of half 1, refits, and records the variance of the half-1 metric computed on the resampled half 1, $V_i^{\text{own}}$. The estimate is

  $$\hat{\lambda}_i = \frac{\sqrt{V_i^{\text{other}}}}{\sqrt{V_i^{\text{own}}} + \sqrt{V_i^{\text{other}}}}, \tag{S1}$$

  summarized by the median over the included players. It is non-negative by construction and measures the *sensitivity* of a player's metric to the other half's data. Supplement S2.5 shows by simulation that this sensitivity is not the same thing as the covariance that biases a split-half correlation: $\hat{\lambda}$ has a floor above zero even when nothing leaks, and it carries no sign.

- The *covariance leakage diagnostic* (Supplement S3.8; exploratory) uses the same draws to estimate the signed covariance between a player's two half metrics that fit-once induces. Computed together with $\hat{\lambda}$ it needs no further fits; both require $2D$ fits for $D$ draws, 40 for the registered $D = 20$, in addition to the full-season fit, against two fits for refit per half.

## S1.3 Shrinkage and the scope of the extreme cases

**Shrinkage.** Shrinking the player parameter toward a constant lowers the weight of $\hat{\theta}$ in the metric, $\lambda = \beta B_f / \bigl(2(\beta B_f + \gamma)\bigr)$. Shrinkage therefore reduces leakage when $\gamma > 0$, but does not change the $\lambda$ of a plug-in metric, which is $1/2$ whatever $B_f$; with idiosyncratic noise the scale still affects the correlation. It also puts the half-season and the full-season metric on different scales, $a_h = \beta B_h + \gamma$ and $a_f = \beta B_f + \gamma$, with $a_h < a_f$ for $\beta > 0$ and the reverse for an above-expected metric ($\beta < 0$), which matters for extrapolation (Section S1.4). Shrinkage toward *similar players*, as under a conditional autoregressive prior, makes the prior mean itself a function of other players’ data and introduces a component common to several players; that case is outside the present model.

*Remark* S1 (scope of the extreme cases). Statements (iii) and (iv) of Corollary 1 take the shrinkage factors as given. If the shrinkage strength is itself estimated from the data, as in empirical Bayes, a season without true player differences gives $\hat{\tau}^2 \approx 0$, the fitted player parameters collapse to the common mean, and the leakage disappears with them. The overstatement is therefore bounded by how much sampling noise the fitted parameters retain, which depends on whether the shrinkage strength is fixed, absent, or estimated; Section 5 exhibits both regimes.

## S1.4 Shrinkage and full-season extrapolation

A split-half correlation is a half-season quantity. The reliability a user cares about is that of the published, full-season metric, $T2_{\text{full}}$, and the usual route from one to the other is the Spearman–Brown formula $\mathrm{SB}(r) = 2r/(1 + r)$.

**Proposition S1** (Spearman–Brown under shrinkage)**.** *Let $a_f = \beta B_f + \gamma$ and $a_h = \beta B_h + \gamma$. The true reliability of the full-season metric, the correlation between two independent full seasons of the same players, and the Spearman–Brown extrapolation of the refit-per-half*

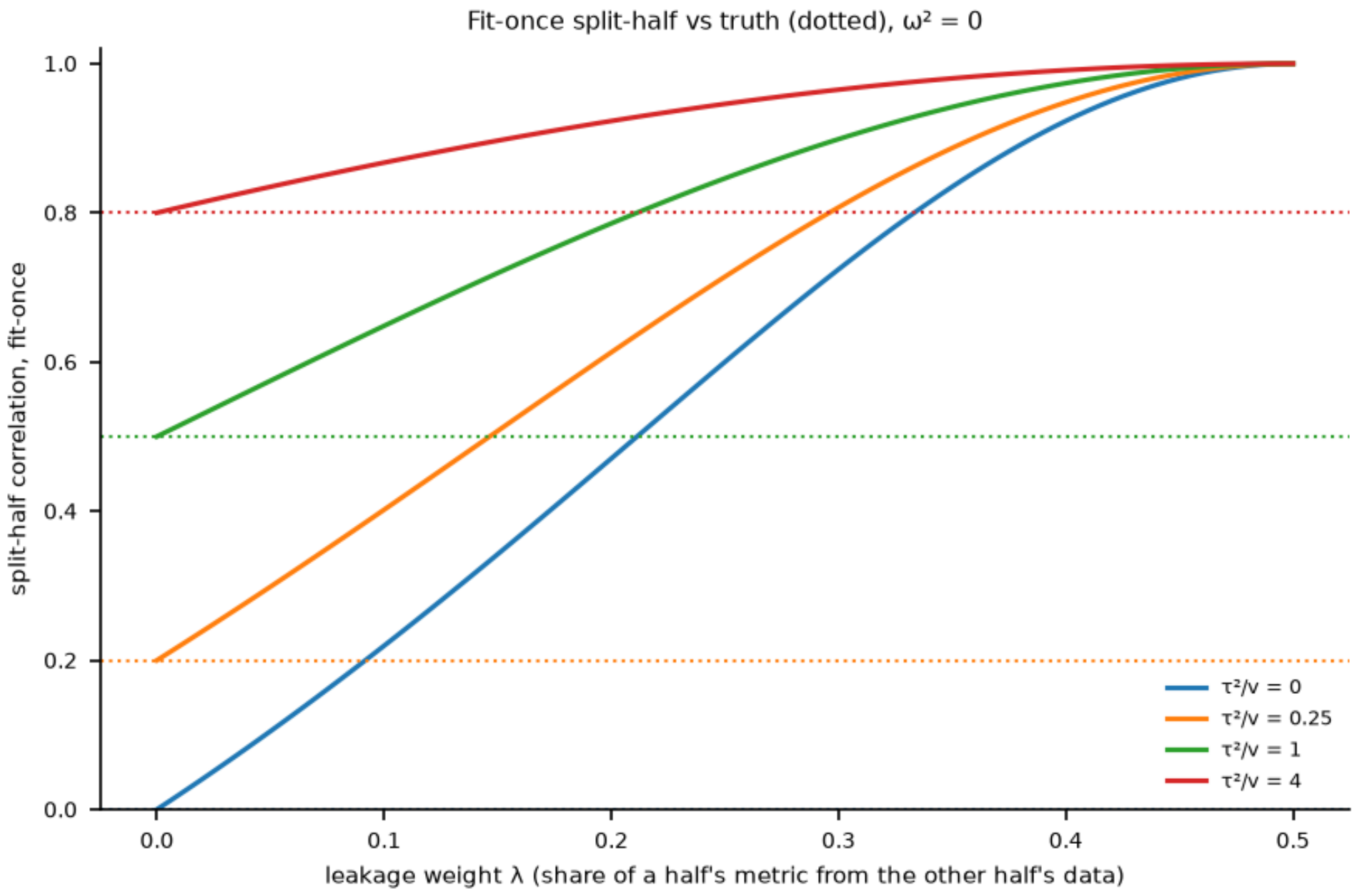


Figure S1: Fit-once split-half correlation as a function of the leakage weight $\lambda$: closed form (6) with $\omega^2 = 0$ and $v = 1$, for $\tau^2/v \in \{0, 0.25, 1, 4\}$. Dotted lines mark the true half-season reliability $\tau^2/(\tau^2 + v)$, recovered at $\lambda = 0$ (refit per half). With no true signal ($\tau^2 = 0$) the fit-once correlation still reaches 1 at $\lambda = 1/2$. An $\alpha$-type metric has $\lambda = \alpha/2$, a plug-in metric $\lambda = 1/2$. Source: `reports/r0/fig_r0_inflation_vs_leakage`.

*split-half are*

$$R_{\textit{full}} = \frac{\tau^2}{\tau^2 + v/2 + \omega^2/(2a_f^2)}, \qquad \mathrm{SB}(r_{\textit{refit}}) = \frac{\tau^2}{\tau^2 + v/2 + \omega^2/(2a_h^2)}. \tag{S2}$$

*Without shrinkage ($a_h = a_f$) or without idiosyncratic noise ($\omega^2 = 0$) the extrapolation is exact. With $\beta > 0$, $\gamma \geq 0$, shrinkage (so that $B_h < B_f$) and $\omega^2 > 0$, $0 < a_h < a_f$ and $\mathrm{SB}(r_{\textit{refit}}) < R_{\textit{full}}$: the extrapolation is conservative.*

The two expressions differ only in the idiosyncratic term, which is scaled by the half-season and the full-season scale of the metric respectively. The direction depends on the sign of $\beta$. For an above-expected metric with a player component ($\beta < 0$, $\gamma = 1$), $a = \gamma + \beta B$ decreases with the shrinkage factor, so $a_h > a_f$ and, when $\omega^2 > 0$, the extrapolation is optimistic instead. In the example of Supplement S2.9 (plug-in metric with shrinkage, $\omega^2 = v/4$, $\tau^2 = v/2$) the extrapolation gives 0.235 against a true full-season reliability of

0.333. The remedy is not to extrapolate but to estimate the full-season reliability directly (Section S1.6). Applied to the fit-once correlation, Spearman–Brown inherits its bias, so that under positive leakage “stabilization points”, the sample sizes at which a metric is said to reach a target reliability, come out too small, and under negative leakage too large or undefined.

## S1.5 Coverage of the fixed-model bootstrap

Consider the full-season metric $M_{\text{full}} = \beta\hat{\theta} + \gamma\bar{y} + \bar{w}$, with $\hat{\theta}$ fitted on the whole season, and an interval for its expectation given the player’s skill, $E[M_{\text{full}} \mid \theta] = a_f\theta$. This is the epistemic target of Section 3.5: the interval is meant to cover what the metric would be without sampling and estimation error, a pipeline expectation that can be shrunken and is not the true skill $\theta$, nor the realized value of a future season.

**Proposition S2** (what a fixed-model bootstrap misses)**.** *Given $\theta$, the sampling variance of the full-season metric under resampling of the season with refitting is*

$$\operatorname{Var}(M_{\textit{full}} \mid \theta) = a_f^2\, v/2 + \omega^2/2. \tag{S3}$$

*A fixed-model bootstrap, which holds $\hat{\theta}$ fixed and resamples only the observations, has limiting variance $\gamma^2 v/2 + \omega^2/2$. Under a normal approximation the actual coverage of its nominal $1 - \alpha_0$ interval is*

$$2\,\Phi\left(z_{1-\alpha_0/2}\sqrt{\frac{\gamma^2 v + \omega^2}{a_f^2 v + \omega^2}}\right) - 1. \tag{S4}$$

For a plug-in metric ($\beta = 1$, $\gamma = 0$, so $a_f = B_f$) the coverage of a nominal 95% interval is

$$2\,\Phi\bigl(1.96\sqrt{\omega^2/(B_f^2 v + \omega^2)}\bigr) - 1,$$

and without shrinkage ($B_f = 1$) it is $2\Phi(1.96\sqrt{\omega^2/(v + \omega^2)}) - 1$, which does not depend on $\tau^2$: about 0.62 when $\omega^2 = v/4$ and 0.83 when $\omega^2 = v$ (Figure S2, right). With shrinkage $B_f < 1$

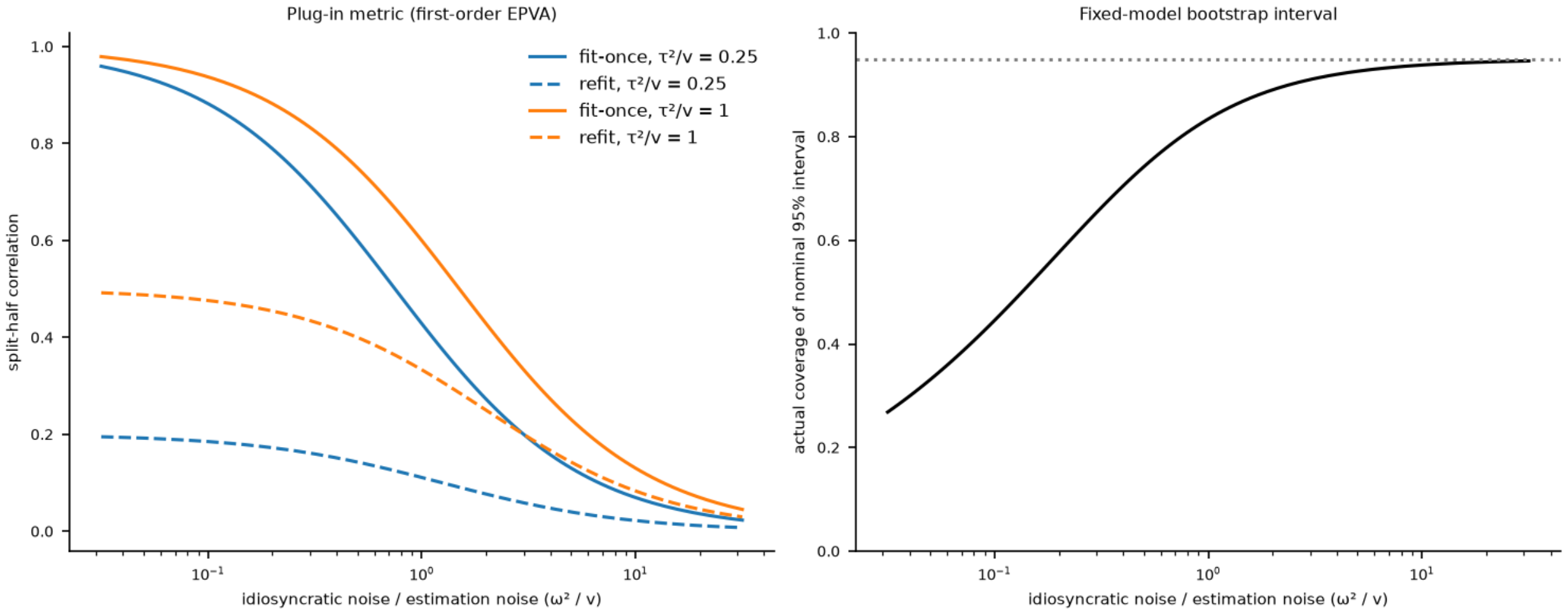


Figure S2: Plug-in metric ($\beta = 1$, $\gamma = 0$, $\lambda = 1/2$), closed forms without shrinkage ($B_f = B_h = 1$). Left: fit-once and refit-per-half split-half correlations against the ratio of idiosyncratic to estimation noise, $\omega^2/v$, for $\tau^2/v \in \{0.25, 1\}$; fit-once counts the estimation noise as signal, and the gap to refit is largest when idiosyncratic noise is small. Right: actual coverage of a nominal 95% fixed-model bootstrap interval, $2\Phi(1.96\sqrt{\omega^2/(v + \omega^2)}) - 1$, independent of $\tau^2$; the dotted line is the nominal level. Source: `reports/r0/fig_r0_plugin_reliability_and_coverage`.

the coverage is higher, and it depends on $\tau^2$ through $B_f$. At the other extreme, a metric that is the fitted parameter ($\alpha = 1$, $\omega^2 = 0$) has a fixed-model interval of zero width and coverage zero. A refit bootstrap, which refits $\hat{\theta}$ on each resample with the hyperparameters held fixed, captures the full variance (if they are re-estimated by moments in each draw, Proposition S4 applies) $a_f^2 v/2 + \omega^2/2$; its Monte Carlo coverage in Supplement S2.9 is 0.94–0.95, the shortfall coming from the finite number of observations behind each standard error.

Two further habits deserve a warning. Checking whether the two halves’ 95% intervals *overlap* is not a test: when the true values are equal and the standard errors are equal and correct, the two intervals overlap with probability $2\Phi(1.96\sqrt{2}) - 1 = 0.994$, a test at level about 0.6%. And with few observations per half the bootstrap standard errors are themselves noisy, which pushes the Monte Carlo $\mathrm{Var}(z)$ a few per cent above 1 even when everything is done correctly (Supplement S2.9).

### S1.6 Full-season reliability: the model-based rerun estimator

$T2_{\text{full}}$, the correlation of the published metric between two independent seasons with the whole pipeline rerun on each, is the quantity of interest and cannot be observed from one season. Three estimators are candidates.

(1) *Spearman–Brown* applied to the refit-per-half split-half: exact only when the half and the full metric are on the same scale or there is no idiosyncratic noise ($\omega^2 = 0$); conservative under shrinkage for $\beta > 0$ with idiosyncratic noise, optimistic for $\beta < 0$ (Proposition S1).

(2) *Discrimination* in the sense of Franks et al. (2016), $1 - \overline{\text{Var}_{\text{boot}}} / \operatorname{Var}(M)$, one minus the average bootstrap variance of the metric over its variance across players: with a fixed-model bootstrap it overstates in the same way as fit-once; with a refit bootstrap it is close but slightly optimistic, and unstable when the true signal is near zero, because resampling perturbs the estimated shrinkage hyperparameters (Supplement S2.4).

(3) *Model-based rerun.* Estimate the generative model from the observed season: the league-level parameters, and the between-player spread of the player parameters *de-shrunk*, that is, the variance of the per-player maximum-likelihood estimates minus their mean sampling variance. Draw a new set of players from that spread, simulate two independent full seasons with the observed exposures, run the whole pipeline on each, correlate, and average over a few simulations (Supplement S2.8).

The third estimator requires the generative model to be correctly specified, the exposure structure to be reproduced, and the player spread to be de-shrunk, since the spread of the shrunk estimates understates it. Where the metric's own model is generative, as a possession-value model is, the rerun uses that model directly. Its behavior under misspecification is not covered by the theory and remains to be studied; in the case studies it is a registered exploratory analysis.

## S1.7 First-order theory: assumptions, the size of leakage and the diagnostics

Let the two halves $D_1, D_2$ be independent given the true parameter $\theta^*$, and let $\hat{\theta}(D_S)$ be the estimator of $\theta$, of any dimension and possibly including player-specific components, fitted on the game set $S$. The metric of player $i$ in half $k$ is $M_{ik} = g_i(\hat{\theta}, D_k)$.

**Assumption S1** (asymptotic linearity with matching first-order terms)**.** $\hat{\theta}(D_k) - \theta^* = \phi_k + R_k$ *and* $\hat{\theta}(D_1 \cup D_2) - \theta^* = \frac{1}{2}(\phi_1 + \phi_2) + R_{12}$*, where* $\phi_k$ *depends only on half* $k$ *(a sum of influence functions), has mean zero and variance* $V_k$*, and the remainders* $R_k$ *and* $R_{12}$ *are of order* $o(n^{-1/2})$ *in* $L^2$ *in the directions of the metric gradients, through the total remainder of Assumption S2. Convergence in probability would not suffice for the moment expansions:* $R_n = \mathbf{1}\{U < 1/n\}$ *with* $U$ *uniform satisfies* $\sqrt{n}\, R_n \to_p 0$*, but* $E[R_n^2] = 1/n$*. The same* $\phi_k$ *enter the half-season and the full-season fits. Shrinkage whose strength depends on the sample size (empirical Bayes, fixed pseudo-counts) does not violate the assumption: its conditional bias* $b_S$*, of order* $1/n_S$ *and varying with the players' parameters, is part of the remainder. For adaptive trees and early stopping no such analytical result is available, and the assumption is an assumption. The conditional bias is, however, of the same order as the leakage in second moments across players and contributes to the scale term of Section S1.10, whose exact decomposition does not need Assumption S1.*

**Assumption S2** (differentiable metric)**.** $M_{ik} = m_{ik} + G_{ik}^\top \phi_{(S)} + R_{ik}$*, where* $\phi_{(S)}$ *is the first-order term of the fit used (*$\phi_k$ *for a fit on half* $k$*,* $\frac{1}{2}(\phi_1 + \phi_2)$ *for the full season),* $m_{ik} = g_i(\theta^*, D_k)$ *is the metric scored with the true model, which contains only true differences and the half's sampling noise, and* $G_{ik} = \lim E[\nabla_\theta\, g_i(\theta^*, D_k)]$ *is a deterministic limiting gradient. The total remainder* $R_{ik}$ *collects the estimator's remainder in the direction of the gradient,* $G_{ik}^\top R_S$*, the deviation of the random gradient from its limit,* $(\nabla_\theta g_i(\theta^*, D_k) - G_{ik})^\top(\hat{\theta} - \theta^*)$*, and the curvature terms, and satisfies* $\sup_i E[R_{ik}^2] = o(1/n)$*; when each player has a parameter, the bound is required on the scale of the player's own data,* $\sup_i n_i E[R_{ik}^2] \to$

0. *By the Cauchy–Schwarz inequality,* $|\operatorname{Cov}(R_{ik}, X)| \leq (E[R_{ik}^2] \operatorname{Var} X)^{1/2} = o(1/n)$ *for* $X \in \{m_{ik'}, G_{ik'}^\top \phi\}$*, whose variances are* $O(1/n)$*, so the remainder contributes* $o(1/n)$ *to every covariance in (10) and Proposition 5, an order below the leakage.*

Under the two assumptions, $M_{ik}^{\text{refit}} \approx m_{ik} + G_{ik}^\top \phi_k$ and $M_{ik}^{\text{once}} \approx m_{ik} + \frac{1}{2} G_{ik}^\top (\phi_1 + \phi_2)$.

The first two terms of (10) are the influence of the player's *own* data: the player's half-1 observations move $\hat{\theta}$, and $\hat{\theta}$ enters the player's half-2 metric. The third is the *shared estimation noise*. Under refit per half each half has its own $\phi_k$ and all three vanish. For a correlation across players, centering removes the error component common to all players (Assumption C of Supplement S1.11 states the cross-player approximation); equal $c_i$ for all players still produce leakage unless they come from a common error: writing $\tilde{G}_{ik} = G_{ik} - \bar{G}_k$ for the gradient centered at the player average, the increase in the split-half covariance is $P^{-1} \sum_i \tilde{c}_i$, with $\tilde{c}_i$ obtained from (10) by replacing $G$ with $\tilde{G}$. Model error that moves all players in the same direction does not enter the split-half correlation, but it does enter every player's interval (Proposition 5). In the model of Section 4.1 without shrinkage, $\phi_k = e_k$, $G = \beta$ and $c_i = \beta\gamma v + \frac{1}{2}\beta^2 v = 2pq\, v$, the covariance increment of Proposition 1.

**Proposition S3** (when leakage is negligible)**.** *Let there be* $P$ *players with* $n$ *observations per player and half. (1) If the model has only league-level parameters of fixed dimension, each player is a share* $1/P$ *of the data,* $\operatorname{Cov}(\phi_k, m_{ik})$ *and* $V_k$ *are* $O(1/(Pn))$*, and* $\tilde{c}_i = O(v/P)$*. If, in addition, (a) the refit metrics are non-degenerate across players,* $V_{\text{refit}} \geq v_0$ *for some* $v_0 > 0$ *that does not depend on* $P$ *(a positive lower bound on the players' signal variance or on their conditional variance), and (b) the sample moments across players concentrate around their expectations, for which it suffices that, given the estimation error of the common parameters, the players' errors are weakly dependent, for example correlated only within teams with the number of teams growing with* $P$*, then the fit-once and refit-per-half sample correlations differ by* $o_p(1)$ *as* $P \to \infty$*, provided the scale term* $s$ *and the contributions of the total remainder of Assumption S2 to the moments across players vanish, as they do under asymptotic linearity in the* $Pn$ *observations of a half. If, in addition,* $s$ *and these contributions are* $O(1/(Pn))$*, for*

*example when the conditional bias of the estimator is of order $1/(Pn)$, the ratios of expected moments differ by $O(1/(Pn))/v_0$. (2) If the model has player-specific parameters, or is flexible enough to identify players from their features, $G_{ik}$ lies in directions whose estimation error comes mainly from the player's own data, both quantities are $O(1/n) = O(v)$ in those directions, and the leakage is of the same order as the sampling noise.*

Both conditions are needed: with a single league coefficient whose true value is zero, covariance and variance both vanish at rate $1/(Pn)$ and the fit-once correlation stays at one (proof in Supplement S1.11). The rate needs more than asymptotic linearity: an extra bias of order $(Pn)^{-3/4}$, which leaves the estimator asymptotically linear, gives a scale term, and a difference of the correlations, of that order; and the remainder condition of Assumption S2, stated on the per-player scale $1/n$, must hold on the scale $1/(Pn)$ of the league-level moments for the rate to follow.

**The sign criterion.** In words, leakage is of the order of the sampling noise when the metric's gradient falls on parameters that are estimated mainly from the player's own data, and negligible for a league-level model of fixed dimension; Proposition S3 gives orders of magnitude, not an equivalence, and leakage can still be small in the first case if the gradient vanishes or the terms of (10) cancel. Its sign is governed by Proposition 6: for a value-type metric, or a model whose features identify the player, good outcomes of the player typically raise the fitted parameter and the parameter raises the metric, so $A_i \geq 0$ (zero for a pure plug-in metric, $\gamma = 0$, whose leakage is the shared term $\frac{1}{2}H_i$) and $c_i = A_i + \frac{1}{2}H_i > 0$ (a metric built from differences of predicted values or against a replacement baseline need not have a positive gradient everywhere, and its sign has to be checked); for an above-expected metric the player component of $\hat{\theta}$ enters the metric with the opposite sign ($G_i < 0$) while the player's own outcomes enter $m_{ik}$ positively, so $A_i < 0$, and the negative leakage of Section 4.3 is recovered if $A_i < -\frac{1}{2}H_i$, that is, if the player's own data dominate the estimation error of that component. For each player, given the players' parameters, the same condition fixes

the direction of both errors, because the variance missed by a fixed-model bootstrap is twice the conditional fit-once covariance increment; across players, the direction of the correlation also depends on the scale term (Corollary 2). The algebra is not new. A split-half covariance computed from fitted metrics is a quadratic form in estimated parameters, and the bias of such plug-in quadratic forms, $\mathrm{tr}(A\,\mathrm{Var}[\hat{\beta}])$ for a form $\hat{\beta}^\top A \hat{\beta}$, can be positive or negative because $A$ need not be positive semi-definite (Kline et al., 2020); shared estimation error depressing a plug-in correlation, even below zero, is the limited-mobility bias of Andrews et al. (2008). In a pipeline that is linear in the observations, the noise part of the fit-once increment of the split-half covariance is exactly such a plug-in bias, $\mathrm{tr}(Q\Sigma)$; when the shrinkage changes between the half-season and the full-season fit, the mean part adds the scale term $s$ of Corollary 2. The noise part is a sum over games of the direct loadings of a player's observations on one half metric and their loadings, through the shared estimate, on the other, weighted by the within-game covariance (Corollary S1 in Supplement S1.11). The sign criterion is the special case of this general result for model-derived player metrics; what it adds is the closed-form consequence for the reliability, which is a ratio of two such forms; a criterion that can usually be anticipated from the construction of a metric, provided the player's own data dominate the estimation error of the component that enters it; and the consequences for intervals and for the self-check of Section 4.2.

Three consequences follow. First, $\delta_{ik}$ is not centered over players, so model error common to all players enters every player's interval even though it cancels in a correlation across players; a league-level metric can therefore have no leakage in its split-half correlation and still have fixed-model intervals that are too narrow, if $G^\top V G$ is not small relative to $\mathrm{Var}(m)$. Section S2.6 finds, however, that a league-level gradient-boosting model fitted on context features alone produces no such narrowing in simulation, and the mechanism behind the excess of the fixed-model $\mathrm{Var}(z)$ over one for xT and VAEP in Section 7 (1.60 and 1.38; 1.33 in the registered VAEP run) (in the point estimates; for xT the excess is not robust to team clustering and heavy tails, Section 7.4) is not settled; candidates are a multiplicative change

of scale common to all players, such as a rescaling of the xT value grid, which enters each player's variance without changing the correlation, and noise in a high-dimensional league model that affects only players in particular positions. Second, for a low-dimensional model fitted on many observations the first term of $\delta$ is small and its sign is decided by the second: when the metric loads negatively on a player-specific parameter, as an above-expected metric does on a shooter offset, $G^\top \operatorname{Cov}(\phi, m) < 0$, because refitting the offset absorbs part of the player's own luck, and the fixed-model variance is, if anything, too large. Whether fixed-model intervals are too narrow therefore depends on the effective dimension of the model relative to the data and on how the metric loads on player-specific parameters; Proposition 5 gives the missing variance, and in the Gaussian random-effects model $\delta = (a_h^2 - \gamma^2)\, v$, which is $\beta^2 v + 2\beta\gamma v$ without shrinkage, the half-season version of the gap of Proposition S2. Third, under the usual conditions for the cluster bootstrap (Field and Welsh, 2007) (independent games, a growing number of games, and a pipeline that is asymptotically linear in the game contributions, as smooth M-estimators are), the refit bootstrap captures the missing variance, in the spirit of work on uncertainty after model selection, where Efron (2014) bootstraps the whole procedure and smooths the estimator by bagging, noting that the ordinary bootstrap can be unreliable for intervals after selection; in sports, Brill et al. (2025) refit their models in every bootstrap draw; pipelines with data-dependent tuning such as early stopping fall outside these conditions. Such tuning must at least be implemented correctly in each resample: a validation set drawn from a bootstrap sample must not contain copies of the training rows (deviation 8, Supplement S4). Under the frequency-weighted bootstrap that replaces it, the refit standard errors of the Premier League VAEP metrics give $\operatorname{Var}(z)$ of 0.98 and 0.86, while those of the replication's league-level VAEP remain large relative to the half-season variation (Supplement S5); in simulation, holding the tuning fixed came closest to nominal coverage, but the design could not tell the pipeline target from the target conditional on the tuning, and freezing a data-chosen hyperparameter does not by itself give valid inference conditional on the selection (Supplement S2.7). These bootstrap

conditions are cited, not proved here.

The two diagnostics of Section 3.6 can be placed in this framework. Under Assumptions S1 and S2, the bootstrap conditions above and a growing number of draws, the covariance leakage diagnostic estimates the first-order leakage covariance $\bar{\tilde{c}}$. Its reconstruction of the refit correlation additionally relies on the symmetric identity of Proposition 4 (variance loss equals covariance gain), which fails across players under shrinkage or boosting, because of the scale term of Section S1.10 and because the conditional terms differ when the estimation variance is not proportional to $1/n$ (Section S2.6). We therefore report the covariance increment and its share of the between-half covariance as the diagnostic's output, and the reconstructed gap only for reference. The cross-half sensitivity diagnostic $\hat{\lambda}$ measures a sensitivity of the form $G^\top V_{k'} G$, uncentred and without the covariance term with $m$; that is why it has a floor without leakage and carries no sign. Because it is a ratio of standard deviations, league-level estimation noise of variance $O(1/(Pn))$ alone gives it a floor of order $P^{-1/2}$ (about $1/(2\sqrt{P})$ for a metric that subtracts a fitted league mean, 0.03 for $P = 300$), while the leakage in the split-half correlation is then $O(1/P)$, or zero after centering.

## S1.8 Resampling under a data-estimated prior variance

Bootstrapping an empirical-Bayes model in order to carry the uncertainty of its estimated hyperparameters into the intervals goes back to Laird and Louis (1987), and Carlin and Gelfand (1990) show that empirical-Bayes intervals that ignore it are too short. The point here is different: resampling games with replacement also biases the moment estimate of the hyperparameter itself.

**The bootstrap and a data-estimated prior variance.** Let the between-player variance be estimated by moments, $\hat{\sigma}^2 = \mathrm{Var}_i(\hat{\delta}_i) - \overline{1/I_i}$, where $\hat{\delta}_i$ is player $i$'s one-step offset and $1/I_i$ its nominal sampling variance. In a bootstrap sample game $g$ appears $k_g$ times, approximately Poisson(1). A player's information is counted as $\sum_g k_g I_g$, but the residuals are

duplicated as well, $\mathrm{Var}(\sum_g k_g r_g) = \sum_g k_g^2 \,\mathrm{Var}(r_g)$, and $E[k^2]/E[k] = 2$: the actual sampling variance of $\hat{\delta}_i$ is about twice its nominal value, and the moment estimator counts the excess, about $\overline{1/I}$, as between-player variance.

**Proposition S4** (bootstrap inflation of a moment-estimated prior variance)**.** *If the prior variance of player offsets is estimated by moments, the game bootstrap with replacement inflates it by about $\overline{1/I}$, the mean over players of the inverse information: $E[\hat{\sigma}^2_{boot}] \approx \sigma^2 + \overline{1/I}$. The inflation grows with $\overline{1/I}$ relative to $\sigma^2$, that is, with fewer events per player and smaller true differences.*

A mechanism, not part of the proposition: a larger $\hat{\sigma}^{2*}$ gives a larger shrinkage factor, the offsets absorb more of the residual, and an above-expected metric $M^* = (1 - B^*)R^*$ then tends to vary less across draws, so that its refit-bootstrap standard errors tend to be too small; whether they are depends also on the variability of $B^*$ and its covariance with $R^*$. In the pre-registered replication of Section 8 the increase of the prior variance under the bootstrap was 0.82 to 1.06 times $\overline{1/I}$ for the four offset fits, as predicted (C5), but the refit-bootstrap $\mathrm{Var}(z)$ of the two offset metrics was 0.711 and 1.062, so the consequence for the standard errors was not uniform (Supplement S5). Half-sampling avoids duplicated games but, when the shrinkage strength depends on the sample size, is biased in a direction set by the sign of $\beta$ (Supplement Proposition S5); neither scheme is calibrated by default.

## S1.9 Resampling when the shrinkage strength depends on the sample size

Under empirical-Bayes shrinkage, whether the pseudo-counts are fixed or the prior variance is estimated from the data, the shrinkage factor depends on the sample size, and this has consequences for the two resampling schemes used to compute refit standard errors. This subsection gives first-order arguments in the linear model of Section 4.1; both results hold at first order under assumptions stated with their proofs in Supplement S1.11. Write $B_n$ for the

shrinkage factor of a fit on $n$ games, increasing in $n$, and $a_n = \beta B_n + \gamma$ for the corresponding scale of the metric.

**Half-sampling.** Half-sampling draws $n/2$ of a half's $n$ games without replacement; for a mean, the variance of the half-sample mean, $\frac{S^2}{n/2}(1 - \frac{1}{2}) = S^2/n$, already equals that of the mean of $n$ games, so the finite-population factor needed to rescale the draw-to-draw variance is 1. For a raw mean the rescaling is exact, but each draw is refitted, with shrinkage factor $B_{n/2}$ rather than $B_n$ and scale $a_{n/2}$. The true sampling variance of the half-season metric is $a_n^2 v + \omega^2$, half-sampling estimates about $a_{n/2}^2 v + \omega^2$, and

$$\mathrm{Var}(z) \approx \frac{a_n^2 v + \omega^2}{a_{n/2}^2 v + \omega^2}, \tag{S5}$$

which lies between 1 and $a_n^2/a_{n/2}^2$.

**Proposition S5** (half-sampling under sample-size-dependent shrinkage)**.** *If the shrinkage factor increases with the sample size, then (i) for plug-in and value-type metrics ($\beta > 0$), $a_{n/2} < a_n$, half-sampling underestimates the variance and its intervals are too narrow ($\mathrm{Var}(z) > 1$); (ii) for above-expected metrics with a player component ($\beta < 0$, $\gamma = 1$), $a_n = 1 - |\beta| B_n$, positive for $|\beta| B_n < 1$, decreases with $n$, half-sampling overestimates the variance and its intervals are too wide ($\mathrm{Var}(z) < 1$); (iii) the bias vanishes without shrinkage or when $\omega^2$ is large relative to $v$.*

Two checks against results of Sections 7 and S3.6. For EPVA, halving the training data reduces the spread of the fitted player make offsets from 0.093 to 0.079–0.081 and that of the free-throw percentages from 0.070 to 0.061 (Supplement S3.10). These comparisons are qualitatively consistent with stronger shrinkage on smaller samples. They do not identify the shrinkage-factor ratio relevant to quarter-season against half-season fits and therefore do not provide a numerical bound for the half-sampling diagnostic. The observed value of 1.29 is consistent with the direction predicted by Proposition S5, but is not a quantitative

validation of that proposition. For the soccer passer offsets ($\hat{\sigma}^2 = 0.144$ in the half-season fit, mean information about 37 per player), $B_n \approx 0.84$ and $B_{n/2} \approx 0.73$, and the prediction is a value between 0.34 and 1; the observed 0.15 has the predicted direction but lies below the lower bound, so the linear model understates the size of the bias there (the prior variance is re-estimated in every draw, the information varies widely across players, and the link is logistic; none of these has been examined).

For the soccer shooter offsets (an exploratory, post-hoc check; 50 draws per half), $\overline{1/I} = 0.832$ and 0.914 in the two halves and the half-season moment estimate of $\sigma^2$ is at its lower bound of 0 ($-0.054$ before truncation), so the bootstrap estimate should be about $-0.054 + 0.832 = 0.78$; the bootstrap gives a mean of 0.71 (range 0.22–2.05), an increase of 0.92 and 0.85 times $\overline{1/I}$ in the two halves, while half-sampling gives 0.04 and 0.05, no increase. The refit-bootstrap $\mathrm{Var}(z)$ of 4.67 falls to 1.03 under half-sampling, which has no duplicates. For the passer offsets, $\overline{1/I} = 0.027$, the moment estimates are 0.144 and 0.164, and the bootstrap gives 0.187 and 0.191 (half-sampling 0.143 and 0.142); with so small an $\overline{1/I}$ the ratio is noisy (1.60 and 1.00), and the effect on $\mathrm{Var}(z)$ is correspondingly small. Sections 8 and S5 test both propositions on independent data with predictions registered in advance (C5).

Two corrections suggest themselves: in the bootstrap, computing the nominal sampling variance with the duplication counts, $\sum_g k_g^2 I_g / (\sum_g k_g I_g)^2$, or holding the prior variance at its original estimate; and in half-sampling, computing the shrinkage factor from the full-sample information. The second bootstrap correction brings $\mathrm{Var}(z)$ to about one in simulation, but on real data it brought $\mathrm{Var}(z)$ close to one for one of four metrics only (Supplement S3.14); the others have not been tested on real data. The practical advice of Section 6 does not depend on them: the standard errors of refit resampling should be checked pipeline by pipeline, and Propositions S5 and S4 say in which direction to expect a failure.

## S1.10 Covariance dominance, the scale term, cross-fitting and the $z$ test in general pipelines

Throughout, the halves are symmetric: $V_1 = V_2 = V$, $G_{i1} = G_{i2} = G_i$, and $\mathrm{Cov}(\phi_k, m_{ik})$ is the same in both halves. Write $A_i = G_i^\top \mathrm{Cov}(\phi_k, m_{ik})$ and $H_i = G_i^\top V G_i \geq 0$.

**The sign of $A_i$ and the sign of entry.** When players' data are independent, $A_i$ contains only the part of the estimation error that comes from the player's own data, while $H_i$ contains all of it; with shocks shared within a game, other players' data also enter $A_i$, with unknown sign. A positive $A_i$ is therefore sufficient for positive conditional leakage and a negative $A_i$ necessary for negative leakage; the sign of entry is neither necessary nor sufficient (Supplement S1.10: an all-linear example in which fit-once gives 3/7 against a true 1/9 although the parameter enters negatively, Remark S2, and an estimator with positive conditional leakage and a lower fit-once correlation, Remark S5). Because $\delta_{ik}$ is not centered, a league-level metric can show no leakage in its split-half correlation and still have too narrow fixed-model intervals if its effective dimension is high relative to the data.

**Finite samples in the Gaussian random-effects model.** The conditional fit-once covariance involves the full-season shrinkage factor $B_f$ and the missing variance the half-season factor $B_h$, so that $\delta = 2c$ holds exactly only when $B_f = B_h$; the same difference produces the scale term $s$ of Corollary 2 and makes $\bar{d} \neq \bar{c}$ there.

**Proposition 6.** With symmetric halves, (10) becomes $c_i = \frac{1}{2}A_i + \frac{1}{2}A_i + \frac{1}{4}G_i^\top(2V)G_i = A_i + \frac{1}{2}H_i$, and the missing variance of Proposition 5 is $\delta_{ik} = H_i + 2A_i = 2c_i$; the two directions follow. Split the first-order error into the part that comes from the player's own data and the rest, $\phi_k = \phi_k^{\mathrm{own}} + \phi_k^{\mathrm{other}}$. Then $A_i = G_i^\top \mathrm{Cov}(\phi_k^{\mathrm{own}} + \phi_k^{\mathrm{other}}, m_{ik})$, while $H_i$ contains the variance of both parts. The second covariance is 0 only if the players' data are independent, as in the Gaussian random-effects model; that $m_{ik}$ uses only the player's own records does not make it independent of the others', because team-mates and opponents share the shocks

of a game (score state, opposition, tempo), and with game-level dependence $\phi_k^{\text{other}}$ enters $A_i$ with unknown sign. In the Gaussian random-effects model without other sources, $\phi_k = B_h e_k$, and an above-expected metric has $G = \beta = -B$, $m_{ik} = (1-B)\theta_i + e_{ik} + w_{ik}$, so $A = -BB_h v$, $H = B^2 B_h^2 v$ and $c = -BB_h v(1 - BB_h/2)$, negative because $BB_h < 2$. $\square$

*Remark* S2 (a negative entry without negative leakage)*.* Let $\bar{y}_k = \theta + e_k$, $\hat{\theta}_k = \bar{y}_k + u_k$ and $M_k = \bar{y}_k - \frac{1}{2}\hat{\theta}$, with $\theta, e_1, e_2, u_1, u_2$ independent with variances $1, 1, 1, 7, 7$, and the full-season estimate the average of the two half estimates. Under refit per half $M_k = \frac{1}{2}(\theta + e_k - u_k)$ and $r_{\text{refit}} = (1/4)/(9/4) = 1/9$. Under fit-once $M_1 = \frac{1}{2}\theta + \frac{3}{4}e_1 - \frac{1}{4}e_2 - \frac{1}{4}(u_1 + u_2)$, so $\text{Cov}(M_1, M_2) = \frac{1}{4} - \frac{3}{8} + \frac{7}{8} = \frac{3}{4}$, $\text{Var}(M_k) = \frac{7}{4}$ and $r_{\text{once}} = 3/7$. The parameter enters negatively, $A = -\frac{1}{2}$, but most of its estimation noise ($u_k$) does not come from the player's data, $H = \frac{1}{4} \cdot 8 = 2$, and $c = -\frac{1}{2} + 1 = \frac{1}{2} > 0$.

*Remark* S3 (a positive entry without positive leakage)*.* A positive entry does not guarantee $A_i \geq 0$ in a general pipeline. Let $G = 1$, $\text{Var}(\phi) = 1$ and $m = t - \phi + \varepsilon$ with $\varepsilon$ independent: the parameter enters positively, but $A = -1$, $H = 1$ and $c = -\frac{1}{2}$. The Gaussian random-effects model, with independent idiosyncratic noise, excludes such a construction; a general pipeline does not, and the condition $A_i > -\frac{1}{2}H_i$ of Proposition 6 is needed for either sign of entry.

**Corollary 2: an exact decomposition.** Fix the players and the true parameters, and let $\mu_i^S = E[M_{ik}^S \mid \text{true parameters}]$, with $S$ the half-season fit for refit per half and the full-season fit for fit-once (symmetric halves). The split-half correlation is computed within each realization across the $P$ players: with $\bar{M}_k = P^{-1}\sum_i M_{ik}$ and the centered metrics $\tilde{M}_{ik} = M_{ik} - \bar{M}_k$, the sample covariance is $\hat{C} = P^{-1}\sum_i \tilde{M}_{i1}\tilde{M}_{i2}$ and the sample variance $\hat{V}_k = P^{-1}\sum_i \tilde{M}_{ik}^2$. Write $C^S = E[\hat{C}^S \mid \cdot]$ and $V^S = E[\hat{V}_k^S \mid \cdot]$. Then

$$C^S = \text{Var}_i(\mu^S) + \frac{1}{P}\sum_i \text{Cov}(\tilde{M}_{i1}^S, \tilde{M}_{i2}^S \mid \cdot), \qquad V^S = \text{Var}_i(\mu^S) + \frac{1}{P}\sum_i \text{Var}(\tilde{M}_{ik}^S \mid \cdot),$$

with $\mathrm{Var}_i$ the variance across players with divisor $P$; equivalently, the conditional term is $P^{-1}\sum_i \mathrm{Cov}(M_{i1}^S, M_{i2}^S \mid \cdot) - \mathrm{Cov}(\bar{M}_1^S, \bar{M}_2^S \mid \cdot)$, and likewise for the variance. Under refit per half the centered metrics of the two halves depend on different data and are conditionally independent if the data of the two halves are, so the conditional term of $C^{\mathrm{refit}}$ is 0. With $\bar{c} = P^{-1}\sum_i \mathrm{Cov}(\tilde{M}_{i1}^{\mathrm{once}}, \tilde{M}_{i2}^{\mathrm{once}} \mid \cdot)$, $\bar{d} = P^{-1}\sum_i [\mathrm{Var}(\tilde{M}_{ik}^{\mathrm{refit}} \mid \cdot) - \mathrm{Var}(\tilde{M}_{ik}^{\mathrm{once}} \mid \cdot)]$ and $s = \mathrm{Var}_i(\mu^{\mathrm{full}}) - \mathrm{Var}_i(\mu^{\mathrm{half}})$, without any expansion,

$$\Delta C = C^{\mathrm{once}} - C^{\mathrm{refit}} = \bar{c} + s, \qquad \Delta V = V^{\mathrm{refit}} - V^{\mathrm{once}} = \bar{d} - s,$$

and, writing $r = C^{\mathrm{refit}}/V^{\mathrm{refit}}$, $C^{\mathrm{once}}/V^{\mathrm{once}} - r = (C^{\mathrm{refit}} + \bar{c} + s - rV^{\mathrm{refit}} + r\bar{d} - rs)/V^{\mathrm{once}} = (\bar{c} + r\bar{d} + (1-r)s)/V^{\mathrm{once}}$. Here $r$ and $C^{\mathrm{once}}/V^{\mathrm{once}}$ are ratios of expected moments; with a finite number of players the expected sample Pearson correlation differs from them in general. At first order with symmetric halves $\bar{c} \approx \bar{d} \approx \overline{A_i + \frac{1}{2}H_i}$ with $G$ replaced by its centered version $\tilde{G}$ (Assumption C), and the numerator becomes $(1+r)\bar{c} + (1-r)s$. The conditional terms are the leakage of Propositions 4 and 6; $s$ is not leakage but the change, with the sample size, of the spread of the players' expected outputs.

Centering matters. Let $M_{ik}^{\mathrm{refit}} = t_i + U_k + e_{ik}$ and $M_{ik}^{\mathrm{once}} = t_i + \frac{1}{2}(U_1 + U_2) + e_{ik}$, with $U_1, U_2$ independent model errors common to all players. The two procedures differ in each half only by a constant common to all players, so the two sample correlations are equal in every realization. Without centering, the conditional covariance and variance terms would be $\bar{c} = \bar{d} = \mathrm{Var}(U)/2$ with $s = 0$, and the formula would wrongly predict an increase; with centering, $U$ drops out and $\bar{c} = \bar{d} = 0$.

With a shrinkage factor common to all players, $\mu_i^S = a_S\theta_i$ up to a constant and $s = (a_f^2 - a_h^2)\,\mathrm{Var}_i(\theta) = \mathrm{Var}_i(\theta)\,\beta(B_f - B_h)\{\beta(B_f + B_h) + 2\gamma\}$. Because the shrinkage weakens as the sample grows ($B_f > B_h$), $s > 0$ for a value-type metric ($\beta > 0$), and for an above-expected metric ($\beta < 0$) $s < 0$ if and only if $\gamma > \frac{1}{2}|\beta|(B_f + B_h)$, which holds for instance when $\gamma \geq |\beta|B_f$; in these cases $s$ has the sign of $\bar{c}$ and the direction is reinforced. Since

the exact conditional fit-once covariance is $c = \beta B_f \gamma v + \frac{1}{2}\beta^2 B_f^2 v$, negative for $\beta < 0$ if and only if $\gamma > \frac{1}{2}|\beta| B_f$, only in the narrow range $\frac{1}{2}|\beta| B_f < \gamma < \frac{1}{2}|\beta|(B_f + B_h)$, in which the expectation subtracts more than the player's own data, do the two signs differ, and there Proposition 1 gives the direction exactly. With heterogeneous shrinkage the guarantee is lost: with exposure independent of skill (Layer 1 of Supplement Table S5) $s$ has the sign of $\bar{c}$ in every design, but it can be reversed when exposure is correlated with skill (Remark S4). For early stopping and complexity that changes with the sample size $s$ has no general sign; its direction has to be checked, as in Supplement Table S5. □

*Remark* S4 (heterogeneous shrinkage). Let two equally weighted groups of players have true parameters 1 and 2, shrunk towards 0 with prior variance 1, and half-season noise variances $v_h = (1/9, 4)$, so that $B_h = (0.9, 0.2)$ and $B_f = (18/19, 1/3)$. For the plug-in metric $M = \hat{\theta}$, which enters positively, $\mu^{\text{half}} = (0.9, 0.4)$ and $\mu^{\text{full}} = (0.9474, 0.6667)$: each group's expected output is closer to its true value in the full-season fit, yet the variance across groups falls from 0.0625 to 0.0197, and $s = -0.0428 < 0$. Here exposure is correlated with skill: the group with the larger true value has less data and is shrunk more. That shrinkage weakens for every player does not guarantee the sign of $s$ across players.

**Sources of the scale term.** At first order

$$\mu_i^S - M_i(\theta^*) = G_i^\top b_S + \tfrac{1}{2} \operatorname{tr}\left(\nabla_\theta^2 M_i \, V_S\right) + E\left[(G_{ik} - \bar{G}_i)^\top \phi_S\right] + o(1/n_S),$$

the bias of the estimator, the curvature of the metric, and the covariance between a gradient that depends on the half's data (its situations or exposure) and the estimation error. Hence $s$ is zero when the conditional mean of the metric given the players' parameters is the same under half-season and full-season fits; it arises from any conditional bias of the estimator that varies with the players' parameters (shrinkage, or the small-sample bias of a maximum-likelihood offset) and from the curvature of the metric. The remainder is negligible if, across players, $\operatorname{Var}_i(r_S) = o(1/n_S)$ and $\operatorname{Cov}_i(t_i, r_S) = o(1/n_S)$, with $t_i$ the signal common to both

halves; the first-order approximation $\bar{c} \approx \bar{d}$ needs in addition that third-order terms be $o(1/n_S)$. For an interpolation-type empirical-Bayes metric with prior variance and single-observation variance 1, $b_{\text{half}} = -v\theta$ and $b_{\text{full}} = -\frac{v}{2}\theta$ to first order, so $s = v$ and $\bar{c} = \bar{d} = v/2$: $\Delta C = \frac{3}{2}v$ and $\Delta V = -\frac{1}{2}v$. Proposition 1 contains the shrinkage exactly through $B_f$ and $B_h$, and its split-half results are unaffected. The fit-once minus refit discrepancy is therefore not leakage alone: it also contains the change of shrinkage strength and model complexity with the sample size. The direct evidence of leakage is the placebo analysis of Supplement S3.6, where the true reliability is 0 and a non-zero fit-once correlation can only come from the shared estimation.

*Remark* S5 (positive leakage, lower correlation)*.* Let $\hat{\theta}_n = (1 + 2/n)\,\bar{y}_n$, an estimator that inflates small-sample estimates by a factor that decreases with the sample size, $M = \hat{\theta} + w$, $\operatorname{Var}\theta = \operatorname{Var} w = 1$, half-seasons of $n = 100$ with $\operatorname{Var}(\bar{y} \mid \theta) = 0.01$. Then $\mu^{\text{half}} = 1.02\,\theta$, $\mu^{\text{full}} = 1.01\,\theta$ and $s = 1.0201 - 1.0404 = -0.0203$; $\bar{c} = 1.0201 \times 0.005 = 0.0051$ and $\bar{d} = 0.0104 - 0.0051 = 0.0053$. The numerator is $0.0051 + 0.507 \times 0.0053 - 0.493 \times 0.0203 = -0.0022$, and $r_{\text{once}} - r_{\text{refit}} = -0.0011$ (0.506222 against 0.507313): the conditional leakage is positive, yet the fit-once correlation is lower.

*Remark* S6 (curvature)*.* Let $M = \hat{\theta}^3$ with $\hat{\theta} = \theta + e$, $E[e] = E[e^3] = 0$ (for example, $e$ symmetric) and $\operatorname{Var}(e) = v_S$. Then $b_S = 0$, but $\mu^S = \theta^3 + 3\theta v_S$: the curvature term $3\theta v_S$ differs between the half-season and the full-season fit by $3\theta(v_h - v_f)$, varies across players, and enters $s$.

**Cross-fitting.** Under cross-fitting $M_1 \approx m_1 + G^\top\phi_2$ and $M_2 \approx m_2 + G^\top\phi_1$, while under refit per half $M_k \approx m_k + G^\top\phi_k$. Since the halves are independent, the covariance of the two half metrics is $\operatorname{Cov}(m_1, m_2) + 2A_i$ under cross-fitting and $\operatorname{Cov}(m_1, m_2)$ under refit per half, and each half's variance is $\operatorname{Var}(m_k) + H_i$ against $\operatorname{Var}(m_k) + H_i + 2A_i$. Relative to refit per half, cross-fitting changes a player's conditional covariance by $2A_i$ and each variance by $-2A_i$, with no $H$ term. For the correlation across players the centered version

counts: with $\bar{A}_c = P^{-1} \sum_i (G_i - \bar{G})^\top \operatorname{Cov}(\phi_k, m_{ik} - \bar{m}_k \mid \theta)$, the expected moments satisfy $C_{\text{cross}} - C_{\text{refit}} \approx 2\bar{A}_c$ and $V_{\text{cross}} - V_{\text{refit}} \approx -2\bar{A}_c$, so that, for ratios of expected moments, $r_{\text{cross}} - r_{\text{refit}} = (C_{\text{refit}} + 2\bar{A}_c)/(V_{\text{refit}} - 2\bar{A}_c) - r_{\text{refit}} \approx 2(1 + r_{\text{refit}})\bar{A}_c / V_{\text{cross}}$. Under a common first-order linearization, and when the difference between the conditional means of cross-fitting and refit per half contributes negligibly to the cross-player second moments, cross-fitting gives the refit-per-half correlation if and only if $\bar{A}_c = 0$, and its bias has the sign of $\bar{A}_c$. As in double/debiased machine learning, where cross-fitting is paired with Neyman-orthogonal scores (Chernozhukov et al., 2018), cross-fitting needs a condition; here it is a covariance condition for comparing reliabilities rather than a property of a score. This proviso excludes score functions whose gradient or curvature depends on the scoring half's data in a way correlated with that half's estimation error: half-season fits make the conditional biases of the two estimators equal, but not the conditional means of the metric, because the estimation error also enters the metric's conditional mean through a data-dependent gradient or curvature of the score, which under refit per half is correlated with the scoring half's own data and under cross-fitting is not. In general, with $s_{\text{cross}} = \operatorname{Var}_i(\mu^{\text{cross}}) - \operatorname{Var}_i(\mu^{\text{refit}})$, the moments change by $\Delta C = 2\bar{A}_c + s_{\text{cross}}$ and $\Delta V = -2\bar{A}_c + s_{\text{cross}}$, and

$$r_{\text{cross}} - r_{\text{refit}} \approx \frac{2(1 + r_{\text{refit}})\bar{A}_c + (1 - r_{\text{refit}})\, s_{\text{cross}}}{V_{\text{cross}}}.$$

In the Gaussian random-effects model the gradient is constant and the curvature zero, so $s_{\text{cross}} = 0$. A random gradient acts on the cross-fit comparison through the conditional means, that is through $s_{\text{cross}}$; the remainder condition of Assumption S2 controls covariances, does not bound this term and cannot replace a check of it; for a league-level model of fixed dimension the player-dependent part of $s_{\text{cross}}$ is $O(1/P)$; in the linear model, where the parameter vector has one component per player and $G_i$ is $\beta$ in the $i$th component, centering gives $\bar{A}_c = (1 - 1/P)\, \beta\gamma B_h v$ (and the centered $H$ term carries the same factor), which is Proposition 3 up to the finite-$P$ factor. The per-player condition $A_i = 0$ is not the right

one: with $m_{ik} = t_i + U_k + e_{ik}$, $G_i = 1$ and $\phi_k = U_k$, a model error common to all players, refit per half gives $t_i + 2U_k + e_{ik}$ and cross-fitting $t_i + U_1 + U_2 + e_{ik}$; the two differ in each half by a constant common to all players, so their sample correlations are equal in every realization, although $A_i = \mathrm{Var}(U) > 0$ for every player, while $\bar{A}_c = 0$. There is no general order between cross-fitting and fit-once, which also depends on $H_i$ and $s$: for the shooter offsets cross-fitting gives 0.133, fit-once 0.117 and refit per half 0.281; for the Premier League passer offsets cross-fitting gives $-0.856$ and fit-once $-0.740$.

**The $z$ test with fit-once metrics.** In general,

$$M_{i1}^{\mathrm{once}} - M_{i2}^{\mathrm{once}} \approx m_{i1} - m_{i2} + (G_{i1} - G_{i2})^\top (\hat{\theta}_{\mathrm{full}} - \theta^*) + (\text{difference of the curvature terms}).$$

Only when the two halves' gradients and curvatures agree does the shared model error cancel, so that $\mathrm{Var}(M_1 - M_2) = \mathrm{Var}(m_1 - m_2)$; a fixed-model bootstrap estimates $\mathrm{Var}(m_k)$. The $z$ test on fit-once metrics with fixed-model standard errors therefore gives exactly 1 in the Gaussian random-effects model with population standard errors, and 1 at first order in general when the two halves' gradients agree and the fixed-model bootstrap estimates $\mathrm{Var}(m)$ correctly. The values of 1.44 to 1.79 for the Premier League soccer metrics (Supplement S3.6) show that the ideal cancellation does not hold in those pipelines; its source (an underestimated $\mathrm{Var}(m)$, asymmetric gradients between the halves, or non-linear remainders) has not been separated.

**Cross-fitting in general pipelines.** In a general pipeline, at first order and with symmetric halves, cross-fitting changes each player's conditional covariance by $2A_i$ and each variance by $-2A_i$ relative to refit per half ($A_i$ as in Proposition 6 below). Across players, with the metrics centered in every realization, the expected moments change by $\pm 2\bar{A}_c$, with $\bar{A}_c = P^{-1} \sum_i (G_i - \bar{G})^\top \mathrm{Cov}(\phi_k, m_{ik} - \bar{m}_k)$; provided the two estimators have the same conditional means to first order, cross-fitting gives the refit-per-half correlation if and only if

$\bar{A}_c = 0$ (this subsection gives the scale term that enters otherwise and the analogy with double/debiased machine learning). In the linear model $\bar{A}_c = (1 - 1/P)\,\beta\gamma B_h v$, and for a league-level model of fixed dimension $\bar{A}_c = O(1/P)$. Identifying players can break the condition but need not: a metric that only reports the fitted player component ($\gamma = 0$) satisfies it in the linear model, and the value-type metrics here did so empirically (Layer 2 value-type metric with the signature, 0.514 against 0.515; EPVA, 0.482 against 0.486), whereas when the half's own data enter the metric and shape the player component fitted on that half, the covariance can be non-zero (VAEP with player style, 0.319 against 0.202; Section 7).

## S1.11 Proofs

Throughout, the notation of Section 4.1 is used, the player index is dropped and $\mu = 0$. The three noise sources $\theta$, $e_k$ and $w_k$ are independent.

**Lemma 1.** Substitute (4) into $M_k = \beta\hat{\theta} + \gamma\bar{y}_k + w_k$ with $\bar{y}_k = \theta + e_k$ and collect the coefficients of $\theta$, $e_1$, $e_2$ and $w_k$. Under fit-once, $\hat{\theta} = B_f\big(\theta + (e_1 + e_2)/2\big)$, so $M_1 = (\beta B_f + \gamma)\,\theta + (\beta B_f/2 + \gamma)\,e_1 + (\beta B_f/2)\,e_2 + w_1$ and $M_2$ is obtained by exchanging $e_1$ and $e_2$. Under refit per half, $\hat{\theta}_1 = B_h(\theta + e_1)$ and the coefficient of $e_2$ in $M_1$ is zero. $\square$

**Proposition 1.** From (5), $\mathrm{Cov}(M_1, M_2) = a^2\tau^2 + 2pq\,v$ and $\mathrm{Var}(M_k) = a^2\tau^2 + (p^2 + q^2)\,v + \omega^2$. Writing $p = a(1 - \lambda)$ and $q = a\lambda$ gives $2pq = a^2\kappa$ and $p^2 + q^2 = a^2(1 - \kappa)$ with $\kappa = 2\lambda(1 - \lambda)$; divide numerator and denominator by $a^2$. $\square$

**Corollary 1.** (i) Set $\lambda = 0$. (ii) In (6), for fixed $a$, the numerator increases and the denominator decreases in $\kappa$, and $\kappa$ increases in $\lambda$ on $[0, 1/2]$. With shrinkage the two estimators also differ in scale: for $\beta > 0$, $\gamma \geq 0$ and $B_f \geq B_h$, $a_f \geq a_h > 0$, so the idiosyncratic term $\omega^2/a^2$ is no larger under fit-once and the direction is reinforced; for fixed $a$, $r_{\text{once}} - r_{\text{refit}}$ has the sign of $\kappa$, that is, of $pq$. (iii) Set $\tau^2 = 0$ and, for the $\alpha$-type metric without shrinkage, $\omega^2 = 0$ and $\lambda = \alpha/2$: $r = \kappa/(1 - \kappa)$, which is 0.6 at $\alpha = 0.5$ ($\kappa = 3/8$) and 1 at $\alpha = 1$ ($\kappa = 1/2$); a

metric equal to $\hat{\theta}_i$ gives two identical half metrics under fit-once. (iv) Set $\lambda = 1/2$, $\kappa = 1/2$ and $a = a_f = B_f$, which gives the term $\omega^2/B_f^2$; without shrinkage $a = 1$. $\square$

**Proposition S1.** Over a full season, $\bar{y} = \theta + \bar{e}$ with $\bar{e} = (e_1 + e_2)/2 \sim N(0, v/2)$, $\hat{\theta} = B_f \bar{y}$, and the idiosyncratic noise averages to $\bar{w} \sim N(0, \omega^2/2)$, so $M_{\text{full}} = a_f(\theta + \bar{e}) + \bar{w}$. Two independent full seasons share $\theta$ and have independent noise: $\text{Cov} = a_f^2 \tau^2$ and $\text{Var} = a_f^2(\tau^2 + v/2) + \omega^2/2$, whose ratio is $R_{\text{full}}$. Under refit per half, Proposition 1 with $q = 0$ and $p = a_h$ gives $r_{\text{refit}} = \tau^2/(\tau^2 + v + \omega^2/a_h^2)$, and $2r/(1 + r)$ has numerator $2\tau^2$ and denominator $2\tau^2 + v + \omega^2/a_h^2$. The two expressions in (S2) differ only in the term $\omega^2/a^2$; $B_h < B_f$ and $\beta > 0$ give $a_h < a_f$. $\square$

**Proposition S2.** By the previous proof, $M_{\text{full}} - a_f\theta = a_f\bar{e} + \bar{w}$, with variance $a_f^2 v/2 + \omega^2/2$. In a fixed-model bootstrap $\hat{\theta}$ does not change, so only $\gamma\bar{y} + \bar{w}$ varies with the resampled observations; the bootstrap variances of $\bar{e}$ and $\bar{w}$ converge to $v/2$ and $\omega^2/2$, and the bootstrap variance of the metric to $\gamma^2 v/2 + \omega^2/2$. The interval $M_{\text{full}} \pm z\,\hat{\sigma}_{\text{boot}}$ covers $a_f\theta$ if and only if $|a_f\bar{e} + \bar{w}| \leq z\,\hat{\sigma}_{\text{boot}}$; standardizing the left-hand side gives (S4). $\square$

**Proposition 2.** Under refit per half, $M_1 - M_2 = a_h(e_1 - e_2) + (w_1 - w_2)$ has variance $2(a_h^2 v + \omega^2)$; the squared standard error of one half is $a_h^2 v + \omega^2$ under a refit bootstrap and $\gamma^2 v + \omega^2$ under a fixed-model bootstrap, which gives the first two lines of the table. Under fit-once, $M_1 - M_2 = (p - q)(e_1 - e_2) + (w_1 - w_2)$ with $p - q = \gamma$, so $\text{Var}(M_1 - M_2) = 2(\gamma^2 v + \omega^2)$, exactly twice the squared fixed-model standard error. Here a standard error is the sampling standard deviation that its bootstrap estimates. Standard errors estimated from the data change these values by a finite-sample factor: for the mean of $m$ independent Gaussian observations per half with a common variance, and the plug-in standard error $\hat{\sigma}_k/\sqrt{m}$ (divisor $m$) to which the bootstrap converges as the number of draws grows, $z = \sqrt{m/(m-1)}\,t_{2m-2}$ and $\text{Var}(z) = m/(m-2)$ for $m > 2$. $\square$

**Negative leakage (Section 4.3).** With $\beta = -B$, $\gamma = 1$ and no shrinkage, Lemma 1 gives $p = 1 - B/2$, $q = -B/2$ and $a = 1 - B$. Without shrinkage fit-once and refit per half have the same $a$; relative to refit, the numerator of (6) changes by $2pq\,v < 0$ and the denominator by $-2pq\,v > 0$, so $r_{\text{once}} < r_{\text{refit}}$. With shrinkage, $B$ becomes $BB_f$ or $BB_h$ and the signs are unchanged: $B_f \geq B_h$ gives $0 < a_f \leq a_h$, so the idiosyncratic term $\omega^2/a^2$ is no smaller under fit-once. $\square$

**Proposition 3.** Cross-fitting gives $M_1 = a_h\theta + \gamma e_1 + \beta B_h e_2 + w_1$ and, symmetrically, $M_2$: this is (5) with $p = \gamma$ and $q = \beta B_h$, and Proposition 1 applies. Relative to refit per half ($p = a_h$, $q = 0$) the numerator gains $2pq\,v$ and the denominator has $p^2 + q^2 = a_h^2 - 2pq$, so the difference has the sign of $pq = \gamma\beta B_h$ and vanishes if and only if $\gamma\beta = 0$. With $\tau^2 = \omega^2 = 0$, $\gamma = 1$ and $\beta < 0$, write $\beta' = |\beta|\,B_h$: $p = 1$, $q = -\beta'$ and $r_{\text{cross}} = 2pq/(p^2 + q^2) = -2\beta'/(1 + \beta'^2)$. $\square$

**Covariance leakage diagnostic (Sections 3.6 and 4.4).** In (5) with the same scale $a$ for fit-once and refit per half (no shrinkage, or fixed shrinkage with $B_f = B_h$), let $C$ and $s_1, s_2$ be the cross-player covariance and standard deviations of the two fit-once half metrics, and $\bar{c} = 2pq\,v$ the covariance induced by the shared estimation noise. Fit-once has $C = a^2\tau^2 + 2pq\,v$ and $s_k^2 = a^2\tau^2 + (p^2 + q^2)\,v + \omega^2$; refit per half, with the same $a$ and $q = 0$, has covariance $a^2\tau^2 = C - \bar{c}$ and variance $a^2\tau^2 + a^2 v + \omega^2 = s_k^2 + \bar{c}$, because $a^2 = p^2 + q^2 + 2pq$. Hence, with symmetric halves,

$$r_{\text{refit}} = \frac{C - \bar{c}}{s_1 s_2 + \bar{c}}. \tag{S6}$$

Resampling only the games of half 2 and refitting the fit-once model changes $M_1$ by $q\,e_2^*$ and the resampled $M_2^*$ by $p\,e_2^*$, whose covariance across draws converges to $pq\,v$; the same operation on half 1 gives the other half of $\bar{c}$. With shrinkage, $a_f \neq a_h$ and the reconstruction returns $\tau^2/(\tau^2 + v + \omega^2/a_f^2)$ in place of $\tau^2/(\tau^2 + v + \omega^2/a_h^2)$; the error is confined to the idiosyncratic term and vanishes when $\omega^2 = 0$. $\square$

**Setting and assumptions for Propositions 4–5.** The two halves $D_1, D_2$ are independent given the true parameter; $\theta^*$ is the probability limit of the estimator $\hat{\theta}(\cdot)$; $M_{ik} = g_i(\hat{\theta}, D_k)$. Assumption S1 (asymptotic linearity with matching first-order terms) and Assumption S2 (differentiable metric) are stated in the subsection on first-order theory of this Supplement. Assumption S1 does not exclude estimators whose bias changes with the sample size: if the strength of regularization or shrinkage depends on the sample size (as for empirical-Bayes shrinkage with fixed pseudo-counts, where $B_f \neq B_h$), the estimator remains asymptotically linear, and the half-season and full-season fits differ by a conditional bias of order $1/n$ that is part of the remainder. Because it varies with the players’ parameters, this bias adds a scale term to moments across players (Section S1.10; in the Gaussian random-effects model a term of the form $(a_f^2 - a_h^2)\tau^2$, which Proposition 1 handles exactly). We add:

*Assumption C (cross-player quantities).* The split-half covariance and variances are computed within each realization from the metrics centered over players, and their expectations are approximated by the variance of the players’ expected values plus the player average of the conditional (given the true parameters) moments of the centered metrics (Corollary 2); components common to all players drop out with the centering, and components independent across players average to constants.

Under the assumptions, $M_{ik}^{\text{refit}} \approx m_{ik} + G_{ik}^\top \phi_k$ and $M_{ik}^{\text{once}} \approx m_{ik} + \frac{1}{2} G_{ik}^\top (\phi_1 + \phi_2)$.

**Proposition 4.** The half-1 noise ($m_{i1}$ and $\phi_1$) is independent of the half-2 noise. Under fit-once,

$$
\begin{aligned}
\operatorname{Cov}(M_{i1}^{\text{once}}, M_{i2}^{\text{once}}) = \operatorname{Cov}(m_{i1}, m_{i2}) &+ \tfrac{1}{2} G_{i2}^\top \operatorname{Cov}(\phi_1, m_{i1}) \\
&+ \tfrac{1}{2} G_{i1}^\top \operatorname{Cov}(\phi_2, m_{i2}) + \tfrac{1}{4} G_{i1}^\top (V_1 + V_2) G_{i2},
\end{aligned}
$$

where the second and third terms arise because the half-1 data appear both in $m_{i1}$ and in $\frac{1}{2} G_{i2}^\top \phi_1$ (and symmetrically), and the fourth because both halves share $\frac{1}{2}(\phi_1 + \phi_2)$. Under

refit per half, $M_{i1}$ contains only half-1 noise and $M_{i2}$ only half-2 noise, so the covariance is $\mathrm{Cov}(m_{i1}, m_{i2})$ alone (the true differences); subtracting gives (10). For the variances,

$$
\begin{aligned}
\mathrm{Var}(M_{ik}^{\mathrm{once}}) &= \mathrm{Var}(m_{ik}) + \tfrac{1}{4} G_{ik}^{\top}(V_k + V_{k'})G_{ik} + G_{ik}^{\top}\,\mathrm{Cov}(\phi_k, m_{ik}), \\
\mathrm{Var}(M_{ik}^{\mathrm{refit}}) &= \mathrm{Var}(m_{ik}) + G_{ik}^{\top} V_k G_{ik} + 2\, G_{ik}^{\top}\,\mathrm{Cov}(\phi_k, m_{ik}),
\end{aligned}
$$

whose difference is $d_{ik}$; the symmetric conditions give $d_{ik} = c_i$. Across players, the covariance equals the average conditional covariance plus the covariance of the conditional means; the part of the shared term that moves all players in the same direction is a random shift common to every $i$, which the cross-player covariance removes, leaving the $\tilde{G}$ part (Assumption C). $\square$

*Check in the Gaussian random-effects model.* In the model of Section 4.1 without shrinkage, $\phi_k = e_k$, $m_{ik} = (\beta + \gamma)\theta_i + \gamma e_{ik} + w_{ik}$ and $G = \beta$, so $c_i = \beta\gamma v + \tfrac{1}{2}\beta^2 v = 2pq\,v$ with $p = \gamma + \beta/2$, $q = \beta/2$, the covariance increment of Proposition 1, and $d = c$. With shrinkage the conditional bias $(B - 1)\theta$ changes with the sample size and adds the scale term of Section S1.10; Proposition 1 remains exact and Proposition 4 is its part conditional on the players' parameters.

*Numerical check (Section S2.6).* Statement (1), the existence and sign of the covariance increment, is supported in gradient-boosting and shrinkage pipelines; the symmetric identity $d = c$ is not, with $dV/dC$ between 0.17 and 1.82, and $-0.38$ under strong shrinkage, because across players the moments contain the scale term $s$ and the conditional terms $\bar{c}$ and $\bar{d}$ differ when the estimation variance is not proportional to $1/n$ (Section S1.10 and Supplement Table S5).

**Proposition S3.** Let each half have $P$ players with $n$ observations each, $v = O(1/n)$. (1) With league-level parameters only, of fixed dimension and with bounded per-observation influence functions, $\phi_k = (Pn)^{-1} \sum_j \psi(z_j)$ with $\psi$ bounded and mean zero, so $V_k = O(1/(Pn))$; player $i$ contributes $n$ of the terms, so $\mathrm{Cov}(\phi_k, m_{ik}) = (Pn)^{-1}\,\mathrm{Cov}\big(\sum_{j \in i} \psi(z_j), m_{ik}\big) = O\big((Pn)^{-1} \cdot n \cdot n^{-1}\big)$; both are $O(1/(Pn)) = O(v/P)$ and $c_i = O(v/P)$ vanishes as $P \to \infty$

with $n$ fixed. For the correlation, Corollary 2 gives $C_{\text{once}}/V_{\text{once}} - r = (\bar{c} + r\bar{d} + (1 - r)s)/V_{\text{once}}$ with $|r| \leq 1$. Here $\bar{c}$ and $\bar{d}$ are $O(1/(Pn))$, and $s$ and the remainder terms vanish by assumption; by (a), $V_{\text{once}} \geq V_{\text{refit}} - |\bar{d}| - |s| \geq v_0/2$ for $P$ large, so the difference of the ratios of expected moments is $O(|\bar{c}| + |\bar{d}| + |s|)/v_0 = o(1)$, and $O(1/(Pn))/v_0$ under the additional rate condition. That condition is not implied by asymptotic linearity: with $\theta = 1$, $\hat{\theta} = 1 + \phi + N^{-3/4}$ for a fit on $N$ observations, $\text{Var}(\phi) = 1/N$, and $M_{ik} = x_i\hat{\theta} + w_{ik}$ with $x_i = \pm 1$ in equal numbers and independent $w_{ik}$ of unit variance, the gradient is deterministic, the metric has no Taylor remainder and $V_{\text{refit}}$ is bounded below, but with $N = Pn$ for a half, $s = [1 + (2N)^{-3/4}]^2 - [1 + N^{-3/4}]^2 = \Theta(N^{-3/4})$. The total remainder of Assumption S2 is nevertheless non-zero: it consists of the estimator's deterministic bias multiplied by the player-specific coefficient, $x_i N^{-3/4}$, and this term satisfies the mean-square condition of Assumption S2. A sample correlation is a continuous function of the sample covariance and the two sample variances, uniformly continuous where the variances are at least $v_0/2$; by (b) each estimator's sample moments differ from their expectations by $o_p(1)$, hence so do its sample correlations, and the claim follows by subtraction. Without (a) it fails: let $x_i = \pm 1$ in equal numbers, $M_{ik} = x_i\hat{\theta}$ with true coefficient zero, and half estimates $\hat{\theta}_1, \hat{\theta}_2$ independent $N(0, \sigma^2)$ with $\sigma^2 = 1/(Pn)$. Fit-once scores both halves with $\frac{1}{2}(\hat{\theta}_1 + \hat{\theta}_2)$, so the two centered vectors are identical and the sample correlation is 1; refit per half gives $\text{sign}(\hat{\theta}_1\hat{\theta}_2)$, with expectation 0; all expected moments are $O(1/(Pn))$. (2) With a player-specific parameter $\theta_i$ estimated mainly from the player's own $n$ observations (or a flexible model whose features identify the player, so that the fit contains a player component in effect), the estimation error in the direction of $\theta_i$ has variance $O(1/n)$ and covariance $O(1/n)$ with $m_{ik}$, so $c_i = O(v)$, the order of the sampling noise, and does not vanish with $P$. (3) The sign of $c_i = A_i + \frac{1}{2}H_i$ is set by the direction in which the player's own data push the parameter and by the sign of the metric's loading on it. For a pure plug-in metric, whose $m_{ik}$ does not contain the half's own outcomes, $A_i = 0$ in the linear model and the leakage is the shared term $\frac{1}{2}H_i > 0$; for a value-type metric that also contains them, $A_i \geq 0$. For an above-expected metric $m_{ik}$

contains the player's own outcomes and $G < 0$, so $A_i < 0$, the dominant term when the player's own data dominate. □

*Remark.* “League-level” does not by itself mean negligible leakage: if the effective dimension of a league model grows with the data and the model can distinguish individual players, as a tree ensemble can through combinations of context features, case (2) applies.

**Proposition 5.** Holding $\hat{\theta}$ fixed is the generated-regressor problem of two-step estimation (Pagan, 1984; Murphy and Topel, 1985). The omitted contribution $\delta_{ik}$ includes a covariance term and can therefore have either sign, depending on how model estimation error enters the metric; what this paper adds is a reading of that sign from the construction of a player metric and its consequences for split-half reliability and intervals. The half-versus-half $z$ test of Section 3.5 is a consistency check of two independent estimates, of the kind reviewed by Pernot (2022). With $\hat{\theta}$ held fixed, resampling the observations of half $k$ changes only the dependence of $g_i(\hat{\theta}, D_k^*)$ on the data, and under Assumption S2 its bootstrap variance converges to $\operatorname{Var}(m_{ik})$ (plus higher-order terms from $\hat{\theta} - \theta^*$). The variance of the refit metric is the expression in the proof of Proposition 4, $\operatorname{Var}(m_{ik}) + \delta_{ik}$ with $\delta_{ik} = G_{ik}^\top V_k G_{ik} + 2\, G_{ik}^\top \operatorname{Cov}(\phi_k, m_{ik})$. The numerator of $z$ has variance equal to the sum of the two refit variances and the denominator to the sum of the two fixed-model variances; averaging over players gives the stated approximation for $\operatorname{Var}(z)$. Three remarks: $\delta$ is not centered, so model error common to all players enters every player's interval even when the split-half correlation shows no leakage (Proposition S3, case 1), provided $G^\top V G$ is not small relative to $\operatorname{Var}(m)$, which depends on the effective dimension of the model relative to the data; $\delta$ is negative when $G^\top \operatorname{Cov}(\phi, m) < -\frac{1}{2} G^\top V G$, as for an above-expected metric whose refitted player parameter absorbs part of the player's own luck; and in the Gaussian random-effects model $\delta = (a_h^2 - \gamma^2)v$, which is $\beta^2 v + 2\beta\gamma v$ without shrinkage, the half-season version of the gap of Proposition S2. □

*Numerical check (Section S2.6).* The scaling of Proposition S3 and the two sign predic-

tions of Proposition 5 are supported in simulation; a league-level model fitted on context features alone shows no interval narrowing there, so the excess of the fixed-model $\mathrm{Var}(z)$ over one for xT and VAEP in Section 7 (in the point estimates; for xT the excess is not robust to team clustering and heavy tails, Section 7.4) is not explained by these results.

**Proposition S5.** Consider one player and one half of $n$ games, with half-season mean $\bar{y} = \theta + e$, $\mathrm{Var}(e) = v = s^2/n$ ($s^2$ the per-game variance), and an empirical-Bayes offset with known prior $(\mu, \sigma^2)$, $\hat{\theta}_n = \mu + B_n(\bar{y} - \mu)$, $B_n = \sigma^2/(\sigma^2 + s^2/n)$, increasing in $n$. The metric is $M = \beta\hat{\theta}_n + \gamma\bar{y} + w$ with $\mathrm{Var}(w) = \omega^2$, $w$ independent of $e$; write $a_n = \beta B_n + \gamma$. Assume (H1) the prior is fixed, or estimated with error $O(1/P)$; (H2) the idiosyncratic noise scales under half-sampling with the same finite-population factor as $\bar{y}$; (H3) games are independent given the player's state, and $n$ is large enough that the finite-population-corrected variance of the half-sample mean matches $v$. Refitted on the $n$ games, $M = a_n(\theta + e) + w$ up to a constant, so $\mathrm{Var}(M \mid \theta) = a_n^2 v + \omega^2$. A half-sample draws $n/2$ of the $n$ games without replacement and refits, with shrinkage factor $B_{n/2}$, so $M^* = a_{n/2}\bar{y}^* + w^* + \mathrm{const}$. Given the data, $\mathrm{Var}_*(\bar{y}^*) = \frac{s^2}{n/2}\left(1 - \frac{n/2}{n}\right) = s^2/n$, so with a finite-population factor of 1 the raw mean contributes $v$ (H3), and the idiosyncratic term $\omega^2$ (H2). The half-sampling variance is therefore about $a_{n/2}^2 v + \omega^2$, and for the $z$ test on refit metrics with half-sampling standard errors $\mathrm{Var}(z) \approx (a_n^2 v + \omega^2)/(a_{n/2}^2 v + \omega^2)$, between 1 and $a_n^2/a_{n/2}^2$. Since $B_n > B_{n/2}$: with $\beta > 0$ and $\gamma \geq 0$, $a_n > a_{n/2} > 0$ and $\mathrm{Var}(z) > 1$; with $\beta < 0$, $\gamma = 1$ and $|\beta|B_n < 1$, $0 < a_n < a_{n/2}$ and $\mathrm{Var}(z) < 1$; without shrinkage ($B \equiv 1$) or with $\omega^2 \gg v$ the ratio tends to 1. $\square$

*Not covered.* If each half-sample re-estimates $\sigma^2$, as the pipelines of this paper do, $B_{n/2}$ also varies from draw to draw, which can increase or decrease the half-sampling variance further, depending on the sampling distribution of $\hat{\sigma}^2$; this may be one reason why the soccer passer offsets fall below the bound implied above. The proposition gives direction and order of magnitude only.

**Proposition S4.** Player $i$ has games $g$, each giving a score residual $r_{ig}$ (mean zero at the true offset) and information $I_{ig}$, with $\mathrm{Var}(r_{ig}) \approx I_{ig}$. The one-step estimate is $\hat{\delta}_i = \sum_g r_{ig}/I_i$, $I_i = \sum_g I_{ig}$, with nominal variance $1/I_i$, and the prior variance is estimated by moments across the included players, $\hat{\sigma}^2 = \mathrm{Var}_i(\hat{\delta}_i) - \overline{1/I_i}$. Assume (K1) in the game bootstrap the counts $k_g$ are approximately independent Poisson(1), so $Ek = 1$, $\mathrm{Var}\, k = 1$; (K2) each player has enough games for a first-order delta method for $\sum_g k_g r_{ig} / \sum_g k_g I_{ig}$; (K3) the number of players is large enough that the sampling error of the cross-player variance can be ignored; (K4) on the original data the moment estimate is approximately unbiased, $\mathrm{Var}_i(\hat{\delta}_i) \approx \sigma^2 + \overline{1/I}$. In a bootstrap sample, $\hat{\delta}_i^* = \sum_g k_g r_{ig} / \sum_g k_g I_{ig}$, and given the data, by (K1)–(K2),

$$E_*[\hat{\delta}_i^*] \approx \hat{\delta}_i, \qquad \mathrm{Var}_*(\hat{\delta}_i^*) \approx \frac{\sum_g \mathrm{Var}(k_g)\,(r_{ig} - \hat{\delta}_i I_{ig})^2}{I_i^2} \approx \frac{1}{I_i},$$

while the nominal variance $1/\sum_g k_g I_{ig}$ remains about $1/I_i$ to first order. By (K3), the cross-player variance in a bootstrap sample is the original one plus the resampling noise, while the nominal term is unchanged:

$$E_*[\mathrm{Var}_i(\hat{\delta}_i^*)] \approx \mathrm{Var}_i(\hat{\delta}_i) + \overline{1/I}, \qquad E_*[\overline{1/I^*}] \approx \overline{1/I},$$

so that $E_*[\hat{\sigma}^{2*}] \approx \mathrm{Var}_i(\hat{\delta}_i) = \hat{\sigma}^2 + \overline{1/I}$: relative to the untruncated moment estimate on the original data the bootstrap raises the prior variance by about $\overline{1/I}$, and by (K4) $E[\hat{\sigma}^{2*}] \approx \sigma^2 + \overline{1/I}$. Half-sampling draws without replacement, has no duplicated games, and after the finite-population factor its nominal and actual variances agree, so it does not inflate the moment estimate (only the effect of Proposition S5 remains). $\square$

*Scope.* (K4) holds only approximately when the original moment estimate is near its lower bound (truncation), and when the numbers of events per game vary strongly between players, the duplication acts in proportion to information and the ratio of the increase to $\overline{1/I}$ departs from 1. Numerical checks: Premier League xG shooter offsets 0.92 and 0.85 (exploratory, 50 draws per half), passer offsets 1.60 and 1.00 (with $\overline{1/I} = 0.027$, noisy);

Chinese Super League, registered as C5(a), 1.01, 1.06, 0.82 and 1.04.

**The sign criterion as a plug-in quadratic-form bias.** Stack the observations of both halves in a vector $y$ with $E[y] = \mu_y$ and $\mathrm{Var}(y) = \Sigma$; given the players' states the halves are independent, so $\Sigma$ is block diagonal between halves. Let the vector of half-$k$ metrics be linear in the observations, $M_k = L_k y$; this holds in the Gaussian random-effects model, for one-step estimates and for empirical Bayes with fixed shrinkage factors, and at first order for a general pipeline, with $L_k$ the Jacobian (the gradients $G$ and influence functions of Section 4.4). The split-half covariance across the $P$ players is a quadratic form, $S = P^{-1} M_1^\top C M_2 = y^\top Q y$ with $Q = (2P)^{-1}(L_1^\top C L_2 + L_2^\top C L_1)$ and $C$ the centering matrix, so that $E[S] = \mu_y^\top Q\, \mu_y + \mathrm{tr}(Q\Sigma)$, the starting point of Kline et al. (2020).

**Corollary S1** (split-half covariance as a plug-in quadratic form)**.** *Under refit per half, $L_k$ is non-zero only on the observations of half $k$, so $\mathrm{tr}(Q\Sigma) = 0$ and the expected covariance contains only the signal $\mu_y^\top Q\, \mu_y$. Under fit-once, $L_k$ loads on the observations of both halves through the shared estimate, and*

$$\mathrm{tr}(Q\Sigma) = \frac{1}{P} \sum_i \sum_{o,o'} \tilde{\ell}_{1,i,o}\, \Sigma_{oo'}\, \tilde{\ell}_{2,i,o'} = \frac{1}{P} \sum_i \sum_g \tilde{\ell}_{1,i,g}^\top\, \Sigma_g\, \tilde{\ell}_{2,i,g},$$

*where $o, o'$ run over observations, $\tilde{\ell}_{k,i,o}$ is the centered loading of player $i$'s half-$k$ metric on observation $o$, and the second form, with $\tilde{\ell}_{k,i,g}$ the loadings on the observations of game $g$ and $\Sigma_g$ their covariance, holds when games are independent. Observations of the same game (a player's actions, his team-mates' and opponents') are correlated, and the leakage is a sum of such game blocks. Only when the within-game covariance is diagonal, or the loadings are constant within a game, does its sign reduce to that of a single product: for the player's own half-1 observations $\tilde{\ell}_1$ is the direct loading $p$ and $\tilde{\ell}_2$ the loading $q$ transmitted through the shared estimate, so the sign is that of $p\,q$: positive for value-type metrics ($p, q > 0$), negative for above-expected metrics whose expectation contains the player's own offset ($p > 0 > q$),*

*and negligible for league-level parameters, for which $q = O(1/P)$. Under the symmetric-half conditions of Proposition 6, observations that enter both half metrics only through $\hat{\theta}$ (other players' data) have $\tilde{\ell}_1 = \tilde{\ell}_2$ and contribute $\tilde{\ell}^\top \Sigma_g \tilde{\ell} \geq 0$, part of the shared estimation term $\frac{1}{2} H_i$ of Proposition 6, which also contains the estimation error from the player's own data; without equal loadings the contribution $\tilde{\ell}_1^\top \Sigma_g \tilde{\ell}_2$ need not be non-negative. In the Gaussian random-effects model this is the increment $2pq\,v$ of Proposition 1; for a general pipeline it is $c_i$ of Proposition 4. Relative to refit per half, the expected covariance also changes through the signal part, $\mu_y^\top (Q_{once} - Q_{refit}) \mu_y$, which is the scale term $s$ of Corollary 2; it vanishes whenever the two fits give the same cross-player variance of expected metric values, for which identical loadings on the means, as without shrinkage, are sufficient.*

The reliability is a ratio of two such forms, since the variances in its denominator are biased under fit-once as well (the variance loss $d_{ik}$ of Proposition 4); the closed forms of Proposition 1 give the ratio, which a single quadratic form does not. The leave-out estimators of Kline et al. (2020) correct such a form in linear pipelines with known error structure and would be an alternative to refitting per half for linear empirical-Bayes pipelines; we have not tested them.

# S2 Simulations: designs and full results

The theory for the Gaussian random-effects model is exact in that model and first-order elsewhere. This section tests its predictions in three generators of increasing realism (Table S2), checks the estimators of full-season reliability, examines what the two leakage diagnostics measure, and verifies the first-order results of Section 4.4. In every layer the *truth* is the pipeline reliability of Section S1.1: the correlation of the metric between two independent re-runs of the whole pipeline on fresh data for the same players, half-season ($T2_{\text{half}}$) or full-season ($T2_{\text{full}}$). Generator specifications, seeds and configuration hashes are in Supplement S2.8; entries below are means over replications with Monte Carlo standard errors in the source

reports.

Table S2: The three simulation layers.

| Layer | Generator | Fitted model and metric | Question |
| --- | --- | --- | --- |
| L1 | Gaussian random-effects model of Section 4.1 with heterogeneous exposure and estimated hyperparameters | Hierarchical normal model with empirical-Bayes shrinkage; $\alpha$-type and plug-in metrics | Do the closed forms survive heterogeneity and hyperparameter estimation? |
| L2 | Binary outcomes from a non-linear context function plus a player effect | League-level gradient boosting on context features, with or without player-identifying features; above-expected and value-type metrics | How large is leakage through memorization? Cross-fitting against fit-once; negative leakage |
| L3 | Markov chain over three court zones with player-specific shooting and finishing | Parametric model of the same family with shrinkage to league rates; an EPVA-like plug-in metric | Does the plug-in prediction $\lambda \approx 1/2$ hold for a non-linear value function? |

## S2.1 Layer 1: the Gaussian random-effects model with heterogeneous exposure

Players have lognormal numbers of observations per half (median 60, $\sigma_{\log} = 0.8$, at least 5), outcomes $y \sim N(\theta_i, 1)$, and $\tau^2/v \in \{0, 0.5, 2\}$ with $v$ the half-season sampling variance at the median exposure; $P = 450$ players, or 150 in two designs. The $\alpha$-type design has $\beta = \gamma = 0.5$ and no idiosyncratic noise; the plug-in design has $\beta = 1$, $\gamma = 0$ and idiosyncratic variance 0.25 per observation. The pipeline estimates $\mu$ and $\tau^2$ by moments and shrinks by empirical Bayes; eight designs, 100 replications each.

Refit per half is within 0.011 of $T2_{\text{half}}$ in every design. Two cross-fits are computed. The cross-fit of Section 3.3, which scores each half with the whole model fitted on the other half, player parameters included, agrees with the truth for the plug-in metric (0.149 against 0.139 and 0.549 against 0.545) and overstates the reliability of the $\alpha$-type metric by more than fit-once does (0.658 against a truth of 0.310 and a fit-once value of 0.563; 0.948 against 0.633 and 0.844; 0.635 against 0.303 with $P = 150$), as Proposition 3 predicts: with $\gamma > 0$ the player

parameters estimated on the other half and the half's own raw data are correlated across the two halves. In a homogeneous design with $\beta = \gamma = 0.5$, $\tau^2 = 0.5$, $v = 1$ and $\omega^2 = 0$ ($B_h = 1/3$), the closed forms 1/3 (refit per half), 7/9 (cross-fit) and 0.636 (fit-once) are reproduced by Monte Carlo (0.335, 0.778 and 0.637; 2,000 players, 200 replications). A second variant, which takes only the hyperparameters $\mu$ and $\tau^2$ from the other half and estimates the player parameters within the half, coincides with refit per half up to $O(1/P)$ in every design. Fit-once is inflated as Proposition 1 predicts: from 0.310 to 0.563 and from 0.633 to 0.844 in the $\alpha$-type designs with $\tau^2/v = 0.5$ and 2, and from 0.139 to 0.430 and from 0.545 to 0.821 in the plug-in designs. The perturbation estimate of the leakage weight agrees with the theoretical value (0.167 against 0.162 in the $\alpha$-type design; 0.170 against 0.161 with $P = 150$; exactly 0.500 for the plug-in metric), and Figure S3 shows the fit-once bias growing with it, the bias of the whole-model cross-fit large for the $\alpha$-type and zero for the plug-in metric, and that of the hyperparameter-only variant at zero. Two further points. With heterogeneous exposure the cross-player correlation is approximated by pooling the variance components across players before taking the ratio, $r \approx (\overline{a_i^2}\tau^2 + \overline{2p_iq_iv_i})/(\overline{a_i^2}\tau^2 + \overline{(p_i^2 + q_i^2)v_i} + \overline{\omega_i^2})$, which reproduces the simulated values within 0.013 (Supplement S2.8). And when there is no true player variance, the empirical-Bayes estimate $\hat{\tau}^2$ is close to zero, the fitted parameters collapse to the mean, and the fit-once inflation almost disappears (0.024 and 0.019 against truths of $-0.009$ and 0.006): this is the scope condition of Remark S1, and it is the reason the extreme values of Corollary 1(iii) appear in Layer 3, where the shrinkage is fixed, and not here.

## S2.2 Layer 2: design and table

Outcomes are Bernoulli with probability $\text{expit}(f(x) + \theta_i)$, where $f$ is a non-linear function of four context features and $\theta_i \sim N(0, 0.25^2)$ (zero in the “no skill” designs); 300 players with about 150 observations per half. The league model is a histogram gradient-boosting classifier (200 iterations, 31 leaves, at least 20 observations per leaf, no early stopping)

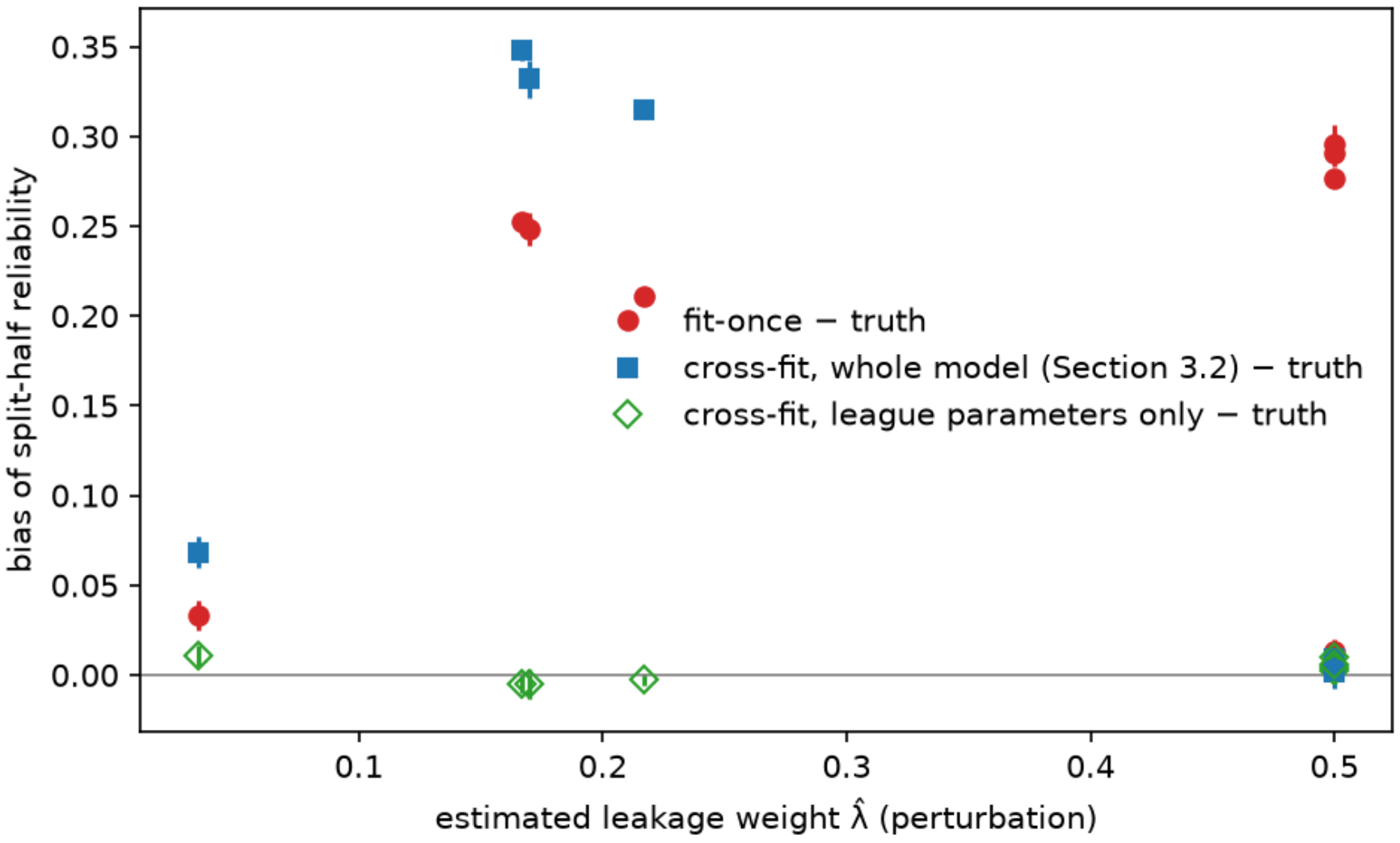


Figure S3: Layer 1: bias of the fit-once and the two cross-fit split-half correlations relative to the pipeline reliability $T2_{\text{half}}$ (filled squares: whole-model cross-fit of Section 3.3; open squares: hyperparameters only), against the perturbation estimate of the leakage weight; one point per design (eight designs, 100 replications each; bars: Monte Carlo standard errors). Source: `reports/r1/fig_r1_l1_bias_vs_lambda`.

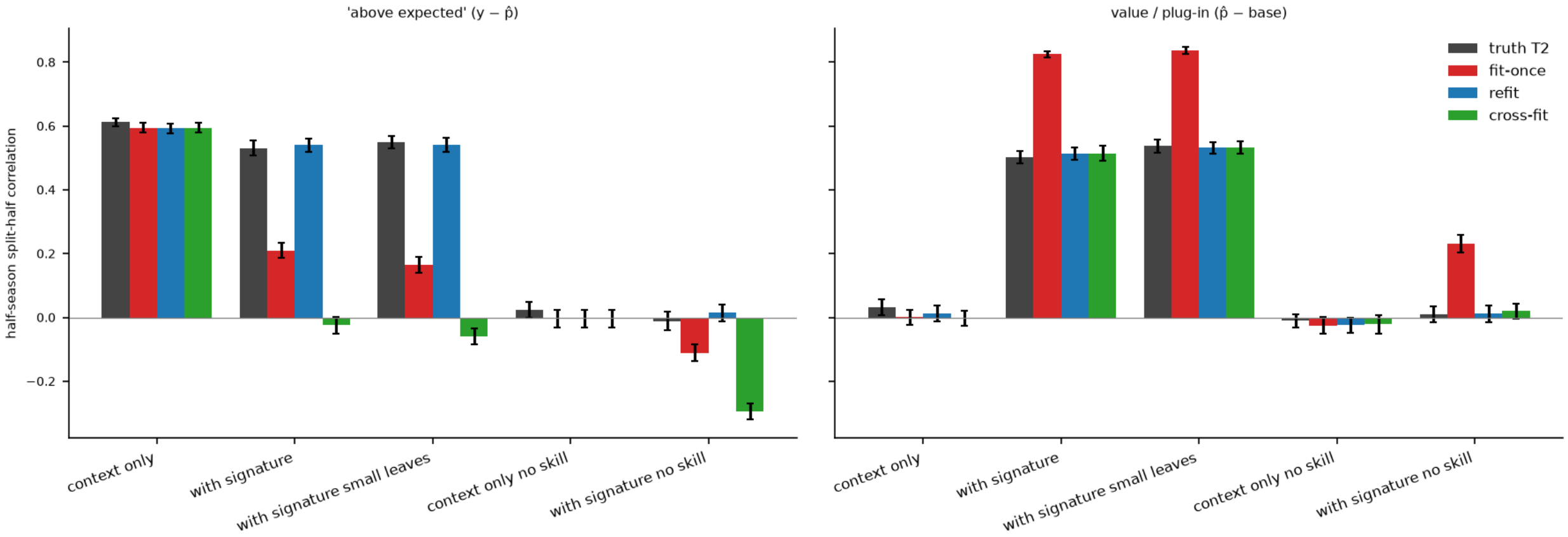


Figure S4: Layer 2: half-season split-half correlation of the above-expected metric (left) and the value-type metric (right) under fit-once, refit per half and cross-fit, with the pipeline reliability $T2_{\text{half}}$ (first bar of each group), for the five designs; bars: 1.96 Monte Carlo standard errors. Source: `reports/r1/fig_r1_l2_leakage_sign`.

fitted either on the context features alone or with a player *signature*: three fixed, player-specific features drawn independently of skill, which carry no information about outcomes but allow the model to identify the player. A “small leaves” variant (at least 5 observations per leaf, 63 leaves) makes the model more flexible. Two metrics are computed from the

Table S3: Layer 2: half-season split-half correlations of the above-expected and the value-type metric under the three estimators, against the pipeline reliability $T2_{\text{half}}$ (30 replications per design; Monte Carlo standard errors are 0.005–0.015). The last column is the correlation of the refit-per-half metric with the true skill.

| Metric | Design | $T2_{\text{half}}$ | fit-once | refit per half | cross-fit | corr. with skill |
|---|---|---|---|---|---|---|
| above expected | context only | 0.612 | 0.594 | 0.593 | 0.594 | 0.775 |
| above expected | with signature | 0.531 | 0.210 | 0.540 | −0.024 | 0.677 |
| above expected | with signature, small leaves | 0.549 | 0.165 | 0.541 | −0.060 | 0.681 |
| above expected | context only, no skill | 0.023 | −0.004 | −0.003 | −0.004 | — |
| above expected | with signature, no skill | −0.012 | −0.111 | 0.014 | −0.294 | — |
| value | context only | 0.032 | 0.000 | 0.013 | −0.004 | 0.125 |
| value | with signature | 0.501 | 0.826 | 0.515 | 0.514 | 0.628 |
| value | with signature, small leaves | 0.537 | 0.837 | 0.532 | 0.533 | 0.662 |
| value | context only, no skill | −0.010 | −0.025 | −0.024 | −0.021 | — |
| value | with signature, no skill | 0.010 | 0.232 | 0.011 | 0.020 | — |

fitted probabilities: the above-expected metric $\overline{y - \hat{p}}$ and the value-type metric $\overline{\hat{p} - \bar{y}_{\text{league}}}$; five designs, 30 replications each.

Table S3 and Figure S4 show three things. When the model cannot identify players, there is no visible leakage: with context features only, fit-once, refit per half and cross-fit agree with each other and with the truth for both metrics, so memorization of individual observations by a flexible league model does not, by itself, bias a split-half correlation. When the model can identify players, the direction of the leakage depends on the type of metric, as Proposition S3 states: the value-type metric is inflated from 0.501 to 0.826, and shows a split-half correlation of 0.232 when there is no skill at all, while the above-expected metric is deflated from 0.531 to 0.210, because the model absorbs part of the player’s skill into the expectation. No player parameter is needed for this: a league-level model whose features identify the player produces negative leakage in an above-expected metric just as an explicit player offset does. And cross-fitting is not a general remedy: for the value-type metric it coincides with refit per half, but for the above-expected metric it is worse than fit-once ($-0.024$, and $-0.294$ without skill), the value that Proposition 3 gives for $\beta' = 0.15$, because the model fitted on the other half still carries the player’s component. Refit per half matches the truth in every design. Letting the model identify players also costs validity: the

correlation of the above-expected metric with true skill falls from 0.775 to 0.677.

## S2.3 Layer 3: a mini possession-value model

Thirty teams of five players play possessions on a court with three zones; at each touch the handler shoots, passes or turns the ball over with league probabilities that depend on the zone, and a shot is made with a league probability, both modified by player-specific shifts (a multiplicative shift of the shooting probability with $\sigma = 0.35$ and a logit shift of the make probability with $\sigma = 0.25$, both zero in the “no player signal” design). Each team plays 1,200 possessions per half (500 in the small-sample design, 3,000 in the large-sample design), giving about 590 touches per player and half in the base design. The pipeline estimates league rates by frequencies, shrinks player rates to them with fixed Dirichlet and Beta pseudo-counts (20 and 30; 5 in the weak-shrinkage design), solves the value function of the chain, and computes an EPVA-like metric: the average over a player’s touches of the team’s value with the player’s rates minus the value with the player replaced by league rates; five designs, 60 replications each.

The fit-once split-half correlation is 0.998–1.000 in every design, including the design without any player differences, whose true reliability is 0.002 (Figure S5). Refit per half and cross-fit are within 0.010 of the truth (0.753 against 0.757 in the base design, $-0.001$ against 0.002 without signal). The plug-in formula of Corollary 1(iv), evaluated with the variance components estimated from the half differences, predicts the fit-once value to within 0.001, so the linear theory carries over to this non-linear value function; the reason the inflation is so extreme is that the idiosyncratic component is tiny here (the estimated $\omega^2/v$ is 0.001–0.006), the opposite of the real EPVA in Section 7. Because the shrinkage strength is fixed, the collapse of the leakage seen in Layer 1 under estimated shrinkage does not occur.

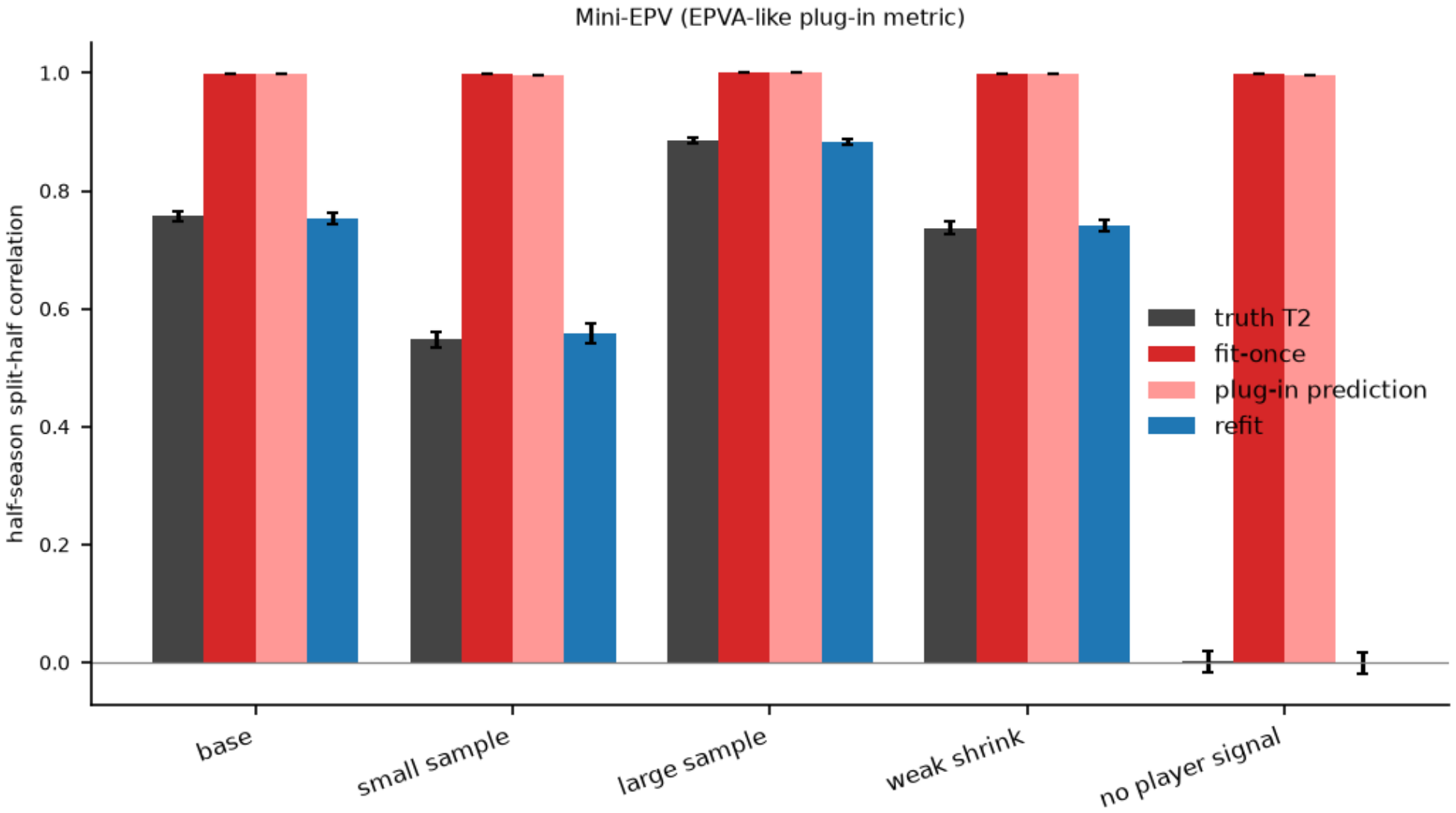


Figure S5: Layer 3: half-season split-half correlation of the EPVA-like metric under fit-once and refit per half, the pipeline reliability $T2_{\text{half}}$, and the fit-once value predicted by the plug-in formula of Corollary 1(iv) from estimated variance components; five designs, 60 replications each; bars: 1.96 Monte Carlo standard errors. Source: `reports/r1/fig_r1_l3_epva_fit_once`.

## S2.4 Full-season reliability

Figure S6 compares the candidate estimators of $T2_{\text{full}}$ in Layer 1 and in a full-season version of Layer 3 (five designs, 30 replications, three simulated season pairs per replication). The model-based rerun estimator lies on the diagonal: within 0.013 of the truth in every Layer 1 design with signal (for instance 0.332 against 0.332 and 0.716 against 0.718 for the plug-in designs, 0.467 against 0.464 for an $\alpha$-type design) and within 0.008 in Layer 3 (0.856 against 0.856; 0.705 against 0.713 in the small-sample design), with the de-shrunk player spreads recovered (0.351 and 0.257 against generating values of 0.35 and 0.25); without signal it returns 0.025 against truths of $-0.006$ (Layer 1, $\alpha$-type) and $-0.002$ (Layer 3), and 0.006 against $-0.007$ in the Layer 1 plug-in design. Spearman–Brown applied to the refit-per-half correlation is conservative under estimated shrinkage with idiosyncratic noise, as Proposition S1 predicts (0.254 against 0.332 in the Layer 1 plug-in design), and close to unbiased in Layer 3 (0.859 against 0.856), where the shrinkage is fixed and the idiosyncratic

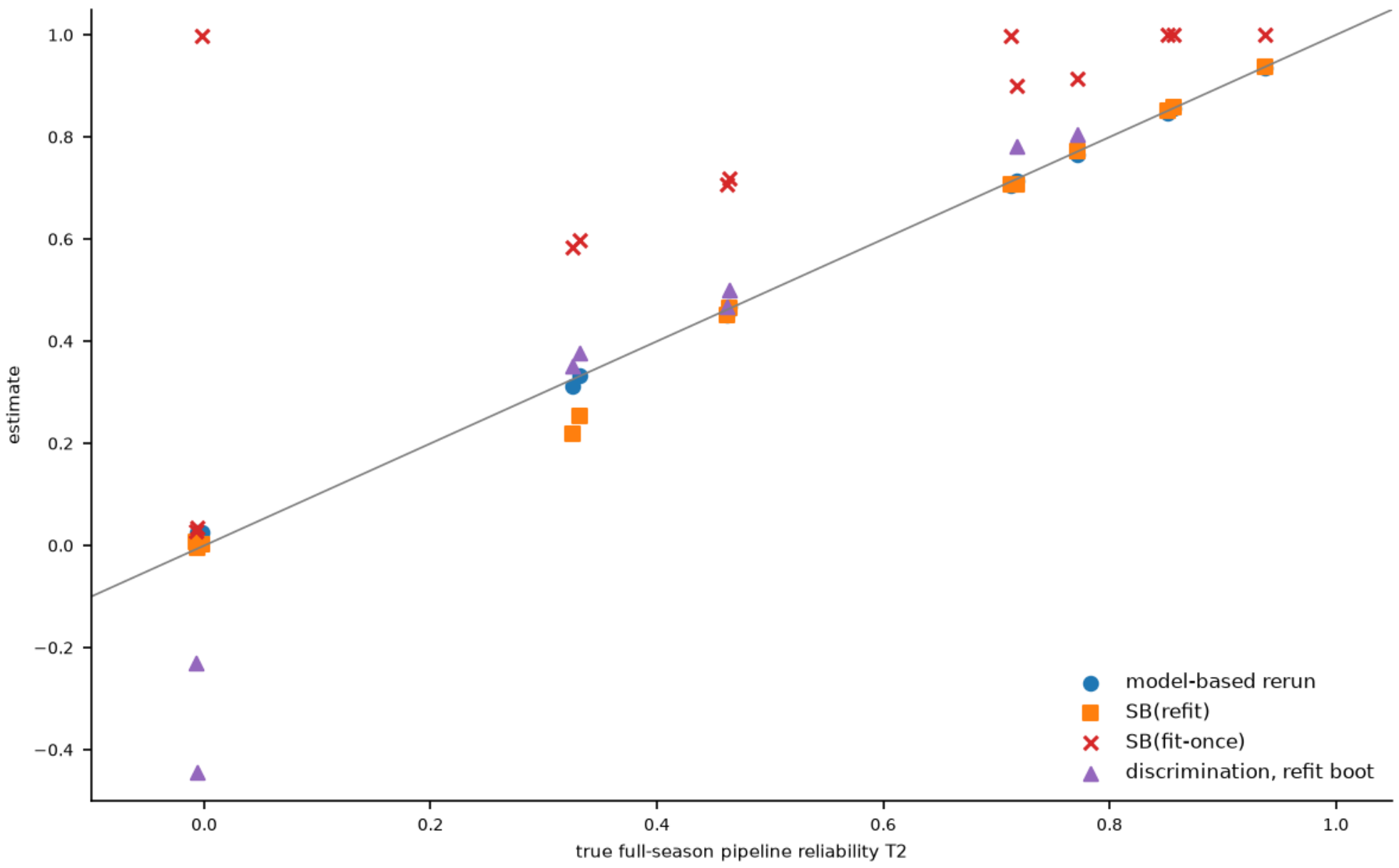


Figure S6: Estimates of full-season pipeline reliability against its true value, one point per design (Layer 1 and the full-season Layer 3); the diagonal marks an unbiased estimator. Source: `reports/r1/fig_r1_full_season_estimators`.

noise small. Discrimination with a fixed-model bootstrap is inflated in the same way as Spearman–Brown applied to fit-once (0.601 against 0.332); with a refit bootstrap it is slightly optimistic (0.007–0.063 too high) and unstable near zero signal ($-0.445$ and $-0.231$), because resampling perturbs the estimated shrinkage hyperparameters. Spearman–Brown applied to fit-once is about 1 in every Layer 3 design.

## S2.5 What the cross-half sensitivity diagnostic measures

The resampling estimate $\hat{\lambda}$ and the covariance leakage diagnostic were examined in a game-level version of Layer 2, with observations assigned to 150 games per half and the estimators of the case studies applied unchanged; four designs with four replications each (Table S4, Figure S7). In the two context-only designs the gap between fit-once and refit per half is 0.005 and 0.004, yet $\hat{\lambda}$ is 0.165 and 0.172: the resampling estimate has a floor unrelated to leakage. Centering each draw across players does not remove it (0.157, 0.165), so the floor is not a common shift of all players; $\hat{\lambda}$ measures how much the other half's data move

Table S4: Game-level Layer 2 (four replications per design, 20 draws per replication): gap between fit-once and refit per half, the gap reconstructed by the covariance leakage diagnostic, and the cross-half sensitivity diagnostic $\hat{\lambda}$ (registered estimator and a variant with each draw centered across players). Means with Monte Carlo standard errors.

| Design | gap | reconstructed gap | $\hat{\lambda}$ | $\hat{\lambda}$, centered |
| --- | ---: | ---: | ---: | ---: |
| context only | $0.005 \pm 0.012$ | $-0.002 \pm 0.001$ | $0.165 \pm 0.003$ | $0.157 \pm 0.002$ |
| context only, player situation mix | $0.004 \pm 0.002$ | $0.002 \pm 0.000$ | $0.172 \pm 0.002$ | $0.165 \pm 0.002$ |
| with signature, value | $0.295 \pm 0.012$ | $0.328 \pm 0.003$ | $0.351 \pm 0.004$ | $0.351 \pm 0.004$ |
| with signature, above expected | $-0.316 \pm 0.015$ | $-0.187 \pm 0.009$ | $0.256 \pm 0.009$ | $0.255 \pm 0.010$ |

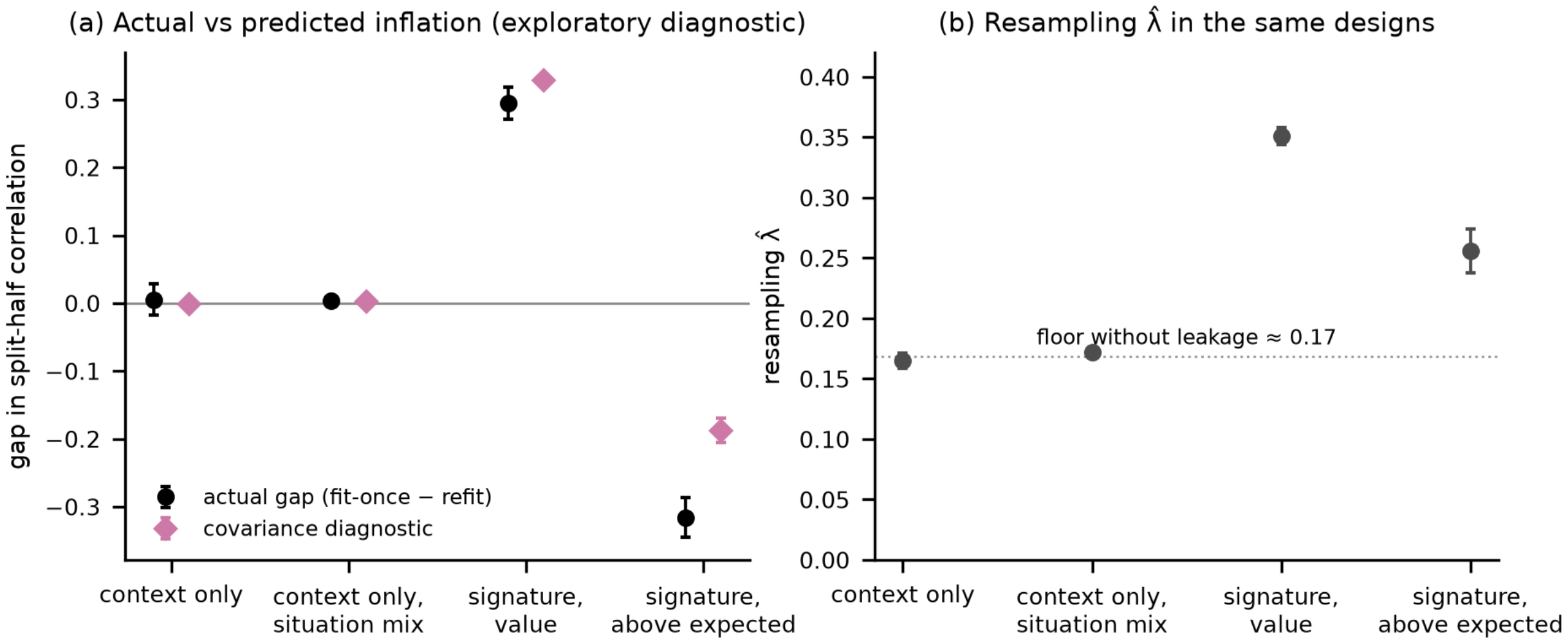


Figure S7: Game-level Layer 2 (exploratory diagnostic). (a) Actual gap between fit-once and refit per half and the gap reconstructed by the covariance leakage diagnostic. (b) The cross-half sensitivity diagnostic $\hat{\lambda}$ in the same designs; the dotted line marks its value in the two designs without leakage. Bars: 1.96 Monte Carlo standard errors. Source: `reports/paper/fig_r1_l2_diagnostics`.

a player's metric, a sensitivity, whereas a split-half correlation is biased only by the part of that movement that is shared with the player's other-half metric, a covariance. With negative leakage (the signature design with the above-expected metric, gap $-0.316$) $\hat{\lambda}$ is still positive, 0.256. The covariance diagnostic has no floor and carries a sign: its reconstructed gaps are $-0.002$ and $0.002$ in the context-only designs, 0.328 against an actual 0.295 for the value-type metric, and $-0.187$ against $-0.316$ for the above-expected metric, the right sign at about 60% of the size. Section S2.6 traces the size errors to the symmetric identity of Proposition 4.

## S2.6 Numerical checks of the first-order theory

Three checks of Propositions 4–5 were run in Layers 2 and 3 (20 replications, 5 for the check of the missing variance; seed 20261005; Supplement S2.8).

*The covariance increment and the symmetric identity.* Writing $dC$ for the increase in the between-half covariance across players under fit-once relative to refit per half, and $dV$ for the decrease in the half variances, Proposition 4 predicts $dC > 0$ for value-type and $dC < 0$ for above-expected metrics with a player component, and, for the conditional moments with symmetric halves, $dV = dC$; across players both also contain the scale term $s$ of Supplement S1.10, $dC = \bar{c} + s$ and $dV = \bar{d} - s$. The sign prediction holds in every design. The identity does not: $dV/dC$ is 0.17 for the value-type and 0.47 for the above-expected metric in the signature designs of Layer 2, 1.82 in the no-skill value design, and in Layer 3 it is 0.36 under weak shrinkage and $-0.38$ under the base shrinkage (Table S5), with the departure growing with the shrinkage strength. The departure has two sources: the scale term $s$, and a difference between the conditional terms $\bar{c}$ and $\bar{d}$, because the estimation variance is not proportional to $1/n$ under shrinkage or a model complexity that changes with the sample size. A direct decomposition (Table S5; exploratory, fixed true parameters, 40 pairs of independent half-seasons per replication, 4 replications; module `metrel.simulate.l13_decomp`, configuration hash `b194d337ba`, seed 20261020; three Layer 1 designs added) shows both. The decomposition holds within Monte Carlo error; $\bar{d}/\bar{c}$ lies between 0.51 and 1.81 in Layers 2 and 3 and is about 0.1 in the Layer 1 interpolation designs, where $s$ is large; without player differences $s = 0$ and the whole departure comes from $\bar{d} \neq \bar{c}$; and in every design, including heterogeneous exposure independent of skill (Layer 1), $\bar{c}$, $\bar{d}$ and $s$ share a sign where they are not zero. This is why the reconstruction of the covariance diagnostic, which uses the identity, misstates the size of the leakage while getting its sign right, and why we report the covariance increment rather than the reconstructed gap.

*Scaling with the number of players.* For the value-type metric with context features only, $dC$ relative to the refit variance is $-0.092$, $-0.018$ and $+0.001$ for $P = 100$, 300 and 900,

Table S5: Exact decomposition of the fit-once minus refit-per-half moments across players, $dC = \bar{c} + s$ and $dV = \bar{d} - s$ (Corollary 2), estimated directly with fixed true parameters; units $10^{-4}$, means over 4 replications of 40 pairs of independent half-seasons (Monte Carlo standard errors at most 1.69 in Layer 1 and 0.29 in Layers 2 and 3). $\bar{c}$ and $\bar{d}$ are computed on the metric centered over players within each realization, with moments dividing by $P$; the residuals of the decomposition, $|dC - (\bar{c} + s)|$ and $|dV - (\bar{d} - s)|$, are at most $0.08 \pm 0.07$, within Monte Carlo error; centering changes the conditional terms by at most $0.3 \times 10^{-4}$ in these designs. In Layer 1 exposure is heterogeneous and independent of skill, and the shrinkage is estimated from the data. Exploratory. Source: `reports/r1/l13_decomp.md`.

| Design | Metric | $dC$ | $\bar{c}$ | $s$ | $dV$ | $\bar{d}$ |
|---|---|---:|---:|---:|---:|---:|
| Layer 1, interpolation type, EB | value-type | +63.93 | +34.74 | +29.21 | −25.74 | +3.50 |
| Layer 1, above expected, EB | above-expected | −105.16 | −83.58 | −21.50 | −23.90 | −45.32 |
| Layer 1, interpolation, wider exposure | value-type | +53.49 | +29.91 | +23.57 | −21.21 | +2.35 |
| Layer 2, signature | value-type | +3.31 | +2.32 | +0.99 | +0.57 | +1.56 |
| Layer 2, signature | above-expected | −5.12 | −4.02 | −1.10 | −2.42 | −3.52 |
| Layer 2, signature, no skill | value-type | +0.58 | +0.58 | 0.00 | +1.05 | +1.04 |
| Layer 2, signature, no skill | above-expected | −1.67 | −1.68 | 0.00 | −2.79 | −2.79 |
| Layer 3, base | value-type | +10.14 | +4.19 | +5.95 | −3.81 | +2.14 |
| Layer 3, weak shrinkage | value-type | +7.47 | +5.44 | +2.03 | +2.72 | +4.75 |
| Layer 3, no player differences | value-type | +4.14 | +4.16 | 0.00 | +2.15 | +2.16 |

vanishing as Proposition S3 states for league-level parameters; with the signature it is 0.19, 0.29 and 0.36 and does not vanish.

*The variance a fixed-model bootstrap misses.* The $\mathrm{Var}(z)$ predicted for refit-per-half metrics with fixed-model standard errors is 0.98 and 1.00 for the two metrics with context features only, 2.73 for the value-type metric with the signature (too narrow) and 0.53 for the above-expected metric with the signature (too wide, $\delta < 0$). Both sign predictions of Proposition 5 hold, and the second matches the shooter-offset metric of Section 7 (0.77). The league-level model fitted on context features alone, however, shows no narrowing: the model error common to all players accounts for about 0.1% of the true variance. The excess of the fixed-model $\mathrm{Var}(z)$ over one for xT and VAEP in Section 7 (in the point estimates; for xT the excess is not robust to team clustering and heavy tails, Section 7.4) is therefore not reproduced by this generator, and its mechanism remains open (Section 4.4).

## S2.7 Coverage, length and $\mathrm{Var}(z)$ under tuning (exploratory)

This simulation was added after the registered analyses; its design was fixed before it was run, and it had no predictions (module `metrel.simulate.tuning_sim`, configuration hash `688ce82b5c`, seed 20261019). There are 300 players and 190 games per half. Player offsets are fitted by regularized stagewise boosting (learning rate 0.05, L2 penalty 20, at most 500 rounds) with early stopping on a row-level validation set of 10%, which imitates the early-stopping tuning of the gradient-boosting pipelines. Exposure is heterogeneous, in a high-exposure and a low-exposure design (mean event rates 0.6 and 0.15 per game, log standard deviation 0.6; prior variance 0.02), with 40 replications per design and 100 resamples per replication; the targets and the true standard deviation of each player's metric are computed from 200 fresh halves. Two targets are used: the pipeline expectation $E_D[M_i(D, \hat{t}(D))]$, with the tuning re-selected on every fresh half, and the fixed-tuning expectation $E_D[M_i(D, t_0)]$, with $t_0$ the tuning chosen on the observed half and every fresh half fitted with $t_0$ (separate random streams; the pipeline-target columns are reproduced to all digits). Both a value-type and an above-expected metric are computed. Coverage is the share of players whose interval $M \pm 1.96\,SE$ covers the pipeline expectation (nominal 0.95); length is the mean standard error divided by the true standard deviation (1 is the right length); $\mathrm{Var}(z)$ is that of the half-versus-half test (1 means consistent half-difference standard errors). Five schemes are compared: fixed-model standard errors; the bootstrap with duplicated rows in the validation set (the defect of deviation 8, Supplement S4); the frequency-weighted bootstrap of deviation 8 (each drawn game fitted once, with its multiplicity as weight; unlike in VAEP, the validation set is not stratified by label) with the tuning re-selected in each resample; the frequency-weighted bootstrap with the tuning held at the original choice; and half-sampling.

Table S6 gives the results. Fixed-model intervals are too narrow for the value-type and too wide for the above-expected metric, as the theory predicts. The defect makes value-type intervals too wide and above-expected intervals too narrow; the first is the direction seen in

the registered VAEP runs. With the frequency-weighted bootstrap and re-selected tuning, value-type intervals are slightly narrow and above-expected intervals too wide, and half-sampling behaves alike. Holding the tuning at the original choice comes closest to nominal (coverage 0.94 to 0.96 against the pipeline target, 0.937 to 0.969 against the fixed-tuning target; $\mathrm{Var}(z)$ 0.87 to 1.07). Coverage differs by at most 0.008 between the two targets in every cell: in these designs the chosen tuning varies little between halves, so the two targets cannot be told apart here. Fixing the tuning at its original value came closest to nominal under both; freezing a data-chosen hyperparameter does not by itself give valid inference conditional on the selection. Wherever $\mathrm{Var}(z)$ departs from 1 by more than its Monte Carlo error, coverage departs from 0.95 in the matching direction; in two cells $\mathrm{Var}(z)$ is within Monte Carlo error of 1 while coverage is 0.940 and 0.936.

Table S6: Exploratory simulation: coverage of $M \pm 1.96\,SE$ and length (mean SE / true SD) against two targets, the pipeline expectation $E_D[M_i(D, \hat{t}(D))]$ with the tuning re-selected on every fresh half, and the fixed-tuning expectation $E_D[M_i(D, t_0)]$ with $t_0$ the tuning chosen on the observed half (“fixed $t$”), and $\mathrm{Var}(z)$, by scheme, metric type and exposure design; means over 40 replications (Monte Carlo standard errors at most 0.012 for coverage, 0.049 for length and 0.078 for $\mathrm{Var}(z)$). Source: `reports/r1/tuning_sim.md`.

| | high exposure | | | | | low exposure | | | | |
|---|---|---|---|---|---|---|---|---|---|---|
| | pipeline | | fixed $t$ | | | pipeline | | fixed $t$ | | |
| Scheme | cov. | length | cov. | length | $\mathrm{Var}(z)$ | cov. | length | cov. | length | $\mathrm{Var}(z)$ |
| *Value-type metric* | | | | | | | | | | |
| fixed model | 0.745 | 0.57 | 0.753 | 0.61 | 3.08 | 0.857 | 0.76 | 0.860 | 0.79 | 1.79 |
| bootstrap, duplicated rows | 0.961 | 1.08 | 0.967 | 1.14 | 0.86 | 0.983 | 1.25 | 0.983 | 1.30 | 0.64 |
| bootstrap, weighted, tuning re-selected | 0.922 | 0.90 | 0.927 | 0.95 | 1.23 | 0.923 | 0.92 | 0.923 | 0.96 | 1.16 |
| bootstrap, weighted, tuning fixed | 0.940 | 0.97 | 0.945 | 1.02 | 1.00 | 0.936 | 0.96 | 0.937 | 0.98 | 1.07 |
| half-sampling | 0.922 | 0.89 | 0.927 | 0.95 | 1.24 | 0.932 | 0.95 | 0.934 | 0.98 | 1.10 |
| *Above-expected metric* | | | | | | | | | | |
| fixed model | 1.000 | 2.26 | 1.000 | 2.31 | 0.21 | 0.985 | 1.42 | 0.987 | 1.50 | 0.50 |
| bootstrap, duplicated rows | 0.920 | 0.90 | 0.927 | 0.92 | 1.24 | 0.839 | 0.71 | 0.842 | 0.75 | 1.85 |
| bootstrap, weighted, tuning re-selected | 0.991 | 1.36 | 0.990 | 1.39 | 0.55 | 0.970 | 1.15 | 0.971 | 1.22 | 0.72 |
| bootstrap, weighted, tuning fixed | 0.962 | 1.11 | 0.969 | 1.12 | 0.87 | 0.936 | 0.98 | 0.938 | 1.00 | 1.00 |
| half-sampling | 0.992 | 1.39 | 0.992 | 1.42 | 0.53 | 0.977 | 1.22 | 0.978 | 1.29 | 0.64 |

## S2.8 Simulation details

Module names refer to the analysis code; configurations and seeds are those of the reports cited in Section 5.

## Estimators of the leakage weight

**Perturbation estimate** (module `perturbation_lambda`; Layer 1). For player $i$: add $\delta = 1$ to each of the player's outcomes in half 2, refit with fit-once and record the change in the player's half-1 metric, $d_{\text{other}} = \Delta M_{i1}/\delta$; do the same in half 1 to obtain $d_{\text{own}}$; then $\lambda_i = d_{\text{other}}/(d_{\text{own}} + d_{\text{other}})$. With the hyperparameters and shrinkage weights held fixed the map is linear and the perturbation estimate equals $q/a$ of Lemma 1 exactly (with empirical-Bayes weights, $\beta B_i/2$ over $\beta B_i + \gamma$). Our implementation re-estimates $\mu$, $\tau^2$ and the shrinkage weights after each perturbation (a finite difference with $\delta = 1$), so it measures the sensitivity of the full pipeline; the difference is $O(1/P)$ (0.167 against 0.162 in Layer 1). Each perturbed player needs two fits. In Layer 1, 20 randomly chosen players per replication are perturbed and their mean is the replication's estimate.

**Resampling estimate** (module `lambda_resampling`; registered stage B, Supplement S4). For each draw $d = 1, \ldots, D$ ($D = 20$): resample the games of half 2 (the bootstrap with replacement in soccer, half-sampling in basketball), fit once on half 1 plus the resampled half 2 and compute each player's half-1 metric $M_{i,d}^{\text{other}}$; then resample half 1, fit on the resampled half 1 plus half 2 and compute the half-1 metric on the resampled half, $M_{i,d}^{\text{own}}$. With one random stream per metric, $V_i^{\text{other}}$ and $V_i^{\text{own}}$ are the variances across draws (times the finite-population factor under half-sampling), $\lambda_i$ is given by (S1), and $\hat{\lambda}$ is the median over players included in both halves. The estimate needs $2D$ fits besides the full-season fit.

**Covariance leakage diagnostic** (module `leakage_covariance`). The same draws, with two further metrics recorded: the metric on the resampled half 2, $M_{i2,d}^{*}$, and that on the original half 2 when half 1 is resampled, $M_{i2,d}$. After centering each draw over the included players, $c_i^{(2)} = \text{Cov}_d(M_{i1,d}^{\text{other}}, M_{i2,d}^{*})$ and $c_i^{(1)} = \text{Cov}_d(M_{i1,d}^{\text{own}}, M_{i2,d})$, and $\bar{c}$ is the player average of $c_i^{(1)} + c_i^{(2)}$. With the fit-once between-half covariance $C$ and standard deviations $s_1, s_2$, the reconstructed refit correlation is $(C - \bar{c})/(s_1 s_2 + \bar{c})$; it is not reported when the implied

variance ratio $(s_1 s_2 + \bar{c})/(s_1 s_2)$ is below 0.25.

## The model-based rerun estimator of full-season reliability

**Layer 1** (`simulate.l1.model_based_t2_full`). On the full season, estimate $\hat{\mu}$ (the mean of player means), the pooled within-player variance $\hat{\sigma}^2$ and the de-shrunk between-player variance $\hat{\tau}^2 = \max\{\mathrm{Var}(\bar{y}_i) - \overline{\hat{\sigma}^2/n_i}, 10^{-8}\}$, and, with idiosyncratic noise, its pooled variance. Then, four times: draw $\theta_i^{(s)} \sim N(0, \hat{\tau}^2)$; keep the observed exposures; simulate two independent full seasons; run the whole pipeline on each; and correlate the two full-season metrics across players. The estimate is the mean of the four correlations.

**Layer 3** (`simulate.l3_full`). Estimate the league action distributions and make probabilities by zone; estimate the de-shrunk between-player spread of shooting and making separately by a per-player logit-shift maximum-likelihood fit (25 Newton steps, shifts truncated at $\pm 5$, variance one over the information, players with at least 20 observations),

$$\widehat{sd} = \sqrt{\max\{\mathrm{Var}(\hat{b}_i) - \overline{\hat{v}_i},\, 0\}}.$$

Three times: draw new players from the league parameters and $N(0, \widehat{sd}^2)$, keep the team structure and the possessions per team and half, simulate two independent full seasons, run the whole pipeline on each and correlate; report the mean.

## Generators

**Layer 1** (`simulate.l1`; 100 replications, seed 20260926). $P = 450$ players (150 in two designs); observations per half lognormal with median 60, $\sigma_{\log} = 0.8$, at least 5, equal in both halves; outcomes $y \sim N(\theta_i, 1)$; $\tau^2 = (\tau^2/v)/60$ with $\tau^2/v \in \{0, 0.5, 2\}$; $\alpha$-type designs with $\beta = \gamma = 0.5$ and no idiosyncratic noise, plug-in designs with $\beta = 1$, $\gamma = 0$ and idiosyncratic variance 0.25 per observation; empirical-Bayes shrinkage with $\mu$ and $\tau^2$ estimated by moments. Two cross-fits are reported: the whole model of Section 3.3, with

player parameters taken from the other half, and a variant with only $\mu$ and $\tau^2$ from the other half; the report also compares Proposition 3 with Monte Carlo.

**Layer 2, observation level** (`simulate.l2`; 30 replications, seed 20260929). 300 players; observations per half lognormal with median 150, $\sigma_{\log} = 0.6$, at least 20; four context features $x \sim N(0, I)$; outcomes Bernoulli with probability $\text{expit}(f(x) + \theta_i)$, $f(x) = -0.4 + 0.8 \sin x_1 + 0.5 x_2 x_3 - 0.3 x_4^2$, $\theta_i \sim N(0, 0.25^2)$ (0 in the no-skill designs). The player signature is three fixed $N(0, 1)$ features per player, independent of skill, attached to each of the player's observations. Histogram gradient boosting with 200 iterations, 31 leaves, at least 20 observations per leaf and no early stopping (small-leaves variant: 5 and 63); metrics $\overline{y - \hat{p}}$ and $\overline{\hat{p} - \bar{y}_{\text{league}}}$.

**Layer 2, game level** (`simulate.l2_lambda`; 4 replications, 20 draws, seed 20261002). The same generator, with observations assigned at random to 150 games per half; a player's own situation mix (standard deviation 0 or 0.7 per context feature); inclusion at 10 observations in each half; the estimators of the case studies applied unchanged, and the covariance diagnostic on the same random streams.

**Layer 3, mini possession-value model** (`simulate.l3`; 60 replications, seed 20260927). 30 teams of 5 players; three zones (at the rim, mid-range, three-point; 2, 2 and 3 points; reception distribution 0.35, 0.30, 0.35); league probabilities of shooting, passing and turning over by zone $(0.45, 0.47, 0.08)$, $(0.25, 0.68, 0.07)$, $(0.28, 0.66, 0.06)$; league make rates 0.62, 0.40, 0.36. Player differences: shooting propensity multiplied by $e^{s_i}$ and renormalized, $s_i \sim N(0, 0.35^2)$; make logit shifted by $N(0, 0.25^2)$. 1,200 possessions per team and half (500 and 3,000 in the small and large designs); the first handler drawn uniformly, passes uniformly to the four teammates, at most 20 touches per possession (about 589 touches per player and half in the base design). The league is fitted by zone frequencies, the players by Dirichlet and Beta pseudo-counts of 20 and 30 towards the league (5 and 5 under weak shrinkage); the metric is the mean over a player's touches of the team value minus the value with the

player replaced by the league, from a 15-state linear system. Designs: base, small and large samples, weak shrinkage, no player signal.

**Common error and the $z$ test** (`simulate.zdiag_sim`; 300 players in 20 teams, 2,000 replications, seed 20261016). $M_{ik} = t_i + U_k + V_{\mathrm{team}(i),k} + e_{ik}$ with $t_i \sim N(0, 1)$, $V \sim N(0, 0.1)$, $e_{ik} \sim N(0, \sigma_i^2)$, $\sigma_i^2 \sim U(0.5, 2)$, and $U_k \sim N(0, \sigma_U^2)$ with $\sigma_U^2$ set so that the common share $\sigma_U^2/\overline{SE^2}$ is 0, 0.01, 0.05, 0.1 or 0.3. Complete standard errors $SE^2 = \sigma_U^2 + 0.1 + \sigma_i^2$; standard errors without the common part $SE^2 = 0.1 + \sigma_i^2$. Reported: the coverage of $M_{i1} \pm 1.96\,SE$ for $t_i$, the demeaned $\mathrm{Var}(z)$ and the uncentred mean of $z^2$ (Table S32).

## S2.9 Additional tables

**Closed forms against Monte Carlo.** Observation-level Monte Carlo of the Gaussian random-effects model with $m = 40$ observations per half and per-observation variance 40, so $v = 1$ (2,000 players and 10 replications for correlations; 3,000 players and 200 bootstrap draws for intervals; 4,000 players for the $z$ test). Monte Carlo entries are means with their standard errors. Bootstrap variances are compared with the closed form times $(n - 1)/n$. Standard errors estimated from 40 observations are noisy, which pushes the Monte Carlo $\mathrm{Var}(z)$ a few per cent above the closed form and the coverage of the refit interval slightly below 0.95. Source: `reports/r0/verification`.

**Layer 1.** Means over 100 replications (Monte Carlo standard errors at most 0.019; in the report). Truth: pipeline reliability from two independent reruns on fresh data with the same players. Source: `reports/r1/l1_report`.

The Monte Carlo check of Proposition 3 in a homogeneous design ($\beta = \gamma = 0.5$, $\tau^2 = 0.5$, $v = 1$, $\omega^2 = 0$, $B_h = 1/3$; 2,000 players, 200 replications) gives 0.335 (closed form 1/3) for refit per half, 0.778 (7/9) for the whole-model cross-fit and 0.637 (0.636) for fit-once. The Layer 2 tables are Table S3 and Table S4; the remaining layers are reported in `reports/r1` (`l1b`, `l3`, `l3_full`, `l13_validation`).

Table S7: Split-half correlation: closed forms (Proposition 1) against Monte Carlo. “Plug-in + shrink” uses empirical-Bayes shrinkage; the others have none.

| | | fit-once | | refit per half | | | |
|---|---|---|---|---|---|---|---|
| Design | $\lambda$ | closed | MC | closed | MC | SB(refit) | full rel. |
| $\alpha = 0.25$, $\tau^2 = 0$ | 0.125 | 0.280 | 0.276 (0.005) | 0.000 | −0.005 (0.006) | 0.000 | 0.000 |
| $\alpha = 0.5$, $\tau^2 = 0$ | 0.250 | 0.600 | 0.604 (0.004) | 0.000 | 0.007 (0.007) | 0.000 | 0.000 |
| $\alpha = 1$, $\tau^2 = 0$ | 0.500 | 1.000 | 1.000 (0.000) | 0.000 | −0.011 (0.006) | 0.000 | 0.000 |
| plug-in, $\omega^2 = 0.25$, $\tau^2 = 0$ | 0.500 | 0.667 | 0.672 (0.005) | 0.000 | 0.019 (0.005) | 0.000 | 0.000 |
| plug-in, $\omega^2 = 1$, $\tau^2 = 0$ | 0.500 | 0.333 | 0.329 (0.006) | 0.000 | 0.000 (0.009) | 0.000 | 0.000 |
| $\alpha = 0.25$, $\tau^2 = 0.5$ | 0.125 | 0.561 | 0.553 (0.003) | 0.333 | 0.324 (0.004) | 0.500 | 0.500 |
| $\alpha = 0.5$, $\tau^2 = 0.5$ | 0.250 | 0.778 | 0.773 (0.003) | 0.333 | 0.322 (0.008) | 0.500 | 0.500 |
| $\alpha = 1$, $\tau^2 = 0.5$ | 0.500 | 1.000 | 1.000 (0.000) | 0.333 | 0.331 (0.005) | 0.500 | 0.500 |
| plug-in, $\omega^2 = 0.25$, $\tau^2 = 0.5$ | 0.500 | 0.800 | 0.799 (0.002) | 0.286 | 0.282 (0.008) | 0.444 | 0.444 |
| plug-in, $\omega^2 = 1$, $\tau^2 = 0.5$ | 0.500 | 0.500 | 0.504 (0.005) | 0.200 | 0.201 (0.006) | 0.333 | 0.333 |
| plug-in + shrink, $\omega^2 = 0.25$, $\tau^2 = 0.5$ | 0.500 | 0.500 | 0.499 (0.006) | 0.133 | 0.130 (0.008) | 0.235 | 0.333 |

Table S8: Bootstrap variance of the full-season metric and coverage of nominal 95% intervals (Proposition S2): closed forms against Monte Carlo. Hyperparameters are held at their true values in every draw (resampling within player).

| | variance, fixed model | | variance, refit | | coverage, fixed model | | coverage, refit |
|---|---|---|---|---|---|---|---|
| Design | closed | MC | closed | MC | closed | MC | MC |
| $\alpha = 1$, $\tau^2 = 0$ | 0.000 | 0.000 | 0.494 | 0.495 | 0.000 | 0.000 | 0.939 |
| plug-in, $\omega^2 = 0.25$, $\tau^2 = 0$ | 0.123 | 0.123 | 0.617 | 0.617 | 0.619 | 0.622 | 0.944 |
| plug-in, $\omega^2 = 1$, $\tau^2 = 0$ | 0.494 | 0.494 | 0.988 | 0.990 | 0.834 | 0.828 | 0.951 |
| $\alpha = 1$, $\tau^2 = 0.5$ | 0.000 | 0.000 | 0.494 | 0.496 | 0.000 | 0.000 | 0.946 |
| plug-in, $\omega^2 = 0.25$, $\tau^2 = 0.5$ | 0.123 | 0.123 | 0.617 | 0.623 | 0.619 | 0.605 | 0.949 |
| plug-in, $\omega^2 = 1$, $\tau^2 = 0.5$ | 0.494 | 0.491 | 0.988 | 0.989 | 0.834 | 0.836 | 0.951 |
| plug-in + shrink, $\omega^2 = 0.25$, $\tau^2 = 0.5$ | 0.123 | 0.123 | 0.247 | 0.248 | 0.834 | 0.818 | 0.942 |

Table S9: Half-versus-half $z$ test (Proposition 2): $\mathrm{Var}(z)$, closed form against Monte Carlo, for refit-per-half metrics with refit or fixed-model standard errors and for fit-once metrics with fixed-model standard errors.

| Design | halves / standard errors | closed | MC |
|---|---|---|---|
| plug-in, $\omega^2 = 0.25$, $\tau^2 = 0$ | refit / refit | 1.000 | 1.045 |
| | refit / fixed model | 5.000 | 5.219 |
| | fit-once / fixed model | 1.000 | 1.009 |
| plug-in, $\omega^2 = 0.25$, $\tau^2 = 0.5$ | refit / refit | 1.000 | 1.029 |
| | refit / fixed model | 5.000 | 5.138 |
| | fit-once / fixed model | 1.000 | 1.030 |
| plug-in + shrink, $\omega^2 = 0.25$, $\tau^2 = 0.5$ | refit / refit | 1.000 | 1.025 |
| | refit / fixed model | 1.444 | 1.473 |
| | fit-once / fixed model | 1.000 | 1.057 |

Table S10: Layer 1, half-season split-half correlations against $T2_{\text{half}}$: theoretical and perturbation estimates of $\lambda$; fit-once, refit per half and the two cross-fits (hyperparameters only; whole model as in Section 3.3).

| Design | $\lambda$ | $\lambda_{\text{pert}}$ | $T2_{\text{half}}$ | fit-once | refit | cross-fit, hyper. | cross-fit, whole |
|---|---|---|---|---|---|---|---|
| $\alpha$, $\tau^2/v = 0$ | 0.000 | 0.034 | $-0.009$ | 0.024 | 0.002 | 0.002 | 0.060 |
| $\alpha$, $\tau^2/v = 0.5$ | 0.162 | 0.167 | 0.310 | 0.563 | 0.305 | 0.305 | 0.658 |
| $\alpha$, $\tau^2/v = 2$ | 0.216 | 0.217 | 0.633 | 0.844 | 0.630 | 0.630 | 0.948 |
| plug-in, $\tau^2/v = 0$ | — | 0.500 | 0.006 | 0.019 | 0.008 | 0.009 | 0.008 |
| plug-in, $\tau^2/v = 0.5$ | 0.500 | 0.500 | 0.139 | 0.430 | 0.149 | 0.149 | 0.149 |
| plug-in, $\tau^2/v = 2$ | 0.500 | 0.500 | 0.545 | 0.821 | 0.548 | 0.548 | 0.549 |
| $\alpha$, $\tau^2/v = 0.5$, $P = 150$ | 0.161 | 0.170 | 0.303 | 0.552 | 0.298 | 0.298 | 0.635 |
| plug-in, $\tau^2/v = 0.5$, $P = 150$ | 0.500 | 0.500 | 0.127 | 0.423 | 0.132 | 0.133 | 0.129 |

Table S11: Layer 1, full-season reliability: candidate estimators against $T2_{\text{full}}$. Discrimination is $1 - \overline{\text{Var}_{\text{boot}}}/\operatorname{Var}(M)$ with the fixed-model or the refit bootstrap.

| Design | $T2_{\text{full}}$ | SB(fit-once) | SB(refit) | discr., fixed | discr., refit | model-based rerun |
|---|---|---|---|---|---|---|
| $\alpha$, $\tau^2/v = 0$ | $-0.006$ | 0.035 | $-0.004$ | 0.036 | $-0.445$ | 0.025 |
| $\alpha$, $\tau^2/v = 0.5$ | 0.464 | 0.719 | 0.466 | 0.723 | 0.499 | 0.467 |
| $\alpha$, $\tau^2/v = 2$ | 0.772 | 0.915 | 0.772 | 0.916 | 0.806 | 0.766 |
| plug-in, $\tau^2/v = 0$ | $-0.007$ | 0.029 | 0.008 | 0.028 | $-0.231$ | 0.006 |
| plug-in, $\tau^2/v = 0.5$ | 0.332 | 0.598 | 0.254 | 0.601 | 0.378 | 0.332 |
| plug-in, $\tau^2/v = 2$ | 0.718 | 0.902 | 0.707 | 0.902 | 0.781 | 0.716 |
| $\alpha$, $\tau^2/v = 0.5$, $P = 150$ | 0.462 | 0.707 | 0.453 | 0.708 | 0.469 | 0.451 |
| plug-in, $\tau^2/v = 0.5$, $P = 150$ | 0.325 | 0.585 | 0.220 | 0.585 | 0.351 | 0.312 |

# S3 Premier League and NBA: data, further results and robustness

## S3.1 Data, metrics and fixed components

**Soccer.** The data are the StatsBomb Open Data for the Premier League 2015/16, all 380 matches, converted to SPADL actions with the `socceraction` package. The matches are split by the parity of their position in (date, match id) order, 190 in each half. Three metrics are sums of action values per 90 minutes played.

- *xT*: a $16 \times 12$ expected-threat grid fitted at league level; a successful pass, cross or dribble is worth $\text{xT(end cell)} - \text{xT(start cell)}$ and other actions are worth 0. Expected leakage about 0.

- *VAEP* (Decroos et al., 2019): two gradient-boosted classifiers estimate the probabilities of scoring and of conceding within the next 10 actions from the standard `socceraction` features of the current and the two previous actions (learning rate 0.05, at most 500 iterations, 15 leaves, at least 200 samples per leaf, L2 penalty 1.0, early stopping on a seeded 10% validation fraction with patience 20); the value of an action is the change in the scoring probability minus the change in the conceding probability. League level; small expected leakage, through possible memorization.

- *VAEP + player style*: as VAEP, with a player-identifying signature added to the features (the player's shares of action types and mean start location, computed on the games used for fitting). Positive expected leakage; this is the high-leakage variant constructed within the sport.

Players with at least 100 SPADL actions in each half are included: 408 players, the same set for every metric and estimator. Bootstraps resample matches with replacement, $B = 500$ for xT and $B = 200$ for the two VAEP variants.

**Basketball.** The data are the publicly available SportVU player-tracking data for the 2015–16 NBA season with play-by-play, 631 usable games from 27 October 2015 to 23 January 2016, processed by a data pipeline whose version was frozen before registration; the halves have 316 and 315 games. The analysis covers half-court possessions: transition possessions (a shot or possession end within 4 s of the ball crossing half court), possessions starting with a jump ball, possessions with technical, flagrant or clear-path fouls and possessions with tracking gaps are excluded. Three metrics are compared.

- *Shots above expected, league model*: $100 \times \sum(\text{made} - \hat{p})/\text{FGA}$ over a player's field-goal attempts, in made shots per 100 attempts, where $\hat{p}$ comes from an L2-regularized logistic shot-make model with shot zone (rim, paint, mid-range, corner three, above-the-break three), distance, angle, nearest-defender and frontal-defender distance, dribble count and catch-and-shoot as features. Expected leakage about 0.

- *Shots above expected, shooter offsets*: the same model with empirical-Bayes shooter-by-zone offsets added. Negative expected leakage.

- *EPVA*: expected-possession-value added (Cervone et al., 2016), per 100 touches. The possession model is a Markov chain over coarse states (ball handler $\times$ 7 court regions $\times$ whether the nearest defender is within 5 ft, with separate “just arrived” states near the basket, $\times$ 8 shot-clock bins) with pass, rebound, free-throw and inbound states. Handler-specific transition rates (discrete-time competing-risk hazards with empirical-Bayes player multipliers), make-probability offsets, free-throw percentages and pass-receiver distributions are estimated for players with at least 3 tracked ball-handling frames per game in the fitted game set; other players share one pooled row. A touch is a run of consecutive frames in which the same player holds the ball. For each touch by player $\ell$, $\mathrm{EPVA} = A_k(\ell, s_1) - V_{r(\ell)}(s_0)$, where $A_k(\ell, s_1)$ is the chain value after the event $k$ that ended the touch (shot, pass, turnover, shooting foul or non-shooting foul) from the touch’s last state $s_1$, with shots valued at their expected rather than realized outcome, and $V_{r(\ell)}(s_0)$ is the value at the touch’s first state $s_0$ of a chain in which $\ell$’s rows are replaced by league-average rows, teammates unchanged; replacement values are computed to first order, re-solving only $\ell$’s own states. Positive expected leakage (about 1/2 in a linear approximation).

Whenever the EPVA pipeline is refitted, all its estimated components are re-estimated on the games the estimator prescribes: the transition hazards with their covariate standardization, player multipliers and empirical-Bayes strength, the transition counts of the chain, the make probabilities and player offsets, the free-throw, and-one and rebound-phase constants, the set of players with their own rows, and the replacement-player chain values. The shot-make model of the two shot metrics is likewise refitted on the prescribed games. Fixed in advance are structural choices and prior strengths: the 7 regions, the 5 ft defended threshold (entered at 4.5 ft and left at 5.5 ft), the 0.6 s “just arrived” state, the 8 shot-clock bins, the empirical-Bayes pseudo-counts (150 for makes, 30 for free throws, 10 for ball movement), the hazard

covariates and ridge penalty, the 3-frames-per-game threshold for a player's own rows, and the modeling scope and event detection, which are data processing rather than estimation. These were chosen before registration on predictive criteria, as disclosed in the registration.

Shooters with at least 50 field-goal attempts in each half are included in the shot metrics (250 players); EPVA includes players with at least 100 touches in each half who have their own rows in every fit used (305 players; 339, 335 and 341 players have their own rows in the full-season and the two half-season fits). Because the number of scored touches depends on the fitted model, all EPVA comparisons use the players included under every estimator. Basketball uses half-sampling, 200 draws per half and bootstrap type, because the empirical-Bayes shrinkage changes when games are duplicated; $\hat{\lambda}$ uses 20 draws in both sports.

## S3.2 Registered hypotheses, foreknowledge and deviations

**Registered hypotheses.** H1a: for VAEP + player style and for EPVA, the fit-once split-half correlation exceeds the refit-per-half correlation. H1b: for shots above expectation with shooter offsets, fit-once is lower than refit per half. For the three league-level metrics a small difference was predicted and no direction stated. H2: across the five metrics other than shots with shooter offsets, the gap (fit-once minus refit per half) increases with $\hat{\lambda}$, i.e. the Spearman correlation across the five metrics is positive; the registration states that only the direction and effect size are reported. H3: in the half-versus-half $z$ test on refit-per-half metrics, $\mathrm{Var}(z) > 1.25$ with fixed-model standard errors and $0.8 \leq \mathrm{Var}(z) \leq 1.25$ with refit-bootstrap standard errors. H4: player-level EPVA results are reported if the refit-per-half split-half correlation of EPVA is at least 0.3, and only EPVA components and team-level results otherwise. Each hypothesis is decided for each metric on the point estimate.

**Foreknowledge and deviations.** Before registration the VAEP classifiers had been checked for predictive quality on a date split (test AUC 0.76 for scoring and 0.79 for conceding, with the feature error described below; a first, unregularized conceding model

was worse than a constant prediction and was replaced before any reliability analysis), the basketball model had been developed on a date split for accuracy and calibration, and EPVA had been computed once on the full season to choose the first-order replacement values (player-level correlation 0.996 with an exact re-solve). No split-half correlation, bootstrap interval, $\hat{\lambda}$ or $z$ statistic had been computed. Eight deviations from the registration occurred after it; Supplement S4 states each in full. Four concern how the analyses were run and leave every registered result unchanged: soccer stages interrupted by a memory guard were resumed under later commits that only added per-metric random streams and per-draw checkpoints; the basketball runner was written after the code freeze, implementing the registered specification with estimator functions from the frozen commit; the basketball analyses were run earlier than the registration anticipated; and an optional argument was added to the scope function for the registered 6 s sensitivity analysis. One concerns reporting: Monte Carlo errors were added after the first runs. One changed registered values slightly: the median defining $\hat{\lambda}$ was first taken over players meeting the inclusion threshold in half A only (443 players) rather than in both halves (408), and recomputing it on the same draws changed the values from 0.1135, 0.2025 and 0.3323 to 0.1135, 0.1991 and 0.3324 for xT, VAEP and VAEP + style; the paper uses the registered-rule values. The last is an *implementation error* that affects both VAEP metrics. The cached SPADL actions already have every team attacking towards the same end, and the VAEP feature code flipped the game states of away-team actions a second time, so the VAEP classifiers saw away-team states mirrored (in three checked matches the mean start of away shots moved from 89–93 m to 12–16 m from the own goal line) with no home/away feature to tell them apart. xT, the xPass and xG metrics, all basketball results, the theory and the simulations do not use this code and are unaffected. We report the corrected run, with the second flip removed and the same random streams, so that the draws are identical and the comparison paired, as the primary VAEP result; it is a corrective analysis made after the implementation error was found, not part of the registered analysis. The registered values are shown beside it in the

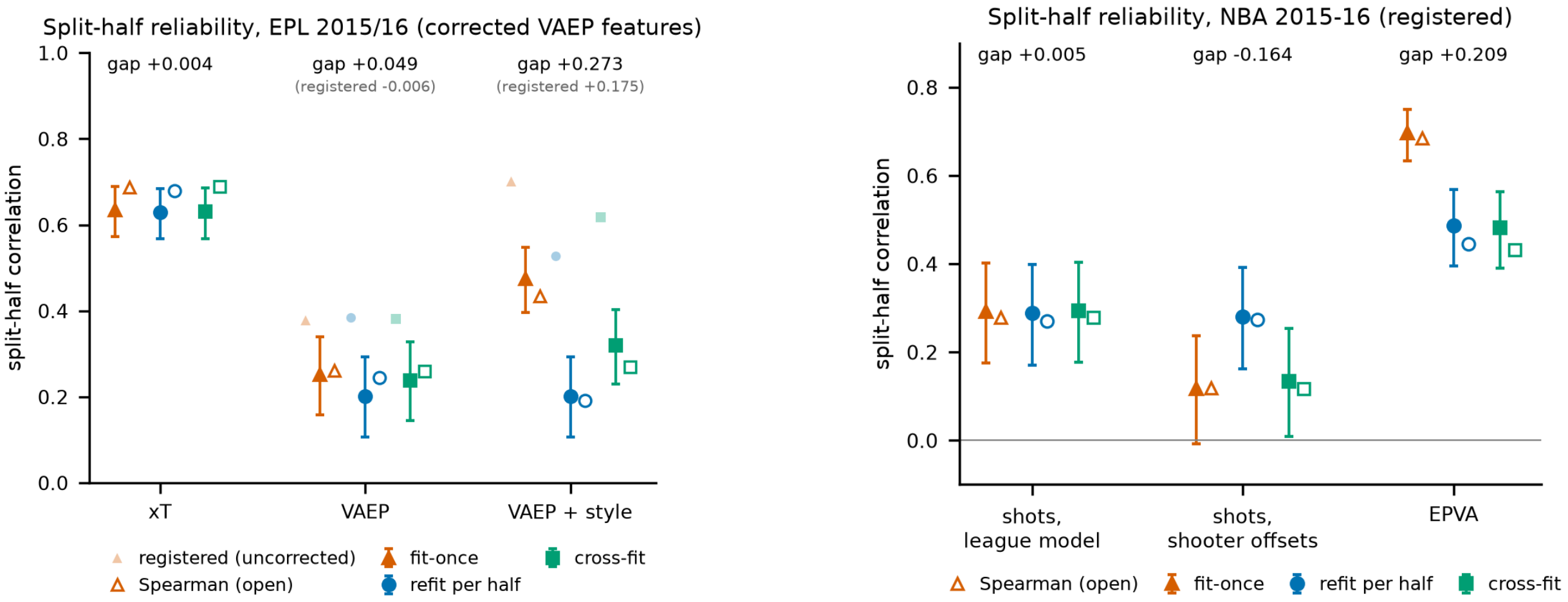


Figure S8: Split-half correlations by estimator. Left: soccer, 408 players; VAEP and VAEP + style with the corrected features (main markers) and the registered run (offset markers to the left); gaps +0.004 (xT), +0.049 (VAEP; registered −0.006) and +0.273 (VAEP + style; registered +0.175). Right: basketball, 250 shooters for the shot metrics and 305 players for EPVA. Filled markers: Pearson with 95% Fisher $z$ intervals; open markers: Spearman. The annotated gap is fit-once minus refit per half. Sources: `reports/paper/fig_r2_split_half`, `fig_nba_split_half`.

same tables. A second implementation error, in the early stopping of the refit bootstrap, was found later and is handled in the same way (deviation 8). H1a is decided the same way under both runs; H2 and H3 are decided on the registered values. Corrected classifiers are better (scoring AUC 0.762 to 0.803, conceding 0.790 to 0.794). The exploratory analyses built on VAEP are reported only for the corrected run.

## S3.3 Split-half results: further detail

Figure S8 shows the registered split-half correlations of Table 3 by estimator.

**Cross-fitting.** Cross-fit equals refit per half for EPVA (0.482 against 0.486), as Proposition 3 predicts for a plug-in metric ($\lambda_{\text{cross}} = 1$), and nearly so for xT and the league shot model; for the corrected VAEP it lies between the other two (0.239 against 0.201 and 0.251). For the shooter-offset metric it lies well below refit per half (0.133), again as Proposition 3 predicts for an above-expected metric with a player component: the model fitted on the other

Table S12: Split-half correlations (Pearson, with 95% Fisher $z$ intervals), the gap between fit-once and refit per half, and the cross-half sensitivity diagnostic $\hat{\lambda}$ (median over the included players, 20 draws). $n$ = number of included players. Soccer: EPL 2015/16, 190 matches per half; basketball: NBA 2015–16, 316 and 315 games per half. [†]Corrected VAEP features (deviation 7, Supplement S4): a corrective analysis after an implementation error was found, with the same draws and random streams as the registered run; reported as the primary VAEP result. [*]Registered run, with the feature error. H1a holds under both runs; H2 is decided on the registered values. Spearman correlations (fit-once / refit per half): xT 0.688 / 0.678, VAEP 0.261 / 0.245 (registered 0.364 / 0.350), VAEP + style 0.435 / 0.192 (registered 0.742 / 0.567), shots with the league model 0.278 / 0.270, shots with shooter offsets 0.119 / 0.274, EPVA 0.685 / 0.445. The two correlations of a metric are computed on the same players, so their separate Fisher intervals do not give the uncertainty of the gap; team-cluster intervals and random splits for the gap are in the robustness subsection of this Supplement.

| Metric | $n$ | fit-once | refit per half | cross-fit | gap | $\hat{\lambda}$ |
| --- | --- | --- | --- | --- | --- | --- |
| *Soccer* | | | | | | |
| xT | 408 | 0.634 [0.572, 0.688] | 0.630 [0.567, 0.685] | 0.631 [0.568, 0.686] | +0.004 | 0.114 |
| VAEP[†] | 408 | 0.251 [0.157, 0.339] | 0.201 [0.106, 0.293] | 0.239 [0.145, 0.328] | +0.049 | 0.205 |
| *registered*[*] | 408 | 0.378 [0.291, 0.458] | 0.384 [0.298, 0.464] | 0.381 [0.295, 0.461] | −0.006 | 0.199 |
| VAEP + style[†] | 408 | 0.475 [0.396, 0.547] | 0.202 [0.107, 0.293] | 0.319 [0.229, 0.404] | +0.273 | 0.322 |
| *registered*[*] | 408 | 0.702 [0.649, 0.748] | 0.527 [0.453, 0.594] | 0.617 [0.553, 0.674] | +0.175 | 0.332 |
| *Basketball* | | | | | | |
| shots, league model | 250 | 0.293 [0.175, 0.402] | 0.288 [0.170, 0.398] | 0.294 [0.176, 0.403] | +0.005 | 0.030 |
| shots, shooter offsets | 250 | 0.117 [−0.007, 0.238] | 0.281 [0.163, 0.391] | 0.133 [0.009, 0.253] | −0.164 | 0.069 |
| EPVA | 305 | 0.696 [0.633, 0.749] | 0.486 [0.396, 0.568] | 0.482 [0.391, 0.564] | +0.209 | 0.214 |

half still carries the player's offset. For VAEP + style it lies between the other two estimators (0.319; 0.617 in the registered run). The first-order condition of Section 4.3 accounts for this: at first order, and when the conditional means of the two estimators agree, cross-fitting gives the refit-per-half correlation if and only if the centered, player-averaged covariance $\bar{A}_c$ is 0. The style signature is computed on the games the model is fitted on and stored with it (Table S13), so in cross-fitting half B is scored with half A's signature. The discrepancy is consistent with a non-zero $\bar{A}_c$, a difference in conditional means, or both; these contributions have not been separately identified. One possible mechanism for $\bar{A}_c > 0$ is that the value of an action is computed from the state after it, which contains the action's own outcome and end location: these are data of the evaluation half, correlated with the labels used to fit the model on that half (a goal scored or conceded within the next 10 actions), and the style signature computed from the same half's actions lets the model attribute them to the player

Table S13: Data used by each VAEP procedure for one half: the training data of the classifiers, the player-style signature used in training and in scoring, and the scoring data. The signature belongs to the model: it is computed on the model's fitting games, stored with the model and used for scoring. A multiset counts a game drawn $k$ times $k$ times. xT has no signature; its other columns are as here.

| Procedure | Classifier training data | Signature in training | Signature in scoring | Scoring data |
| --- | --- | --- | --- | --- |
| fit-once | full season | full season | full season (with the model) | this half |
| refit per half | this half | this half | this half (with the model) | this half |
| cross-fit | other half | other half | other half (with the model) | this half |
| refit bootstrap | multiset of drawn games; registered: each copy fitted; frequency-weighted bootstrap: each game once with weight $k$ | multiset, copies counted $k$ times | as in training (with the model) | multiset, copies counted $k$ times |
| fixed-model bootstrap | original games of this half (no refit) | original games of this half | as in training (with the model) | multiset, copies counted $k$ times |

(not tested separately). In the Layer 2 value-type metric, by contrast, the player's metric is the average of the model's predictions over his observations, minus a league base rate that cancels across players, so the evaluation half's outcomes do not enter the differences between players ($\gamma = 0$), and cross-fitting equals refit per half. In theory and simulation, refit per half is the only estimator that returns the true reliability in every case, and it is the estimator on which the remaining hypotheses are decided.

**The size of the EPVA inflation.** The fit-once correlation of EPVA is 0.70, not close to 1 as in the mini-EPV simulation of Section 5. In the plug-in formula of Corollary 1(iv) the gap to refit shrinks as the idiosyncratic variance $\omega^2$ grows; real EPVA has a much larger idiosyncratic component than the simulation, since the states in which a player's touches occur vary from half to half, and $\omega^2$ is no longer negligible.

**H2.** Figure S9 plots the gap against $\hat{\lambda}$. Over the five registered metrics other than shots with shooter offsets, the Spearman correlation between the gap and $\hat{\lambda}$ is $+0.5$, so H2 holds

by the registered rule. The support is weak, and three qualifications are part of the result. There are only five points; the three league-level gaps are within noise of zero, so their ordering carries no information. The resampling $\hat{\lambda}$ has a floor unrelated to leakage (about 0.17 for context-only models in the simulations of Supplement S2.5, and 0.11–0.20 for the league-level soccer metrics here), so it cannot be read as a measure of the size of the leakage. And it carries no sign: the shooter-offset metric has $\hat{\lambda} = 0.069$ and a gap of $-0.164$, which is why the registration excluded it from H2. In the corrected VAEP run (deviations 7 and 8), $\hat{\lambda}$ hardly changes (0.205 and 0.322, against 0.199 and 0.332 registered, with the same random streams), but the gaps of VAEP and VAEP + style do ($+0.049$ and $+0.273$). With the corrected values the Spearman correlation over the same five metrics is $+0.9$; the only discordant pair is xT and shots with the league model, whose gaps differ by 0.0006. We report this as a post-hoc description, not as a decision: H2 is decided on the registered values, and the qualifications above apply equally to it.

**H4.** The refit-per-half split-half correlation of EPVA per 100 touches is 0.486, above the registered threshold of 0.3, so player-level EPVA results will be reported, in a companion paper on the possession-value model; the present paper reports only the reliability analysis. (Per game rather than per 100 touches, the correlations are 0.763 under fit-once, 0.524 under refit per half and 0.512 under cross-fitting; the per-game metric includes the number of touches, which is itself highly repeatable.)

## S3.4 The half-versus-half $z$ diagnostic: further detail

Table S14 and Figure S10 give the half-versus-half $z$ test on the refit-per-half metrics with the two kinds of standard error, again with the corrected VAEP run first.

**Fixed-model standard errors.** The fixed-model part of H3 holds for four metrics: xT (1.60), VAEP (registered 1.33; corrected 1.38), VAEP + player style (registered 3.25; corrected 3.35) and EPVA (1.67). The standard errors are small relative to the variation of

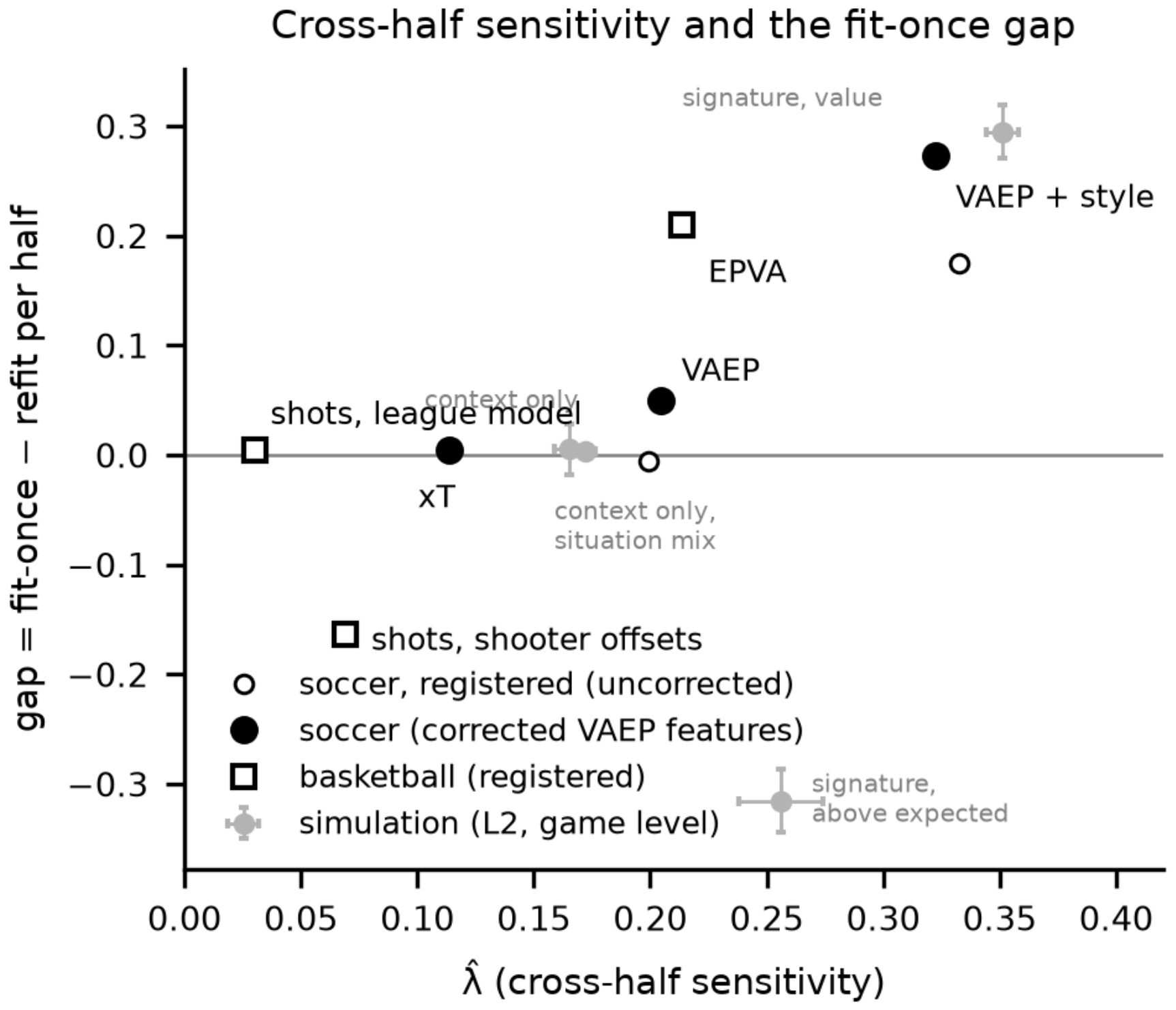


Figure S9: Gap between the fit-once and the refit-per-half split-half correlation against the cross-half sensitivity diagnostic $\hat{\lambda}$, for the six registered metrics, with the corrected VAEP values as main points and the registered VAEP values as small open circles (filled circles: soccer; open squares: basketball) and, as small labeled circles with error bars, the four designs of the game-level simulation of Supplement S2.5 (bars: 1.96 Monte Carlo standard errors). H2 is decided on the registered values of the five metrics other than shots with shooter offsets (Spearman $+0.5$); with the corrected VAEP values the Spearman correlation is $+0.9$, a post-hoc description. The registered analysis gives no interval for the gaps; team-cluster intervals and random splits are in Supplement S3.14. Source: `reports/paper/fig_gap_vs_lambda`.

the half-season difference, most severely for the player-identifying model, where only 78% of the players fall within $\pm 1.96$ (76% in the registered run), and clearly for EPVA; for xT the excess is not robust (below). It fails for both shot metrics: with the league model $\mathrm{Var}(z)$ is 0.91, consistent with 1, and with shooter offsets it is 0.77 with an interval entirely below 1, so that the fixed-model standard errors are, if anything, large. This is the pattern of Proposition 5: the shot-make model is a low-dimensional logistic regression fitted on tens of thousands of shots per half, so the model-noise term is small next to the binomial noise of a single player's makes, and with shooter offsets the own-data term is negative, because

Table S14: Half-versus-half $z$ test on refit-per-half metrics: $\mathrm{Var}(z)$ across players with 95% $\chi^2$ intervals and, in parentheses, the share of players with $|z| < 1.96$. Soccer: bootstrap over matches ($B = 500$ for xT, 200 for the VAEP variants); basketball: half-sampling, 200 draws. The fixed-model part of H3 holds if $\mathrm{Var}(z) > 1.25$; the refit part holds if $0.8 \leq \mathrm{Var}(z) \leq 1.25$. †Corrected VAEP features (deviation 7) and frequency-weighted bootstrap (deviation 8), same draws, no draw discarded; primary VAEP result. *Registered run, with both errors; H3 is decided on it. Entries in parentheses in the H3 column of the corrected run are not decisions.

| Metric | fixed-model resampling | H3 | refit resampling | H3 |
| --- | --- | --- | --- | --- |
| *Soccer* | | | | |
| xT | 1.597 [1.398, 1.841] (0.93) | holds | 1.193 [1.045, 1.376] (0.94) | holds |
| VAEP† | 1.382 [1.210, 1.593] (0.92) | (holds) | 0.980 [0.858, 1.130] (0.95) | (holds) |
| *registered** | 1.330 [1.165, 1.533] (0.94) | holds | 0.644 [0.564, 0.742] (0.98) | fails ($< 0.8$) |
| VAEP + style† | 3.345 [2.929, 3.857] (0.78) | (holds) | 0.863 [0.756, 0.995] (0.98) | (holds) |
| *registered** | 3.247 [2.843, 3.744] (0.76) | holds | 0.664 [0.581, 0.765] (0.99) | fails ($< 0.8$) |
| *Basketball* | | | | |
| shots, league model | 0.913 [0.772, 1.097] (0.96) | fails | 0.908 [0.768, 1.092] (0.96) | holds |
| shots, shooter offsets | 0.767 [0.648, 0.922] (0.97) | fails | 0.833 [0.704, 1.001] (0.96) | holds |
| EPVA | 1.671 [1.434, 1.972] (0.87) | holds | 1.287 [1.105, 1.519] (0.92) | fails, narrowly |

refitting the offset absorbs part of the player's own luck. Whether fixed-model standard errors are too small is therefore not a general fact about model-derived metrics; it depends on the effective dimension of the model relative to the data and on how the metric loads on player-specific parameters. The mechanism behind the excess for the league-level VAEP, and for xT in its low-exposure tail, is not settled (Section 4.4).

**Refit standard errors.** The refit part of H3 holds for xT (1.19) and for both shot metrics (0.91 and 0.83). It fails for the two VAEP variants in the registered run, whose refit standard errors are large relative to the half-season variation (0.64 and 0.66; about 20 to 25% larger than consistent with it), and it fails narrowly for EPVA (1.29, with an interval that includes 1.25), whose refit half-sampling standard errors are slightly small. The VAEP failure is consistent with the implementation error of deviation 8: under the frequency-weighted bootstrap the refit values are 0.980 and 0.863, within the registered range; an eight-draw sensitivity comparison with the duplicated-games bootstrap is consistent with this but does not validate per-player standard errors (Supplement S4); H3 is decided on the registered

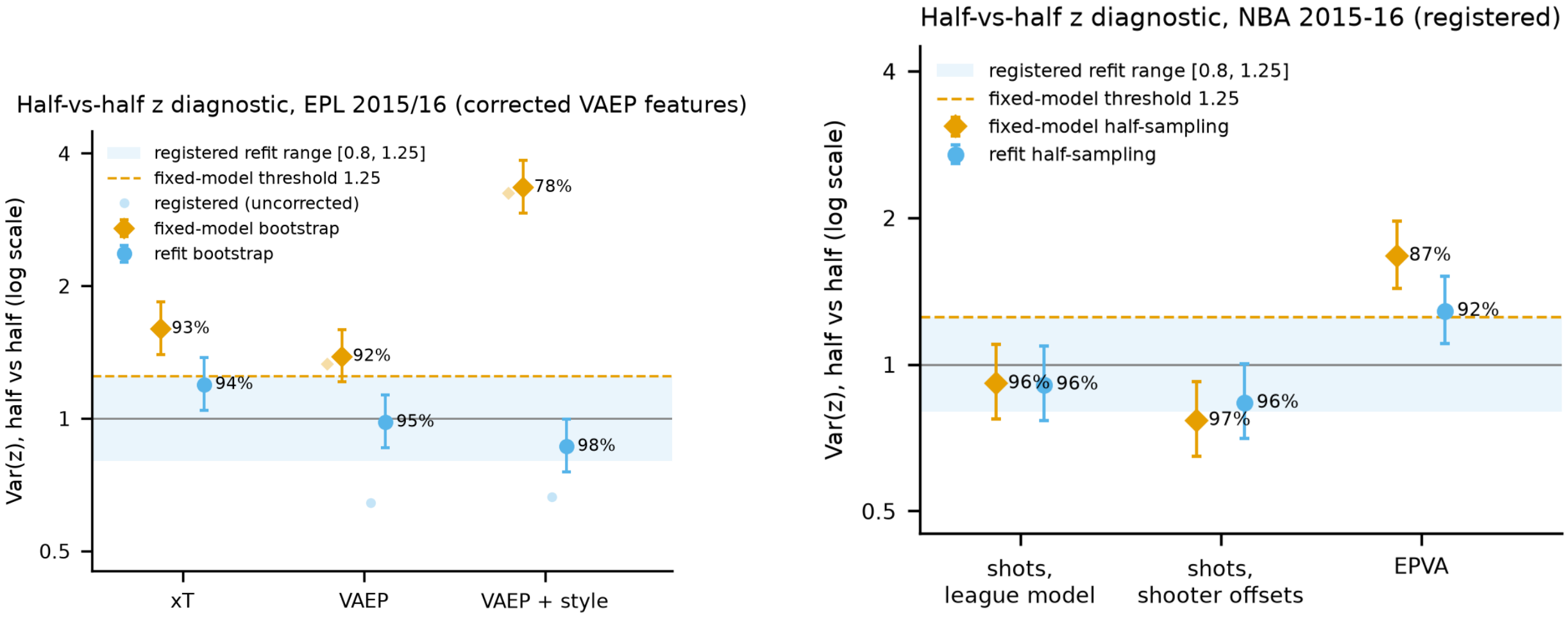


Figure S10: Registered half-versus-half $z$ diagnostic: $\mathrm{Var}(z)$ of the half-versus-half $z$ test on refit-per-half metrics, with fixed-model and refit-resampling standard errors (match bootstrap for soccer, half-sampling for basketball), on a logarithmic scale with 95% $\chi^2$ intervals; labels give the share of players with $|z| < 1.96$. The shaded band is the registered range for refit resampling and the dashed line the registered threshold for fixed-model resampling. Left: soccer. Right: basketball. Sources: `reports/paper/fig_r2_var_z`, `fig_nba_var_z`. Soccer VAEP entries: corrected run (corrected features and frequency-weighted bootstrap) as main markers, registered run as offset markers to the left; H3 is decided on the registered run.

run. Errors common to all players do not account for these departures: their share of the per-player resampling variance is 0.2 to 1.7% for every metric, half and scheme, and the uncentred mean of $z^2$ and centering the standard errors change no decision (Supplement S3.14). The exploratory check with fixed numbers of boosting iterations (Section S3.6) is explained by the same error: without early stopping no validation set is used. For EPVA the result is consistent with the half-season models of Supplement S3.10: with fixed pseudo-counts, fits on less data shrink the player rows more (the spread of player make offsets falls from 0.093 to 0.079–0.081 when the training games are halved), so a half-sampling fit, which uses a quarter of the season, compresses player differences further and the draw-to-draw variability understates the half-season variance, a consequence of a conditional bias that changes with the sample size. This is supporting evidence, not a test: the comparison there is between half and full seasons, not quarter and half seasons, and $\mathrm{Var}(z)$ was not examined directly.

Table S15: Half-versus-half $z$ diagnostic with team-cluster intervals, tail measures and exposure groups (exploratory; computed from the saved per-player $z$, without refitting). Team-cluster intervals: percentiles over 2,000 resamples of whole teams (soccer 20, basketball 30). Robust variance: from the interquartile range. Exposure: actions (soccer) or touches (basketball) over both halves, in terciles. VAEP rows: frequency-weighted bootstrap; basketball refit rows: half-sampling. Source: `reports/zdiag/zdiag_cluster.md`, configuration hash `ec94325415`; reproduction steps in `docs/REPRODUCE.md`.

| | | | 95% interval | | excess | robust | $\mathrm{Var}(z)$ by exposure | | |
|---|---|---|---|---|---|---|---|---|---|
| Metric | SE | $\mathrm{Var}(z)$ | $\chi^2$ | team cluster | kurtosis | variance | low | middle | high |
| xT | refit | 1.19 | [1.04, 1.38] | [0.91, 1.60] | 10.5 | 0.96 | 1.82 | 0.90 | 0.87 |
| | fixed | 1.60 | [1.40, 1.84] | [0.99, 2.54] | 33.4 | 1.03 | 2.87 | 0.96 | 0.97 |
| VAEP | refit | 0.98 | [0.86, 1.13] | [0.86, 1.10] | −0.1 | 1.11 | 1.01 | 0.99 | 0.88 |
| | fixed | 1.38 | [1.21, 1.59] | [1.16, 1.61] | 2.1 | 1.43 | 1.59 | 1.27 | 1.23 |
| VAEP + style | refit | 0.86 | [0.76, 1.00] | [0.76, 0.96] | −0.4 | 0.96 | 0.89 | 0.89 | 0.81 |
| | fixed | 3.35 | [2.93, 3.86] | [2.60, 4.18] | 4.5 | 2.49 | 3.61 | 3.13 | 3.29 |
| shots, league model | refit | 0.91 | [0.77, 1.09] | [0.75, 1.07] | −0.1 | 0.89 | 0.96 | 0.94 | 0.81 |
| | fixed | 0.91 | [0.77, 1.10] | [0.75, 1.07] | 0.1 | 0.81 | 0.98 | 0.93 | 0.81 |
| shots, shooter offsets | refit | 0.83 | [0.70, 1.00] | [0.68, 0.98] | 0.1 | 0.86 | 0.92 | 0.85 | 0.73 |
| | fixed | 0.77 | [0.65, 0.92] | [0.63, 0.90] | 0.2 | 0.80 | 0.86 | 0.77 | 0.66 |
| EPVA | refit | 1.29 | [1.10, 1.52] | [1.04, 1.55] | 0.7 | 1.03 | 1.38 | 1.33 | 1.16 |
| | fixed | 1.67 | [1.43, 1.97] | [1.35, 2.04] | 1.0 | 1.20 | 1.40 | 1.82 | 1.81 |

The refit bootstrap gives standard errors far more consistent with the half-season variation wherever the fixed-model ones are small, but its behavior depends on the stability of the fitting procedure and, under half-sampling, on whether the shrinkage strength changes with the sample size; it is not valid automatically, and Section S3.6 adds a case in which the bootstrap itself distorts a data-estimated hyperparameter.

**Team clusters, tails and exposure (exploratory).** Table S15 treats teams rather than players as independent and adds tail measures; it was computed from the saved per-player $z$ after the registered analyses. Every direction stated above is unchanged under team-cluster intervals except for xT: both xT values are consistent with one under team-cluster intervals, and their excess comes from heavy tails among low-exposure players (excess kurtosis 10.5 and 33.4; $\mathrm{Var}(z)$ of 1.82 and 2.87 in the lowest exposure tercile against 0.87 to 0.97 in the other two; robust variances 0.96 and 1.03). The registered H3 decision for xT stays as recorded. For EPVA the refit value of 1.29 also comes partly from the tails (robust variance 1.03);

Table S16: Exploratory: split-half correlations (Pearson, 95% Fisher $z$ intervals) of the soccer above-expected metrics, EPL 2015/16, game-parity halves. Design fixed before computing; not registered.

| Metric | $n$ | fit-once | refit per half | cross-fit |
|---|---|---|---|---|
| xPass, league model | 343 | 0.865 [0.836, 0.890] | 0.866 [0.837, 0.890] | 0.864 [0.834, 0.889] |
| xPass, passer offsets | 343 | −0.740 [−0.784, −0.687] | 0.716 [0.660, 0.764] | −0.856 [−0.882, −0.824] |
| xG, league model | 142 | −0.111 [−0.271, 0.055] | −0.104 [−0.264, 0.062] | −0.117 [−0.276, 0.049] |
| xG, shooter offsets | 142 | −0.153 [−0.310, 0.012] | −0.104 [−0.264, 0.062] | −0.117 [−0.276, 0.049] |

the shrinkage explanation above is unchanged. For both shot metrics $\mathrm{Var}(z)$ is lower in the highest exposure tercile (0.66 to 0.81).

## S3.5 Passes and goals above expectation in soccer

The only soccer metric with a player component in the registration, VAEP + player style, is one we constructed. To have a widely used soccer metric, passes completed above expectation, in a player-offset variant of our construction with the structure of the basketball shooter-offset metric, we added two above-expected metrics after the registered analyses were complete, with the design fixed before any split-half correlation was computed: passes completed above expectation (xPass, the primary metric) and goals above expected goals (xG, secondary). The data and the parity split are those of the registered soccer analysis. xPass uses open-play passes and crosses, with completion as the outcome; xG uses non-penalty shots, with a goal as the outcome. Each has a league model, an L2-regularized logistic regression (for xPass on start and end location, length, direction and forward distance, with squares and header and cross indicators; for xG on distance, log distance, the angle subtended by the goal, header, free kick and a preceding cross), and a player-offset version: a one-step estimate of each player's offset on the logit scale, shrunk by empirical Bayes with the between-player variance estimated from the data by moments, as for the basketball shooter offsets. The metric is the sum of outcome minus expectation per 100 passes or shots. Players need at least 100 open-play passes (343 players) or 10 non-penalty shots (142 players) in each half.

Table S16 gives the results. With passer offsets, *fit-once reverses the sign of the reliability*: the correct estimate, refit per half, is 0.716, and fit-once reports $-0.740$. This is the above-expected case of Section 4.3 close to the limit (8). A regular passer has several hundred passes in a season, so the shrinkage is weak and the full-season offset absorbs nearly all of the player's season residual; what is left in each half is roughly half the difference between the two halves' residuals, with opposite signs in the two halves. The correlation stops short of $-1$ because the effective weight is below 1, there is idiosyncratic noise, and players' passes are not split evenly between the halves. Cross-fitting fails as well ($-0.856$), as Proposition 3 predicts for an above-expected metric with a player component. The mechanism is the one behind the basketball shooter-offset metric ($-0.164$, Section 7.2); the size is much larger because the samples are larger and the shrinkage weaker. With the league model, the three estimators agree, as predicted. Neither xG metric shows repeatable player differences within a half-season (all correlations near $-0.1$ with intervals that include 0): in this sample, with these metrics and at this time scale, none was detected; in the half-season fits the estimated between-shooter variance is at its lower bound, the offsets are zero, and the two xG versions coincide under refit per half. Full results, including the interval checks, are in Supplement S3.11.

**Reliability against sample size.** Figure 1 (the reliability curves, registered as an exploratory analysis and here extended to the two xPass metrics) repeats the fit-once and refit-per-half split-half correlations on nested random subsets of 25, 50, 75 and 100% of each half's games, with the inclusion threshold scaled in proportion and both estimators evaluated on the same players at each size; the two VAEP panels of Figure 1 use the corrected features (deviation 7), with the corrected stage A as their 100% point; for the other registered metrics the 100% points reproduce the registered values. Whether leakage appears, and in which direction, depends here on whether the model has a player component. For xT and the league models for shots and pass completion the two curves coincide at every size; for the

corrected VAEP fit-once lies slightly above refit per half from 50% on (by 0.03 to 0.05). For the two value-type metrics with player components fit-once lies above refit per half at every size (gaps 0.11–0.21 for EPVA and 0.15–0.37 for VAEP + style); for the two above-expected metrics with player offsets it lies below, and the gap *widens* with the amount of data: from $-0.05$ to $-0.16$ for the shooter offsets and from $-0.88$ to $-1.46$ for the passer offsets, whose fit-once correlation falls from $-0.49$ to $-0.74$ while the refit correlation rises from 0.39 to 0.72. More data do not guarantee that the problem disappears; within the range studied, the gap of the two offset metrics widened with the amount of data. A practitioner who reads the number of games needed for a target reliability off a fit-once curve would be too optimistic for the value-type metrics and too pessimistic for the above-expected ones. The intervals of single points are wide, so the curves support statements about direction at every size rather than about any single value; most curves do not reach 0.7 within the range of the data, and we do not extrapolate beyond it. The values are tabulated in Supplement S3.13.

## S3.6 The registered counter-example and other exploratory analyses

**Placebo players (exploratory; designed before computing, after the registered analyses).** To see what fit-once does when there is nothing to find, we replaced the players by pseudo-players while keeping everything else real. In every game, each real player's records were handed as a block to a pseudo-player drawn at random from a pool the size of the registered player set, independently across games, so that a pseudo-player's two halves come from two independent random mixtures of real players and the true split-half correlation is 0 by construction; matches, events, outcomes, the whole fitting pipeline and the inclusion rules are real (20 scramblings per metric, 10 for EPVA). Figure S11 shows the result. For EPVA, fit-once reports a substantial reliability for pseudo-players with no skill differences at all, 0.435 (all 10 scramblings above 0.36), while refit per half stays near 0 (0.024); for VAEP + style the values are 0.348 (all 20 scramblings between 0.24 and 0.48) and 0.005;

for the league-level metrics, including VAEP, both stay near 0. For the basketball shooter offsets fit-once also stays near 0 (0.000): their prior variance is estimated from the data, and without real differences the offsets are shrunk to about zero. We had predicted the same for the passer offsets in soccer. *That prediction failed*: fit-once gives $-0.462$ (all 20 scramblings below $-0.39$; refit per half 0.005). A pseudo-player is a mixture of real players, and real players differ greatly in passing ability, so within one fit the pseudo-players do differ, the estimated prior variance is not zero, and the offsets absorb those differences; they are simply not repeatable, because the two halves are independent mixtures. Shrinkage with a data-estimated prior therefore does not guarantee that leakage vanishes when there is no repeatable signal; it vanishes only if there are no differences of any kind in the fitted data. The placebo shows that fit-once can manufacture reliability from nothing; it does not measure how much of the fit-once value in the real analysis is manufactured, because pseudo-players, being averages of many players, are more alike than real players. The sizes in the real analysis are the registered gaps ($+0.209$ for EPVA; $+0.175$ for VAEP + style, $+0.273$ in the corrected run). The xG shooter offsets lie between these cases (fit-once $-0.093$, SD 0.086). Full results, including the two xG metrics, are in Supplement S3.13.

**The $z$-test trap on real data.** Proposition 2 says that half metrics from fit-once combined with fixed-model standard errors give $\text{Var}(z) = 1$ in the linear model, however large the leakage. The registration listed this combination as a counter-example (not a hypothesis); it was computed with an exploratory module on the draws, resampling scheme and players of the registered interval analysis (Figure S12). For EPVA it gives $\text{Var}(z) = 0.98$ [0.84, 1.16]: the self-check gives a value close to one, although fit-once overstates the reliability (0.696 against 0.486) and the fixed-model standard errors of the correct metric are small relative to the half-season variation (1.67); the two errors cancel in the difference of the halves, as the proposition predicts. For the shooter offsets it gives 0.91 [0.77, 1.09] (league shot model, without leakage: 0.90 [0.76, 1.08]; `reports/ztrap/`), again close to one although fit-once

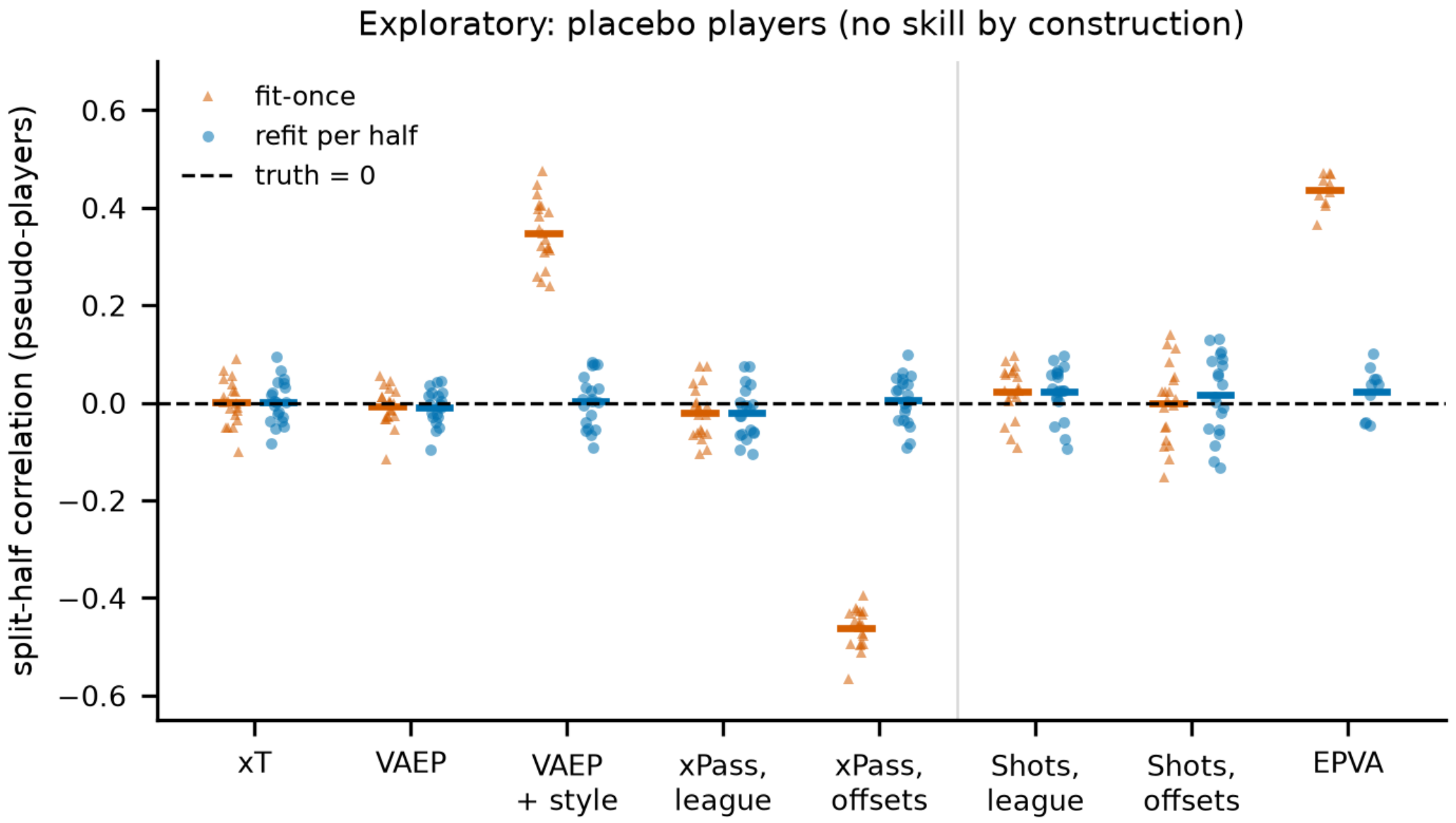


Figure S11: Exploratory: split-half correlations for placebo pseudo-players, whose true split-half correlation is 0 by construction, under fit-once and refit per half; points are scramblings (20 per metric, 10 for EPVA), bars their means. Soccer VAEP metrics use the corrected features (deviation 7). Source: `reports/paper/fig_placebo`.

understates the reliability (0.117 against 0.281), and in the replication (Supplement S5) the passer-offset metric gives 0.85 although fit-once reverses the sign of its reliability, and VAEP with published style features gives 0.92 although fit-once nearly triples its reliability. The cancellation is not guaranteed outside the linear model. In the registered VAEP + style run the trap gave 1.15 [1.01, 1.33], close to 1; with the corrected features (deviation 7) it gives 1.49, and the two errors no longer offset. Without leakage there is nothing to cancel: for xT the trap gives 1.79 [1.57, 2.06], about as narrow as refit with fixed-model errors (1.60), and corrected VAEP gives 1.44. The cancellation therefore requires that the leakage and the variance missing from the fixed-model errors come from the same source, the estimation noise of player-specific parameters, and even then it can be partial. $\mathrm{Var}(z)$ above 1 with about 93% of players inside $\pm 1.96$, as for xT, indicates a heavy-tailed $z$, so both numbers should be reported.

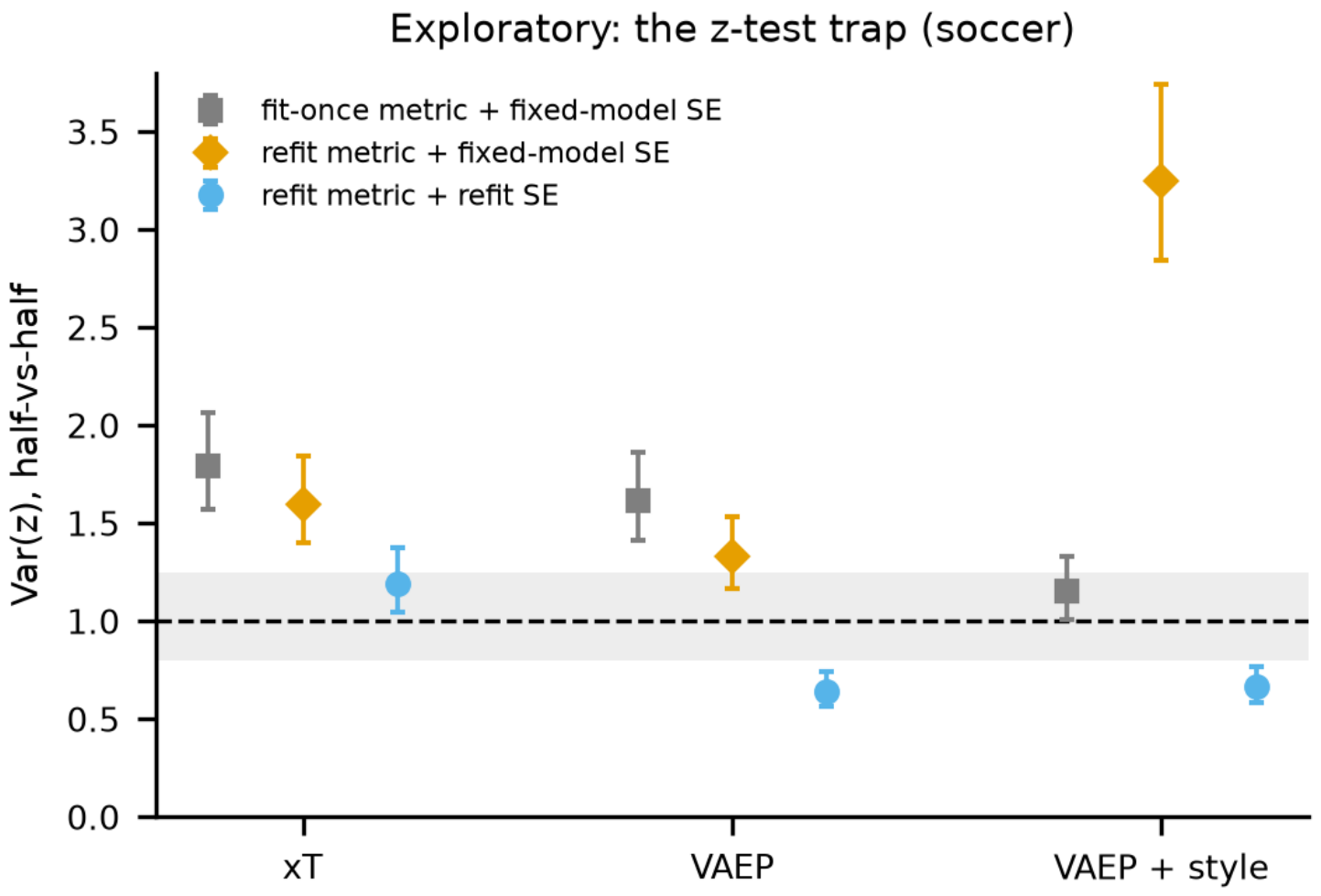


Figure S12: Counter-example listed in the registration (not a hypothesis), computed with an exploratory module: $\mathrm{Var}(z)$ of the half-versus-half $z$ test for the trap combination (fit-once half metrics with fixed-model standard errors) and the two registered combinations, soccer; bars: 95% $\chi^2$ intervals; shaded band: registered range. The soccer VAEP entries are from the registered run; with the corrected features (deviation 7) the trap gives 1.44 for VAEP and 1.49 for VAEP + style. Source: `reports/paper/fig_z_trap`.

**Stabilization points (exploratory, after the registered analyses).** The registration listed a comparison of full-season reliability with Spearman–Brown extrapolation as exploratory. Two independent full seasons are not observable in one season, so we ran the in-range version, with the design fixed before computing: on the nested subsets of the reliability curves, restricted to players included at every size under both estimators, the split-half at 50% of each half's games was extrapolated by Spearman–Brown to 100% and compared with the refit-per-half value observed there, with paired player-bootstrap intervals (Supplement S3.12). The robust result concerns the common practice of fitting once, splitting and extrapolating. For the two value-type metrics with player components, extrapolating the fit-once split-half overstates the reliability actually reached by 0.372 [0.247, 0.490] for VAEP + style and 0.140 [0.016, 0.250] for EPVA (from 50%; for VAEP + style 0.21 to 0.37 across starting sizes), while for the league-level VAEP it does not ($-0.01$ to 0.05); stabilization points obtained this way are too optimistic. For Proposition S1 the support is directional only. We predicted that extrapolating the refit split-half of EPVA, whose shrinkage uses

fixed pseudo-counts, would be conservative; from 50% the observed value does exceed the prediction ($+0.094$ $[-0.038, 0.257]$), but the interval includes 0, and from 25% the difference has the opposite sign. For the shooter-offset metric, for which no direction had been predicted, extrapolating the refit split-half is conservative (observed minus prediction $+0.206$ $[0.017, 0.475]$ from 50%; $+0.400$ $[0.022, 1.282]$ from 25%). For an above-expected metric with a player component the linear model of Section S1.4 predicts the opposite, an optimistic extrapolation, so this departure is not explained by that model; the moment-estimated prior variance, the zone-specific offsets and the logit link lie outside it. The evidence is weak, two comparisons (from 50% and from 25%) with lower limits near 0, and we do not offer a cause. The players in this analysis are a more stable subset than in the registered analysis, so its split-half values are not comparable with Table 3.

**Resampling with a data-estimated prior (exploratory; the prior-variance check was made after the bootstrap $z$-test results).** For the soccer above-expected metrics the $z$ test was run as for the registered soccer metrics, with the match bootstrap; a half-sampling version was added afterwards as a diagnostic, not part of the design fixed in advance (Supplement S3.11). Two findings matter for practice. The fixed-model standard errors of the passer-offset metric are about five times too large ($\mathrm{Var}(z) = 0.035$): the refit metric is what remains after the offset has absorbed the player's own residual, while the fixed-model error keeps all of the passing noise, the extreme case of a negative $\delta$ in Proposition 5, of which the basketball shooter offsets (0.77) are a milder instance. And the refit standard errors of the xG shooter-offset metric are far too small for the half-season variation (4.67): duplicated matches inflate the moment estimate of the between-shooter variance (zero in the half-season fit, a mean of 0.71 over 50 bootstrap draws, about 0.04 under half-sampling), so that the offsets absorb residual they should not; with half-sampling $\mathrm{Var}(z)$ is 1.03. This is a concrete instance of why the basketball analyses were registered with half-sampling. Half-sampling is not generally right either: for the passer offsets it is more conservative than the bootstrap

(0.15 against 0.54), because each half-sample is a quarter of the season and the shrinkage is stronger, and because in our comparisons half-sampling gave larger standard errors than the bootstrap even without refitting (Supplement S3.8). Together with EPVA (1.29 under half-sampling), this is the pattern of Proposition S5, and the duplicated-match effect is that of Proposition S4; Section 6 draws the practical conclusion.

**Consequences for rankings (exploratory, after the registered analyses).** Translated into rankings (one split, aggregate figures only; Supplement S3.13), of the 20 players ranked highest by EPVA in one half, 13 are also in the top 20 of the other half under fit-once but 5 under refit per half (1.3 expected by chance); for VAEP + style the counts are 6 and 3. For the shooter-offset metric the direction is reversed (1 and 3), and for the league-level metrics the two estimators agree. These are single splits without intervals and serve as illustration only.

**Published split-half values, the covariance diagnostic and early stopping.** The comparison with published values was registered as a secondary check. Van Roy et al. (2020) report split-half correlations of 0.89 for xT and 0.25 for VAEP, with models fitted on the Premier League 2017/18 and scored on 2018/19 and the season divided into two random disjoint subsets; the unit of the split and the inclusion threshold are not stated. Their models were fitted on another season, so their values carry no within-sample leakage (instrument reliability, T1), and the comparison is limited to magnitudes and to the ordering. Under our registered inclusion rule xT gives 0.634; requiring in addition at least 450 minutes in each half raises it to 0.830 and 0.829 (fit-once and refit per half). Under the minutes rule the unit of the split matters little (0.82–0.83), but under the registered rule random halves of matches give 0.699 against 0.634 for the parity split, so both the inclusion threshold and the split move these values. For VAEP, with the corrected features (deviation 7), the parity split gives 0.251 and 0.201 (fit-once and refit per half) under the registered inclusion rule and 0.289 and 0.291 with the minutes requirement, and random halves of actions give 0.31 (range over five seeds

0.28–0.35) and 0.30 (0.23–0.37) under the two rules; these values lie between 0.20 and 0.31 (single random splits from 0.23 to 0.37), so the published magnitude of 0.25 is reproduced (the features with the error gave 0.38 to 0.53). The covariance leakage diagnostic attributes a share of 0.001 of the between-half covariance of xT to shared estimation noise; with the corrected VAEP features, the frequency-weighted bootstrap and the random streams of the registered stage B (which give $\hat{\lambda}$ of 0.114, 0.205 and 0.322), the share is 0.012 for VAEP and 0.525 for VAEP + style, and the reconstructed gaps are +0.001, +0.004 and +0.294 for xT, VAEP and VAEP + style against actual gaps of +0.004, +0.049 and +0.273. The diagnostic separates the metric with substantial leakage from the others and gives the right sign; its size is close for VAEP + style (implied refit-per-half reliability 0.18 against an observed 0.20) and too small for VAEP, whose gap cannot be distinguished from zero across random splits. The values computed with the uncorrected features, and with the corrected features before the repair of deviation 8 (+0.011 and +0.405), are withdrawn. Why the refit standard errors of VAEP were large was examined in a post-hoc, exploratory check, designed after the registered interval analysis had shown $\mathrm{Var}(z)$ below the registered range, with the corrected features, 100 draws per half paired with the registered ones and the 408 registered players (Table S30). With the numbers of boosting iterations fixed at the full-season early-stopping choices (224 for scoring, 124 for conceding), the refit bootstrap gives $\mathrm{Var}(z) = 1.021$ [0.894, 1.177], against 0.678 under the bootstrap with early stopping before the repair of deviation 8, while the fixed-model bootstrap gives 1.629 [1.427, 1.879]; half-sampling gives 0.897 [0.785, 1.034] and 1.105 [0.967, 1.274]. The improvement is explained by the implementation error of deviation 8: in the bootstrap the early-stopping validation set contained copies of training rows, so the bootstrap fits did not stop early, and fixing the iterations, which uses no validation set, bypassed the error. With the frequency-weighted bootstrap, early stopping gives 0.980 [0.858, 1.130], and the fixed-model value is unchanged. In the replication the refit standard errors of the league-level VAEP remain large under the frequency-weighted bootstrap (0.720) and under half-sampling, which the error does not

affect (Supplement S5). None of these findings changes the registered decision on H3.

## S3.7 Three further leagues (exploratory)

We applied the soccer pipelines unchanged to the 2015/16 seasons of La Liga, Serie A and Ligue 1 in the StatsBomb open data, with the same thresholds and parity rule. Six predictions per league were written down before any computation: a gap below 0.05 in absolute value for xT, VAEP and the league models for pass completion and goals, a positive gap for VAEP + style, and a negative gap for pass completion with passer offsets. The analyses are exploratory: they were done after the Premier League results, and Serie A and Ligue 1 also after La Liga; only the predictions were fixed in advance. As predicted, VAEP + style is inflated in every league ($+0.299$, $+0.285$, $+0.256$), the passer-offset metric reverses sign in every league, and the league-level gaps lie between $-0.010$ and $+0.025$ (Supplement Table S17). Goals above expectation with shooter offsets, which had no prediction, are discussed below.

The open data for the 2015/16 Bundesliga contain a single team and were not used. For goals above expectation with shooter offsets, for which no prediction was made, in La Liga the moment estimate of the between-shooter variance is at its lower bound in both halves and the full season, so the metric equals its league version; in the Premier League it is at its bound only in the half-season fits. In Serie A and Ligue 1 the gap is negative ($-0.232$ and $-0.406$). There the full-season prior variance is above its lower bound while that of one half is at or near it, so that the fit-once offsets absorb part of the shooters' skill while the refitted halves shrink almost to the league version. The direction is the one expected for this construction, but the gap partly reflects the different amount of shrinkage in the two fits and cannot be attributed to leakage alone; we report it as an observation in the expected direction.

Table S17: Three further leagues, 2015/16 (exploratory; predictions written before computing): split-half correlations (Pearson) under the three estimators and the gap fit-once − refit per half with a 95% interval from 2,000 team resamples. Prediction: $\approx 0$ means $|\text{gap}| < 0.05$. VAEP metrics use the corrected features. Goals above expectation with shooter offsets had no prediction; in La Liga its row equals the league row because the moment estimate of the prior variance is at its floor in both halves and the full season, so the offsets are 0; in the Premier League it is at its floor only in the half-season fits (fit-once $-0.153$ against $-0.111$), as in Serie A and Ligue 1. La Liga and Serie A have 380 matches and Ligue 1 has 377 (three are missing from the open data), split 190/190, 190/190 and 189/188. Sources: `reports/r2_laliga`, `r2_seriea`, `r2_ligue1`.

| Metric | $n$ | fit-once | refit | cross-fit | gap [team cluster] | prediction |
|---|---|---|---|---|---|---|
| *La Liga* | | | | | | |
| xT | 429 | 0.701 | 0.699 | 0.699 | +0.002 [−0.006, +0.009] | $\approx 0$, holds |
| VAEP | 429 | 0.383 | 0.358 | 0.372 | +0.025 [−0.004, +0.053] | $\approx 0$, holds |
| VAEP + style | 429 | 0.613 | 0.314 | 0.439 | +0.299 [+0.241, +0.358] | $> 0$, holds |
| pass completion, league | 367 | 0.805 | 0.805 | 0.804 | −0.000 [−0.001, +0.001] | $\approx 0$, holds |
| pass completion, offsets | 367 | −0.802 | 0.715 | −0.883 | −1.517 [−1.580, −1.456] | $< 0$, holds |
| goals, league | 118 | 0.126 | 0.126 | 0.120 | −0.001 [−0.005, +0.004] | $\approx 0$, holds |
| goals, offsets | 118 | 0.126 | 0.126 | 0.120 | −0.001 [−0.005, +0.004] | none |
| *Serie A* | | | | | | |
| xT | 438 | 0.584 | 0.582 | 0.572 | +0.002 [−0.016, +0.020] | $\approx 0$, holds |
| VAEP | 438 | 0.285 | 0.269 | 0.282 | +0.016 [−0.023, +0.062] | $\approx 0$, holds |
| VAEP + style | 438 | 0.486 | 0.201 | 0.400 | +0.285 [+0.181, +0.382] | $> 0$, holds |
| pass completion, league | 364 | 0.786 | 0.788 | 0.782 | −0.002 [−0.004, −0.001] | $\approx 0$, holds |
| pass completion, offsets | 364 | −0.753 | 0.646 | −0.874 | −1.399 [−1.505, −1.299] | $< 0$, holds |
| goals, league | 131 | 0.134 | 0.144 | 0.115 | −0.010 [−0.035, +0.014] | $\approx 0$, holds |
| goals, offsets | 131 | −0.088 | 0.144 | 0.103 | −0.232 [−0.275, −0.186] | none |
| *Ligue 1* | | | | | | |
| xT | 435 | 0.670 | 0.663 | 0.669 | +0.007 [−0.005, +0.020] | $\approx 0$, holds |
| VAEP | 435 | 0.177 | 0.186 | 0.159 | −0.009 [−0.040, +0.021] | $\approx 0$, holds |
| VAEP + style | 435 | 0.449 | 0.193 | 0.302 | +0.256 [+0.160, +0.325] | $> 0$, holds |
| pass completion, league | 360 | 0.801 | 0.802 | 0.796 | −0.001 [−0.005, +0.003] | $\approx 0$, holds |
| pass completion, offsets | 360 | −0.768 | 0.702 | −0.850 | −1.470 [−1.576, −1.352] | $< 0$, holds |
| goals, league | 113 | 0.083 | 0.084 | 0.081 | −0.001 [−0.012, +0.006] | $\approx 0$, holds |
| goals, offsets | 113 | −0.329 | 0.077 | −0.051 | −0.406 [−0.495, −0.345] | none |

## S3.8 Diagnostics and practice: further detail

**Diagnosing leakage.** The leakage weight has a perturbation estimate that is exact in the linear model with the hyperparameters held fixed (Supplement S2.8), but for a general pipeline the registered resampling estimate $\hat{\lambda}$, the cross-half sensitivity diagnostic, is a measure of sensitivity, not of the covariance that biases a correlation: it has a floor without leakage (about 0.17 for context-only models in Supplement S2.5, 0.11–0.20 for the league-

level soccer metrics of Section 7) and no sign. It cannot serve on its own as a quantitative scale of leakage, and the weak support for H2 in Section 7 should be read in that light. The covariance leakage diagnostic, which uses the same draws, does separate leakage from no leakage and gives its direction. Neither is a cheap substitute for refitting: with the registered 20 draws they need about 40 fits, computed together, whereas refit per half needs two (a single run of the diagnostic in the Premier League with the frequency-weighted bootstrap took about 2 minutes for xT and about 40 and 60 minutes for VAEP and VAEP + style). The value of the covariance diagnostic is explanatory: it decomposes the fit-once between-half covariance and shows how much of a fit-once reliability is due to leakage, and in which direction. We recommend reporting its primary output, the estimated covariance increment and its share of the between-half covariance, and treating the reconstructed gap as a rough guide only, since the reconstruction relies on an identity that fails across players under shrinkage and boosting, because of the scale term and because the conditional terms differ (Sections S2.6 and S1.10). The diagnostic has been checked in simulation and applied to the three soccer metrics of the first registration as an exploratory analysis (Section S3.6); it was not part of the registered analyses. There it identified whether leakage was present and its sign, and its size for the metric with substantial leakage: the reconstructed gaps were $+0.001$, $+0.004$ and $+0.294$ for xT, VAEP and VAEP + style against actual gaps of $+0.004$, $+0.049$ and $+0.273$, so that for VAEP + style it implied a refit-per-half reliability of 0.18 where refitting gives 0.20; for VAEP it was too small, but that gap cannot be distinguished from zero across random splits. Its estimated share of the fit-once between-half covariance that comes from shared estimation error was 0.001, 0.012 and 0.525. It is an optional, explanatory check for the presence and direction of leakage, not a step of the recommended procedure and not a correction: the reliability itself is obtained, at lower cost, by refitting per half. When the question is simply whether a published split-half correlation is inflated, the answer is to refit per half.

**Intervals.** Resampling with refitting captures the model-estimation variance that the fixed-model bootstrap omits, and its standard errors were far more consistent with the half-season variation wherever the fixed-model ones were not; but it is not valid by default, and the case studies give three ways in which refitting can go wrong. First, data-dependent tuning must be implemented correctly in each resample. In our registered VAEP runs the early-stopping validation set drawn from a bootstrap sample contained copies of training rows, so the bootstrap fits did not stop early and the standard errors were large (deviation 8); under the frequency-weighted bootstrap the Premier League VAEP metrics give 0.980 and 0.863, values that an eight-draw comparison with the duplicated-games bootstrap is consistent with but does not validate player by player. Fixing the numbers of boosting iterations had moved the value from 0.68 to 1.02 by avoiding the error (exploratory; Section S3.6). In the replication the refit standard errors of the league-level VAEP remain large under the frequency-weighted bootstrap (0.720) and under half-sampling, which the error does not affect and on which the registered decision rests (0.654; 0.675 with fixed iterations), for reasons not yet found (Supplement S5). Whether the tuning is re-selected in each resample or held fixed also changes the target: if the object of inference is the output of the complete pipeline, the variability of the tuning step belongs to it, and fixing the tuning changes the target towards the uncertainty given the selected hyperparameters, although freezing a data-chosen hyperparameter does not by itself give valid inference conditional on the selection; choosing them on the full season, moreover, lets the two halves share a data-driven choice. That shared choice is a single league-level quantity, with leakage of order $1/P$, and in a post-hoc check it moved the refit-per-half split-half by about 0.02 in either direction (0.201 to 0.184 for VAEP in the Premier League, 0.333 to 0.349 in the replication), the size of the variation from the randomness of the gradient-boosting fit. The runs with fixed iterations reported above are analyses with fixed tuning. How the tuning is treated should be stated; in simulation, holding the tuning fixed came closest to nominal coverage, but the design could not tell the two targets apart, and freezing a data-chosen hyperparameter does

not by itself give valid inference conditional on the selection (Supplement S2.7). Second, a hyperparameter estimated from the data, such as the between-player variance behind player offsets, is distorted by the bootstrap itself: duplicated games inflate its moment estimate by about $\overline{1/I}$ (Proposition S4), for which the registered prediction of the replication held with ratios of 0.82 to 1.06 (C5, Section S5), and for shooter offsets in soccer the refit bootstrap standard errors were far too small ($\mathrm{Var}(z)$ of 4.67), returning to 1.03 under half-sampling (Section S3.6). This is a specific mechanism, not a general verdict on the bootstrap: the inflated prior variance does not by itself show that the variance of the final metric is estimated worse, and in the replication the refit bootstrap was closer to $\mathrm{Var}(z) = 1$ than half-sampling for both offset metrics (0.711 against 0.165 and 1.062 against 0.216). Holding the prior variance at its half-season estimate in every bootstrap draw removes this mechanism and brings $\mathrm{Var}(z)$ to about one in simulation, but on real data it brought $\mathrm{Var}(z)$ close to one for one of four metrics only: the low-information xG shooter offsets (4.67 to 1.22), whereas the intervals of the high-information pass-completion offsets became wider still (0.54 to 0.46 in the Premier League, 0.711 to 0.510 and 1.062 to 0.670 in the replication), so their large standard errors have another cause, not yet identified (exploratory; Supplement S3.14). Third, half-sampling fits on a quarter of the season, so that a shrinkage whose strength depends on the sample size is stronger in every draw; Proposition S5 predicts that this makes value-type standard errors too small and above-expected ones too large, as observed for EPVA (1.29), for passer offsets in soccer (0.15) and in the replication (0.165 and 0.216, C5). Part of the difference between the schemes has nothing to do with refitting: for per-90 and per-action ratios, half-sampling gave larger standard errors than the bootstrap even with the model held fixed (fixed-model $\mathrm{Var}(z)$ 0.73 to 0.80 times the bootstrap value in all eleven comparable cases), so the difference between the schemes is not entirely due to refitting. Finite-sample effects in ratio statistics are a possible explanation: half-samples of about $m/2$ of a player's $m$ games inflate the second-order term of a ratio; for a statistic linear in the game sums the two schemes agree (ratio 0.999; the per-90 count of actions,

without any model, gives 0.79; exploratory, `reports/zdiag/hs_vs_boot.md`, configuration hash `7d4a8ae785`). These comparisons do not establish that half-sampling is conservative in general, since the bootstrap is not guaranteed to be calibrated here; the difference may contribute to the replication's refit value of 0.654 for M6a, but has not been separated or tested there. Both resampling schemes can therefore fail when the pipeline shrinks or estimates hyperparameters from the data, in directions that the propositions anticipate but by amounts they do not, and the scheme has to be checked for each metric. The practical rule is to run the half-versus-half $z$ test on refit-per-half metrics, with each resampling scheme that is under consideration, and never on fit-once metrics with fixed-model standard errors, where the two errors can cancel and make the check pass (Proposition 2; for EPVA $\mathrm{Var}(z) = 0.98$, Section S3.6, and 0.83 to 0.95 for the seven replication metrics tested, including passer offsets with 0.85, Section S5). Fixed-model standard errors should not be the default even where $\mathrm{Var}(z)$ happens to be close to one: whether they are too small or too large is set by the sign of leakage for metrics with a player component (Table 1) and by the effective dimension of the model for league-level metrics, and for passer offsets in soccer the fixed-model standard errors were about five times larger than the half-season variation implies ($\mathrm{Var}(z)$ of 0.035).

**Reporting.** The estimand should be stated: instrument reliability (a model fitted elsewhere), pipeline reliability (the model refitted on the data at hand), or skill reliability (a simulation quantity). Split-half correlations should come with the sample sizes behind them, since inclusion thresholds move them substantially (xT from 0.63 to 0.83 in Section S3.6), and the number of games needed to reach a target reliability should be read from refit-per-half curves and not extrapolated beyond the range of the data. Extrapolating a fit-once split-half by Spearman–Brown, the usual route to a “stabilization point”, overstated the reliability actually reached at twice the sample by 0.37 for VAEP + style and 0.14 for EPVA (Section S3.6); stabilization points obtained in this way are too optimistic for metrics with

player components. Analyses that were planned before the data were seen should be distinguished from those that were not.

## S3.9 Discussion: further detail

**Beyond sports.** Teacher value-added (Chetty et al., 2014), observed-to-expected ratios of healthcare providers and person parameters in psychometric models share this structure; we make no claim about practice there.

**Consequences of negative leakage.** Negative leakage is the less familiar side and, in our data, the more severe. A metric whose reliability is about 0.7 can appear to have a strongly negative one; in the replication, the share of the top 20 passers of one half that are also in the top 20 of the other was 0.00 under fit-once against 0.55 under refit per half (exploratory). The same metrics have fixed-model standard errors far larger than the half-season variation implies ($\mathrm{Var}(z)$ of 0.048 for passer offsets in the replication and 0.035 in the Premier League), so an analyst would conclude that the players’ values do not repeat, when refitting shows that they do. Both errors misdescribe the repeatability of the pipeline in the same direction. Whether the refitted metric carries useful information about ability is a separate question that a reliability analysis does not answer: scaling a metric’s signal and noise by the same factor leaves its correlation unchanged, so an above-expected metric whose values are nearly zero can still have a high split-half correlation. In soccer the refitted metric with passer offsets (completions above the passer-adjusted expectation per 100 passes) spreads across players by only about a sixth to a third as much as the league-level version (between-player standard deviations 0.81–0.86 against 5.36–5.60 completions per 100 passes in the Premier League, 1.14–1.18 against 4.60–4.94 and 1.24–1.30 against 3.43–3.64 in the replication), so “repeatable” does not mean “large”; the basketball shot metric with shooter offsets is only about 10% less dispersed than its league version. Fit-once does not simply compress signal and noise: its metric is more dispersed than the refitted one (1.53–1.56 in

the Premier League) and negatively correlated between halves, because it places one half's noise, with the opposite sign, in the other.

**Limitations.** The half-versus-half $z$ statistic diagnoses the consistency of standard errors of half-season differences; it is not a measure of coverage, and it cannot reliably detect a model error common to all players (Section 3.5); we estimated that common component directly and found it small (0.2 to 1.7%), and direct coverage has been checked only in simulations. The intervals and the $z$ test treat players as independent, although teammates share games and are not; resampling teams instead of players gives split-half intervals 0.84 to 1.66 times as wide as those assuming independence, but every gap larger than 0.05 in absolute value keeps its sign in all team-cluster draws (Supplement S3.14). The basketball possession-value model is a reconstruction simplified so that it can be refitted many times, not a reproduction of the original model (Supplement S3.10). Each dataset covers a single season, and the basketball data cover only part of one. The cross-half sensitivity diagnostic $\hat{\lambda}$, registered as an estimate of the leakage weight, measures a sensitivity, not the magnitude of leakage; it has a floor without leakage and carries no sign, and the registered dose–response hypothesis H2 is supported only weakly (five metrics, Spearman correlation 0.5). Gradient-boosting fits depend on the order of the rows through their internal validation split, which moves split-half correlations by up to 0.04 (Supplement S5.3); the decisions rest on the registered runs. The registered VAEP analyses contained two implementation errors; the corrected run is reported as the primary VAEP result, with the registered values beside it; H1a is decided the same way under both, and H2 and H3 on the registered values (deviations 7 and 8, Supplement S4). Propositions S5 and S4 are first-order results under stated assumptions (Supplement S1.11), supported by the replication, and in the first-order theory of Section 4.4 the moments across players contain the scale term, and the conditional terms differ when the estimation variance is not proportional to $1/n$ (Section S2.6); for adaptive trees and early stopping asymptotic linearity is an assumption.

## S3.10 The possession-value model: specification and validation

This section documents the possession-value model behind EPVA. It is a model-validation section and involves no registered hypothesis. The argument of the paper does not require this model to be the best available predictor of possession outcomes; it requires a real pipeline with player components that has to be refitted. The limitations listed at the end bear on EPVA as an evaluation of players, which is the subject of a companion paper.

### S3.10.1 Model

The model keeps the multiresolution structure of Cervone et al. (2016): a coarsened Markov chain yields expected points, and frame-level information enters through macro-transition hazards. Table S18 lists the differences.

Table S18: The possession-value model compared with Cervone et al. (2016).

| Aspect | Cervone et al. (2016) | This paper |
| --- | --- | --- |
| Data | Private SportVU, 2013–14 | Public SportVU, 2015–16, 631 games |
| Fouls and free throws | Possessions with fouls excluded | Included: shooting fouls, and-ones, bonus free throws, fouls in the rebound phase; free-throw states with player free-throw percentages |
| Macro-transition hazards (M2) | Bayesian hierarchical model fitted with R-INLA | Discrete-time Poisson competing-risk GLM, ridge-penalized IRLS, empirical-Bayes player multipliers; one M2 fit about 5 minutes (290 s) on a CPU |
| Shot clock | Not used | 8 shot-clock bins in the coarse state; time-inhomogeneous value function |
| Micro-movement (M1) | Player-level parametric model, Monte Carlo | League-level micro-transition rates between coarse states; frame hazards held until the end of the touch; closed form |
| Ball-handler identity | In M2 and M3 | Part of the coarse state (player $\times$ region $\times$ defended $\times$ shot clock) |
| Shot value | Make model | Chain: state make probability with an empirical-Bayes player logit offset (a frozen external make model is used only in a frame-level variant, not in EPVA) |
| Intervals | Not reported | Refit bootstrap and half-sampling (this paper) |

**States.** A ball-handling state is $(p, s, b)$. $p$ is the handler: players with at least 3 tracked handling frames per game in the training games have their own rows, all others share a generic row. $s$ is one of 18 coarse states: the 7 regions of the original model (behind the backboard, restricted area, rest of the paint, inside the arc, corner three, above-the-break three, other) crossed with whether the nearest defender is within 5 ft (entered at 4.5 ft and left at 5.5 ft to avoid flicker), plus “just arrived” states ($< 0.6$ s) in the restricted area and the paint. $b$ is one of 8 shot-clock bins (boundaries 2, 4, 6, 8, 12, 16 and 20 s). Transitional states cover passes, receptions, rebounds, free throws and inbounds, and terminal states made twos and threes, defensive rebounds, turnovers and the end of a period. A full-season fit has about 157,000 states and 4.3 million transitions.

**Macro-transitions (M2).** Five kinds: shot, pass, turnover, shooting foul and non-shooting foul, as a discrete-time ($\varepsilon = 0.2$ s) Poisson competing-risk model with covariates: whether the handler is defended, $\log(1 + d)$ of the nearest-defender distance, whether the handler has dribbled, touch duration and distance moved in the previous second (each with a missing indicator), shot-clock steps ($< 4$, 8, 12, 16 and 20 s), a final-two-minutes indicator, entry type (offensive rebound, inbound, continuation) and region (6 indicators). The shot clock enters as steps, not as a spline, and the spatial basis functions, teammate distance ranks and receiver openness of the original model are not used. Player multipliers are shrunk by empirical Bayes separately for each kind, with the strength $\kappa$ estimated from the data (on the training games: shot 8.9, pass 9.7, turnover 17.4, shooting foul 5.6, non-shooting foul 9.5). Macro-transition rates enter the chain as Rao–Blackwellized expected counts (Cervone et al., 2016, their eq. 11).

**Other parts of the chain.** League-level, counted on the training games: micro-transition rates between coarse states, pass outcomes and reception states, state make probabilities, offensive-rebound and putback probabilities, and-one rates, numbers of free throws and the distribution of starting states. Player-specific: the M2 multipliers; make-probability logit

offsets (empirical Bayes with 150 pseudo-shots); free-throw percentages (30 pseudo-attempts, shrunk to the league mean); and distributions of pass receivers and of the handler after offensive rebounds and inbounds (10 pseudo-counts).

**Value and EPVA.** Two chains, according to whether the defense is in the bonus, are solved by fixed-point iteration on sparse matrices in about 5 s. EPVA is defined in Section 7.1. Frame-level information is carried only until the end of the current touch; after that the coarse state takes over. The original model carries it along simulated paths with M1; we do not, so that the pipeline can be refitted repeatedly on a CPU.

**What is re-estimated, and computation.** Every fit in the reliability analyses calls the whole pipeline on the prescribed games and re-estimates M2 with its covariate standardization, player multipliers and $\kappa$; all counts of the chain; state make probabilities and player offsets; free-throw constants and player free-throw percentages; the set of players with their own rows; and the replacement-player chain values. Fixed in advance are the state definitions, the pseudo-counts (150, 30, 10), the M2 covariates and ridge penalty, the 3-frames-per-game threshold, the modeling scope and the event detection of the data pipeline. One full fit on all 631 games takes about 455 s on a CPU (frame scan 154 s, M2 290 s, the two chains 11 s), first-order replacement values 9 s, and full-season EPVA about 3 minutes, with peak memory of about 2–4 GB. A rerun with the current code reproduced the validation results below to all reported digits.

### S3.10.2 Validation on held-out games

The test set is the last 126 games in date order; the model is trained on the first 505. Calibration uses the 628,706 test frames in each possession's first live window before its first shot, with the possession's points as the target.

Table S19: Out-of-sample multinomial negative log-likelihood of M2 per 0.2 s frame (five macro-transition kinds or no event), nested layers; 689,344 test frames. Only the structure is comparable with Table 1 of Cervone et al. (2016), which used private 2013–14 data and a random 10% hold-out of games; the values are not.

| Layer | NLL per frame | change |
| --- | ---: | ---: |
| L0 constant | 0.3266 | |
| L1 + covariates | 0.3107 | −4.86% |
| L2 + regions | 0.2979 | −4.13% |
| L3 + player (empirical Bayes) | 0.2947 | −1.06% |

Table S20: Possession accounting on 15,197 test possessions: actual counts per possession and the counts implied by the chain from each possession's first usable state.

| Per possession | actual | player chain | league chain | player chain vs actual |
| --- | ---: | ---: | ---: | ---: |
| points | 1.026 | 1.032 | 1.028 | +0.6% |
| field-goal attempts | 0.881 | 0.878 | 0.876 | −0.4% |
| free-throw attempts | 0.198 | 0.216 | 0.216 | +9.1% |
| offensive rebounds | 0.132 | 0.129 | 0.129 | −2.3% |
| turnovers | 0.153 | 0.153 | 0.155 | 0.0% |

**Calibration.** The frame-level value has mean 1.021 against 1.019 points; by deciles it runs from 0.940 against 0.942 to 1.107 against 1.151, with a calibration slope of 1.32, that is, it is under-dispersed (high values too low, low values too high); its correlation with points is 0.056 and its mean squared error 1.2789 against 1.2827 for a constant. The player-chain value used by EPVA has slope 1.24 and correlation 0.049. At the start of possessions the value is 1.028 against 1.026 points (SE 0.009). Across the 30 teams the correlation between mean value and points is 0.41; the standard deviation of team means is 0.019 for the model and 0.066 for points, of which sampling error accounts for about 0.051, leaving a team signal of about 0.042, of which the model accounts for a little under half; the residual team signal is 0.032 (Figure S13). By region (Table S21) the cells with many frames are within $\pm 0.02$; the largest gaps are open restricted-area frames (1.371 against 1.578, 313 frames) and defended corner threes (1.021 against 0.883, 2,771 frames).

**Martingale diagnostic.** $V_{t+h}$ is the value at the first frame at or after $t + h$ in the same possession, or the possession's points if it has ended; a martingale has drift 0 and slope 1

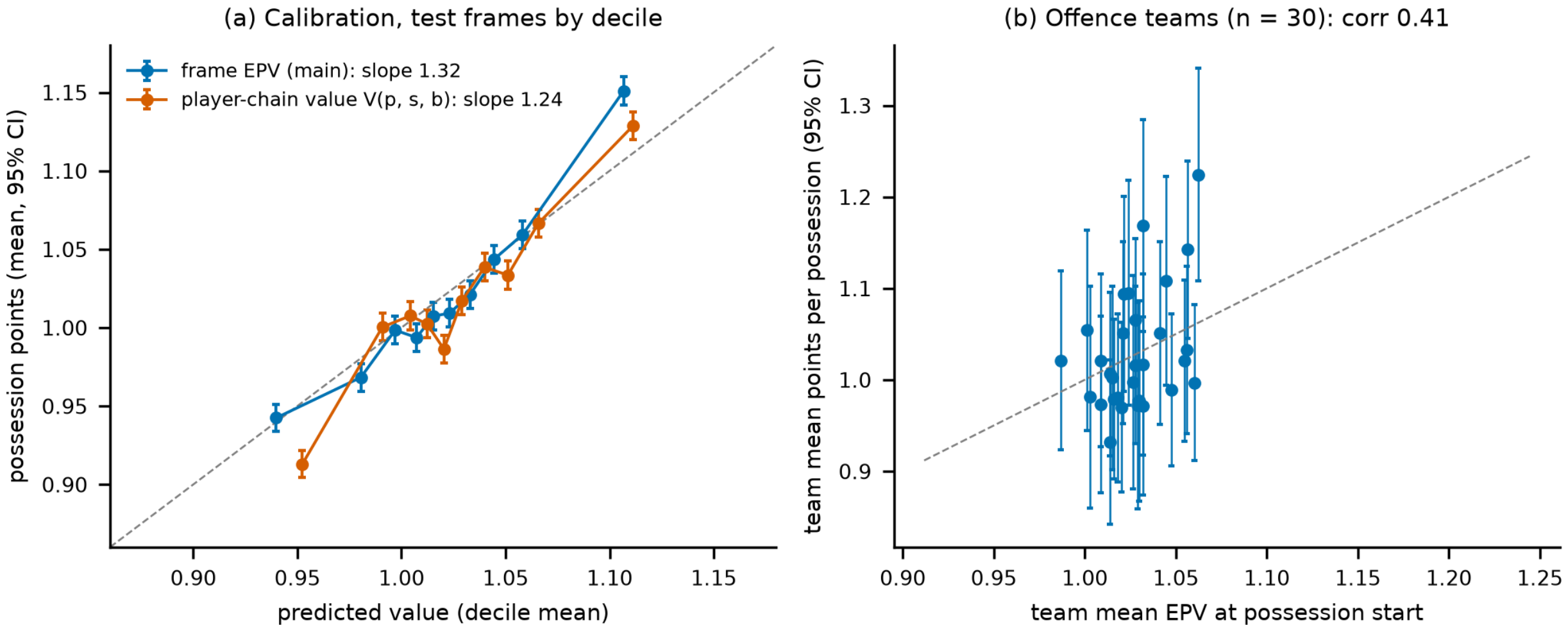


Figure S13: Calibration of the possession-value model on held-out games: (a) by deciles of the frame-level value; (b) the 30 teams at the start of possessions. Source: `reports/paper/supp_fig_e2_calibration`.

Table S21: Calibration by region and defender status, test calibration frames sorted by count. Frames within a possession are correlated, so the counts overstate the information in small cells.

| Region | defender | frames | mean value | mean points | points − value |
|---|---|---:|---:|---:|---:|
| other | open | 259,615 | 1.025 | 1.017 | −0.008 |
| inside the arc | defended | 124,783 | 0.988 | 0.995 | 0.007 |
| above-the-break three | open | 58,822 | 1.046 | 1.042 | −0.003 |
| inside the arc | open | 53,723 | 1.016 | 1.034 | 0.018 |
| other | defended | 52,172 | 1.011 | 0.999 | −0.012 |
| above-the-break three | defended | 33,198 | 1.018 | 1.011 | −0.007 |
| paint | defended | 22,893 | 1.047 | 1.080 | 0.033 |
| corner three | open | 7,847 | 1.116 | 1.125 | 0.009 |
| behind the backboard | defended | 4,815 | 0.984 | 0.925 | −0.059 |
| restricted area | defended | 4,349 | 1.208 | 1.207 | −0.001 |
| corner three | defended | 2,771 | 1.021 | 0.883 | −0.138 |
| paint | open | 2,360 | 1.110 | 1.186 | 0.075 |
| behind the backboard | open | 1,045 | 1.012 | 1.081 | 0.070 |
| restricted area | open | 313 | 1.371 | 1.578 | 0.208 |

(Table S22). The drift at 1 s is statistically different from 0 but about 0.3% of a point; the slopes above 1 match the under-dispersion. The value function is internally consistent and computable; the diagnostic does not imply that its paths are smooth.

Table S22: Martingale diagnostic on 628,706 test calibration frames; standard errors clustered by possession.

| Value | $h$ | drift | SE | slope | share ended |
|---|---|---|---|---|---|
| frame-level value | 1 s | 0.0034 | 0.0010 | 1.03 | 0.10 |
| | 3 s | 0.0028 | 0.0027 | 1.07 | 0.28 |
| | 5 s | 0.0037 | 0.0045 | 1.10 | 0.46 |
| player-chain value | 1 s | 0.0022 | 0.0010 | 1.08 | 0.10 |
| | 3 s | 0.0023 | 0.0027 | 1.13 | 0.28 |
| | 5 s | 0.0019 | 0.0045 | 1.18 | 0.46 |

### S3.10.3 Half-season models

Refit per half uses models fitted on half a season. If those models were much worse, the lower refit reliability could reflect model quality rather than shared estimation error. Table S23 refits the model on each game-parity half of the training games (253 and 252 games; each half of the reliability analysis has 316) and evaluates it on the same test games.

Table S23: Models fitted on all training games and on each game-parity half of them, evaluated on the same 126 test games.

| Quantity | all (505) | half 0 (253) | half 1 (252) |
|---|---|---|---|
| NLL, layer L3 | 0.2947 | 0.2949 | 0.2949 |
| frame-level value: calibration slope | 1.32 | 1.28 | 1.34 |
| frame-level value: correlation with points | 0.056 | 0.055 | 0.053 |
| possession-start value (actual 1.026) | 1.029 | 1.027 | 1.028 |
| points per possession, chain | 1.032 | 1.030 | 1.032 |
| martingale slope, 5 s | 1.10 | 1.04 | 1.15 |
| players with own rows | 337 | 335 | 341 |
| SD of player make offsets (logit) | 0.093 | 0.079 | 0.081 |
| SD of player free-throw percentages | 0.070 | 0.061 | 0.061 |
| team mean value: correlation with team points | 0.41 | 0.31 | 0.33 |

The half-season models predict and calibrate almost as well as the full model (the NLL differs by 0.0002, and the calibration slopes of the two half models differ more from each other than from the full model), but similar overall predictive quality cannot exclude changes in the player-level estimates. Player differences are compressed by about 14% (the spreads of make offsets and free-throw percentages), and team-level discrimination falls (0.41 to 0.31–0.33): with fixed pseudo-counts, each player's estimates are pulled further toward the league when the data are halved. The lower refit-per-half reliability of EPVA may therefore come in

part from estimation on less data, not only from the absence of leakage: the conditional bias of the pipeline changes with the sample size and adds the scale term of Supplement S1.10 to the fit-once minus refit discrepancy. This is also consistent with the slightly narrow refit half-sampling intervals of EPVA (Section 7.4).

#### S3.10.4 Limitations

These are limitations of the model as a predictor of possession outcomes.

1. Under-dispersion: calibration slopes 1.32 (frame-level value) and 1.24 (player-chain value); the top decile is under-predicted (1.107 against 1.151), most of all open restricted-area frames (1.371 against 1.578).

2. About half of the team differences are captured: team standard deviation 0.019 against a team signal of about 0.042 after sampling error; there are no defensive effects, and micro-transitions and pass destinations are league-level.

3. Free throws are over-predicted by 9%: the chain produces more foul events per possession than are labeled; the labeled fouls agree with the recorded free throws, so the excess comes from the chain's dynamics.

4. The Markov approximation keeps possessions near the basket for too long (about 20% more time there on the training games than observed), whereas drives in the data end quickly in a shot; the “just arrived” states did not visibly help.

5. Frame information is carried only to the end of the current touch, so the frame-level value discriminates little (correlation 0.056 with points).

6. The shot clock enters M2 as steps rather than a smooth function.

7. The martingale drift at 1 s is small (+0.0034, SE 0.0010) but not zero.

8. The data cover only the first part of one season (631 games, 27 October 2015 to 23 January 2016), and the test set is the last 126 games in time.

None of these affects the argument of the paper, which needs a real, refitted pipeline with player components rather than the best possible possession model. Limitations 1 and 2 do affect what EPVA means as an evaluation of players, which belongs to the companion paper.

## S3.11 Soccer above-expected metrics: full results

Design: Section S3.5; fixed before computing (exploratory, not registered). The half-versus-half $z$ test used 200 draws per half and kind with the match bootstrap; the half-sampling version (half of each half's matches without replacement, with a finite-population factor) was added afterwards as a diagnostic.

Table S24: Soccer above-expected metrics: $\mathrm{Var}(z)$ of the half-versus-half $z$ test on refit-per-half metrics, with 95% $\chi^2$ intervals and, in parentheses, the share of players with $|z| < 1.96$.

| Metric, standard errors | match bootstrap | half-sampling (diagnostic) |
| --- | --- | --- |
| xPass, league, refit | 0.845 [0.731, 0.987] (0.95) | 0.665 [0.575, 0.777] (0.98) |
| xPass, league, fixed-model | 0.862 [0.746, 1.007] (0.95) | 0.684 [0.592, 0.799] (0.97) |
| xPass, passer offsets, refit | 0.536 [0.464, 0.626] (0.99) | 0.151 [0.131, 0.176] (1.00) |
| xPass, passer offsets, fixed-model | 0.035 [0.031, 0.041] (1.00) | 0.026 [0.022, 0.030] (1.00) |
| xG, league, refit | 1.273 [1.021, 1.631] (0.93) | 0.986 [0.791, 1.263] (0.94) |
| xG, league, fixed-model | 1.273 [1.021, 1.631] (0.91) | 0.989 [0.794, 1.268] (0.94) |
| xG, shooter offsets, refit | 4.671 [3.747, 5.986] (0.65) | 1.029 [0.825, 1.318] (0.94) |
| xG, shooter offsets, fixed-model | 1.243 [0.997, 1.593] (0.92) | 0.975 [0.782, 1.250] (0.95) |

The between-player variance of the offsets is estimated by moments. In a post-hoc check with 50 draws per half and scheme: for xG it is at its lower bound in both half-season fits ($-0.054$ before truncation), with $\overline{1/I} = 0.832$ and 0.914; the bootstrap gives means of 0.714 and 0.723 (ranges 0.22–2.05 and 0.29–1.72), increases of 0.92 and 0.85 times $\overline{1/I}$, and half-sampling 0.038 and 0.051 (ranges 0–0.28 and 0–0.32). For xPass the half-season estimates are 0.144 and 0.164, with $\overline{1/I} = 0.027$; the bootstrap gives 0.187 and 0.191 (1.60 and 1.00 times $\overline{1/I}$) and half-sampling 0.143 and 0.142. This check replaces an earlier five-draw check without a fixed seed whose results were not saved. Reliability curves (fit-once / refit per half at 25, 50, 75 and 100% of each half's matches): xPass, league model 0.554/0.551, 0.766/0.766, 0.826/0.826, 0.865/0.866; xPass, passer offsets $-0.488$/0.390, $-0.660$/0.605, $-0.689$/0.707,

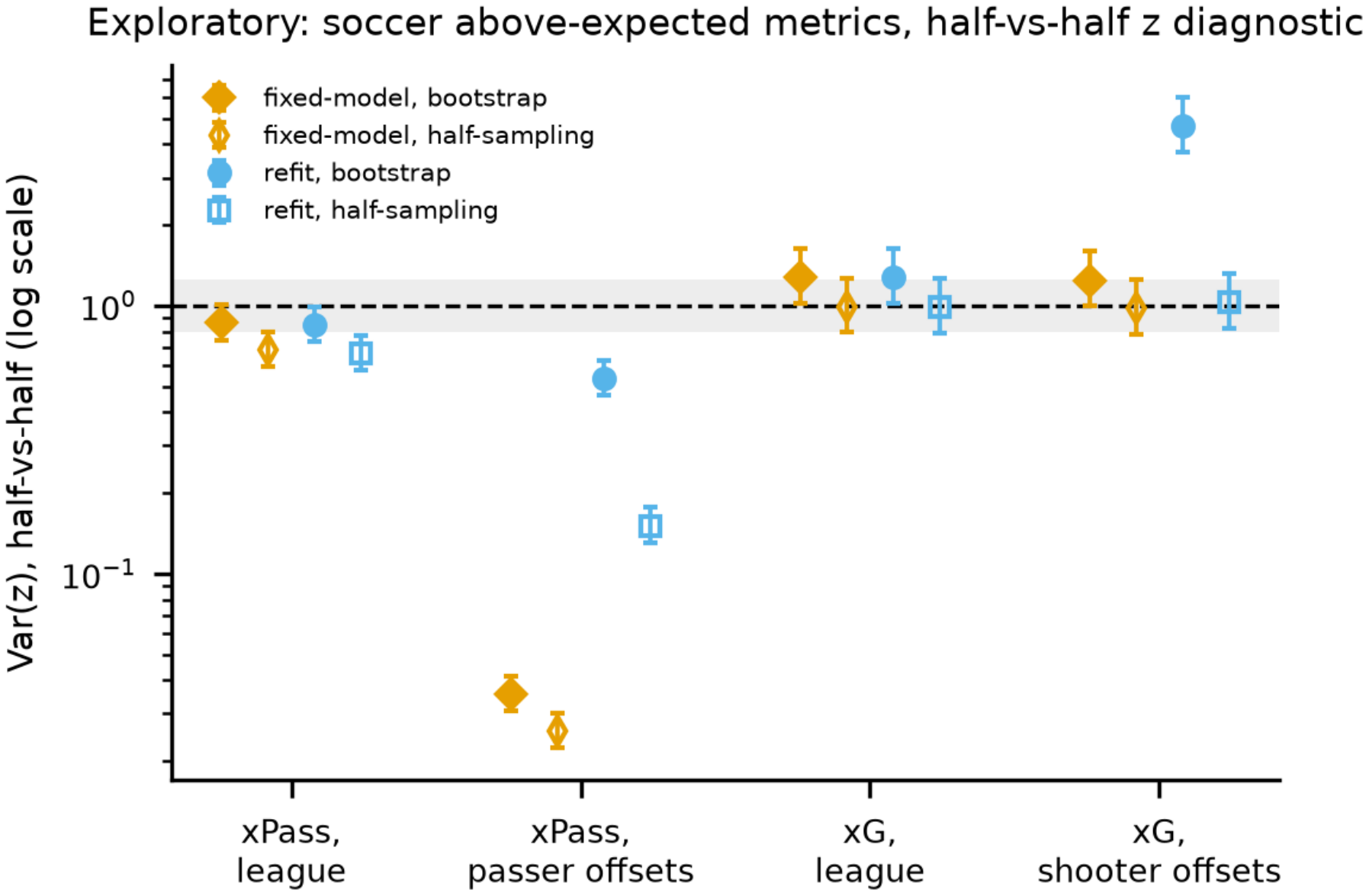


Figure S14: Soccer above-expected metrics: $\mathrm{Var}(z)$ under the match bootstrap (filled) and half-sampling (open), logarithmic scale; bars: 95% $\chi^2$ intervals; shaded band: the registered range. Source: `reports/paper/fig_soccer_ae_var_z`.

$-0.740/0.716$; xG, league model $0.084/0.086$, $-0.157/-0.155$, $-0.013/-0.002$, $-0.111/-0.104$; xG, shooter offsets $-0.103/-0.104$, $-0.187/-0.177$, $-0.280/-0.273$, $-0.153/-0.104$.

## S3.12 Spearman–Brown extrapolation within the range of the data

Design (fixed before computing): nested subsets of the reliability curves; players included at every size under both estimators; the split-half at a smaller size extrapolated by Spearman–Brown to 100% of each half's games and compared with the refit-per-half value observed there; 95% intervals from a paired player bootstrap (2,000 draws). Positive differences mean that the extrapolation is too low.

Table S25: Observed refit-per-half split-half at 100% minus the Spearman–Brown prediction from 50% or 25% of the games, extrapolating from refit per half or from fit-once; $n$ = players common to all sizes. Rows for VAEP and VAEP + style use the corrected VAEP features (deviation 7, Supplement S4).

| | | from 50% | | from 25% | |
|---|---|---|---|---|---|
| Metric | $n$ | refit per half | fit-once | refit per half | fit-once |
| xT | 326 | +0.005 [−0.08, 0.09] | −0.002 [−0.08, 0.08] | −0.007 [−0.11, 0.10] | −0.027 [−0.13, 0.08] |
| VAEP | 313 | −0.034 [−0.16, 0.16] | −0.041 [−0.17, 0.18] | −0.080 [−0.31, 0.33] | −0.020 [−0.28, 0.48] |
| VAEP + style | 315 | −0.029 [−0.19, 0.16] | −0.372 [−0.49, −0.25] | −0.055 [−0.25, 0.21] | −0.308 [−0.49, −0.09] |
| shots, league | 187 | −0.046 [−0.18, 0.13] | −0.047 [−0.18, 0.13] | −0.107 [−0.32, 0.23] | −0.102 [−0.31, 0.24] |
| shots, offsets | 195 | +0.206 [0.02, 0.47] | +0.379 [0.16, 0.71] | +0.400 [0.02, 1.28] | +0.691 [0.17, 2.27] |
| EPVA | 244 | +0.094 [−0.04, 0.26] | −0.140 [−0.25, −0.02] | −0.028 [−0.21, 0.26] | −0.181 [−0.33, 0.01] |

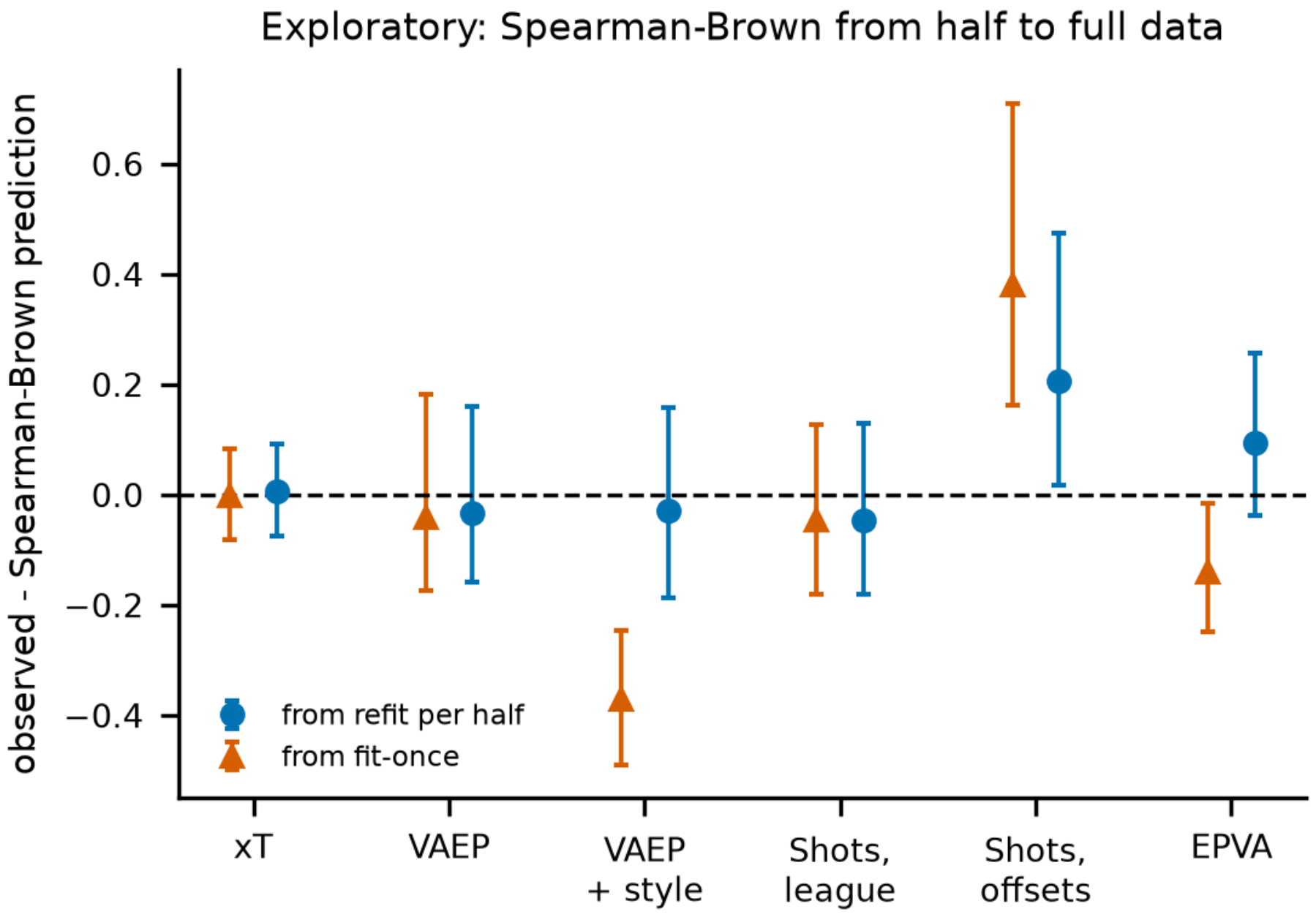


Figure S15: Spearman–Brown extrapolation from 50% to 100% of each half's games, from refit per half and from fit-once, against the observed refit-per-half value; bars: paired player-bootstrap 95% intervals. VAEP and VAEP + style: corrected features (deviation 7). Source: `reports/paper/fig_sb_check`.

## S3.13 Further exploratory results

This subsection collects the tables and figures of the exploratory analyses of Section S3.6; all were done after the registered analyses, with the timing and foreknowledge stated there.

Table S26: Placebo pseudo-players (true split-half 0 by construction): mean (SD) over scramblings, 20 per metric and 10 for EPVA. Rows for VAEP and VAEP + style use the corrected VAEP features (deviation 7, Supplement S4).

| Metric | fit-once | refit per half |
|---|---|---|
| xT | 0.001 (0.046) | 0.002 (0.044) |
| VAEP | −0.006 (0.039) | −0.009 (0.036) |
| VAEP + style | 0.348 (0.067) | 0.005 (0.054) |
| xPass, league model | −0.020 (0.053) | −0.020 (0.053) |
| xPass, passer offsets | −0.462 (0.040) | 0.005 (0.050) |
| xG, league model | −0.017 (0.082) | −0.019 (0.082) |
| xG, shooter offsets | −0.093 (0.086) | 0.016 (0.101) |
| shots, league model | 0.023 (0.052) | 0.023 (0.052) |
| shots, shooter offsets | 0.000 (0.080) | 0.017 (0.082) |
| EPVA | 0.435 (0.035) | 0.024 (0.051) |

Table S27: Consequences for rankings (one game-parity split, players of the registered analysis, aggregate figures only): top-20 retention between halves (chance in parentheses), top-10% retention, and the share of the top fifth in one half that falls to the bottom half of the other (mean of both directions; chance 0.5). Fit-once / refit per half. Rows for VAEP and VAEP + style use the corrected VAEP features (deviation 7, Supplement S4).

| Metric | $n$ | top 20 | top 10% | top fifth to bottom half |
|---|---|---|---|---|
| xT | 408 | 10 / 9 | 22/41 / 22/41 | 0.07 / 0.09 |
| VAEP | 408 | 3 / 2 | 10/41 / 11/41 | 0.34 / 0.35 |
| VAEP + style | 408 | 6 / 3 (1.0) | 19/41 / 10/41 | 0.24 / 0.36 |
| shots, league model | 250 | 4 / 4 | 6/25 / 6/25 | 0.36 / 0.35 |
| shots, shooter offsets | 250 | 1 / 3 (1.6) | 4/25 / 7/25 | 0.44 / 0.32 |
| EPVA | 305 | 13 / 5 (1.3) | 17/31 / 12/31 | 0.11 / 0.26 |

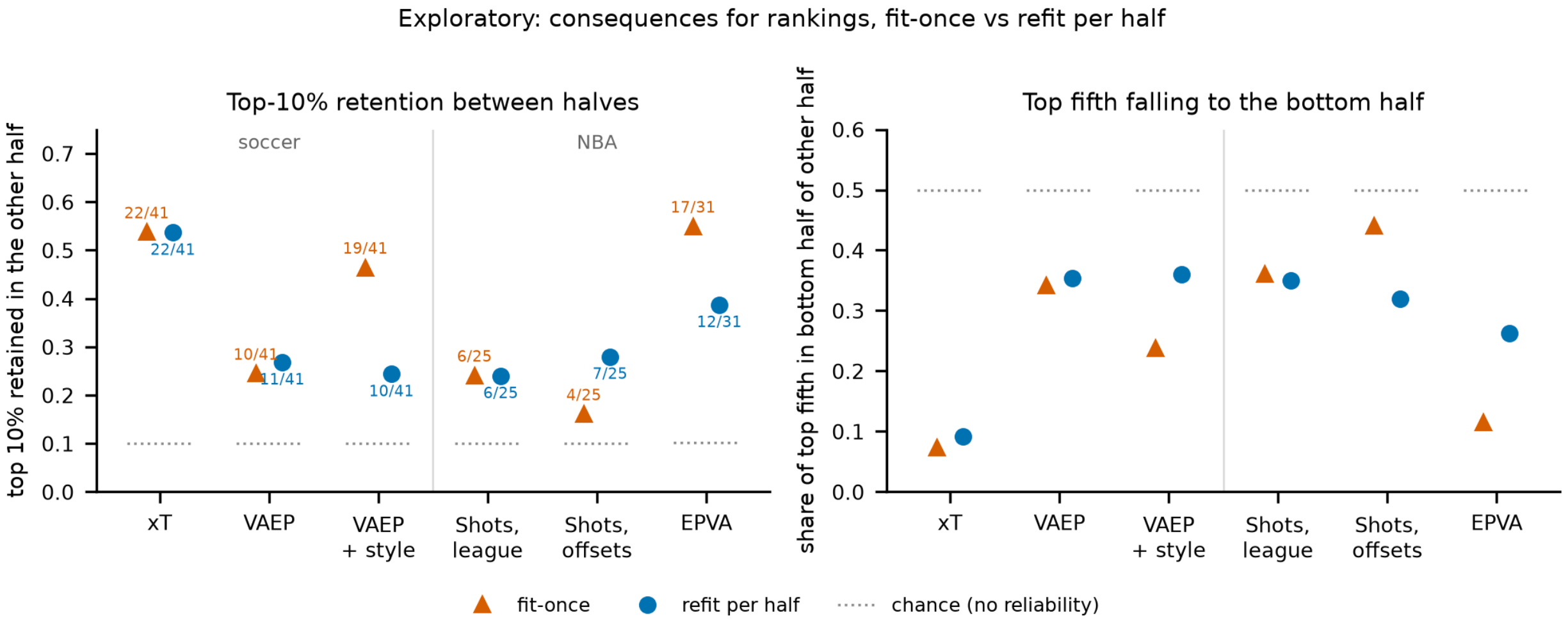


Figure S16: Consequences for rankings: top-10% retention between halves and the share of the top fifth falling to the bottom half, fit-once against refit per half; dotted lines: chance. Source: `reports/paper/fig_rank_consequences`.

Table S28: Reliability curves of the registered metrics: split-half correlations (Pearson, fit-once / refit per half) on nested subsets of each half's games, inclusion threshold scaled with the fraction, both estimators on the same players. Rows for VAEP and VAEP + style use the corrected VAEP features (deviation 7, Supplement S4); their 100% column is the corrected stage A (the same computation). The soccer above-expected metrics are in Supplement S3.11.

| Metric | 25% | 50% | 75% | 100% |
| --- | --- | --- | --- | --- |
| xT | 0.434 / 0.407 | 0.492 / 0.483 | 0.569 / 0.563 | 0.634 / 0.630 |
| VAEP | 0.129 / 0.147 | 0.172 / 0.137 | 0.245 / 0.211 | 0.251 / 0.201 |
| VAEP + style | 0.234 / 0.084 | 0.529 / 0.164 | 0.522 / 0.312 | 0.475 / 0.202 |
| shots, league model | 0.101 / 0.098 | 0.208 / 0.208 | 0.282 / 0.278 | 0.293 / 0.288 |
| shots, shooter offsets | −0.030 / 0.024 | −0.020 / 0.059 | 0.071 / 0.196 | 0.117 / 0.281 |
| EPVA | 0.337 / 0.229 | 0.435 / 0.240 | 0.563 / 0.372 | 0.696 / 0.486 |

Table S29: The $z$-test trap on the soccer metrics: $\mathrm{Var}(z)$ with 95% $\chi^2$ intervals and the share of players with $|z| < 1.96$, for fit-once half metrics with fixed-model standard errors, next to the two registered combinations; draws, resampling and players as in the registered interval analysis. The counter-example was registered (not as a hypothesis) and computed with an exploratory module on the draws, resampling scheme and players of stage C (Supplement S4), so the table and Figure S12 show the registered VAEP runs. With the corrected VAEP features (deviation 7) the fit-once + fixed-model values are 1.44 [1.26, 1.66] (share 0.934) for VAEP and 1.49 [1.31, 1.72] (share 0.926) for VAEP + style, so the two errors no longer offset for VAEP + style; the corrected refit + fixed-model and refit + refit values are in Table S14.

| Metric | fit-once + fixed-model | refit + fixed-model | refit + refit |
| --- | --- | --- | --- |
| xT | 1.79 [1.57, 2.06] (0.931) | 1.60 | 1.19 |
| VAEP | 1.62 [1.41, 1.86] (0.941) | 1.33 | 0.64 |
| VAEP + style | 1.15 [1.01, 1.33] (0.936) | 3.25 | 0.66 |

Table S30: Exploratory: $\mathrm{Var}(z)$ for VAEP with the corrected features (95% $\chi^2$ intervals), refit and fixed-model standard errors, under the bootstrap with early stopping before and after the repair of deviation 8 (corrected stage C, 200 draws per half), under half-sampling, and under the bootstrap with the numbers of boosting iterations fixed at the full-season early-stopping choices (224 scoring, 124 conceding); 100 draws per half for the last two, paired with the registered draws; 408 players. Earlier values of this check computed with the uncorrected features are withdrawn.

| Procedure | refit | fixed-model |
| --- | --- | --- |
| bootstrap, early stopping, before the repair | 0.678 [0.59, 0.78] | 1.382 [1.21, 1.59] |
| bootstrap, early stopping, weighted | 0.980 [0.86, 1.13] | 1.382 [1.21, 1.59] |
| half-sampling | 0.897 [0.785, 1.034] | 1.105 [0.967, 1.274] |
| bootstrap, fixed iterations | 1.021 [0.894, 1.177] | 1.629 [1.427, 1.879] |

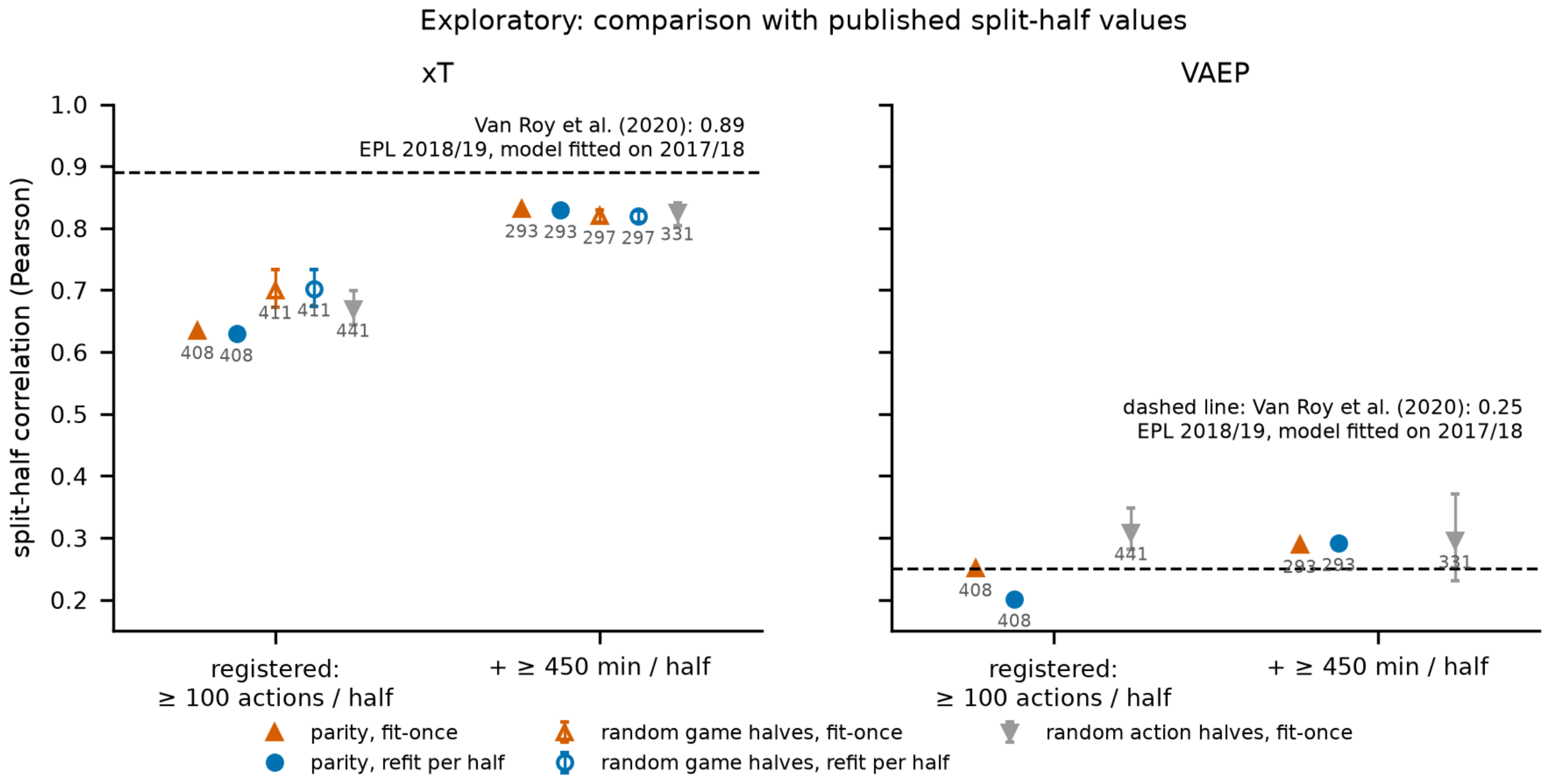


Figure S17: Soccer split-half correlations under the registered inclusion rule and with an additional requirement of at least 450 minutes in each half, for the parity split, random halves of matches (xT only; mean over five seeds; bars: range) and random halves of actions (fit-once); numbers are included players. The VAEP panel uses the corrected VAEP features (deviation 7); all its values lie between 0.20 and 0.31, against 0.38 to 0.53 with the uncorrected features. xT is not affected by deviation 7. Dashed lines: the values of Van Roy et al. (2020), whose models were fitted on the Premier League 2017/18 and scored on 2018/19. Source: `reports/paper/fig_r2_vanroy_check`.

## S3.14 Robustness of the gaps and of the interval diagnostic

All analyses in this section were done after the registered analyses and are exploratory; except for the remedy for the bootstrap at the end, which had a prediction written in advance, they had no predictions. Sources: the record of analyses not in the registration (Supplement S4) and `reports/cluster/`, `reports/random_splits/`, `reports/zdiag/`, `reports/r1/zdiag_sim`, `reports/r1/remedy_sim`; the figures for the replication are aggregate results from its records.

**Team clusters.** The intervals of the split-half correlations and of $\mathrm{Var}(z)$ assume independent players, but teammates share games and tactics. Without refitting any model, the saved player tables were resampled by team with replacement (a cluster bootstrap; Field and

Welsh, 2007) (2,000 draws), each player assigned to the team for which he played most. This gives the uncertainty given the fitted results, from resampling players by team; it is not the repeated-sampling uncertainty of the whole pipeline, which the random splits below reflect in part. The team-cluster intervals of the split-half correlations are 0.84 to 1.46 times as wide as the Fisher intervals in the Premier League (20 teams) and the NBA (30 teams), and 0.92 to 1.66 times in the replication (16 teams). Eight of the sixteen Premier League and NBA ratios are below 1 (one of them 0.9999): the refit correlations of VAEP + style (0.84 registered, 0.88 corrected), the registered fit-once correlations of VAEP (0.96) and VAEP + style (1.00), and the four ratios of the shot metrics (0.97–0.98). For the gap between fit-once and refit per half, for which the registered analysis gives no interval, Table S31 gives the team-cluster interval.

**Random balanced splits.** The registered analysis uses one split of each season. To see how much a gap depends on that split, each metric was recomputed on ten random splits, balanced by round in soccer and by swapping games to balance the number of games per team in basketball (largest imbalance 3 games).

Every gap larger than 0.05 in absolute value keeps its sign in all 2,000 team-cluster draws and in all ten random splits. The corrected VAEP gap has a team-cluster interval that excludes 0 on the registered split, but over random splits its mean is $+0.014$ and its range includes 0; the value on the registered split is larger than in any of the ten random splits, as is that of M6b in the replication. The interval and the random splits answer different questions: the first holds the split fixed and varies the players, the second varies the split. M9 is negative in every random split although its registered value is positive; C8 is decided on the registered split. A paired resampling of games, with both halves refitted in every draw, was not done: it is computationally heavy (both halves are refitted in every draw; about 30 hours for 200 draws of EPVA, longer for VAEP), and the random splits already vary which games fall in which half.

Table S31: Robustness of the gap fit-once − refit per half. Team cluster: 95% interval over 2,000 team resamples of the registered split, and the share of draws with the sign of the estimate. Random splits: mean (minimum, maximum) over ten balanced random splits, and the number of splits with the sign of that mean. “—”: not computed. Replication team-cluster shares from `reports/csl/cluster_sensitivity.json` (configuration hash `6c19d2bda6`). †Corrected VAEP features; *registered run.

| | | team cluster | | random splits | |
|---|---|---|---|---|---|
| Metric | gap | 95% interval | same sign | mean (min, max) | same sign |
| *Premier League 2015/16* | | | | | |
| xT | +0.004 | [−0.006, +0.015] | 0.78 | +0.002 (−0.002, +0.007) | 6/10 |
| VAEP† | +0.049 | [+0.015, +0.080] | 1.00 | +0.014 (−0.021, +0.047) | 7/10 |
| VAEP* | −0.006 | [−0.039, +0.021] | 0.68 | +0.019 (−0.008, +0.055) | 8/10 |
| VAEP + style† | +0.273 | [+0.193, +0.341] | 1.00 | +0.235 (+0.141, +0.292) | 10/10 |
| VAEP + style* | +0.175 | [+0.134, +0.211] | 1.00 | +0.204 (+0.116, +0.270) | 10/10 |
| *NBA 2015–16* | | | | | |
| shots, league model | +0.005 | [−0.002, +0.012] | 0.90 | −0.000 (−0.005, +0.004) | 5/10 |
| shots, shooter offsets | −0.164 | [−0.185, −0.142] | 1.00 | −0.162 (−0.173, −0.154) | 10/10 |
| EPVA | +0.209 | [+0.151, +0.274] | 1.00 | +0.226 (+0.160, +0.267) | 10/10 |
| *Replication (Chinese Super League 2019)* | | | | | |
| M2 | −1.442 | [−1.499, −1.377] | 1.00 | −1.432 (−1.491, −1.395) | 10/10 |
| M4 | −1.210 | [−1.271, −1.138] | 1.00 | −1.217 (−1.248, −1.197) | 10/10 |
| M5 | −0.026 | [−0.067, +0.015] | 0.88 | −0.024 (−0.051, +0.022) | 8/10 |
| M6a | +0.004 | — | 0.61 | +0.023 (−0.036, +0.056) | 8/10 |
| M6b | +0.390 | [+0.282, +0.487] | 1.00 | +0.331 (+0.215, +0.380) | 10/10 |
| M9 | +0.027 | — | 0.92 | −0.038 (−0.085, −0.003) | 10/10 |
| M1, M3, M7a, M8 | $\lvert\cdot\rvert \leq 0.003$ | — | 0.54–0.92 | all within ±0.02 | — |

**Errors common to all players.** The registered interval runs (stage C) of the Premier League (corrected VAEP features) and of the NBA were repeated with the same draws, and the replication’s were rebuilt from its checkpoints, to compute, besides $\mathrm{Var}(z)$, the mean of $z$, the uncentred mean of $z^2$, quantiles of $z$ and the common-mode share: the variance across draws of the change in the metric averaged over players, divided by the mean over players of each player’s variance across draws. The common-mode share is 0.2 to 1.7% for every metric, half and resampling scheme (0.2 to 1.2% in the replication), largest for xT under the refit bootstrap. For xT and the NBA these reruns used 100 draws per half (500 for xT and 200 for the NBA metrics, half-sampling, in the registered runs), so their values differ slightly from the registered ones; for the two VAEP metrics they are the weighted-bootstrap runs of deviation 8, with 200 draws per half, whose common-mode share is 0.7 to 0.9% for VAEP and

0.5 to 0.6% for VAEP + style. With refit standard errors, the uncentred mean of $z^2$ is within 0.02 of $\mathrm{Var}(z)$ and centering the standard errors on each half's mean change alters $\mathrm{Var}(z)$ only in the third decimal (for EPVA, 1.287 to 1.291). With fixed-model standard errors both differ more where the mean of $z$ is not 0: for the corrected VAEP the uncentred mean of $z^2$ is 1.419 against $\mathrm{Var}(z) = 1.382$ (mean $z$ 0.20), centering moves the fixed-model values by up to 0.08 (VAEP + style 3.345 to 3.263, VAEP 1.382 to 1.334, xT 1.597 to 1.564), and the differences are larger for the two VAEP metrics of the replication (Supplement S5.3). No decision category changes. Table S32 shows what a common error would do. Errors common to all players are therefore too small to explain the large registered VAEP standard errors (0.64 and 0.66), which the error of deviation 8 explains, or the small EPVA standard errors (1.29).

Table S32: Simulation of a common error (Supplement S2.8): $M_{ik} = t_i + U_k + V_{\mathrm{team}(i),k} + e_{ik}$ with 300 players in 20 teams, 2,000 replications. Coverage of the per-player interval $M_{i1} \pm 1.96\,SE$ for $t_i$, the demeaned $\mathrm{Var}(z)$ (SD over replications in parentheses) and the uncentred mean of $z^2$, with standard errors that include the common error (complete) or leave it out. Source: `reports/r1/zdiag_sim`.

| | complete standard errors | | | common error left out | | |
|---|---|---|---|---|---|---|
| Common share | coverage | $\mathrm{Var}(z)$ | mean $z^2$ | coverage | $\mathrm{Var}(z)$ | mean $z^2$ |
| 0.00 | 0.950 | 0.995 (0.085) | 0.999 | 0.950 | 0.995 (0.085) | 0.999 |
| 0.01 | 0.950 | 0.988 (0.085) | 1.002 | 0.949 | 0.999 (0.086) | 1.014 |
| 0.05 | 0.950 | 0.942 (0.080) | 0.999 | 0.943 | 0.998 (0.085) | 1.059 |
| 0.10 | 0.951 | 0.892 (0.076) | 0.996 | 0.936 | 1.000 (0.085) | 1.118 |
| 0.30 | 0.949 | 0.684 (0.059) | 0.998 | 0.891 | 1.011 (0.089) | 1.482 |

**A remedy for the bootstrap under a data-estimated prior.** Proposition S4 attributes part of the failure of the refit bootstrap to the inflation of a moment-estimated prior variance. Holding the prior variance at its half-season estimate in every draw removes this mechanism. In a simulation it brings $\mathrm{Var}(z)$ to 1.01–1.13 for both metric types in xG-like and xPass-like designs and to 1.05–1.15 in a design with a weak prior (`reports/r1/remedy_sim`). The remedy was designed after the Premier League bootstrap had failed for the offset metrics (4.67 and 0.54) and after the simulation; the prediction ($\mathrm{Var}(z)$ in $[0.8, 1.25]$) was written

down before it was applied to real data. The prediction held for one of four metrics: the Premier League xG shooter offsets, 4.67 to 1.22. For the Premier League passer offsets the value went from 0.54 to 0.46, and for the replication's M2 and M4 from 0.711 to 0.510 [0.43, 0.61] and from 1.062 to 0.670 [0.57, 0.80], all wider. The remedy addresses the mechanism of Proposition S4, which dominates for the low-information xG offsets ($\overline{1/I}$ of 0.83–0.91); the large standard errors of the high-information pass offsets ($\overline{1/I}$ about 0.03) have another cause, not yet identified. It is therefore not a general remedy.

## S3.15 Shared fitting against training size, validation by game, and splitting the season in time (exploratory)

The three checks in this subsection were added after all other analyses, without registration or predictions. Sources: `reports/shared_vs_indep/`, `reports/vaep_val_by_game/` and `reports/time_split_z/`.

**Shared fitting at equal training size.** Each season was split at random into four groups of games A, B, C and D: in the Premier League 36 of the 38 rounds, nine per group, so that every team plays nine games in each group; in the NBA by game, with games swapped until the teams' numbers of games differ by at most three between any two groups. The split-half correlation between A and B is computed on the same players (those above half the registered half-season threshold in both A and B) in three ways: *shared*, one model fitted on A+B scores both; *independent*, the model fitted on A+C scores A and that fitted on B+D scores B; and *quarter*, the model fitted on A alone scores A and that fitted on B alone scores B. Shared and independent fitting use the same amount of data per model, and in both the scored quarter makes up half of its model's data, so their difference isolates shared fitting. Independent against quarter changes both the training size and the share of the scored quarter in its own fit, so it isolates neither. VAEP uses the corrected pipeline with the validation set drawn by action, as in Section 7. Ten splits (five for EPVA) with fixed

seeds; configuration hash `d40b620173`.

Table S33: Shared against independent fitting at equal training size (exploratory): mean [minimum, maximum] over the splits of the split-half correlation between groups A and B; same sign: splits in which shared − independent has the sign of its mean.

| Metric | splits | shared | independent | quarter | shared − independent | same sign |
|---|---|---|---|---|---|---|
| xPass, passer offsets (EPL) | 10 | −0.725 [−0.775, −0.683] | 0.093 [−0.015, 0.216] | 0.629 [0.538, 0.704] | −0.817 [−0.933, −0.709] | 10/10 |
| xPass, league model (EPL) | 10 | 0.702 | 0.702 | 0.702 | −0.001 [−0.009, 0.005] | 6/10 |
| shots, shooter offsets (NBA) | 10 | 0.064 [−0.038, 0.126] | 0.146 [0.065, 0.203] | 0.160 [0.086, 0.216] | −0.081 [−0.108, −0.065] | 10/10 |
| shots, league model (NBA) | 10 | 0.163 | 0.164 | 0.163 | −0.001 [−0.005, 0.006] | 8/10 |
| VAEP + style (EPL) | 10 | 0.372 [0.248, 0.444] | 0.152 [0.024, 0.242] | 0.103 [0.012, 0.181] | 0.220 [0.168, 0.274] | 10/10 |
| VAEP (EPL) | 10 | 0.115 [−0.015, 0.200] | 0.125 [0.013, 0.224] | 0.129 [0.068, 0.233] | −0.009 [−0.031, 0.017] | 7/10 |
| EPVA (NBA) | 5 | 0.478 [0.366, 0.531] | 0.334 [0.226, 0.417] | 0.309 [0.199, 0.384] | 0.144 [0.114, 0.171] | 5/5 |

Shared fitting moves the correlation in the direction of the leakage in every split for the four metrics with a player component, and leaves the league-level models and VAEP unchanged. The between-player standard deviations under shared and independent fitting are close (passer offsets 2.51 and 2.47 against 2.39 and 2.43; EPVA 2.83 and 2.82 against 2.78 and 2.86), so the difference in correlation is not a difference in spread. The contrast independent − quarter is small except for the passer offsets ($-0.536$). For an offset metric it is not an effect of training size alone: in the Gaussian random-effects model without shrinkage, a fit on A+C scales the player's signal in quarter A by $1 - B$ but the noise of quarter A only by $1 - B/2$, whereas a fit on A alone scales both by $1 - B$ (standard deviations under quarter fitting 1.66 and 1.67). The correlations are between quarter seasons, so their sizes are not those of the half-season analyses.

**Early-stopping validation set drawn by game.** The corrected VAEP pipeline draws its 10% early-stopping validation set by action, so adjacent, correlated actions can fall on both sides. Drawing it instead as 10% of the games (all their actions), with everything else unchanged (configuration hash `f0ef741b55`), leaves the classifiers' quality essentially unchanged (AUC within 0.006, log loss within 0.0001 of Supplement Table S35). The split-half correlations (fit-once / refit per half / cross-fit) become 0.245 / 0.215 / 0.240 for VAEP (gap +0.030, against +0.049) and 0.450 / 0.274 / 0.373 for VAEP + style (gap +0.176, against +0.273). The direction is unchanged; the size of the VAEP + style gap falls by

about a third, mainly through refit per half. This is a single run without resampling.

**Splitting the season in time.** The refit-per-half $\mathrm{Var}(z)$ was recomputed under three splits with 100 draws per half (configuration hash `9577ca1bab`): the registered parity split; first half of the season against second half; and the same with the two rounds (NBA: seven days) on each side of the boundary left out. Players are selected by the registered threshold in each split.

Table S34: Refit-per-half $\mathrm{Var}(z)$ under three splits of the season (exploratory), with $\chi^2$ 95% intervals and the number of players. Registered values (parity split, 200 draws per half) for comparison.

| Metric | resampling | registered | parity | time | time with gap |
| --- | --- | ---: | --- | --- | --- |
| xT | bootstrap | 1.193 | 1.228 [1.08, 1.42] (408) | 1.137 [0.98, 1.33] (342) | 1.168 [1.01, 1.37] (333) |
| shots, league model | half-sampling | 0.908 | 0.930 [0.79, 1.12] (250) | 1.019 [0.86, 1.23] (241) | 0.998 [0.83, 1.22] (206) |
| shots, shooter offsets | half-sampling | 0.833 | 0.830 [0.70, 1.00] (250) | 0.872 [0.74, 1.05] (241) | 0.835 [0.69, 1.02] (206) |
| xPass, passer offsets | bootstrap | 0.536 | 0.585 [0.51, 0.68] (343) | 0.870 [0.75, 1.03] (300) | 0.822 [0.70, 0.97] (290) |
| xPass, passer offsets | half-sampling | 0.151 | 0.154 [0.13, 0.18] (343) | 0.267 [0.23, 0.32] (300) | 0.221 [0.19, 0.26] (290) |

For xT and the two shot metrics the three splits agree within their intervals. For the passer offsets a time split raises $\mathrm{Var}(z)$ beyond the parity interval under both resampling schemes. This is consistent with errors positively correlated across interleaved halves, but it does not establish them: a time split also lets changes in form within the season enter the difference, leaving out the boundary rounds does not raise $\mathrm{Var}(z)$ further, and the players differ between splits. The half-sampling values stay far below 1 under every split, a second-order effect for ratio metrics rather than an effect of the split. The replication's M6a and the Premier League VAEP were not rechecked.

**Offset metrics against their league versions.** For the refitted metrics, the correlation across players within a half between the offset version and the league version (registered players common to both; configuration hash `cde3a2888a`) is, in the two halves, Pearson 0.816 and 0.799, Spearman 0.899 and 0.885 for the Premier League passer offsets (343 players); Pearson 0.910 and 0.939, Spearman 0.971 and 0.982 for the replication's M2 against M1 (268 players), and 0.938 and 0.953, 0.981 and 0.983 for M4 against M3; and Pearson 0.991 and

0.995, Spearman 0.990 and 0.993 for the NBA shooter offsets (250 players). The ratios of their between-player standard deviations are 0.15 (Premier League), 0.23 to 0.38 (replication) and 0.90 to 0.94 (NBA): the passer offsets rank players much as the league versions do on a much smaller scale, and the shooter offsets, shrunk strongly, barely differ from the league shot metric. Single realizations, without intervals.

**Adding style features, split by split.** For each of the ten random balanced splits of Supplement Table S31, the change in split-half correlation from adding the style features was computed under each estimator on the same players (configuration hash `8277d37d88`; players are selected in each split, 302 to 316 in the replication and 407 to 422 in the Premier League). In the replication (M6b − M6a) the change is $+0.253$ under fit-once and $-0.134$ under refit per half on the registered split, and over the random splits $+0.257$ $[+0.206, +0.298]$ under fit-once, positive in all ten, and $-0.051$ $[-0.155, +0.027]$ under refit per half, negative in eight (one of them $-0.0004$). In the Premier League (VAEP + style − VAEP, corrected features) it is $+0.224$ and $+0.001$ on the registered split, and $+0.222$ $[+0.196, +0.267]$ and $+0.001$ $[-0.029, +0.077]$ over the random splits. Under fit-once the gain is stable; under refitting it is at most $+0.027$ in the replication, where it is usually a small loss, smaller than on the registered split, and at most $+0.077$ in the Premier League. Single realizations, without resampling intervals.

# S4 Registrations and deviations

The registered analyses are organized in three stages: stage A, the split-half correlations under the three estimators (Section 7.2); stage B, the resampling leakage weight $\hat{\lambda}$ (in this paper the cross-half sensitivity diagnostic); and stage C, the half-versus-half $z$ test (Section 7.4). They were registered at osf.io/r5hbw on 1 October 2026; the registration froze the analysis code at commit `ecd3adc`. Revisions made before submission of the registration (data version; H1 split into H1a and H1b; H2 restricted to five metrics; the fixed-model threshold of 1.25

in H3; full-season reliability made exploratory; Fisher $z$ and $\chi^2$ intervals; half-sampling for basketball; the shot-metric threshold and unit; the soccer threshold counted in SPADL actions) are disclosed in the registration itself and are not deviations. The following deviations occurred after registration.

1. *Resumed runs used post-freeze code.* Soccer stage A ran on the frozen code. Stages B and C were stopped by a memory guard and resumed with commits `299bb8b` (one random stream per metric instead of one stream shared by the three soccer metrics) and `5c9d8e1` (per-draw checkpoints; all draws generated first and then fitted, which gives the same draws as generating while fitting). Estimators, inclusion rules, numbers of draws and splits are unchanged; resumed and uninterrupted runs give identical results in a unit test, and $\hat{\lambda}$ of xT is the same under the old and the new stream (0.113).

2. *Inclusion set for $\hat{\lambda}$.* The first soccer stage B took the median over players with at least 100 actions in half A only (443) rather than over the registered players with at least 100 in each half (408). It was recomputed on the same draws; the values for xT, VAEP and VAEP + style changed from 0.1135, 0.2025 and 0.3323 to 0.1135, 0.1991 and 0.3324. H2 is decided on the registered rule.

3. *Basketball runner written after registration.* The runner for the basketball analyses and the shots-above-expected pipelines did not exist at the frozen commit. They implement the registered specification and call estimator functions present in the frozen commit (split-half correlations with Fisher intervals, half-sampling with the finite-population factor, the $\chi^2$ interval for $\mathrm{Var}(z)$); an optional player restriction applies the registered EPVA inclusion rule. The EPVA model, the EPVA metric and the gate script are unchanged since the frozen commit; the shot pipelines refit the frozen shot-make model with its own fitting function on the prescribed games.

4. *Timeline.* The registration expected the basketball analyses by mid-2027; they were run on 4–5 October 2026. No basketball split-half quantity had been computed before

registration.

5. *Monte Carlo error not reported with the first runs.* For $\hat{\lambda}$ it was added by rerunning stage B with the registered random streams and draws (identical $\hat{\lambda}$) and resampling the draws. For $\mathrm{Var}(z)$ it is given analytically: with $B$ draws per half each squared standard error has relative standard deviation about $\sqrt{2/(B-1)}$, which inflates $\mathrm{Var}(z)$ by about $2/(B-1)$, i.e. about 1% for $B = 200$ and 0.4% for $B = 500$.

6. *Scope option added to the EPV code* for the registered 6 s sensitivity analysis. With the default 4 s window the code uses the data layer's transition flag exactly as before, so every registered result is unchanged.

7. *Implementation error in the VAEP features.* Found on 10 October 2026 (the correction was committed the same evening); the handling was fixed before the corrected run. Described below.

8. *Implementation error in the early stopping of the VAEP refit bootstrap.* Found on 19 October 2026; the repair and the handling were fixed before the weighted-bootstrap runs. Described below.

## Deviation 7: orientation of the VAEP features

**What went wrong.** The SPADL actions are cached with every team attacking towards $x = 105$. The VAEP feature code applied the standard left-to-right transformation to the game states a second time, which mirrored the states of every action by the away team. The VAEP classifiers therefore saw away-team states as if the away team attacked the other goal, and the features contain no home/away indicator that would let the model separate the two. In three checked matches the mean start $x$ of away-team shots was 92.9, 90.8 and 88.7 m before the second transformation and 12.1, 14.2 and 16.3 m after it; home-team states were unchanged. The labels and the value formula of VAEP were not affected.

**What it affects.** Both VAEP metrics in registered stages A, B and C, and the exploratory analyses computed on them. Not affected: xT, the xPass and xG metrics (which read the cached actions directly), all basketball results, the theory and the simulations. Within the registered run the three estimators use the same model specification and feature construction and differ only in the data on which the model is fitted, so all three carry the same orientation error and the comparisons among them are internally consistent; but the specification itself was worse, and the absolute VAEP reliabilities and the size of the VAEP + style gap rest on it.

**How it is handled.** A corrected run, with the second transformation removed and the same random streams, so that every draw is identical to the registered run, is reported as the primary VAEP result: a corrective analysis made after the implementation error was found, not part of the registration. Table 3 reports the corrected VAEP results; Tables S12 and S14 report the initial and corrected results side by side. H1a is decided the same way under both runs; H2 and H3 are decided on the registered values (under the frequency-weighted bootstrap of deviation 8 the refit values of both VAEP variants lie in the registered range), and the Spearman correlation with the corrected values is given as a post-hoc description only. Exploratory analyses that used VAEP are reported only for the corrected run.

Table S35: VAEP classifier quality on the date split used before registration (304 training and 76 test matches), test set; registered features $\rightarrow$ corrected features.

| Model | scoring AUC | conceding AUC | scoring log loss | conceding log loss |
| --- | --- | --- | --- | --- |
| VAEP | $0.762 \rightarrow 0.803$ | $0.790 \rightarrow 0.794$ | $0.0547 \rightarrow 0.0527$ | $0.0146 \rightarrow 0.0144$ |
| VAEP + style | $0.761 \rightarrow 0.801$ | $0.784 \rightarrow 0.797$ | $0.0545 \rightarrow 0.0529$ | $0.0147 \rightarrow 0.0144$ |

**Results of the corrected run.** Stage A (408 players; fit-once / refit per half / cross-fit): VAEP 0.251 / 0.201 / 0.239, gap $+0.049$ (registered 0.378 / 0.384 / 0.381, gap $-0.006$); VAEP + style 0.475 / 0.202 / 0.319, gap $+0.273$ (registered 0.702 / 0.527 / 0.617, gap $+0.175$). H1a holds under both runs. Stage C (200 bootstrap draws per half, no draw

discarded; registered values in parentheses): VAEP fixed-model 1.382 [1.210, 1.593] (1.330), refit with the frequency-weighted bootstrap of deviation 8 0.980 [0.858, 1.130] (0.644); VAEP + style fixed-model 3.345 [2.929, 3.857] (3.247), refit 0.863 [0.756, 0.995] (0.664). With the corrected features but before the repair the refit values were 0.678 [0.594, 0.782] and 0.642 [0.563, 0.741]; these are superseded. The fixed-model part of H3 holds under both runs; the refit part fails in the registered run; under the frequency-weighted bootstrap the refit values lie in the registered range. Stage B ($\hat{\lambda}$, 20 draws, the registered random streams, frequency-weighted bootstrap): VAEP 0.205, VAEP + style 0.322 (registered 0.199 and 0.332; with the corrected features before the repair 0.202 and 0.336, Monte Carlo standard errors 0.004 and 0.006). $\hat{\lambda}$ hardly changes, but the gaps do (VAEP $-0.006$ to $+0.049$, VAEP + style $+0.175$ to $+0.273$), so the positions of the two VAEP metrics among the five H2 metrics change on the gap axis: with the corrected values the Spearman correlation is $+0.9$ (registered $+0.5$). H2 is decided on the registered values; the corrected correlation is a post-hoc description, not a decision.

**Exploratory analyses.** The exploratory analyses built on VAEP (reliability curves, placebo, in-range Spearman–Brown comparison, rankings) are reported only for the corrected features. The $z$-test counter-example was registered (not as a hypothesis) and computed with an exploratory module on the draws, resampling scheme and players of stage C; it is shown for the registered run, with the corrected values beside it (1.44 for VAEP, 1.49 for VAEP + style; Table S29); after the correction the two errors no longer offset for VAEP + style. The comparison with published split-half values has been rerun with the corrected features: the VAEP values now lie between 0.20 and 0.31, against 0.38 to 0.53 before, and agree with the published 0.25 (Section S3.6). The bootstrap with fixed numbers of boosting iterations and half-sampling have been rerun with the corrected features, 100 draws per half paired with the original runs (refit $\mathrm{Var}(z)$ 1.021 and 0.897; Table S30); the values with the uncorrected features (0.876 and 0.788) are withdrawn. The covariance leakage

diagnostic has been rerun with the corrected features, the frequency-weighted bootstrap and the random streams of stage B (reconstructed gaps +0.004 and +0.294 for VAEP and VAEP + style; Section S3.6); the values with the uncorrected features (+0.007 and +0.326) and those with the corrected features before the repair (+0.011 and +0.405) are withdrawn.

## Deviation 8: copies of training rows in the early-stopping validation set

**What went wrong.** This is data leakage in the sense of machine learning: copies of training rows in the validation set (Kaufman et al., 2012; Kapoor and Narayanan, 2023), the same overlap of bootstrap samples with training points that makes naive bootstrap error estimates optimistic (Efron and Tibshirani, 1997). The VAEP classifiers stop early on a random 10% of the rows used as a validation set. In the game bootstrap, a game drawn $k$ times entered the design matrix $k$ times, so copies of training actions sat in the validation set and early stopping did not trigger. On the first half of the Premier League season (corrected features) the original fits stop after 106 and 154 rounds (scoring and conceding); in each of four diagnostic bootstrap draws both models ran to the maximum of 500 rounds, and the same draws refitted without the duplicated copies and without weights stopped after 50 to 171 rounds; the rounds after the repair are given below.

**What it affects.** Every refit with resampling with replacement and early-stopped gradient boosting: the refit-bootstrap columns of stage C for VAEP and VAEP + style (the refit part of H3), $\hat{\lambda}$ of stage B (bootstrap draws), the covariance leakage diagnostic and the exploratory comparison with fixed numbers of boosting iterations in the Premier League, and the bootstrap columns of M6a and M6b in the replication. Not affected: every split-half correlation, the random splits, the placebo analysis, half-sampling (basketball; the replication's C4, decided under half-sampling), every fixed-model bootstrap, xT, and the pass and shot models, which do not stop early.

**How it is handled.** The repair, the *frequency-weighted bootstrap*, fits a game drawn $k$ times once, with weight $k$; without duplicated games the fit is identical to the registered one (the same numbers of rounds and a difference of 0 in every player metric), so no split-half result changes. That identity does not show equivalence when a draw repeats games: weighting is not the same fit as duplication, the *duplicated-games bootstrap*. (In the code and result files the frequency-weighted bootstrap is called *weighted* and the fixed-model bootstrap *fixed-formula*.) In the version used (`HistGradientBoostingClassifier`, scikit-learn 1.9.1) the bin thresholds use the weights, through a weighted subsample of 200,000 rows (each half has about 310,000), but the minimum leaf size of the classifiers (200) counts rows, not weights, and the validation split differs. Three exploratory checks compare the frequency-weighted bootstrap with the duplicated-games bootstrap without the leak (duplicated games kept, validation set drawn by action so that all copies of an action fall on the same side), on the same draws. The first, on eight draws of the first half, gives single-draw player-level differences of 0.4 to 0.7 between-draw standard deviations and correlations across players of 0.90 to 0.98, so the two are not the same fit; early stopping triggers under both (after 50 to 149 rounds with the frequency-weighted and 50 to 191 in the duplicated-games bootstrap for VAEP, 44 to 267 and 85 to 336 for VAEP + style; original fits 106 / 154 and 237 / 223). The second, on eight new draws of each half with the values of every draw saved (`reports/vaep_boot_repair/dedup_both.md`, configuration hash `bbab8036f0`; the 385 and 391 of the 408 registered players with a value in every draw of the first and the second half; the others had no game drawn in some draw), gives the ratio of the player-averaged between-draw variances, weighted over literal, with 95% intervals from 2,000 resamples of whole draws, which keep the dependence between players within a draw: for VAEP 1.03 [0.97, 1.09] in the first half, 1.00 [0.92, 1.08] in the second and 1.01 [0.95, 1.07] for the denominator of $z$, the sum of the two halves’ variances; for VAEP + style 1.12 [0.96, 1.41], 1.11 [1.00, 1.26] and 1.12 [1.00, 1.32]. This is a sensitivity check at the level of the average variance. Since $z_{\ell,i} = \sqrt{D_i/L_i}\, z_{w,i}$, with $D_i$ and $L_i$ the two halves’ summed variances under the

frequency-weighted and the duplicated-games bootstrap, applying the average ratio to $\mathrm{Var}(z)$ is a common-factor approximation; the per-player, re-centered computation of the third check below does not need it. A third check (`reports/vaep_boot_repair/dedup_hetero.md`, configuration hash `9a980bd994`; all 408 players, each player's variance from the draws in which he appears; no refitting) works player by player. For player $i$, $D_i$ and $L_i$ are the sums over the two halves of his between-draw variances under the frequency-weighted and under the duplicated-games bootstrap, and $r_i = D_i/L_i$. The pooled ratio

$$R = \frac{\sum_i D_i}{\sum_i L_i} = \frac{\sum_i L_i r_i}{\sum_i L_i},$$

an $L_i$-weighted mean of the $r_i$, is 1.00 for VAEP and 1.10 for VAEP + style. It differs in general from the unweighted mean $\bar{r} = P^{-1} \sum_i r_i$, through the Monte Carlo noise of the eight-draw ratios and through heterogeneity between players. The common-factor approximation, which multiplies the weighted-bootstrap $\mathrm{Var}(z)$ of 0.980 and 0.863 by $R$, gives, as an approximate statement about the duplicated-games bootstrap, 0.98 [0.93, 1.03] and 0.95 [0.84, 1.12] for the duplicated-games bootstrap. The per-player computation replaces it: the $r_i$ are heterogeneous across players (their correlation with $z_{w,i}^2$ is $-0.05$ [$-0.09$, 0.04] for VAEP and $-0.06$ [$-0.07$, 0.04] for VAEP + style), and the variance over players of the converted statistic, re-centered, $\mathrm{Var}_i(\sqrt{r_i}\, z_{w,i})$, is 1.03 and 0.97. Its draw-resampling interval is not reported, because resampling the eight draws itself changes the noise in the ratios. As an additional sensitivity analysis, with the ratios rescaled to $\tilde{r}_i = r_i R/\bar{r}$, so that their unweighted mean equals $R$ ($\bar{r} = 1.076$ and 1.167), $\mathrm{Var}_i(\sqrt{\tilde{r}_i}\, z_{w,i})$ is 0.958 [0.90, 1.02] and 0.916 [0.81, 1.12]. Since the rescaling multiplies every $r_i$ by the same constant, $\mathrm{Var}_i(\sqrt{\tilde{r}_i}\, z_{w,i}) = (R/\bar{r})\, \mathrm{Var}_i(\sqrt{r_i}\, z_{w,i})$ exactly, and the difference between the two versions is the gap between $\bar{r}$ and $R$, which is sensitive to the Monte Carlo noise in the estimated ratios but may also reflect heterogeneity between players; we treat neither version as bias-corrected. All values lie inside the registered range. The intervals, from resampling whole

draws, carry only the uncertainty of the variance ratios estimated from eight draws, not that of the duplicated-games bootstrap's $\mathrm{Var}(z)$ itself. The checks are therefore a sensitivity comparison: they are consistent with the weighted-bootstrap results but do not validate per-player standard errors, and beyond these approximations they make no claim about the duplicated-games bootstrap; the first check's ratios (first half only: 0.98 and 1.05) lie within the intervals above. The frequency-weighted version remains the primary result, and the duplicated-games bootstrap was not rerun in full. With the same draws, random streams and the corrected features of deviation 7, the affected results were rerun. As for deviation 7, the registered results stay as registered and decide the hypotheses, and the weighted-bootstrap results are reported beside them as the primary VAEP results, as a corrective analysis made after the error was found. Stage C refit $\mathrm{Var}(z)$: VAEP 0.678 [0.59, 0.78] before and 0.980 [0.86, 1.13] after the repair (share of $|z| < 1.96$: 0.951), VAEP + style 0.642 [0.56, 0.74] and 0.863 [0.76, 1.00] (0.980); fixed-model values unchanged (1.382, 3.345). Stage B: $\hat{\lambda}$ $0.202 \rightarrow 0.205$ and $0.336 \rightarrow 0.322$ (Monte Carlo error about 0.005, computed for the same design before the repair); the Spearman correlation of H2 with the corrected values is unchanged (+0.9). Covariance diagnostic: reconstructed gaps +0.004 (actual +0.049) and +0.294 (actual +0.273), shares 0.012 and 0.525. The improvement of the bootstrap with fixed numbers of iterations ($0.678 \rightarrow 1.021$) is explained: fixing the iterations bypassed the error. In the replication the frequency-weighted bootstrap gives 0.720 [0.62, 0.85] for M6a (before the repair 0.504) and 0.786 [0.68, 0.92] for M6b (before the repair 0.712), both still below the registered range; shares of $|z| < 1.96$: 0.975 for M6a, 0.969 for M6b. The registered C4 decision for M6a (half-sampling, 0.654) is unaffected.

## Registered analyses reported only here, and registered analyses not done

**Six-second transition window (registered sensitivity analysis).** Possessions in which a shot or the end of the possession follows within 6 s, rather than 4 s, of the ball

crossing half court were excluded as transition possessions. With the threshold set to 4 s, the implementation reproduces the original transition flag on all 118,956 possessions with a front-court entry. Increasing the threshold to 6 s reduces the modeled scope from 84,560 to 70,338 possessions. Split-half correlations (fit-once / refit per half / cross-fit; registered 4 s values in parentheses): shots with the league model 0.282 / 0.279 / 0.281, 214 players (0.293 / 0.288 / 0.294, 250 players); shots with shooter offsets 0.115 / 0.263 / 0.133 (0.117 / 0.281 / 0.133); EPVA 0.672 / 0.464 / 0.470, 295 players (0.696 / 0.486 / 0.482, 305 players). No conclusion changes.

**Registered analyses not done.** Two analyses listed in the registration were not carried out as specified. (1) Full-season reliability, registered as exploratory: the reliability of the full-season metric is the correlation between two independent seasons and cannot be observed from one season; only the comparison within the range of the data was made (Supplement S3.12), and the model-based rerun estimator was validated in simulation but not applied to the real data. (2) The reliability of the components of EPVA is left to the companion analysis of EPVA, in which those components are defined and reported.

## The addendum registration (Chinese Super League 2019)

The replication of Section 8 was registered as an addendum in the same OSF project (osf.io/xd3gf, 11 October 2026; embargoed), with the analysis code frozen at commit `883cefe`. Before registration the data had been inspected only for structure and counts (file formats, clock alignment, coordinate directions, event sequences, missing matches), and the pass tracking features and defensive instances had been built; no reliability quantity had been computed. The registration discloses prior published uses of these data. Corrections made before submission of the addendum are part of the registered text. Three deviations occurred after it, and one analysis outside the registration was added (see the end of this subsection):

1. *Order of computation.* The registration lists M2, M5 and M6 before M3, M4, M1 and M7. To use the machine while the corrected VAEP stage C of the first registration ran, the light metrics (M1–M5, M7) were run first; M6 ran after M7. Metric definitions, draws and decision rules are unchanged, and no result was seen before the order was changed.

2. *Code edited after the freeze, outside the replication's runner.* Exploratory modules of the first analysis were edited for the reruns of deviation 7. The replication's runner uses one function from them (the placebo mapping), which is unchanged; the pipelines, the above-expected code, the estimators and all modules of the replication are as frozen.

3. *Implementation error in the early stopping of the bootstrap.* The error of deviation 8 of the first registration also affects the bootstrap columns of M6a and M6b. They were rerun with the frequency-weighted bootstrap and the same draws (M6a refit $0.504 \to 0.720$; M6b $0.712 \to 0.786$); the registered values decide, and C4 is decided under half-sampling, which is unaffected.

*Post-hoc check outside the registration.* After the registered analyses were complete, the refit intervals of M6a, for which C4 failed, were recomputed with the numbers of boosting iterations fixed at the full-season choices, under half-sampling with the first 100 draws per half of the registered random streams. The same check under the bootstrap was added after the half-sampling result had been seen, to match the design of the corresponding Premier League check. Both are exploratory and do not change the decision on C4 (Supplement S5.3).

# S5 The replication: design details and further results

## S5.1 Design details

Matches are split by the parity of the round, 118 matches in one half and 119 in the other, so that every team has 14 or 15 matches in each half. The first registration split by the

parity of the position in date order, which in this league would give some teams 8 matches in one half and 22 in the other; the change was made before registration. The estimators are those of Section 3.3, with refit per half as the primary estimator, and every estimated component (including data-estimated prior variances, player style vectors and the xT grid) is re-estimated on the prescribed matches. Intervals are checked with the half-versus-half $z$ test, with 200 draws per half for each combination of resampling scheme (half-sampling; bootstrap with replacement) and standard error (fixed-model; refit). The registered $z$ diagnostic rule is applied under half-sampling, because Proposition S4 predicts that the bootstrap inflates a data-estimated prior variance; the bootstrap results serve to test that prediction. Placebo players are built as in Section S3.6, with 20 league-wide scramblings. Every prediction is decided on the point estimate by its registered rule; Fisher $z$ and $\chi^2$ intervals are reported and do not change a decision. “About 0” means within $\pm 0.05$, a band fixed before any result on these data, and before the corrected Premier League VAEP gap ($+0.049$) was computed, and chosen from the first registration’s results (league-level differences of at most 0.006, differences with a player component of at least 0.16).

Table S36 lists the eleven metrics; full definitions are in the registration. Above-expected metrics are completions above expectation per 100 open-play passes and crosses, action-value metrics are sums per 90 minutes, and players need at least 100 passes in each half for the pass metrics (268 players) and 100 actions for the action-value metrics (321 for xT). The style vector of M5 and M6b consists of the 30 per-match style features defined by Guan et al. (2024) on these data, averaged over the matches used for fitting; it carries no player identity but partly identifies the player, as style vectors computed from event data are known to do (Decroos and Davis, 2020). M8 is the defensive-anticipation metric of Wu and Swartz (2023), computed on these data with fixed gradient-boosting settings. M7b uses a published, fixed pitch-value grid (Shaw, 2020),[1] so it has no estimated component. The VAEP of M6

[1] The two published analyses of these data cite the repository that contains the grid as Shaw (2019), and so does the registration; according to the repository’s history it was created in 2020 and the grid added in June 2020. The data on which the grid was estimated are not documented, but they are not these data.

uses the corrected features (deviation 7, Supplement S4).

Table S36: Metrics of the replication and the direction of leakage expected under the registration.

| Code | Metric | Expected leakage |
| --- | --- | --- |
| M1 / M2 | xPass, league model / with passer offsets (event features) | $\approx 0$ / negative |
| M3 / M4 | as M1 / M2, adding five defensive-pressure features from tracking | $\approx 0$ / negative |
| M5 | xPass with the published style vector of the passer | negative |
| M6a / M6b | VAEP / VAEP with the published style vector | $\approx 0$ / positive |
| M7a / M7b | xT fitted on these data / published fixed grid | $\approx 0$ / none by construction |
| M8 | published defensive-anticipation metric (gradient boosting) | negative |
| M9 | flexible league xPass: positions and velocities of all players, gradient boosting, no identity | $\approx 0$ (memorization test) |

## S5.2 Results: further detail

**Negative leakage (C1, C2).** As predicted by C1, fit-once gives a lower correlation than refitting for passes completed above expectation with passer offsets, and the difference is large enough to reproduce the sign reversal observed in the Premier League: fit-once reports $-0.753$ $[-0.80, -0.70]$ where refit per half reports 0.689 [0.62, 0.75], almost the values found for the Premier League ($-0.740$ and 0.716, Section S3.5). The tracking-based version shows the same reversal ($-0.650$ against 0.560), and for the league-level controls, including VAEP (M6a), fit-once and refit per half agree to within 0.004 (C2), cross-fit to within 0.015. For the pass metric with the published style vector (M5), the fit-once value is below the refit value as predicted, by a small margin (0.565 against 0.591): the direction agrees with the prediction, but the size is within the noise of a team-cluster resampling ($[-0.067, +0.015]$) and of random splits (mean $-0.024$, range $-0.051$ to $+0.022$, eight of ten negative; both exploratory, after the registered analyses), so the evidence for the predicted direction is weak; its cross-fit value is far lower (0.389), which we note as an exploratory observation: for this metric cross-fitting lies below refit per half. The discrepancy is consistent with a non-zero covariance $\bar{A}_c$ of Section 4.3, a difference in conditional means, or both; one possible mechanism is that the style features partly identify the player.

Table S37: Registered predictions of the replication and their decisions (audit record; moved from the main text). Decisions are on point estimates; “about 0” is $\pm 0.05$. $\mathrm{Var}(z)$ values are from half-sampling; the C5(a) ratios are from the bootstrap, as registered. Seven hold in full, one holds in part and two do not hold.

| | Prediction | Result | Decision |
|---|---|---|---|
| C1 | M2: fit-once below refit per half | $-0.753$ against 0.689 | holds |
| C2 | $\lvert\text{fit-once} - \text{refit}\rvert < 0.05$ for M1, M3, M6a, M7a; M7b identical | 0.001, 0.003, 0.004, 0.002; M7b identical | holds |
| C3 | M5: fit-once below refit; M6b: fit-once above refit | M5: 0.565 against 0.591 (gap within $\pm 0.05$); M6b: 0.589 against 0.199 | holds |
| C4 | fixed-model $\mathrm{Var}(z) < 1$ for M2, M4, M5 and $> 1.25$ for M6b; refit $\mathrm{Var}(z)$ in $[0.8, 1.25]$ for M3, M6a | 0.048, 0.103, 0.722; M6b 3.794; M3 0.850; M6a 0.654 | holds except M6a (refit $\mathrm{Var}(z) < 0.8$) |
| C5 | (a) bootstrap increase of the prior variance over $\overline{1/I}$ in $[0.5, 2]$ for M2, M4; (b) refit $\mathrm{Var}(z) < 1$ for M2, M4 | (a) 1.01, 1.06, 0.82, 1.04; (b) 0.165, 0.216 | holds |
| C6 | placebo fit-once $< -0.05$ for M2, M4, M5, $> 0.05$ for M6b, within $\pm 0.05$ for M3, M6a, M9; placebo refit within $\pm 0.05$ for all | $-0.382$, $-0.229$, $-0.159$; M6b 0.496; M3 0.008, M6a $-0.012$, M9 0.012; refit $-0.005$ to 0.013 | holds |
| C7 | gap and placebo fit-once lower for M4 (tracking) than for M2 (events) | gaps $-1.210$ against $-1.442$; placebo $-0.229$ against $-0.382$ | **does not hold** |
| C8 | M9: $\lvert\text{gap}\rvert$ and $\lvert\text{placebo fit-once}\rvert < 0.05$ | 0.027; 0.012 | holds |
| C9 | M6b: fit-once at 50% extrapolated by Spearman–Brown above refit at 100% | 0.638 against 0.205 | holds |
| C10 | M8: fit-once below refit | 0.921 against 0.920 (difference $+0.001$) | **does not hold** |

**Leakage through published player features (C3, C4, C6, C9).** Apart from C1, the strongest result concerns VAEP with the published style vector (M6b). Fit-once raises its split-half from 0.199 [0.09, 0.30] under refit per half to 0.589 [0.51, 0.66], a gap of $+0.390$ (C3). On placebo players, whose true split-half is 0, fit-once gives 0.496 on average against 0.013 under refit per half (C6). Its fixed-model standard errors are far smaller than the half-season variation, $\mathrm{Var}(z) = 3.794$ [3.27, 4.46] (C4). And the usual extrapolation overstates the reliability: the fit-once split-half at 50% of the matches, extrapolated by Spearman–Brown,

Table S38: Split-half correlations in the replication (Pearson, 95% Fisher $z$ intervals); gap = fit-once − refit per half. M7b has no estimated component, and the three estimators give values identical to all digits.

| Metric | $n$ | fit-once | refit per half | cross-fit | gap |
|---|---|---|---|---|---|
| M1 | 268 | 0.744 [0.69, 0.79] | 0.745 [0.69, 0.79] | 0.742 | −0.001 |
| M2 | 268 | −0.753 [−0.80, −0.70] | 0.689 [0.62, 0.75] | −0.781 | −1.442 |
| M3 | 268 | 0.613 [0.53, 0.68] | 0.616 [0.54, 0.69] | 0.609 | −0.003 |
| M4 | 268 | −0.650 [−0.71, −0.58] | 0.560 [0.47, 0.64] | −0.682 | −1.210 |
| M5 | 268 | 0.565 [0.48, 0.64] | 0.591 [0.51, 0.66] | 0.389 | −0.026 |
| M6a | 321 | 0.337 [0.24, 0.43] | 0.333 [0.23, 0.43] | 0.342 | +0.004 |
| M6b | 321 | 0.589 [0.51, 0.66] | 0.199 [0.09, 0.30] | 0.321 | +0.390 |
| M7a | 321 | 0.708 [0.65, 0.76] | 0.710 [0.65, 0.76] | 0.695 | −0.002 |
| M7b | 321 | 0.745 | 0.745 | 0.745 | 0 |
| M8 | 152 | 0.921 [0.89, 0.94] | 0.920 [0.89, 0.94] | 0.919 | +0.001 |
| M9 | 268 | 0.196 [0.08, 0.31] | 0.168 [0.05, 0.28] | 0.172 | +0.027 |

gives 0.638, against 0.205 observed under refit per half at 100% (C9). This is the pattern of VAEP with player style in the Premier League (Section 7), but the style features here were defined and published on these data before this study (Guan et al., 2024), so the leakage does not depend on features designed for it, although the VAEP + style metric itself is constructed here. In the exploratory analyses (Supplement S5.3) fit-once lies above refit per half by 0.36 to 0.49 at every sample size, the top-20 retention between halves is 0.50 under fit-once against 0.25 under refit per half (chance 0.06), and the Spearman–Brown point at which the split-half would reach 0.7 is about 27 rounds per half from fit-once against about 136 from refit per half, about five times more; both lie beyond the 15 rounds per half of a season and are extrapolations.

**Resampling with a data-estimated prior (C5).** Proposition S4 predicts that the bootstrap raises the moment estimate of the prior variance of the passer offsets by about $\overline{1/I}$. Over 50 bootstrap draws per half, the increase divided by $\overline{1/I}$ is 1.01 and 1.06 for the event-based offsets and 0.82 and 1.04 for the tracking-based offsets, all within the registered range of 0.5 to 2. Proposition S5 predicts that half-sampling makes the refit standard errors of these above-expected metrics too large; the refit $\mathrm{Var}(z)$ is 0.165 and 0.216. Both predictions, registered before the data were analyzed, hold on independent data; this supports the two

first-order propositions on independent data. The registered counter-example of Proposition 2 (fit-once metrics with fixed-model standard errors) gives $\mathrm{Var}(z)$ between 0.83 and 0.95 for every one of the seven metrics tested (Figure S18), so the self-check gives values close to one even where fit-once reverses the sign of the reliability (M2, 0.85 [0.72, 1.01]) or nearly triples it (M6b, 0.92 [0.79, 1.08]).

**Refit standard errors of VAEP (C4, M6a).** The refit standard errors of the league-level VAEP are large relative to the half-season variation, $\mathrm{Var}(z) = 0.654$ [0.56, 0.77], so C4 fails for M6a. Unlike the Premier League VAEP metrics, whose refit $\mathrm{Var}(z)$ under the frequency-weighted bootstrap is 0.980 and 0.863 (Section 7), M6a stays below the registered range both under half-sampling, which the error does not affect, and under the frequency-weighted bootstrap (0.720 [0.62, 0.85]; registered 0.504). The cause has not been established. In a post-hoc check that was not registered, fixing the numbers of boosting iterations at the full-season choices left the half-sampling value, on which C4 is decided, essentially unchanged (0.654 to 0.675 [0.58, 0.79]) and moved the bootstrap towards 1 (0.504 to 0.766 [0.66, 0.90]), still below the registered range; the bootstrap part was added after the half-sampling result had been seen, to match the design of the Premier League check (Supplement S5.3).

**A prediction that failed (C7).** The registration reasoned that tracking features reduce the idiosyncratic noise, so that the fit-once bias of the tracking-based offsets should come closer to its limit of $-1$ than that of the event-based offsets. Both registered comparisons go the other way: the gap is $-1.210$ for the tracking version against $-1.442$ for the event version, and the mean placebo fit-once value is $-0.229$ against $-0.382$. The tracking versions also have lower refit-per-half reliability (0.616 against 0.745 for the league models, 0.560 against 0.689 with offsets). One possible explanation, which we have not tested, is that the tracking features absorb part of the variation that the event model attributes to players, leaving less for the offsets to absorb; the registered reasoning considered only the reduction of idiosyncratic noise.

**A second prediction that failed (C10).** The registration expected negative leakage for the published defensive-anticipation metric (M8), because its covariates include the player's own movement 0.5 s earlier, which partly identifies the player. Fit-once gives 0.921 [0.89, 0.94], refit per half 0.920 [0.89, 0.94] and cross-fit 0.919, so the prediction fails by 0.001, and no leakage is visible in either direction. Every player has at least 10,000 instances in each half, about 7.4 million in all, and the reliability is high. A possible explanation, which we have not tested, is that both the sampling noise of a player's metric and the estimation noise of the model are small relative to the differences between players, so that any leakage is too small to see. The intervals of M8 (half-sampling only, 50 draws per half, as registered) give $\mathrm{Var}(z) = 0.873$ [0.71, 1.11] under refit and 0.920 [0.74, 1.17] with fixed-model standard errors; no prediction was registered for them. In an exploratory check, the construction of the original paper, with the model fitted on one half and the metric computed on both, also gives 0.921 whichever half is used for fitting, so for this published metric that construction does not change the conclusion about its reliability.

**A flexible league-level model (C8).** The flexible pass model (M9) shows no visible memorization leakage on the registered split (gap $+0.027$, placebo fit-once 0.012; Supplement S5.3). The gap is not stable across splits: in all ten random balanced splits, an exploratory check added after the registered analyses, it is negative (mean $-0.038$, range $-0.085$ to $-0.003$; beyond $\pm 0.05$ in three of the ten), while M6a, part of C2, exceeds 0.05 in one of the ten ($+0.056$; mean $+0.023$). C8 is decided on the registered split and holds, but the result is sensitive to how the season is split; one possible explanation of the instability, which we have not tested, is that the positions of the other players partly identify the passer, which for an above-expected metric would produce negative leakage (Section 5).

**Deviations.** Three are recorded (Supplement S4). The bootstrap columns of M6a and M6b are affected by the early-stopping error of deviation 8 of the first registration and were rerun with the frequency-weighted bootstrap (M6a refit $0.504 \rightarrow 0.720$; M6b $0.712 \rightarrow 0.786$

[0.68, 0.92]; both still below the registered range); C4 is decided under half-sampling and is unaffected. The light metrics were run before M6, which the registration listed earlier, to use the machine while another analysis ran; only the order of computation changed, and no result was seen before the change. And code outside the replication's runner was edited after the freeze for the reruns of deviation 7; the replication uses one function from those modules, which is unchanged. The gradient-boosting metrics also depend on the order of the rows through their internal validation split; this is outside the scope of the registration and changes no decision (Supplement S5.3).

## S5.3 Pre-registered replication: further results

Source: the records of the replication's registered and exploratory analyses (Section 8); aggregate results only, without player names or rankings.

Table S39: Replication: $\mathrm{Var}(z)$ of the half-versus-half $z$ test on refit-per-half metrics, 95% $\chi^2$ intervals, 200 draws per half (M8: half-sampling only, 50 draws per half, as registered); no draw discarded. C4 is judged under half-sampling. The last column is the registered counter-example (fit-once metrics with fixed-model standard errors, half-sampling), for which no prediction was registered. Registered values; the bootstrap refit values of M6a and M6b are affected by the early-stopping error of deviation 8 (Supplement S4), and under the frequency-weighted bootstrap they are 0.720 [0.62, 0.85] for M6a and 0.786 [0.68, 0.92] for M6b; fixed-model values are unaffected.

| | half-sampling | | bootstrap | | counter-example |
| --- | --- | --- | --- | --- | --- |
| Metric | refit | fixed-model | refit | fixed-model | fit-once + fixed |
| M2 | 0.165 [0.14, 0.20] | 0.048 [0.04, 0.06] | 0.711 [0.60, 0.85] | 0.064 [0.05, 0.08] | 0.847 [0.72, 1.01] |
| M3 | 0.850 [0.72, 1.02] | 0.849 [0.72, 1.01] | 1.118 [0.95, 1.33] | 1.103 [0.94, 1.32] | 0.889 [0.76, 1.06] |
| M4 | 0.216 [0.18, 0.26] | 0.103 [0.09, 0.12] | 1.062 [0.90, 1.27] | 0.141 [0.12, 0.17] | 0.904 [0.77, 1.08] |
| M5 | 0.726 [0.62, 0.87] | 0.722 [0.61, 0.86] | 0.944 [0.80, 1.13] | 0.992 [0.84, 1.18] | 0.826 [0.70, 0.99] |
| M6a | 0.654 [0.56, 0.77] | 0.989 [0.85, 1.16] | 0.504 [0.43, 0.59] | 1.254 [1.08, 1.47] | 0.889 [0.77, 1.04] |
| M6b | 0.684 [0.59, 0.80] | 3.794 [3.27, 4.46] | 0.712 [0.61, 0.84] | 4.817 [4.15, 5.66] | 0.920 [0.79, 1.08] |
| M8 | 0.873 [0.71, 1.11] | 0.920 [0.74, 1.17] | — | — | 0.947 [0.77, 1.20] |

The refit bootstrap gives $\mathrm{Var}(z) = 1.06$ for M4, which is close to one although C5(a) shows that it inflates the prior variance: two biases combine there, and this does not make the bootstrap usable for such pipelines. For the two VAEP metrics the halves differ in level (mean $z$ between 0.09 and 0.47), so the uncentred mean of $z^2$ exceeds $\mathrm{Var}(z)$ by 0.01 to 0.21 (largest

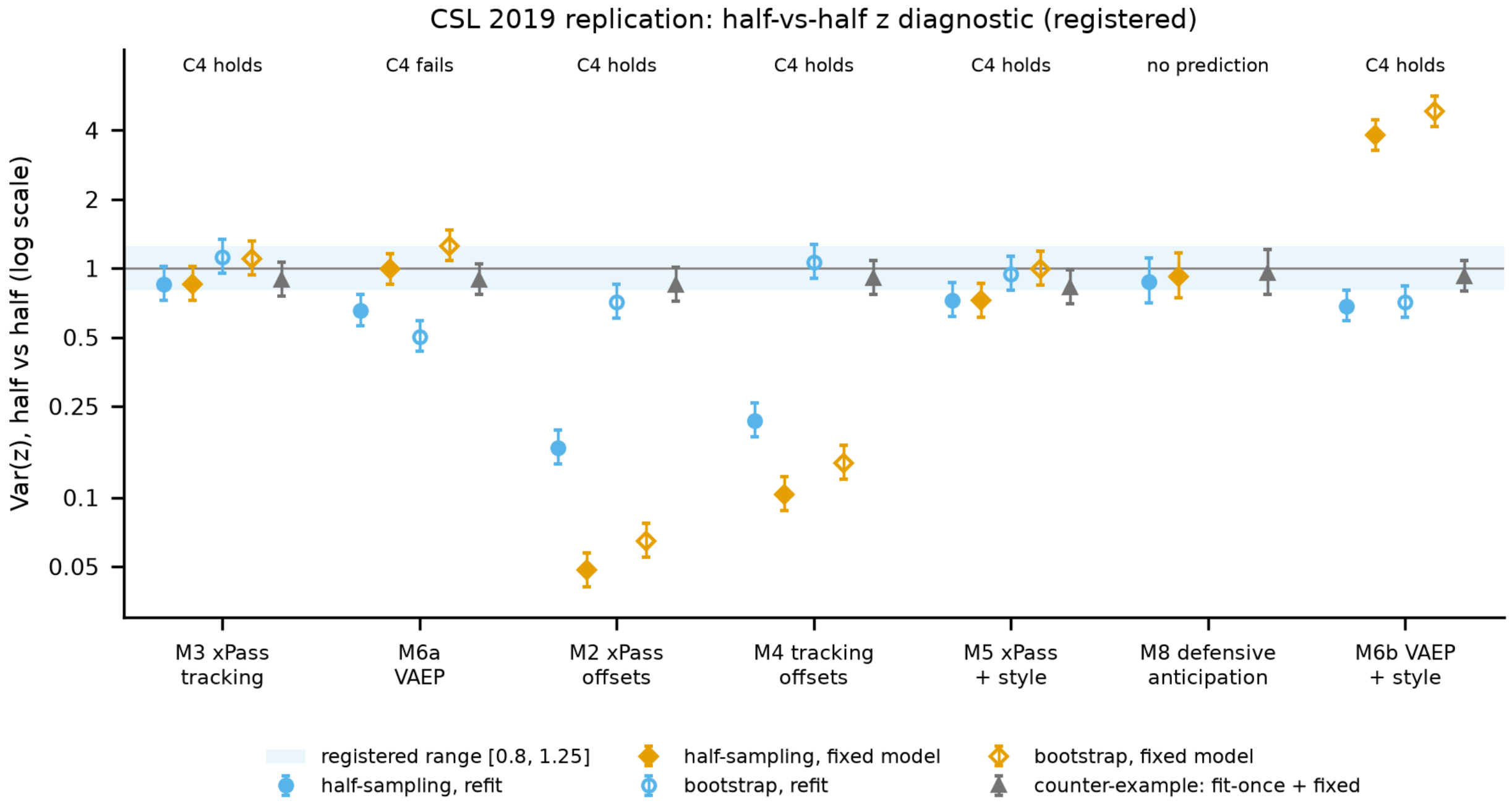


Figure S18: Replication (registered): $\mathrm{Var}(z)$ of the half-versus-half $z$ statistic (log scale) under half-sampling and the bootstrap, with refit and fixed-model standard errors, and the counter-example (fit-once metrics with fixed-model standard errors); bars: 95% $\chi^2$ intervals; band: the registered range $[0.8, 1.25]$. Near 1 means standard errors consistent with the half-difference variation; below 1, larger and above 1, smaller than it. 200 draws per half (M8: half-sampling only, 50 draws). C4 is judged under half-sampling, because the bootstrap inflates a data-estimated prior variance (Proposition S4, tested as C5). Source: `reports/paper/fig_csl_var_z`.

for M6b with fixed-model errors, 5.03 against 4.82); no decision changes. Resampling teams rather than players (exploratory, after the registered analyses) gives intervals for $\mathrm{Var}(z)$ 0.74 to 1.42 times as wide as the $\chi^2$ intervals, without changing any conclusion; for M6a the team-cluster interval of the refit half-sampling value is [0.56, 0.75], still below 0.8.

Spearman–Brown values for M2, reported without a prediction because the formula is not meaningful for negative correlations: on nested subsets of 25, 50, 75 and 100% of each half's matches, fit-once gives $-0.215$, $-0.439$, $-0.672$ and $-0.753$, and refit per half 0.501, 0.589, 0.669 and 0.689.

**The flexible league-level model (C8).** M9 uses the positions and velocities of the other 21 players relative to the passer, fitted by gradient boosting, and no player identity. Its gap

Table S40: Replication: placebo pseudo-players (true split-half 0), mean (SD) over 20 scramblings.

| Metric | fit-once | refit per half |
|---|---|---|
| M2 | −0.382 (0.053) | 0.002 (0.056) |
| M3 | 0.008 (0.063) | 0.008 (0.063) |
| M4 | −0.229 (0.055) | 0.012 (0.050) |
| M5 | −0.159 (0.056) | 0.005 (0.058) |
| M6a | −0.012 (0.069) | −0.005 (0.071) |
| M6b | 0.496 (0.076) | 0.013 (0.063) |
| M9 | 0.012 (0.076) | 0.008 (0.068) |

Table S41: Replication, C5(a): moment estimate of the prior variance of the passer offsets in the half fit and its mean over 50 refit bootstrap draws, against $\overline{1/I}$ over included players.

| Metric | Half | $\hat{\sigma}^2$ (half fit) | mean $\hat{\sigma}^2$ (bootstrap) | $\overline{1/I}$ | increase / $\overline{1/I}$ |
|---|---|---:|---:|---:|---:|
| M2 | A | 0.1245 | 0.1599 | 0.0350 | 1.01 |
| M2 | B | 0.1024 | 0.1390 | 0.0346 | 1.06 |
| M4 | A | 0.0811 | 0.1157 | 0.0423 | 0.82 |
| M4 | B | 0.0652 | 0.1092 | 0.0423 | 1.04 |

is +0.027 and its placebo fit-once value 0.012 (SD 0.076), both within the registered $\pm 0.05$. Its reliability is low (0.196 under fit-once, 0.168 under refit per half), so it behaves like the simple league-level models in leakage but not in reliability.

**Post-hoc check of M6a without early stopping (not registered).** With the numbers of boosting iterations fixed at the full-season early-stopping choices, the refit $\mathrm{Var}(z)$ of M6a is 0.675 [0.58, 0.79] under half-sampling (registered run 0.654) and 0.766 [0.66, 0.90] under the bootstrap (registered run 0.504); the fixed-model values are 0.933 (half-sampling; registered 0.989) and 1.198 (bootstrap; registered 1.254). The half-sampling check used the first 100 draws per half of the registered random streams; the bootstrap check was added after the half-sampling result had been seen. Fixing the iterations moves the bootstrap towards 1 without reaching it and leaves half-sampling unchanged. Much of the bootstrap's movement is explained by the early-stopping error of deviation 8: with the frequency-weighted bootstrap and early stopping the value is 0.720 [0.62, 0.85].

## Exploratory analyses registered as such

These analyses were registered as exploratory; they cannot support or overturn C1–C10.

Table S42: Replication, exploratory: reliability curves, split-half correlations (Pearson, fit-once / refit per half) on nested random subsets of each half's matches (about 30, 59, 89 and 118 matches), inclusion thresholds scaled with the fraction, both estimators on the same players. M2 and M6b equal the registered computation used for C9 (the Spearman–Brown prediction) to all digits. M8 has 82, 118, 145 and 152 players at the four fractions.

| Metric | 25% | 50% | 75% | 100% |
|---|---|---|---|---|
| M1 | 0.46 / 0.47 | 0.62 / 0.63 | 0.72 / 0.73 | 0.74 / 0.75 |
| M2 | −0.22 / 0.50 | −0.44 / 0.59 | −0.67 / 0.67 | −0.75 / 0.69 |
| M3 | 0.25 / 0.26 | 0.43 / 0.43 | 0.55 / 0.55 | 0.61 / 0.62 |
| M4 | −0.17 / 0.30 | −0.48 / 0.37 | −0.61 / 0.46 | −0.65 / 0.56 |
| M5 | 0.27 / 0.34 | 0.40 / 0.48 | 0.50 / 0.52 | 0.57 / 0.59 |
| M6a | 0.16 / 0.17 | 0.30 / 0.26 | 0.32 / 0.32 | 0.36 / 0.34 |
| M6b | 0.48 / 0.06 | 0.47 / 0.05 | 0.58 / 0.10 | 0.57 / 0.21 |
| M7a | 0.47 / 0.44 | 0.55 / 0.55 | 0.61 / 0.61 | 0.71 / 0.71 |
| M7b | 0.52 / 0.52 | 0.64 / 0.64 | 0.70 / 0.70 | 0.74 / 0.74 |
| M8 | 0.79 / 0.79 | 0.90 / 0.90 | 0.89 / 0.89 | 0.92 / 0.92 |
| M9 | 0.16 / 0.18 | 0.11 / 0.09 | 0.21 / 0.23 | 0.18 / 0.21 |

Table S43: Replication, exploratory: consequences for rankings (full season, round-parity halves; fit-once / refit per half; aggregates only): share of the top 20 in one half that is also in the top 20 of the other (chance in parentheses), median change in percentile rank between halves, and share of the top fifth in one half that falls to the bottom half of the other.

| Metric | $n$ | top 20 retained | median rank change | top fifth to bottom half |
|---|---|---|---|---|
| M1 | 268 | 0.50 / 0.50 (0.07) | 0.131 / 0.131 | 0.08 / 0.08 |
| M2 | 268 | 0.00 / 0.55 (0.07) | 0.453 / 0.108 | 0.91 / 0.09 |
| M3 | 268 | 0.55 / 0.50 (0.07) | 0.175 / 0.179 | 0.22 / 0.23 |
| M4 | 268 | 0.00 / 0.55 (0.07) | 0.455 / 0.160 | 0.87 / 0.27 |
| M5 | 268 | 0.50 / 0.40 (0.07) | 0.198 / 0.196 | 0.20 / 0.18 |
| M6a | 321 | 0.30 / 0.35 (0.06) | 0.159 / 0.162 | 0.34 / 0.31 |
| M6b | 321 | 0.50 / 0.25 (0.06) | 0.125 / 0.227 | 0.17 / 0.30 |
| M7a | 321 | 0.45 / 0.50 (0.06) | 0.121 / 0.121 | 0.09 / 0.10 |
| M7b | 321 | 0.35 / 0.35 (0.06) | 0.109 / 0.109 | 0.09 / 0.09 |
| M8 | 152 | 0.55 / 0.60 (0.13) | 0.069 / 0.059 | 0.00 / 0.00 |
| M9 | 268 | 0.25 / 0.25 (0.07) | 0.239 / 0.246 | 0.36 / 0.39 |

**Stabilization.** With 15 rounds per half, the refit-per-half split-half reaches 0.7 within the data for M1 (10.3 rounds per half), M7a (14.6) and M7b (11.5), and for M8 already at the smallest subset (3.75 rounds, where it is 0.79); it does not reach 0.7 within the data for

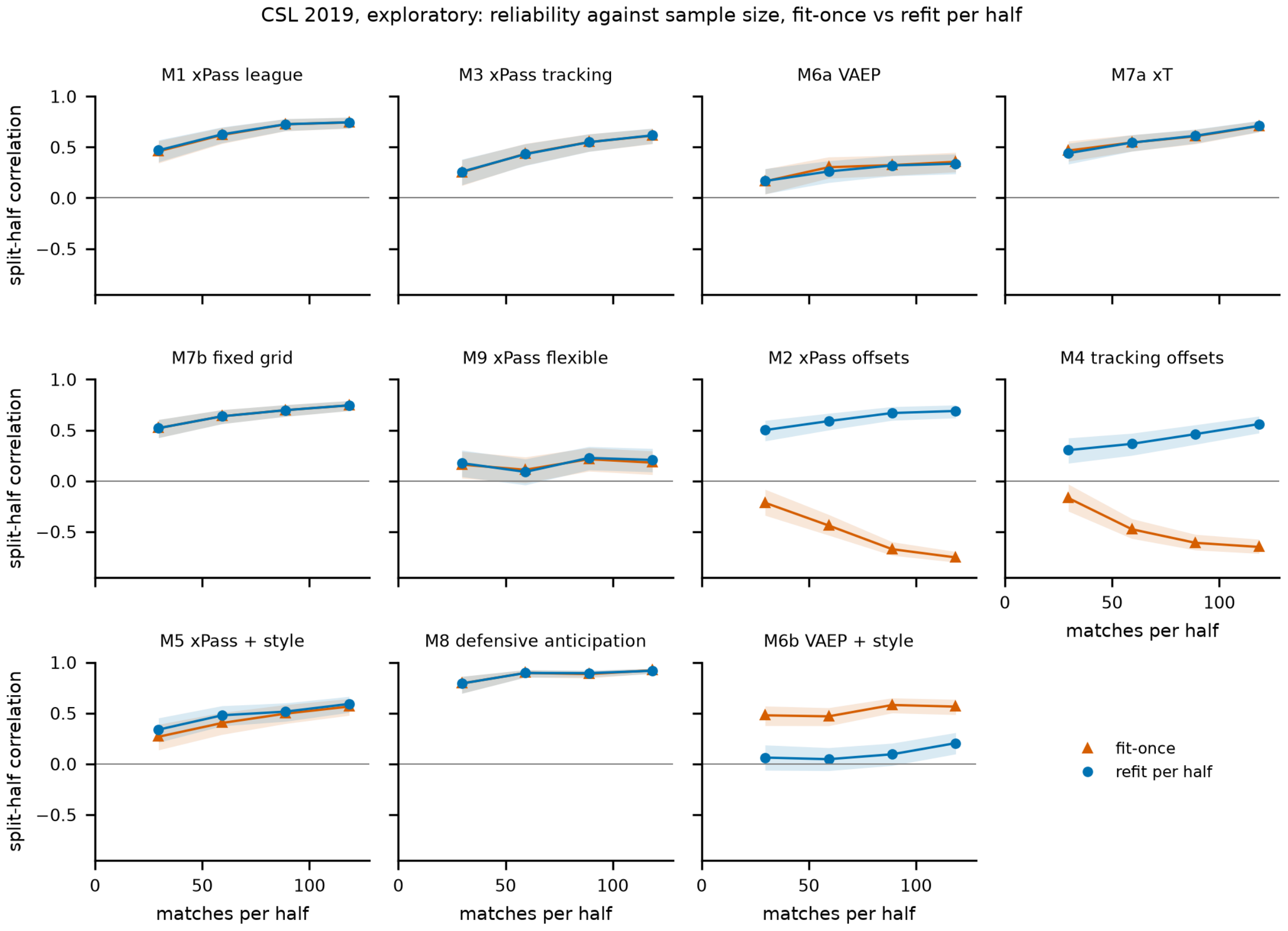


Figure S19: Replication, exploratory: reliability against the number of matches per half, fit-once (triangles) and refit per half (circles); bands: Fisher $z$ 95% intervals computed from the correlation and the number of players. Fit-once lies above refit per half at every size for M6b (by 0.36 to 0.49), below it for the offset metrics M2 and M4 at every size, and on it for the league-level models and M8. Source: `reports/paper/fig_csl_curves`.

M2–M6 and M9. Spearman–Brown points for 0.7 (fit-once / refit per half, in rounds per half; values above 15 are extrapolations beyond the data): M1 12.0 / 12.0, M3 22.1 / 21.8, M5 26.9 / 24.2, M6a 63.4 / 68.8, M6b 27.0 / 135.6, M7a 14.4 / 14.3, M7b 12.0 / 12.0, M8 3.0 / 3.1, M9 159.2 / 134.5; M2 and M4 have no fit-once point (negative split-half), and refit per half gives 15.8 and 27.5.

**M8 as constructed in the original paper.** With the model fitted on one half and the metric computed on both halves, the split-half is 0.921 [0.89, 0.94] when the model is fitted on the even rounds and 0.921 [0.89, 0.94] when it is fitted on the odd rounds (152 players),

equal to fit-once and refit per half to the second decimal.

**Randomness of the fitting algorithm.** Gradient boosting holds out an internal validation set that depends on the order of the rows. The registered reliability-curve stage, which orders the matches of each half at random with a fixed seed but uses the same matches and players as the main stage, gives at 100% split-half correlations of the four gradient-boosting metrics that differ by up to 0.04 (M6a 0.356 / 0.337 against 0.337 / 0.333 in the registered stage, fit-once / refit per half; M6b 0.565 / 0.205 against 0.589 / 0.199; M8 0.922 / 0.918 against 0.921 / 0.920; M9 0.180 / 0.207 against 0.196 / 0.168). For M9 the sign of the gap differs ($+0.027$ in the registered stage, $-0.027$ in the recomputation), but both lie inside the $\pm 0.05$ of C8, so C8 holds either way. This source of variation was outside the scope of the first registration as well. C9 is decided on the reliability-curve stage, as registered (its 50% and 100% values, 0.469 extrapolated to 0.638, and 0.205), and the other predictions on the main stage.

# References


Andrews, M. J., Gill, L., Schank, T., and Upward, R. (2008). High wage workers and low wage firms: Negative assortative matching or limited mobility bias? *Journal of the Royal Statistical Society Series A: Statistics in Society*, 171(3):673–697.

Brill, R. S., Yurko, R., and Wyner, A. J. (2025). Analytics, have some humility: A statistical view of fourth-down decision making. *The American Statistician*, 79(3):393–409.

Carlin, B. P. and Gelfand, A. E. (1990). Approaches for empirical Bayes confidence intervals. *Journal of the American Statistical Association*, 85(409):105–114.

Cervone, D., D'Amour, A., Bornn, L., and Goldsberry, K. (2016). A multiresolution stochastic process model for predicting basketball possession outcomes. *Journal of the American Statistical Association*, 111(514):585–599.

Chernozhukov, V., Chetverikov, D., Demirer, M., Duflo, E., Hansen, C., Newey, W., and Robins, J. (2018). Double/debiased machine learning for treatment and structural parameters. *The Econometrics Journal*, 21(1):C1–C68.

Chetty, R., Friedman, J. N., and Rockoff, J. E. (2014). Measuring the impacts of teachers I: Evaluating bias in teacher value-added estimates. *American Economic Review*, 104(9):2593–2632.

Decroos, T., Bransen, L., Van Haaren, J., and Davis, J. (2019). Actions speak louder than goals: valuing player actions in soccer. In *Proceedings of the 25th ACM SIGKDD International Conference on Knowledge Discovery & Data Mining (KDD)*.

Decroos, T. and Davis, J. (2020). Player vectors: Characterizing soccer players’ playing style from match event streams. In *Machine Learning and Knowledge Discovery in Databases (ECML PKDD 2019)*, pages 569–584. Springer.

Efron, B. (2014). Estimation and accuracy after model selection. *Journal of the American Statistical Association*, 109(507):991–1007.

Efron, B. and Tibshirani, R. (1997). Improvements on cross-validation: The .632+ bootstrap method. *Journal of the American Statistical Association*, 92(438):548–560.

Field, C. A. and Welsh, A. H. (2007). Bootstrapping clustered data. *Journal of the Royal Statistical Society Series B: Statistical Methodology*, 69(3):369–390.

Franks, A. M., D’Amour, A., Cervone, D., and Bornn, L. (2016). Meta-analytics: tools for understanding the statistical properties of sports metrics. *Journal of Quantitative Analysis in Sports*, 12(4). arXiv:1609.09830.

Guan, T., Sarkar, S., and Swartz, T. B. (2024). Comparison of individual playing styles in football. *Journal of Quantitative Analysis in Sports*, 20(4):351–364.

Kapoor, S. and Narayanan, A. (2023). Leakage and the reproducibility crisis in machine-learning-based science. *Patterns*, 4(9):100804.

Kaufman, S., Rosset, S., Perlich, C., and Stitelman, O. (2012). Leakage in data mining: Formulation, detection, and avoidance. *ACM Transactions on Knowledge Discovery from Data*, 6(4):1–21.

Kline, P., Saggio, R., and Sølvsten, M. (2020). Leave-out estimation of variance components. *Econometrica*, 88(5):1859–1898.

Laird, N. M. and Louis, T. A. (1987). Empirical Bayes confidence intervals based on bootstrap samples. *Journal of the American Statistical Association*, 82(399):739–750.

Murphy, K. M. and Topel, R. H. (1985). Estimation and inference in two-step econometric models. *Journal of Business & Economic Statistics*, 3(4):370–379.

Pagan, A. (1984). Econometric issues in the analysis of regressions with generated regressors. *International Economic Review*, 25(1):221–247.

Pernot, P. (2022). Prediction uncertainty validation for computational chemists. *The Journal of Chemical Physics*, 157(14):144103.

Shaw, L. (2020). LaurieOnTracking: code for working with Metrica tracking and event data. GitHub repository, Friends-of-Tracking-Data-FoTD. Includes the expected possession value grid `EPV_grid.csv` (added June 2020).

Van Roy, M., Robberechts, P., Decroos, T., and Davis, J. (2020). Valuing on-the-ball actions in soccer: a critical comparison of xT and VAEP. In *Proceedings of the AAAI-20 Workshop on Artificial Intelligence in Team Sports*. https://tomdecroos.github.io/reports/xt_vs_vaep.pdf.

Wu, L. and Swartz, T. (2023). Evaluation of off-the-ball actions in soccer. *Statistica Applicata – Italian Journal of Applied Statistics*, 35(2).



\end{document}